\documentclass[11pt]{article}

\usepackage[english]{babel}
\usepackage[utf8]{inputenc}
\usepackage{csquotes}
\usepackage{amsmath}
\usepackage{mathtools}
\mathtoolsset{showonlyrefs}
\usepackage{amssymb}
\usepackage{graphicx}
\usepackage{caption}
\usepackage{float}
\usepackage{pdflscape}
\usepackage{adjustbox}
\usepackage{tabularx}
\usepackage{rotating}
\usepackage{tablefootnote}
\usepackage{threeparttable}
\usepackage{subcaption} 
\usepackage{placeins}
\usepackage[colorinlistoftodos]{todonotes}
\usepackage[left=0.8in, right=0.8in, bottom=1in, top=1in]{geometry}
\usepackage{tikz}
\usetikzlibrary{positioning,shapes.geometric,arrows.meta,calc}

\usepackage{afterpage}
\usepackage{enumitem}
\usepackage{footnote}
\usepackage{pdfpages}
\usepackage{wrapfig}
\usepackage{booktabs}
\usepackage{breqn}
\usepackage{longtable}
\usepackage{xcolor}
\usepackage{hyperref}
\usepackage{bookmark}
\usepackage{multirow}
\usepackage{boxedminipage}
\usepackage{empheq}
\usepackage{tcolorbox}
\usepackage{fancybox}
\usepackage{array}
\usepackage{setspace}
\usepackage{bbm}

\usepackage{amsmath, amssymb, amsthm}

\usepackage{microtype}

\newtheorem{proposition}{Proposition}
\newtheorem{lemma}{Lemma}
\newtheorem{remark}{Remark}
\newtheorem{corollary}{Corollary}
\newtheorem{definition}{Definition}

\newcommand{\dd}{\mathrm{d}}

\usepackage{subcaption}
\graphicspath{{figures/}} %

\usepackage[backend=biber,style=apa,hyperref=true]{biblatex}
\DeclareLanguageMapping{american}{american-apa}

\hypersetup{
    colorlinks=true,
    linkcolor=blue,
    citecolor=blue,
    urlcolor=blue,
    pdftitle={The Carbon Cost of Computing: AI, Data Externalities, and Climate Policy},
    pdfauthor={Julia M. Schmidt}
}

\title{
\LARGE \textbf{The Carbon Cost of Computing: \\
AI, Data Externalities, and Climate Policy}\thanks{
I am deeply grateful to my supervisor Lise Patureau for numerous discussions and detailed feedback throughout this project.
I also thank Isaac Baley, Ghassane Benmir, Bruno Conte, Stefano Carattini, Garth Heutel, Vahagn Jerbashian, David Nagy, Rachel Ngai, Albert Marcet, Gernot Müller, Nicholas Kozeniauskas, Oscar Lange, Céline Poilly, Alejandro Rábano, Hugo Reichardt, Andrea Titton, Fabien Tripier, Peio Villanueva, and Gauthier Vermandel for helpful discussions and comments, and participants at the World Conference of Environmental and Resource Economics (WCERE 2026), the ECB conference ``Central Banking Economic Modelling Frontiers: Trends, Cycles and Structural Shifts'', the 11th Green Finance Research Advances Conference organised by the Institut Louis Bachelier and the Banque de France, UPF–BSE–CREI Macro Lunch and the PhD Seminar at Université Dauphine for valuable suggestions. All remaining errors are my own.
}
}

\author{
\large
\textbf{Julia M. Schmidt}\thanks{Université Paris Dauphine–PSL, \texttt{julia.schmidt@dauphine.psl.eu}.}\\
\normalsize Université Paris Dauphine–PSL
}

\date{December 8, 2026\\[0.7em]
{\normalsize\itshape Working paper. Comments welcome.}}

\begin{document}

\maketitle

\begin{abstract}
  How does AI adoption affect emissions and optimal
  carbon pricing? We develop a dynamic
  general-equilibrium model in which AI services
  are produced using carbon-intensive compute
  and unpriced, household-generated data.
  Calibrating the model to the United States,
  we find that AI raises emissions across
  all productivity scenarios. At the first
  best, emissions increase by 6.3--22.9
  percent, while the social cost of carbon
  rises to \$24--\$32 per tonne for domestic
  damages and \$121--\$137 for global damages.
  A government required to introduce a carbon tax while market power and the data externality remain uncorrected faces a trade-off: carbon taxation reduces climate damages but further restricts the productive use of AI. In our baseline calibration, the welfare-maximizing tax is 62 percent below the first-best Pigouvian benchmark. Combining carbon pricing with a subsidy correcting the GenAI markup and a payment for household-generated data generates welfare gains equivalent to \$152 billion in annual U.S. consumption.
  \bigskip


\end{abstract}

\vfill

\clearpage

\section{Introduction}

Artificial intelligence (AI) is transforming production, but the infrastructure required to produce it is increasingly energy-intensive. In the United States, data centres accounted for 4.4 percent of electricity consumption in 2023 \parencite{shehabi2024datacenters}, while real energy use in data processing and hosting has grown by approximately 15 percent annually since 2005 \parencite{bea2026klems}. Technology firms, such as Amazon and Meta, are now building gas-fired power plants for their data centres. These plants could lock in hundreds of millions of tonnes of CO$_2$ for decades \parencite{halper2026climate}. 
The impact of AI on aggregate emissions, however,
depends not only on the energy required to produce it,
but also on how its adoption changes economic activity.
Productivity gains may expand aggregate output and
shift production across sectors with different emissions intensities. AI may thus change the composition of production inputs and sectoral allocation.

Beyond its physical infrastructure, AI production
relies on another essential input: data. Much of
these data are generated through household transactions,
such as purchases, online searches, and the use
of digital services. Firms can use this information
to train AI models, often without compensating
households for the data they generate
\parencite{jones2020nonrivalry,coyle2023valueofdata}.
Data and compute are technological complements:
extracting greater value from data requires additional
computing resources \parencite{demirer_data_2024}.
Moreover, the provision of frontier AI services is
concentrated among a small number of large firms,
raising concerns about market power
\parencite{korinek2025concentrating}. Carbon pricing therefore involves a trade-off.
While a carbon tax reduces emissions and
climate damages, it also raises the cost of
compute and may reduce household-generated
data, further restricting AI production
already distorted by market power and
unpriced data.

A growing literature studies the macroeconomic implications
of data and AI \parencite{baley_data_2025,farboodi2023data,
jones2020nonrivalry}, while climate-economy models examine
the effects of production and technological change on
emissions and optimal carbon pricing
\parencite{golosov2014optimal,acemoglu2012environment,
popp2004entice}. However, models of the data economy
typically abstract from the physical resources and
emissions required to process data, while climate-economy
models do not explicitly account for the market failures
associated with AI production. How does AI adoption
change emissions and the social cost of carbon? And how
should carbon be priced when AI providers exercise market
power and use data generated by households without
paying for them? This paper bridges these literatures.
We show that AI increases the social cost of carbon,
but that the welfare-maximizing carbon tax can lie
substantially below it. Our results show that carbon pricing alone is insufficient to restore efficiency: a broader policy mix must also address the distortions in AI production.

We develop a dynamic general-equilibrium model in which
an upstream generative AI (GenAI) sector combines
carbon-intensive compute with household-generated data
and sells AI services at a markup to services and
manufacturing. The two downstream sectors differ in
their use of AI and their emissions intensity. We
first derive an analytical benchmark model that characterizes
the effects of AI on the social cost of carbon and
identifies the distortions governing optimal carbon
pricing. We then calibrate the full GE model to U.S. industry
accounts to quantify AI adoption under alternative
productivity scenarios. 

\clearpage

Two main results emerge. First, AI raises
emissions and the social cost of carbon
across all three productivity scenarios,
even when its economic benefits are limited.
Under business as usual, AI reduces output
in the skeptic scenario, while correcting
distortions in AI production at the first
best allows larger economic gains, accompanied
by greater increases in emissions. The
domestic social cost of carbon rises from
\$22.2 without AI to \$24.2--\$31.7 per
tonne of CO$_2$ with AI. Accounting for damages worldwide yields \$121--\$137 per tonne at market exchange rates. Second, the welfare-maximizing carbon tax
is substantially below the social cost
of carbon. In our baseline calibration,
a government required to introduce a carbon
tax while distortions in AI production
remain uncorrected sets a tax 62 percent
below the first-best Pigouvian benchmark.
Correcting these distortions alongside
carbon pricing generates welfare gains
of 1.09 percent in consumption-equivalent
terms, equivalent to approximately
\$152 billion in annual consumption,
compared with 0.10 percent under the
second-best tax alone.

\paragraph{Theoretical framework.}
To understand the mechanisms behind these results,
we develop an analytical benchmark extending
\textcite{golosov2014optimal}. The benchmark
demonstrates that AI increases the economic value exposed
to climate damages. Climate damages affect not
only services and manufacturing but also the
production of compute used by AI. We derive an
expression showing how this additional exposure
raises the social cost of carbon relative to
aggregate output. The benchmark also identifies
three channels through which AI affects aggregate
emissions: direct emissions from compute production,
changes in aggregate output, and the reallocation
of production between services and manufacturing.
The latter two can amplify or offset compute-related
emissions, depending on AI productivity and sectoral
emissions intensities. We then examine how market power and unpriced
household-generated data distort the decentralized
allocation relative to the first best. Both
distortions restrict AI production, even when
emissions are priced at their social cost.
Correcting these distortions alongside the
climate externality restores the first-best
allocation.

Our main analytical result concerns a government
required to introduce a carbon tax while these
distortions remain uncorrected. We derive a
welfare decomposition that identifies the
trade-off faced by the government. A higher
carbon tax reduces emissions and the associated
climate damages, but also raises the cost of
compute and may reduce the generation of
household data through its effects on consumption. 
Since compute and data are both productive inputs
into AI, these effects reduce the economic gains
from AI adoption. When higher carbon taxation
reduces compute use and consumption, the
welfare-maximizing tax can therefore lie below
the social cost of carbon. 

\paragraph{Quantification.} To assess the quantitative magnitudes of these
mechanisms, we turn to the full dynamic model. This allows us to study AI adoption and its
implications for emissions, welfare, and
environmental policy. We calibrate the model
to the pre-GenAI U.S. economy in 2022 using industry accounts,
household expenditure data, and evidence on
data-centre energy consumption. Three features are particularly important for
our analysis. Services use AI-related inputs
approximately twice as intensively as manufacturing,
while manufacturing is about five times as emissions-intensive
as services. These differences determine how the
reallocation of production affects aggregate
emissions. Data and compute are difficult to substitute in AI production, with an estimated elasticity of substitution of 0.44
\parencite{demirer_data_2024}. We measure a GenAI markup of 1.12 using the profit-share method of \textcite{hall1988relation}, applied to the BEA--BLS industry-level production account \parencite{bea2026klems}.
A key parameter is the elasticity of
household data generation with respect to
consumption. We estimate it using an Engel curve
for online spending from the U.S. Consumer
Expenditure Survey, treating online purchases
as a proxy for data-generating activity
\parencite{bls2025cepumd}. The resulting
elasticity of 0.9 determines the strength
of the data externality. We discipline
the calibration using aggregate capital
intensity and investment. The model also
captures the broad distribution of
emissions across services and manufacturing,
although it understates the employment
share of services. Holding the
calibrated parameters fixed, we then introduce
AI and examine three productivity scenarios,
ranging from conservative to transformative
improvements
\parencite{acemoglu2024simple,korinek2026transformative}.

\paragraph{Quantitative results.}

Our first result is that AI raises emissions
and the social cost of carbon across all
three productivity scenarios. The domestic
social cost of carbon rises from \$22.2 per
tonne of CO$_2$ without AI to
\$24.2--\$31.7 with AI. Accounting for
damages worldwide yields \$121--\$137
per tonne at market exchange rates.\footnote{
Our no-AI domestic estimate is comparable
to the \$17 per tonne of CO$_2$ estimated by
\textcite{carattini_climate_2023}.
Our estimates including global damages
are of a similar order of magnitude to
the \$185 reported by
\textcite{rennert2022comprehensive}
and the \$190 of \textcite{epa2023scc}.
Valuing global damages at purchasing
power parity yields \$207--\$230 per
tonne of CO$_2$.} Under business as usual, the economic
effects of AI depend on its productivity.
Output falls by 7.4 percent in the skeptic
scenario but rises by 10.8 percent under
transformative AI. Emissions nevertheless
increase across all three scenarios,
by 1.4--19.0 percent. At the first best, correcting the
distortions in AI production allows
larger economic gains, but also leads
to greater increases in emissions,
of 6.3--22.9 percent. Compute production
adds approximately 9--11 percentage
points to emissions, while changes in
aggregate output and sectoral reallocation
can amplify or offset this increase.
The social cost of carbon relative to
aggregate output rises by 13--24 percent
across scenarios.

Our second result concerns a U.S. government
required to introduce a carbon tax while
GenAI market power and the data externality
remain uncorrected. The welfare-maximizing
tax is substantially below the Pigouvian
benchmark. Both distortions already restrict
AI production. A higher carbon tax reduces
emissions and climate damages, but also
raises the cost of compute and, in our
calibration, reduces consumption and the
data households generate. The government
therefore faces a trade-off between reducing
climate damages and further restricting
the productive use of AI. In the baseline scenario, the second-best
domestic carbon tax is \$9.3 per tonne
of CO$_2$, compared with the first-best
SCC of \$24.2, a gap of approximately
62 percent. Considering each distortion
in isolation, market power accounts for
17 percentage points of the gap and the
data externality for 42 percentage points.
The gap widens with AI intensity and
when household data generation responds
more strongly to consumption.

A policy mix combining carbon pricing
with a subsidy correcting the GenAI markup
and a payment for household-generated data
restores the first-best allocation.
It raises welfare by 1.09 percent
in consumption-equivalent terms,
equivalent to approximately \$152 billion
in annual U.S. consumption, compared with
0.10 percent under the second-best tax alone.
Implementing the data payment, however,
requires measuring and valuing the
contribution of household-generated data
to AI production.

\paragraph{Related Literature.}

Our paper contributes to the macroeconomic
literature on data and AI. A growing literature
studies how data generated through economic
activity improve productivity and economic
outcomes \parencite{farboodi2021model,
baley_data_2025,asriyan_macroeconomics_2025, jones2020nonrivalry}.
A central contribution of
\textcite{jones2020nonrivalry} is to show
how the non-rival nature of data creates
a divergence between private and social
returns. Building on this framework,
\textcite{cong2022endogenous} study data
generated through household consumption
and the resulting inefficiencies in data
provision. We follow this approach by
modelling data as a non-rival input
generated through household consumption,
whose productive value households do not
internalize. Data and compute are complementary inputs into
AI production, as documented empirically by
\textcite{demirer_data_2024}. We build on this
evidence by modelling AI services as produced
from household-generated data and compute,
with compute production requiring physical
resources and generating emissions.
We thus connect the economic incentives
governing data generation with the
environmental costs of AI production. A paper close to us is
\textcite{yang2024nonrivalry}, who also connect
non-rival data to environmental externalities,
but through directed technical change.
Our focus is instead on AI-generated emissions and their
implications for optimal carbon pricing.

Further, we relate to the literature on environmental
macroeconomics. We build on the dynamic
climate-economy framework of
\textcite{golosov2014optimal}, which links
economic activity, climate damages, and
optimal carbon taxation. We combine this
tradition of integrated assessment
\parencite{nordhaus_projections_2018}
with a richer macroeconomic production
structure, incorporating endogenous
abatement, capital accumulation, and
labor supply
\parencite{heutel_how_2012,
carattini_climate_2023}. Recent general-equilibrium studies have
begun to examine the environmental
consequences of AI.
\textcite{alpine2026enabled} model
AI-driven productivity improvements in
energy production, while
\textcite{bogmans2025power} examine
the effects of growing data-centre
electricity demand. We complement these
approaches by modelling AI as an
endogenously produced intermediate input
that combines data and compute and is
used across sectors. This allows us
to study how AI adoption changes emissions
through compute production, aggregate
output, and sectoral reallocation, while
also accounting for the additional
exposure of compute production to
climate damages. We characterize the
resulting implications for the social
cost of carbon.

Our main policy contribution relates to the
literature on second-best environmental taxation.
\textcite{buchanan1969external} shows that
market power can make Pigouvian taxation
inefficient when production is already
restricted by monopoly pricing.
A broader public-finance literature examines
how environmental taxation interacts with
pre-existing fiscal distortions
\parencite{bovenberg1994environmental,
goulder1995environmental,
parry1995pollution,fullerton2001environmental}.
\textcite{barrage2020optimal} extends this
analysis to a dynamic climate-economy model
with distortionary taxation. Related work
examines imperfect competition in environmental
policy
\parencite{fullerton2002cap,
jondeau2023environmental}. We identify a distinct interaction between
carbon pricing and the generation of
household data. While market power in AI
production introduces a familiar distortion,
households also generate productive data
through consumption without being compensated
for their value. Carbon pricing reduces
consumption and therefore the data available
for AI production, adding a cost that households
do not account for in their decisions.
We show how this additional margin, alongside
market power, can drive the welfare-maximizing
carbon tax below the social cost of carbon,
even in the absence of distortionary
fiscal taxation.

Finally, our quantitative analysis draws on
empirical evidence on data-centre electricity
consumption and its environmental footprint
\parencite{masanet2020recalibrating,
shehabi2024datacenters,muller2026datacenters}.
In particular, we use the estimates of
\textcite{guidi2024datacenters} to calibrate
the emissions intensity of compute production.
Related empirical studies examine the local
effects of data-centre expansion
\parencite{feher2025public} and the relationship
between AI adoption and emissions across
regions and firms
\parencite{BonfiglioliEtAl2025,
yu2025carboncloud}.
We complement this evidence with an
economy-wide analysis that accounts for
both the direct emissions from compute
and the indirect effects of AI adoption
through aggregate output and sectoral
reallocation, and examines their implications
for optimal carbon pricing.

\paragraph{Outline.}
Section~\ref{sec:facts} documents the environmental footprint of computing
in the United States.
Section~\ref{sec:toy} develops a benchmark model and derives the main theoretical results.
Sections~\ref{sec:model} and \ref{sec:optimal_policy}
present the quantitative model and characterize
optimal policy.
Section~\ref{sec:calibration} describes the
calibration and model validation.
Section~\ref{sec:results} presents the
quantitative results. Section~\ref{sec:conclusion} concludes.

\section{Stylised Facts}
\label{sec:facts}

In the summer of 2024, the AI firm xAI assembled a supercomputer of one
hundred thousand graphics processors in a converted Memphis factory in
under four months, powering it in part with on-site gas
turbines.\footnote{Figures evolve quickly as the site expands;
contemporaneous reporting put the initial ``Colossus'' cluster at roughly
100{,}000 GPUs and a power draw in the hundreds of megawatts, backed by
on-site gas turbines and battery storage.}
Data centres as a whole consumed 4.4 per cent of United States electricity
in 2023 \parencite{shehabi2024datacenters}, while recent estimates suggest that more than half of the electricity attributed to U.S. hyperscale facilities is still generated from fossil fuels \parencite{guidi2026hyperscale}.
The productivity gains from artificial intelligence remain uncertain
\parencite{brynjolfsson2017artificial,
brynjolfsson_rock_syverson_2021,acemoglu2024simple,korinek2026transformative}.

The resource requirements of AI production
are already visible, while its aggregate
productivity gains remain uncertain.
Producing AI services requires compute,
data, capital, labour, and electricity.
AI can therefore affect emissions both
through the resources used to produce it
and through changes in economic activity.
This section documents the growing resource
requirements of AI production and the
sectoral differences that shape its
environmental effects.

\paragraph{AI production requires compute and accumulated data.}

\begin{figure}[!htbp]
\centering
\includegraphics[width=0.92\textwidth]{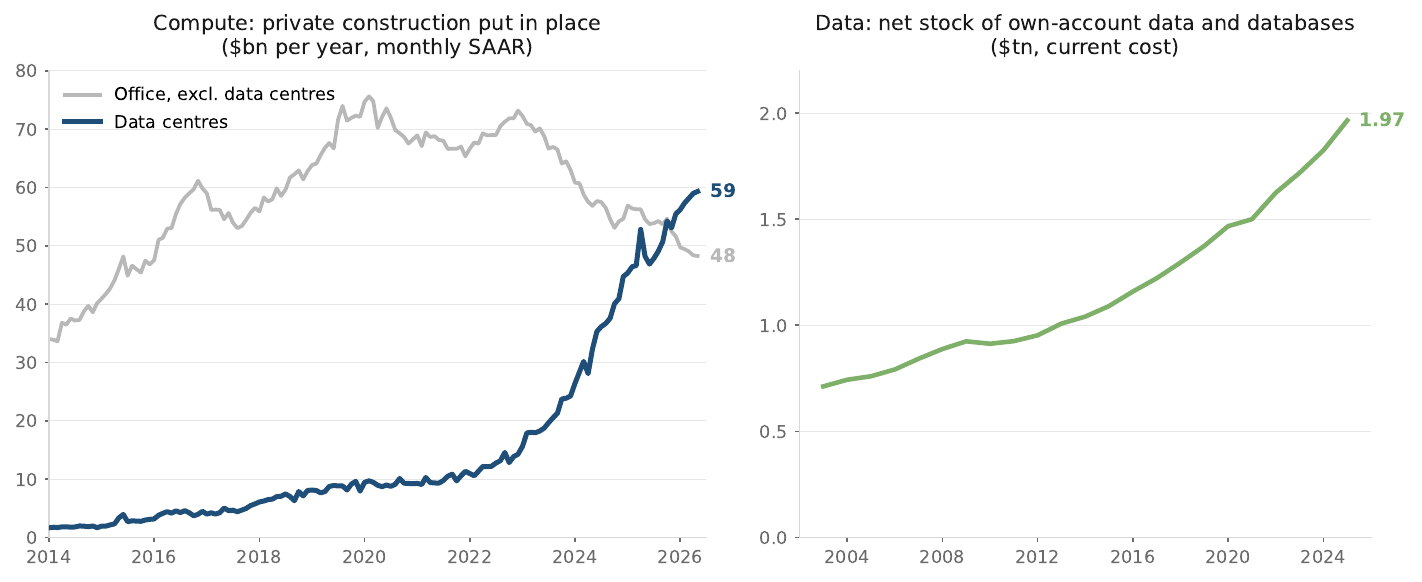}
\caption{Compute infrastructure and the stock of data assets.}
\label{fig:fact_buildout}
\vspace{2pt}
\centering
\begin{minipage}{0.95\textwidth}
\footnotesize
\emph{Note.} Left: private construction put in place, monthly at a
seasonally adjusted annual rate; office construction excludes data centres.
Right: experimental estimate of the United States net stock of own-account
data and database assets, current-cost valuation at year end, economy wide
(private industries and government). The 2024 observation is reported in
the text of the source paper, whose published appendix ends in 2023.
\emph{Sources:} Census Bureau, Value of Construction Put in Place;
\textcite{santiagocalderon2026data}; author's calculations.
\end{minipage}
\end{figure}

The expansion of AI has been accompanied by a rapid build-out of compute
infrastructure. Annual private construction put in place for data centres
rose from less than \$2 billion in 2014 to \$59 billion by mid-2026
(Figure~\ref{fig:fact_buildout}, left panel). By 2025, the United States
was investing more in the construction of data centres than of
conventional offices. Training data are themselves a central input into
model development: dataset sizes used to train large language models have
doubled roughly every six months, with the largest known training corpora
now reaching on the order of fifteen trillion tokens
\parencite{gans2026marketpower,aiindex2025,epoch2025datasets,epoch2024scaling}.

More broadly, data generated and recorded in the course of economic
activity can be organised and retained for repeated productive use, and
the resources devoted to organising and retaining them are an investment.
Experimental estimates that capitalise own-account data and databases on
that principle put the resulting United States net stock close to
\$2.0 trillion in 2024, against \$0.7 trillion in 2002
(Figure~\ref{fig:fact_buildout}, right panel).\footnote{\textcite{santiagocalderon2026data},
previewing the SNA~2025 decision to capitalise own-account data.
Investment is valued at the sum of costs and the stock accumulated by
perpetual inventory at a geometric depreciation rate of one third; the
series is economy wide, with government about a fifth of the stock. The
published appendix carries the net stock to 2023, at \$1{,}825 billion;
the \$1{,}966 billion for 2024 is reported in the text of the paper and is
the same series continued, since with the published 2024 investment it
implies a price index of 107.2 against 105.4 in 2023.}

These estimates illustrate the growing
economic resources devoted to accumulating
and organising data, alongside investment
in physical compute infrastructure.\footnote{
The national-accounts boundary is narrower
than the data flow of the model in
Section~\ref{sec:model}. Data are capitalised
only where resources are deliberately devoted
to recording and organising them for repeated
use, and data arising as a by-product of
other activity enter only once they are
intentionally stored or organised for reuse
\parencite{mitchell2021data}. The series is
therefore an empirical counterpart to treating
data as an accumulated productive asset,
not a measure of the data on which AI models
are trained.}
Operating compute infrastructure, however,
also requires a continuous supply of electricity.

\FloatBarrier
\paragraph{Producing compute consumes energy.}

\begin{figure}[!htbp]
\centering
\includegraphics[width=0.92\textwidth]{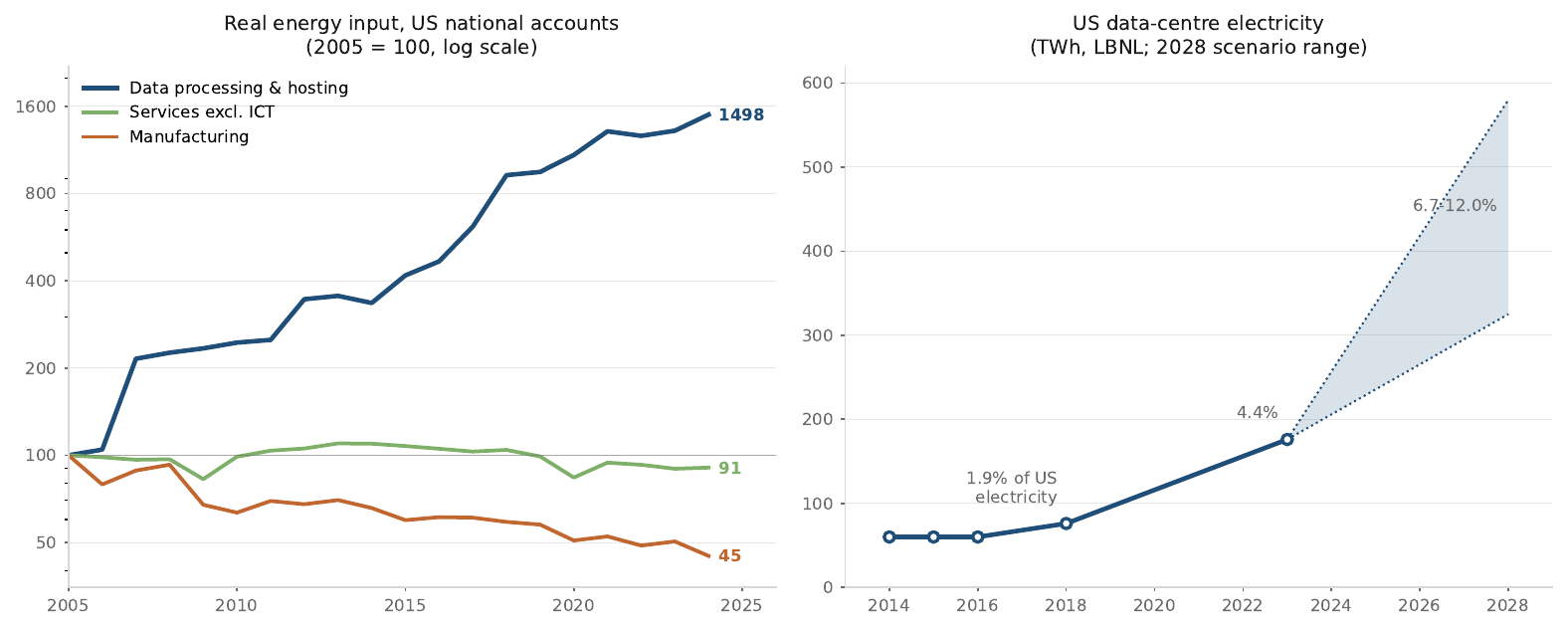}
\caption{Energy use in the accounts and in physical units.}
\label{fig:fact_energy}
\vspace{2pt}
\centering
\begin{minipage}{0.95\textwidth}
\footnotesize
\emph{Note.} Left: real energy input by sector. Each industry's quantity
index is valued at its own 2017 energy cost so that the series are
summable across industries. Series are indexed to $2005=100$ and shown on
a logarithmic scale. Right: total United States data-centre electricity
consumption, beginning in 2014, the first year covered. The 2028 range
reflects LBNL's equipment and cooling scenarios.
\emph{Sources:} BEA--BLS KLEMS; \textcite{shehabi2024datacenters};
author's calculations.
\end{minipage}
\end{figure}

Real energy use in data processing and hosting rose almost fifteen-fold
between 2005 and 2024. Over the same period, energy use remained broadly
unchanged in the rest of services and fell by more than half in
manufacturing (Figure~\ref{fig:fact_energy}, left panel). This increase
predates the recent generative-AI boom and reflects a longer expansion of
data- and compute-intensive production.\footnote{The expansion of the
sector explains only part of the increase. Between 2015 and 2024, energy
use per unit of output rose by 14 per cent in data processing, while it
fell by 23 per cent in manufacturing. Differences in energy prices do not
explain the pattern, since the industries faced similar price movements.
The series begins in 2005 because earlier data contain a sharp temporary
discontinuity in measured energy use that is not mirrored in output or
energy prices.}

Physical estimates of data-centre electricity consumption show a similar
increase. U.S. data centres consumed approximately 60 terawatt-hours
annually in 2014--2016 and 176 terawatt-hours in 2023. Electricity
consumption is projected to reach 325--580 terawatt-hours by 2028
(Figure~\ref{fig:fact_energy}, right panel)
\parencite{shehabi2024datacenters}.

\FloatBarrier
\paragraph{Compute-related inputs are used unevenly across sectors.}

\begin{figure}[!htbp]
\centering
\includegraphics[width=0.85\textwidth]{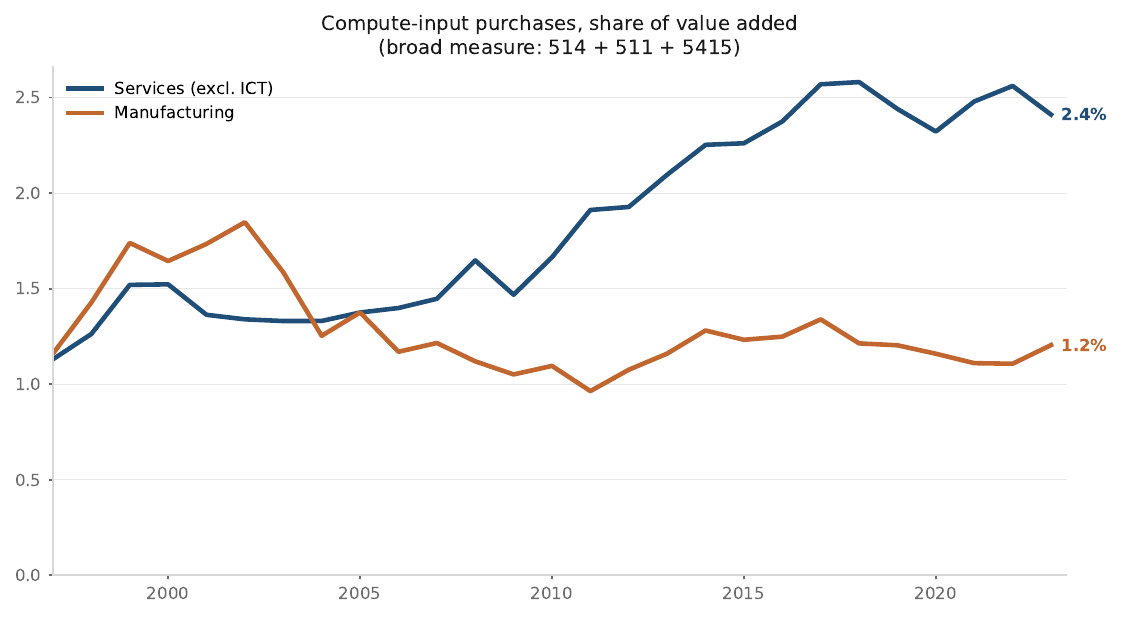}
\caption{Purchases of compute- and software-related inputs, services versus manufacturing.}
\label{fig:fact_adoption}
\vspace{2pt}
\centering
\begin{minipage}{0.90\textwidth}
\footnotesize
\emph{Note.} Purchases of data processing and hosting
(\texttt{514}), software publishing (\texttt{511}), and
computer-systems design (\texttt{5415}) as a share of sectoral value
added. Services exclude information and computer-services industries.
The annual use tables contain one
post-ChatGPT observation.
\emph{Source:} BEA annual summary use tables, 1997--2023; author's
calculations.
\end{minipage}
\end{figure}

We measure the use of compute-related inputs
through purchases of data processing and hosting,
software publishing, and computer-systems design
services. Relative to value added, services
purchase twice as much of these inputs as
manufacturing: 2.4 per cent compared with
1.2 per cent in 2023
(Figure~\ref{fig:fact_adoption}).

This sectoral asymmetry predates the recent
generative-AI boom. Purchases were comparable
across the two sectors until the mid-2000s,
after which they levelled off in manufacturing
but continued to rise in services.\footnote{
Between 1997 and 2004, the ranking was slightly
reversed: manufacturing spent 1.6 per cent of
value added on these inputs, compared with
1.4 per cent in services. This ranking is
robust to the boundary of the measure and is
also present in the European Union enterprise
survey, where the services-to-manufacturing
ratio lies between 2.3 and 2.9 in every year
from 2021 to 2025
(Eurostat, \texttt{isoc\_eb\_ain2}).
For firm-level evidence on uneven AI adoption,
see \textcite{mcelheran2024ai}.}

The sectoral gap reflects the longer-run
digitalisation and greater data intensity of
service production. These differences suggest
that AI adoption may reinforce an existing
asymmetry in the use of digital inputs across
sectors.

\FloatBarrier
\paragraph{Energy use translates into emissions.}

\begin{figure}[!htbp]

    \centering
    
    \includegraphics[width=0.92\textwidth]{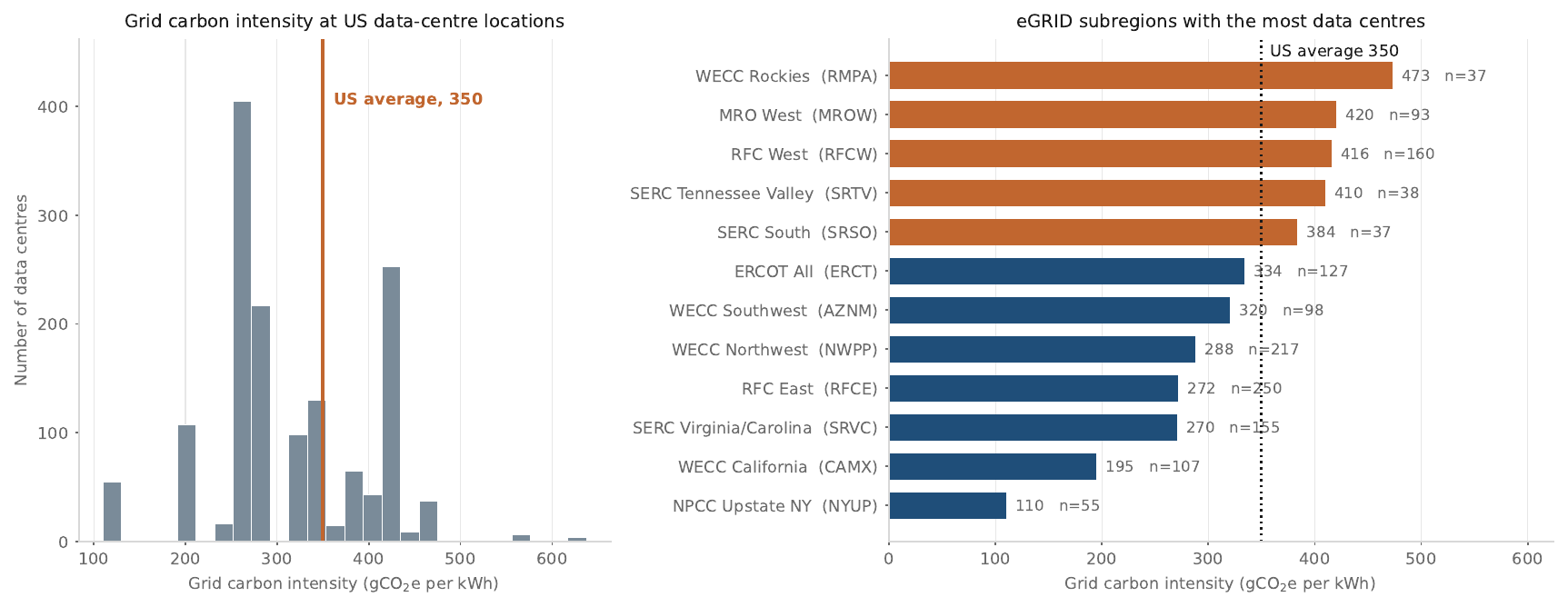}
    
    \caption{The carbon intensity of the grids United States data centres draw on.}
    
    \label{fig:fact_siting}
    
    \vspace{2pt}
    
    \centering
    
    \begin{minipage}{0.95\textwidth}
    
    \footnotesize
    
    \emph{Note.} Left: the $1{,}461$ United States data centres in the sample,
    counted by the carbon intensity of the electricity subregion in which they
    are located; the vertical line is the national average of $350$ grams of
    CO$_2$e per kilowatt-hour. Right: the subregions holding the most data
    centres, ordered by carbon intensity, with $n$ denoting the number of sites
    in each. Locations come from OpenStreetMap and are assigned to EPA eGRID
    subregions. Sites are counted rather than weighted by capacity, which the
    location data do not report. The eGRID rates are location-based annual
    average carbon intensities and should not be interpreted as the marginal
    emissions associated with additional data-centre load.
    
    \emph{Sources:} EPA eGRID 2023; OpenStreetMap; author's calculations.
    
    \end{minipage}
    
    \end{figure}

The emissions associated with compute depend
on how its electricity is generated.
Across the data-centre locations in our sample,
average grid carbon intensity is 315 grams
of CO$_2$e per kilowatt-hour, compared with
a national generation-weighted average of
350 grams (Figure~\ref{fig:fact_siting}).
One third of sites are located in subregions
above the national average, while carbon
intensity varies by roughly a factor of
four across major data-centre regions.

These averages, however, do not necessarily
reflect the emissions generated by additional
compute demand. \textcite{guidi2026hyperscale}
estimate that approximately 54 percent of
electricity generation attributable to U.S.
hyperscale data centres comes from fossil
fuels. Electricity supply also responds
to the expansion of data centres.
\textcite{BonfiglioliEtAl2025} find that
greater AI penetration increases the share
of electricity generated from non-renewable
sources, while power plants closer to data
centres emit more CO$_2$ and rely more
heavily on non-renewable generation.
The emissions intensity of compute therefore
depends both on grid location and on how
electricity supply responds to additional demand.

Downstream emissions also depend on where
AI changes economic activity. Manufacturing
has a substantially larger greenhouse-gas
footprint than services: 1.46 kilograms
of CO$_2$e per dollar of value added in
2022, compared with 0.28 kilograms in
services. Computer and information services
have an even lower footprint, at 0.11
kilograms per dollar
(Figure~\ref{fig:scope_decomposition}).\footnote{
Total greenhouse-gas footprints across all
scopes, divided by value added. Services
is the all-services aggregate less information
and communication (ISIC G--S excluding J),
consistent with Figure~\ref{fig:fact_adoption};
computer and information services is
ISIC J62--63, which is broader than data
centres. \emph{Sources:} OECD ICIO
greenhouse-gas footprints, 2025 edition,
United States, 2022; BEA--BLS KLEMS
value added.}
Since services also use compute-related
inputs more intensively, AI can shift
economic activity toward less
emissions-intensive sectors.

\FloatBarrier

These facts establish two important features
of AI production. First, producing AI requires
substantial compute and data, while the
emissions associated with compute depend
on how electricity is generated. Second,
AI-related inputs are used more intensively
in services than in manufacturing, which
differ considerably in their emissions
intensity. The aggregate emissions effects
of AI therefore depend on compute production,
changes in economic activity, and the
reallocation of production across sectors.

Carbon pricing affects these margins by
changing the cost of compute and downstream
production, while also providing incentives
to abate emissions. Existing projections
of data-centre electricity demand
\parencite{shehabi2024datacenters,iea2025energy}
do not account for these general-equilibrium
responses.\footnote{Compute-related emissions
remained small relative to aggregate emissions
through 2022, while grid decarbonisation more
than offset their growth. The available OECD
input-output series ends in 2022, however,
and therefore captures almost none of the
subsequent data-centre build-out documented
above.}
The next section develops a model in which
these margins adjust jointly.

\section{Benchmark Model}
\label{sec:toy}
\label{subsec:analytics}

This section builds a benchmark economy to study how AI changes the social cost of
carbon (SCC) and the optimal carbon tax. Two downstream sectors that differ
in AI and carbon intensity buy an AI service from a GenAI sector, which produces it
from compute and data and charges a markup; household consumption generates the data
at no cost.

For analytical tractability, the benchmark
abstracts from capital in downstream production
($\beta_j=0$), abatement ($\mu^j=0$), and capital
in compute production ($\alpha_X=1$).
It assumes logarithmic utility ($\sigma=1$)
and Cobb--Douglas technologies for final demand
and AI production. These assumptions simplify
the quantitative model of Section~\ref{sec:model}.

\subsection{Decentralized Equilibrium}
\label{subsec:toy_decentralized}

The decentralized equilibrium is static except for the
atmospheric carbon stock $M$, which accumulates emissions
over time. Households and firms make decisions within each
period, taking $M$ as given.

\paragraph{Household.}
A representative household consumes the final good $C$ and supplies labour
$L$. Preferences are
\begin{equation}
    U(C,L)
    =
    \log C
    -
    \chi\frac{L^{1+\psi}}{1+\psi},
\end{equation}
where $\psi$ is the inverse Frisch elasticity of labour supply and $\chi$ the weight on the
disutility of work. The household owns all firms and receives labour income at
the wage $W$, firm profits $\Pi$, and a lump-sum transfer $T$,
\begin{equation}
    C = WL + \Pi + T.
    \label{eq:toy_budget}
\end{equation}
Taking prices, profits and the transfer as given, the household equates the
marginal rate of substitution between consumption and leisure to the wage,
\begin{equation}
    \chi L^\psi=\frac{W}{C}.
    \label{eq:toy_labor}
\end{equation}
The downstream and final-good technologies are constant returns to scale and
their markets are competitive, so those firms make no profit: all profit in
this economy accrues to the GenAI sector.

\paragraph{Data.}

Aggregate consumption generates a flow of usable data $D$,
\begin{equation}
D=C^\eta,
\qquad \eta>0.
\label{eq:toy_data}
\end{equation}
Here, $\eta$ is the elasticity of the data flow with respect to consumption. Data are nonrival and unpriced. The representative household stands for a continuum of atomistic households: aggregate consumption generates data, but individual households do not internalize the value of the data they generate when choosing consumption and labour.

\paragraph{Final good.}
A competitive final-good producer combines services $Y^S$ and manufacturing $Y^M$,
\begin{equation}
    Y=\mathcal Y(Y^S,Y^M)\equiv(Y^S)^{\omega}(Y^M)^{1-\omega},
    \label{eq:toy_final}
\end{equation}
where $\omega$ is the expenditure share of services.
Let $j\in\{S,M\}$ index the two sectors, with
$\omega_S=\omega$ and $\omega_M=1-\omega$.
Taking the final good as numeraire, the producer pays
each input its marginal product,
$P^j=\omega_jY/Y^j$.
Zero profit of the final-good producer gives
$\sum_j P^jY^j=Y$. Relative demand is
\begin{equation}
    \frac{Y^S}{Y^M}
    =
    \frac{\omega}{1-\omega}\,\frac{P^M}{P^S}.
    \label{eq:toy_relative_demand}
\end{equation}

\paragraph{Downstream sectors.}
Downstream sector $j$ combines labour with the AI service $a^j$,
purchased at the price $P^A$, according to
\begin{equation}
    Y^j
    =
    h(M)
    (a^j)^{\alpha_j}
    (L^j)^{1-\alpha_j},
    \qquad j\in\{S,M\}.
    \label{eq:toy_sector_production}
\end{equation}
The technology has constant returns to scale in $(a^j,L^j)$,
and $\alpha_j$ denotes the share of AI in total expenditure
on AI and labour, which we call sector $j$'s AI intensity. Climate damages reduce output by a fraction $\Gamma(M)$, where $M$ is the atmospheric carbon stock. The surviving
share is $h(M)\equiv1-\Gamma(M)=e^{-\zeta M}$, with $\zeta$
measuring the sensitivity of output to the carbon stock.
The quantitative model instead uses a quadratic damage
function (Section~\ref{subsec:climate}); $\zeta$ corresponds
to its marginal proportional damage rate at the stationary
carbon stock. Following the convention in DICE
\parencite{nordhaus_projections_2018}, sectoral emissions
are proportional to gross output, before climate damages,
with emission intensity $\phi_E^j$:%
\footnote{In contrast, \textcite{heutel_how_2012}
models emissions as a function of output after climate
damages. Table~\ref{tab:gross_net} in
Appendix~\ref{app:golosov_benchmark} compares the two
specifications.}
\begin{equation}
    E^j
    =
    \phi_E^j(a^j)^{\alpha_j}(L^j)^{1-\alpha_j}
    =
    \frac{\phi_E^jY^j}{h(M)}.
    \label{eq:toy_sector_emissions}
\end{equation}
Services are relatively AI intensive and clean, while manufacturing is
relatively carbon intensive,
\begin{equation}
    \alpha_S>\alpha_M,
    \qquad
    \phi_E^S<\phi_E^M.
\end{equation}
Taking the carbon stock $M$, prices, and a common carbon tax $\tau$ as
given, a competitive firm in sector $j$ chooses labour and the AI service to
maximize revenue net of input costs and of the carbon tax payment $\tau E^j$. The firm
takes the damage factor $h$ as given, so the carbon tax acts like a lower output
price, $m^j\equiv P^j-\tau\phi_E^j/h$. The firm problem is
\begin{equation}
    \max_{L^j,a^j}
    \left\{
        m^jY^j-WL^j-P^Aa^j
    \right\}.
    \label{eq:toy_sector_problem}
\end{equation}
The first-order conditions are
\begin{align}
    W
    &=
    m^j(1-\alpha_j)\frac{Y^j}{L^j},
    \label{eq:toy_sector_labor}
    \\
    P^A
    &=
    m^j\alpha_j\frac{Y^j}{a^j}.
    \label{eq:toy_sector_ai}
\end{align}
Substituting the implied factor demands into
\eqref{eq:toy_sector_production} gives
\begin{equation}
    m^j=c_j,
    \qquad
    c_j
    \equiv
    \frac{1}{h}
    \left(\frac{P^A}{\alpha_j}\right)^{\alpha_j}
    \left(\frac{W}{1-\alpha_j}\right)^{1-\alpha_j},
    \label{eq:toy_unit_cost}
\end{equation}
where $c_j$ is the unit cost of production.
Thus, $P^j=c_j+\tau\phi_E^j/h$:
the carbon tax raises sectoral prices in proportion to
their emissions intensity.
Holding $W$, $P^A$, and $M$ fixed, relative demand
\eqref{eq:toy_relative_demand} implies
\begin{equation}
\frac{\partial \ln(Y^S/Y^M)}{\partial\tau}
=
\frac{1}{h}
\left(
\frac{\phi_E^M}{P^M}
-
\frac{\phi_E^S}{P^S}
\right).
\label{eq:toy_reallocation_elasticity}
\end{equation}
The carbon tax shifts demand toward services when
$\phi_E^M/P^M>\phi_E^S/P^S$, or equivalently,
$P^S/P^M>\phi_E^S/\phi_E^M$.
This condition requires manufacturing to generate
more emissions per unit of revenue than services.

\paragraph{GenAI sector.}
The GenAI sector produces compute, combines it with data into
an AI service, and sells that service with market power.
Compute $X$ is produced competitively from labour, with
productivity $A^X$,
\begin{equation}
X=h(M)A^X L^X,
\label{eq:toy_compute}
\end{equation}
and emits $\phi_E^X$ per unit of gross output,
$E^X=\phi_E^XA^XL^X=\phi_E^XX/h(M)$.
Paying the wage $W$ and the carbon tax $\tau$ on its emissions,
the producer's marginal cost is
\begin{equation}
MC^X
=
\frac{W+\tau\phi_E^XA^X}{h(M)A^X}.
\label{eq:toy_compute_cost}
\end{equation}
Compute and aggregate data are combined into the AI service,
\begin{equation}
A=B_AX^{\kappa}D^{1-\kappa},
\label{eq:toy_ai}
\end{equation}
where $B_A$ measures AI productivity and $\kappa\in(0,1)$
governs the contribution of compute relative to data.%
\footnote{Appendices~\ref{subsec:ces_decentralized}
and~\ref{app:toy_second_best} extend the analysis
to CES specifications.}

GenAI providers sell differentiated AI services under
monopolistic competition, charging a constant markup
$\nu_A\geq1$. Taking aggregate data $D$ as given,
their pricing condition is
\begin{equation}
P^AA
=
\frac{\nu_A}{\kappa}MC^XX,
\label{eq:toy_genai_foc}
\end{equation}
as derived in Section~\ref{sec:model}.
The markup raises the price of AI relative to its
marginal production cost, restricting AI and compute use.
\noindent
Since data are unpriced, GenAI profits equal revenue
minus compute costs. Using the pricing condition,
\begin{equation}
\Pi
=
P^AA-MC^XX
=
\left(1-\frac{\kappa}{\nu_A}\right)P^AA.
\label{eq:toy_genai_profit}
\end{equation}
Profits can be decomposed into two components:
\begin{equation}
\Pi
=
\underbrace{
\left(1-\frac{1}{\nu_A}\right)\kappa P^AA
}_{\text{markup rent}}
+
\underbrace{
(1-\kappa)P^AA
}_{\text{data rent}}.
\label{eq:toy_profit_split}
\end{equation}
The first reflects market power in AI production;
the second is the value attributable to data,
for which providers pay no compensation.
Both accrue to the household through
\eqref{eq:toy_budget}.

\paragraph{Carbon accumulation and government.}
Total emissions are the sum of emissions from compute,
services, and manufacturing:
\begin{equation}
E
=
E^X+E^S+E^M
=
\frac{\phi_E^X X
+\phi_E^S Y^S
+\phi_E^M Y^M}{h(M)}.
\label{eq:toy_emissions}
\end{equation}
These emissions accumulate in the atmospheric carbon stock
according to
\begin{equation}
M_{t+1}
=
\gamma M_t+E_t+\bar E,
\qquad 0\leq\gamma<1,
\label{eq:toy_fb_stock}
\end{equation}
where $\gamma$ is the fraction of the stock that persists
each period and $\bar E$ denotes exogenous emissions
from the rest of the world.
The government levies a common carbon tax $\tau$ on
emissions and rebates the revenue $\tau E$ lump-sum
to the household.

\paragraph{Market clearing.}
Labour, AI-service, and final-good markets clear:
\begin{align}
L &= L^S+L^M+L^X, \\
A &= a^S+a^M, \\
Y &= C.
\end{align}

\begin{definition}[Decentralized equilibrium]
Given the carbon stock $M$ and a carbon tax $\tau$,
a decentralized equilibrium consists of allocations
and prices such that households and firms optimize,
taking the relevant aggregate variables as given;
all markets clear; and the data-generation equation
\eqref{eq:toy_data}, emissions equation
\eqref{eq:toy_emissions}, and carbon accumulation
equation \eqref{eq:toy_fb_stock} hold.
\end{definition}

The decentralized equilibrium features three distortions.
First, households do not internalize the productive value
of the data generated by consumption ($C\to D\to A$).
Second, producers do not internalize the climate damages
caused by emissions ($E\to M\to\Gamma(M)$), except through
the carbon tax. Third, market power in the GenAI sector
restricts the production and use of AI services.
\clearpage

\subsection{The Centralized Planner}
\label{subsec:toy_first_best}

Given $M_0$, the planner chooses
$\{C_t,L_t,L_t^S,L_t^M,L_t^X,a_t^S,a_t^M,
Y_t^S,Y_t^M,X_t,D_t,M_{t+1}\}_{t\ge0}$
to maximize the discounted sum of utility,
$\sum_{t=0}^\infty\beta^tU(C_t,L_t)$,
subject to the following constraints, each followed by
its shadow value in brackets:
\begin{align}
C_t
&=\mathcal Y(Y_t^S,Y_t^M)
&&[\lambda_t] \notag\\
Y_t^j
&=h(M_t)(a_t^j)^{\alpha_j}(L_t^j)^{1-\alpha_j},
\quad j\in\{S,M\}
&&[P_t^j] \notag\\
X_t
&=h(M_t)A^XL_t^X
&&[p_{X,t}] \notag\\
a_t^S+a_t^M
&=B_AX_t^\kappa D_t^{1-\kappa}
&&[p_{A,t}] \notag\\
D_t
&=C_t^\eta
&&[v_{D,t}] \notag\\
L_t
&=L_t^S+L_t^M+L_t^X
&&[w_t] \notag\\
M_{t+1}
&=\gamma M_t+E_t+\bar E
&&[SCC_t^{FB}]
\label{eq:toy_fb_problem}
\end{align}
where $E_t$ is given by \eqref{eq:toy_emissions}. The multiplier on each constraint is $\lambda_t$, the
marginal welfare value of the final good, times the
bracketed shadow value, so that shadow values are in
period-$t$ final-good units. $w_t$ is the shadow wage.
With emissions expressed in terms of gross production
inputs, the first-order condition for $Y_t^j$ gives
$P_t^j=\partial\mathcal Y/\partial Y_t^j$,
the same expression as the decentralized market price.
Appendix~\ref{app:toy_scc_derivation} provides the
Lagrangian and first-order conditions.

\paragraph{Social cost of carbon.}
To obtain a tractable expression for the social cost of carbon,
we follow \textcite{golosov2014optimal} (hereafter GHKT)
in assuming logarithmic utility, exponential climate damages,
and a linear carbon cycle.\footnote{
The benchmark features static private-sector
decisions and no capital, so $C=Y$ as in GHKT.}
The social cost of carbon, $SCC_t^{FB}$, is the planner's
shadow value of an additional unit of emissions, expressed
in final-good units.

{\setlength{\abovedisplayskip}{4pt}
\setlength{\belowdisplayskip}{4pt}
\begin{lemma}[SCC accounting]
\label{lem:scc}
At a stationary first best,
\begin{equation}
\begin{gathered}
SCC^{FB}
=
\zeta\sum_{k=1}^{\infty}
\beta^k\gamma^{k-1}\mathcal H
=
\mathcal K\mathcal H,
\\[4pt]
\text{with}\qquad
\mathcal K\equiv\frac{\beta\zeta}{1-\beta\gamma},
\qquad
\mathcal H\equiv
\sum_{j\in\{S,M\}}P^jY^j+p_X X.
\end{gathered}
\label{eq:toy_fb_kernel}
\end{equation}
\end{lemma}
\begin{proof}
An additional unit of emissions raises next period's
carbon stock by one unit, with the effect decaying at
rate $\gamma$. At a stationary allocation, the resulting
production losses are constant per unit of carbon stock,
so their discounted sum is geometric
(Appendix~\ref{app:toy_scc_derivation}).
\end{proof}}

The SCC is the product of two terms. The kernel
$\mathcal K$ captures the discounted effect of an
additional unit of emissions, combining the damage
rate $\zeta$, carbon persistence $\gamma$, and discount
factor $\beta$. The exposure $\mathcal H$ measures the
value of production affected by climate damages:
downstream output, valued at sectoral prices $P^j$,
and compute, valued at its shadow price $p_X$.
Both downstream and compute production are directly
affected by the damage factor $h(M)$.

A cosmopolitan planner also accounts for climate damages
to the rest of the world. With fixed rest-of-world output
$Y^{\mathrm{ROW}}$ and welfare weight
$\omega^{\mathrm{ROW}}$, expressed in domestic
final-good units, the exposure becomes
$\mathcal H+\omega^{\mathrm{ROW}}Y^{\mathrm{ROW}}$.
The cosmopolitan SCC therefore exceeds the domestic SCC
by $\mathcal K\omega^{\mathrm{ROW}}Y^{\mathrm{ROW}}$.

\paragraph{Relation to GHKT.}
Without AI, the compute sector disappears and
$\mathcal H=\sum_j P^jY^j=Y$.
The SCC-to-output ratio then reduces to the
GHKT expression:
\begin{equation}
\frac{SCC^{FB}}{Y}
=
\mathcal K.
\label{eq:toy_fb_scc_noai}
\end{equation}

\paragraph{The social cost of carbon with AI.}
With AI, climate damages affect not only downstream output
but also compute production. Since the final-good producer
earns zero profits, downstream output is worth $Y$.
The exposure therefore becomes
$\mathcal H=Y+p_XX$. To express the value of compute, we use the
Cobb--Douglas AI technology. The planner's first-order
condition for compute implies
\begin{equation}
p_{X,t}X_t=\kappa p_{A,t}A_t.
\label{eq:toy_fb_pxX}
\end{equation}
The shadow value of AI services reflects their contribution
to downstream production, net of the additional emissions
they generate. Define the economy-wide AI intensity as
$\bar\alpha\equiv\omega\alpha_S+(1-\omega)\alpha_M$
and the corresponding emissions exposure as
$E_\alpha\equiv\sum_j\alpha_jE^j$.
The planner's first-order conditions then give
\begin{equation}
p_{A,t}A_t
=
\bar\alpha Y_t
-
SCC_t^{FB}E_{\alpha,t}.
\label{eq:toy_fb_paA}
\end{equation}

Substituting these expressions into
$\mathcal H=Y+p_XX$ yields
$\mathcal H=Y(1+\kappa\bar\alpha)
-\kappa SCC^{FB}E_\alpha$.
Using $SCC^{FB}=\mathcal K\mathcal H$
and collecting terms in $SCC^{FB}$, we obtain
the \emph{technology-share form}:
\begin{equation}
\frac{SCC^{FB}}{Y}
=
\frac{\mathcal K(1+\kappa\bar\alpha)}
{1+\mathcal K\kappa E_\alpha}.
\label{eq:toy_fb_scc_general}
\end{equation}
Alternatively, substituting $\mathcal H=Y+p_XX$
directly into the SCC accounting identity gives
the \emph{resource-exposure form}:
\begin{equation}
\frac{SCC^{FB}}{Y}
=
\mathcal K\left(1+\frac{p_XX}{Y}\right).
\label{eq:toy_fb_scc_resource}
\end{equation}

Relative to GHKT, AI raises the SCC-to-output ratio
because climate damages also affect compute production. The technology-share
form highlights the role of AI intensity, compute's
contribution to AI production, and the emissions
associated with downstream AI use. The resource-exposure
form shows that the increase in the SCC depends on
the shadow value of compute relative to final output.\footnote{
Without damages to compute,
$p_XX$ drops out of $\mathcal H$.}

\paragraph{How AI changes the social cost of carbon.}
We compare the stationary first bests of two economies
with the same preferences, climate-damage function,
and carbon cycle: one with AI (subscript $AI$)
and one without (subscript $0$).

\begin{proposition}[Rise in the social cost of carbon per unit of output]
\label{prop:exposure}
Suppose an interior stationary first best exists
with AI (it is unique for $\eta\le1$,
Appendix~\ref{subsec:uniq_fb}).
Whenever AI is used ($\kappa\bar\alpha>0$),%
\footnote{With emissions proportional to damaged output
\parencite{heutel_how_2012}, the result holds subject
to an additional condition
(Table~\ref{tab:gross_net},
Appendix~\ref{app:golosov_benchmark}).}
\[
\frac{SCC^{FB}_{AI}}{Y_{AI}}
=
\left(1+\frac{p_XX}{Y_{AI}}\right)
\frac{SCC^{FB}_0}{Y_0}
>
\frac{SCC^{FB}_0}{Y_0}
=
\mathcal K.
\]
\end{proposition}

How large is the increase? By Proposition~\ref{prop:exposure},
the SCC-to-output ratio rises relative to GHKT by
$\mathcal K p_XX/Y$. From
\eqref{eq:toy_fb_pxX} and \eqref{eq:toy_fb_paA},
\[
\frac{p_XX}{Y}
=
\kappa\left(
\bar\alpha-\frac{SCC^{FB}}{Y}E_\alpha
\right).
\]
Compute's shadow value increases with its contribution to AI production (\(\kappa\)) and downstream AI intensity (\(\bar\alpha\)), but is reduced by the climate damages associated with downstream AI use, which the planner accounts for when allocating AI services. The technology-share form characterizes the size of
the increase relative to the no-AI benchmark:
\begin{equation}
\frac{SCC^{FB}_{AI}/Y_{AI}}{SCC^{FB}_0/Y_0}
=
1+
\frac{\kappa(\bar\alpha-\mathcal K E_\alpha)}
{1+\mathcal K\kappa E_\alpha}.
\label{eq:toy_fb_scc_increase}
\end{equation}
Two limiting cases illustrate the role of downstream
emissions. If $E_\alpha=0$, AI generates no downstream
emissions cost at the margin, and the SCC-to-output ratio
rises by the factor $1+\kappa\bar\alpha$.
At the other extreme, as $E_\alpha$ approaches
$\bar\alpha/\mathcal K$, the increase approaches zero:
the climate cost of downstream AI use offsets its
productive benefit. At an interior first best with positive downstream
emissions, these limits imply
\begin{equation}
\mathcal K
<
\frac{SCC^{FB}_{AI}}{Y_{AI}}
<
\mathcal K(1+\kappa\bar\alpha).
\label{eq:toy_fb_scc_bounds}
\end{equation}

\paragraph{How AI changes emissions.}
AI raises the social cost of carbon relative to output, but its effect on aggregate emissions depends on how it changes economic activity. AI requires carbon-intensive
compute, changes the scale of production, and can shift
economic activity between services and manufacturing. To distinguish these channels, consider a change in
sector $j$'s AI intensity $\alpha_j$, holding the carbon
stock fixed. Total emissions are $E=E^X+E^{\mathrm{dn}}$,
where $E^{\mathrm{dn}}\equiv E^S+E^M$ denotes downstream
emissions. Under Cobb--Douglas final-good aggregation,
$\mathrm{d}\ln Y=\sum_j\omega_j\,\mathrm{d}\ln Y^j$.
The change in emissions then decomposes as
\begin{equation}
\frac{\partial E}{\partial\alpha_j}
=
\underbrace{
E^X\frac{\partial\ln X}{\partial\alpha_j}
}_{\substack{\text{compute}\\(+\text{ if }X\uparrow)}}
+
\underbrace{
E^{\mathrm{dn}}\frac{\partial\ln Y}{\partial\alpha_j}
}_{\substack{\text{scale (rebound)}\\+/-}}
+
\underbrace{
\mathcal R\,
\frac{\partial\ln(Y^S/Y^M)}{\partial\alpha_j}
}_{\substack{\text{reallocation}\\+/-}},
\qquad
\mathcal R\equiv E^S\omega_M-E^M\omega_S.
\label{eq:toy_emissions_decomposition}
\end{equation}

The compute channel increases emissions when greater
AI intensity raises compute demand.\footnote{
    Greater AI adoption is expected to raise compute
    demand at a given efficiency. Efficiency improvements,
    however, may reduce compute requirements per unit of AI
    service; their effect on total compute demand depends
    on how AI use responds.}
The scale effect raises emissions when AI expands
aggregate output. Reallocation reduces emissions
when production shifts toward services, which are
less emissions-intensive per dollar of output than
manufacturing ($\mathcal R<0$).
The overall effect is therefore ambiguous and is
assessed in the quantitative model
(Section~\ref{sec:model}).

\subsection{Second-best Carbon Taxation}
\label{subsec:toy_ramsey}

Having characterized the decentralized equilibrium
and the planner's allocation, we now examine
the implications for carbon taxation.
We first identify how market power and unpriced
household-generated data drive a wedge between
the two allocations, and establish the policies
that restore the first best. We then consider a government that must
introduce a carbon tax but does not correct
the distortions in AI production, and derive
the tax that maximizes welfare under these
constraints.

\paragraph{Distortions in the decentralized economy.}
To isolate the effects of market power and
unpriced data, we compare the decentralized
equilibrium with the planner's allocation
at a fixed carbon stock, setting
$\tau=SCC^{FB}$. This allows us to examine
the distortions in AI production when
emissions are priced at their first-best
social cost.

\begin{proposition}[Underprovision]
\label{prop:underprovision}
Let technologies be Cobb--Douglas, $0\le\eta\le1$,
and the decentralized equilibrium unique.
Compared with the planner's allocation, at the
carbon tax $\tau=SCC^{FB}$ and any given carbon
stock $M$:
\begin{enumerate}
\item[(a)] The data externality alone lowers compute
and consumption below their planner's levels, for
every $\nu_A$. The fall is strict if and only if
$\eta>0$, $\kappa<1$, and labour supply is elastic.

\item[(b)] The markup lowers compute at every carbon
tax, strictly for $\nu_A>1$. It also lowers consumption
if the carbon tax is small or if both sectors use AI
equally ($\alpha_S=\alpha_M$).
\end{enumerate}
Together, (a) and (b) imply that, in the economy
with both distortions and under the conditions of (b),
\begin{equation}
\boxed{
X^{DE}<X^{FB}
\quad\text{and}\quad
C^{DE}<C^{FB}.
}
\label{eq:toy_underprovision}
\end{equation}
Here, $DE$ denotes the decentralized equilibrium
and $FB$ the first-best allocation.
The proof is in Appendix~\ref{app:toy_instruments}.
\end{proposition}

Market power restricts compute use, while the data
externality reduces the incentive to consume and
generate data. Under the stated conditions,
compute and consumption remain below their
planner levels even when the carbon tax equals
the first-best social cost of carbon.

\paragraph{Restoring the first best.}

Carbon pricing alone therefore does not correct
the distortions in AI production. We now show
how these distortions can be addressed directly,
allowing the carbon tax to equal the social cost
of carbon.

The carbon tax $\tau$ makes firms account for the
climate damages from emissions. An output subsidy
$s_A$ to GenAI providers offsets their markup,
while a data subsidy $s_D$ compensates households
for the productive value of the data they generate.
The output subsidy is defined as a proportion of
GenAI sales revenue. Lump-sum transfers balance
the government budget.

\begin{proposition}[First-Best Decentralization]
\label{prop:firstbest}
The decentralized economy replicates the planner's
stationary allocation when the three instruments
are set at
\begin{equation}
\boxed{
\tau^{FB}=SCC^{FB},
\qquad
s_A^{FB}=\nu_A-1,
\qquad
s_D^{FB}=v_D=(1-\kappa)\frac{P^AA}{D}.
}
\label{eq:toy_dyn_first_best_policy}
\end{equation}
Here, $SCC^{FB}$ is the social cost of carbon
\eqref{eq:toy_fb_scc_general}, and $v_D$ is
the planner's shadow value of an additional
unit of data.
\end{proposition}

\begin{proof}
Each instrument closes a wedge between the
decentralized and planner's optimality conditions.
Setting $\tau=SCC^{FB}$ makes firms internalize
the climate externality. The output subsidy
$s_A=\nu_A-1$ offsets the GenAI markup, aligning
the private and social marginal conditions for
compute use. Finally, households do not internalize
the productive value of data generated by consumption.
The subsidy $s_D=v_D$ rewards this contribution
and restores the missing incentive. Together,
the three instruments implement the planner's
stationary allocation
(Appendices~\ref{app:toy_scc_derivation}
and~\ref{app:toy_instruments}).
\end{proof}

\paragraph{The second-best carbon tax.}

We now consider a government required to introduce
a carbon tax into the decentralized economy,
while market power and the data externality
remain uncorrected. It chooses the tax to maximize
welfare, balancing the benefits of reducing
emissions against the economic costs of further
restricting AI production. Carbon taxation raises the cost of compute
and may also affect consumption and the
generation of household data. We characterize
the welfare-maximizing tax and compare it
with the social cost of carbon at the resulting
allocation, $SCC^{SB}$.

\begin{lemma}[Welfare Perturbation]
    \label{lem:perturbation}
    Let the carbon tax be the only policy instrument,
    and consider a permanent increase $\dd\tau$
    from a stationary allocation. Denote by
    $\dd E_t$, $\dd\ln X_t$, and $\dd\ln C_t$
    the resulting change in emissions and the
    proportional changes in compute use and
    consumption, respectively. The resulting
    change in welfare is
    \begin{equation}
    \frac{\dd\mathcal W}{U_C}
    =
    \sum_{t=0}^{\infty}\beta^t
    \Big[
    \underbrace{
    (\tau-SCC^{SB})\dd E_t
    }_{\substack{\text{climate}\\
    (+\text{ if }\tau<SCC^{SB},\,\dd E_t<0)}}
    +
    \underbrace{
    \kappa\left(1-\frac{1}{\nu_A}\right)
    P^AA\,\dd\ln X_t
    }_{\substack{\text{market power}\\
    (-\text{ if }\dd\ln X_t<0)}}
    +
    \underbrace{
    \eta(1-\kappa)P^AA\,\dd\ln C_t
    }_{\substack{\text{unpriced data}\\
    (-\text{ if }\dd\ln C_t<0)}}
    \Big].
    \label{eq:toy_perturbation}
    \end{equation}
    where $\mathcal W$ denotes discounted household
    welfare and $U_C$ the marginal utility of
    consumption at the stationary allocation.
    The expression $\dd\mathcal W/U_C$ measures
    the change in discounted welfare expressed
    in consumption units at that allocation.
    The term $1-1/\nu_A$ is the Lerner index
    of the GenAI sector, measuring the difference
    between price and marginal cost as a share
    of the price.
    \end{lemma}

    The three terms capture the trade-off faced by
    the government. A higher carbon tax reduces
    emissions and the associated climate damages,
    but it also raises the cost of compute and
    can reduce consumption, thereby limiting the
    generation of data. Both are productive inputs
    into AI, whose provision is already restricted
    by market power and the data externality.
    Carbon taxation can therefore reduce the
    economic gains from AI even as it improves
    environmental outcomes.
    
    At a carbon tax equal to $SCC^{SB}$, the
    marginal climate benefit of a higher tax
    is zero, while further reductions in
    compute use and data generation can still
    impose welfare costs. A government maximizing
    welfare may therefore choose a tax below
    the social cost of carbon to preserve
    the economic gains from AI.
    Under Cobb--Douglas technologies, this
    trade-off yields the following result.

\begin{corollary}[Second-Best Carbon Tax]
\label{cor:secondbest}
The second-best carbon tax equals the social cost of
carbon at the resulting allocation, less a correction
for market power and the data externality:
\begin{equation}
\boxed{
\tau^{\ast}
=
SCC^{SB}
-
P^AA\left[
\underbrace{
\kappa\left(1-\frac{1}{\nu_A}\right)
\frac{s_{E,X}}{E^X}
}_{\text{market power}}
+
\underbrace{
\eta(1-\kappa)
\frac{s_{E,Y}}{E^{\mathrm{dn}}}
}_{\text{data}}
\right].
}
\label{eq:toy_taustar_shares}
\end{equation}
Here,
\[
s_{E,X}\equiv
E^X\frac{\dd\ln X}{\dd E},
\qquad
s_{E,Y}\equiv
E^{\mathrm{dn}}\frac{\dd\ln Y}{\dd E},
\]
measure how compute use and downstream output respond
relative to the change in emissions induced by a
permanent increase in the tax. The operator $\dd$,
when applied without a time subscript, denotes
discounted-average changes
(Appendix~\ref{app:toy_ramsey}). If a higher carbon tax reduces emissions,
compute use, and consumption, the market-power
and data corrections both lower the second-best
tax relative to $SCC^{SB}$. The inequality
is strict when at least one correction is
positive. In the absence of both distortions,
the optimal tax equals $SCC^{SB}$.
\end{corollary}

\begin{proof}
Since $Y=C$, $\dd C=\dd Y$. The response measures imply
$\dd X/\dd E=(X/E^X)s_{E,X}$ and
$\dd C/\dd E=(C/E^{\mathrm{dn}})s_{E,Y}$.
Substituting into the government's first-order
condition, together with
$MC^XX=\kappa P^AA/\nu_A$,
$v_DD=(1-\kappa)P^AA$, and $D_CC=\eta D$,
gives \eqref{eq:toy_taustar_shares}.
The full derivation is in Appendix~\ref{app:toy_ramsey}.
\end{proof}

\paragraph{Comparing the first and second best.}
The preceding result establishes when the second-best
carbon tax falls below the SCC at the second-best
allocation. However, the SCC itself can differ
between the first and second best because the
value of production exposed to climate damages
changes. We now establish conditions under which
the first-best SCC is higher.

\begin{proposition}[Second Best Against First Best]
    \label{prop:ordering}
    Assume the conditions of
    Corollary~\ref{cor:secondbest}.
    If the value of production exposed to
    climate damages is at least as large
    at the first best as under the second-best
    tax, then
    \begin{equation}
    \tau^\ast<SCC^{SB}\leq SCC^{FB}.
    \end{equation}
    The proof and sufficient conditions in
    terms of output, AI expenditure, and
    the GenAI markup are given in
    Appendix~\ref{app:toy_instruments}.
    \end{proposition}
    
    The first inequality reflects the welfare
    cost of further restricting AI production
    when market power and unpriced data remain
    uncorrected. The second follows when
    aggregate output and the value of compute
    production together imply greater exposure
    to climate damages at the first best.\footnote{
    The conditions are sufficient, not necessary,
    and hold in the calibrated model
    (Section~\ref{sec:model}).}

\definecolor{dataBlue}{HTML}{3B5B78}
\definecolor{carbonRed}{HTML}{9C4A4A}

\section{The Quantitative Model}
\label{sec:model}

Section~\ref{sec:toy} used a stylised economy to isolate
the three distortions. We now extend this framework for
calibration and quantitative policy analysis. The model
introduces capital accumulation, endogenous abatement,
CRRA preferences, and CES technologies for aggregating
sectoral output and combining compute with data.
It also explicitly models monopolistic competition
among differentiated AI-service providers.
The three underlying distortions remain unchanged.
Derivations are provided in Appendix~\ref{app:derivations}.

\subsection{Overview and Timing}
\label{subsec:overview_timing}

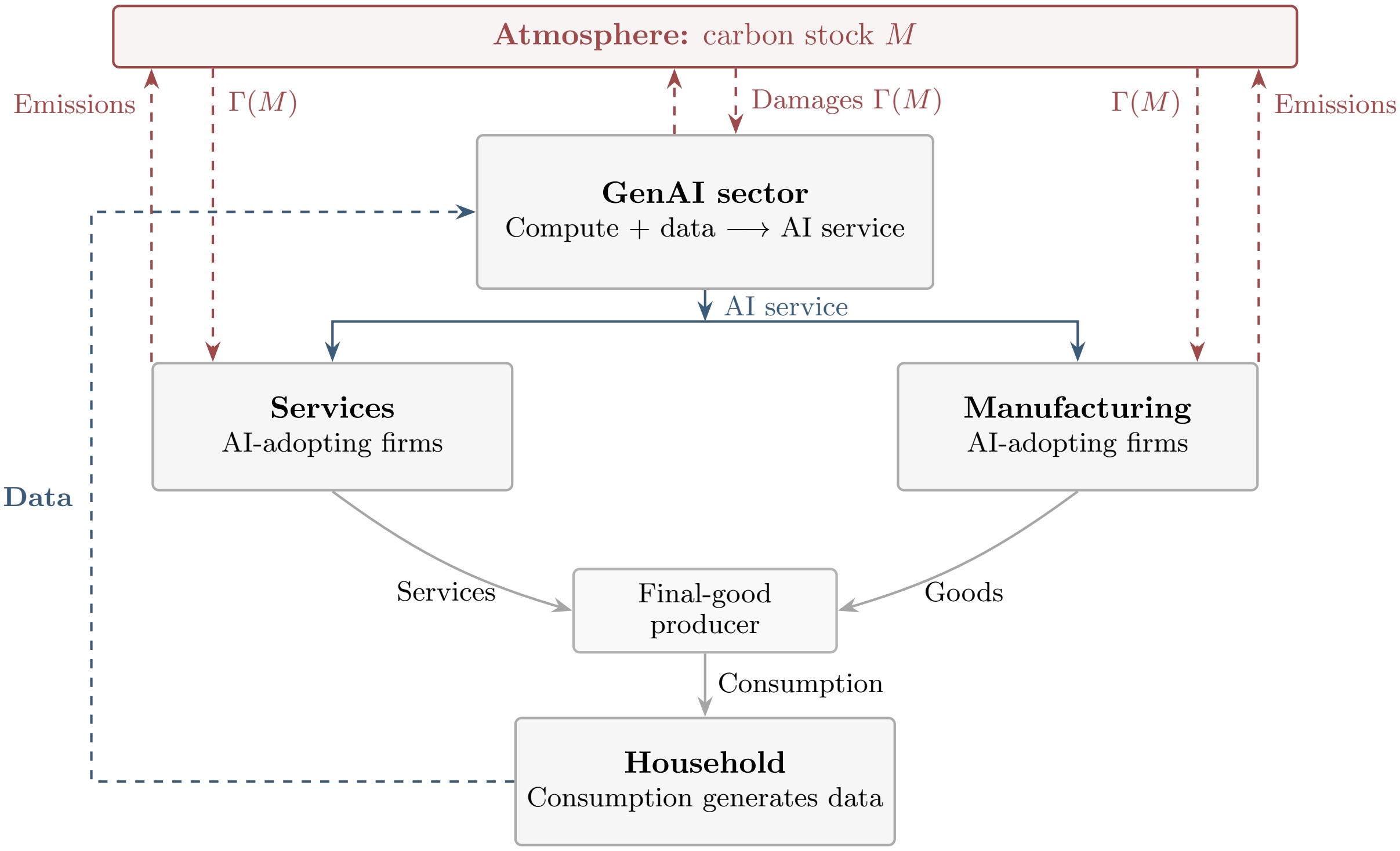
\begin{figure}[H]
\centering
\begin{tikzpicture}[
  every node/.style={font=\small, align=center},
  box/.style={rectangle, rounded corners=2pt, thick, draw=gray!65,
              fill=gray!7, minimum width=4.1cm, minimum height=1.45cm},
  genai/.style={box, minimum width=5.2cm, minimum height=1.75cm},
  finalgood/.style={rectangle, rounded corners=2pt, thick,
                    draw=gray!60, fill=gray!5,
                    minimum width=3.0cm, minimum height=0.95cm},
  emissions/.style={rectangle, rounded corners=2pt, thick,
                    draw=carbonRed, fill=carbonRed!6,
                    minimum width=13.5cm, minimum height=0.7cm},
  flow/.style={-{Stealth}, thick, draw=gray!70},
  aiflow/.style={-{Stealth}, thick, draw=dataBlue},
  dataflow/.style={-{Stealth}, thick, dashed, draw=dataBlue},
  emissionflow/.style={-{Stealth}, thick, dashed, draw=carbonRed}
]
  \node[emissions] (emissions) at (0,5.0)
    {\textcolor{carbonRed}{\textbf{Atmosphere:} carbon stock $M$}};
  \node[genai] (genai) at (0,3.0) {\textbf{GenAI sector}\\[-1pt]
    \footnotesize Compute $+$ data $\longrightarrow$ AI service};
  \node[box] (services) at (-4.25,0.55) {\textbf{Services}\\[-1pt]
    \footnotesize AI-adopting firms};
  \node[box] (manufacturing) at (4.25,0.55) {\textbf{Manufacturing}\\[-1pt]
    \footnotesize AI-adopting firms};
  \node[finalgood] (final) at (0,-1.55) {\footnotesize Final-good\\[-2pt]
    \footnotesize producer};
  \node[box] (household) at (0,-3.50) {\textbf{Household}\\[-1pt]
    \footnotesize Consumption generates data};
  \coordinate (aisplit) at (0,1.75);
  \coordinate (leftturn) at (-4.25,1.75);
  \coordinate (rightturn) at (4.25,1.75);
  \draw[aiflow] (genai.south)
    -- node[right,xshift=2pt]{\textcolor{dataBlue}{\footnotesize AI service}}
    (aisplit);
  \draw[aiflow] (aisplit) -- (leftturn) -- (services.north);
  \draw[aiflow] (aisplit) -- (rightturn) -- (manufacturing.north);
  \draw[flow] (services.south) to[bend right=10]
    node[midway,below,yshift=-2pt]{\footnotesize Services} (final.west);
  \draw[flow] (manufacturing.south) to[bend left=10]
    node[midway,below,yshift=-2pt]{\footnotesize Goods} (final.east);
  \draw[flow] (final.south)
    -- node[right]{\footnotesize Consumption} (household.north);
  \coordinate (dataBottom) at (-7.0,-3.50);
  \coordinate (dataTop) at (-7.0,3.0);
  \draw[dataflow] (household.west) -- (dataBottom)
    -- node[left,xshift=-2pt]
    {\textcolor{dataBlue}{\textbf{\footnotesize Data}}} (dataTop)
    -- (genai.west);
  \draw[emissionflow] ([xshift=-3.5mm]genai.north)
    -- ([xshift=-3.5mm]genai.north |- emissions.south);
  \draw[emissionflow] ([xshift=3.5mm]genai.north |- emissions.south)
    -- node[right,xshift=1pt]
    {\textcolor{carbonRed}{\footnotesize Damages $\Gamma(M)$}}
    ([xshift=3.5mm]genai.north);
  \draw[emissionflow] (services.north west)
    -- node[pos=0.88,left,xshift=-1pt]
    {\textcolor{carbonRed}{\footnotesize Emissions}}
    (services.north west |- emissions.south);
  \draw[emissionflow] ([xshift=7mm]services.north west |- emissions.south)
    -- node[pos=0.12,right,xshift=1pt]
    {\textcolor{carbonRed}{\footnotesize $\Gamma(M)$}}
    ([xshift=7mm]services.north west);
  \draw[emissionflow] (manufacturing.north east)
    -- node[pos=0.88,right,xshift=1pt]
    {\textcolor{carbonRed}{\footnotesize Emissions}}
    (manufacturing.north east |- emissions.south);
  \draw[emissionflow] ([xshift=-7mm]manufacturing.north east |- emissions.south)
    -- node[pos=0.12,left,xshift=-1pt]
    {\textcolor{carbonRed}{\footnotesize $\Gamma(M)$}}
    ([xshift=-7mm]manufacturing.north east);
\end{tikzpicture}
\caption{Model structure.}
\label{fig:model_structure_quant}
\end{figure}

Figure~\ref{fig:model_structure_quant} illustrates
the structure of the economy. The GenAI sector combines
compute and data into an AI service purchased by services
and manufacturing. These downstream sectors use AI,
capital, and labour to produce goods, which are combined
into the final consumption-investment good.

Two feedback loops connect production to households
and the climate. The \textcolor{dataBlue}{data loop}
(dashed blue) links household consumption to AI
production: consumption generates valuable data
that GenAI providers use without compensation.
The \textcolor{carbonRed}{carbon loop} (dashed red)
links production to climate damages: emissions from
compute, services, and manufacturing accumulate in
the atmosphere, reducing productivity throughout
the economy.

\noindent
Time is discrete, $t=0,1,2,\dots$. The economy consists
of a representative household, two perfectly competitive
downstream sectors $j\in\{S,M\}$ (services and
manufacturing), a GenAI sector with monopolistically
competitive providers, and a competitive final-good
producer.

\medskip
\noindent
The aggregate capital stock $K_t$ and atmospheric
carbon stock $M_t$ are predetermined at date $t$.
Emissions in period $t$ affect the carbon stock and
climate damages from period $t+1$ onward.
Data, by contrast, are generated by current aggregate
consumption and are not a state variable.\footnote{
A stock formulation for data,
$D_{t+1}=(1-\delta_D)D_t+C_t^\eta$,
gives $D=C^\eta/\delta_D$ in steady state,
a rescaling absorbed by the calibration of the
data-productivity constant. It therefore matters
only for transition dynamics.}
All variables and prices are expressed in real
terms, with the final good as numeraire, $P_t\equiv1$.

\medskip
\noindent
Within each period, households supply labour, rent
capital, consume, and invest. Firms produce and trade
goods and AI services, while carbon-tax revenues
and GenAI profits are rebated lump-sum to households.
The data generated by aggregate consumption are
used by GenAI providers without payment.

\subsection{Households and Data Generation}
\label{subsec:household_data}

The representative household has preferences that are
CRRA in consumption $C_t$ and isoelastic in hours
worked $L_t$ \parencite{king1988production}:
\begin{equation}
  \max_{\{C_t,L_t,I_t,K_{t+1}\}_{t\geq0}}
  \sum_{t=0}^{\infty}\beta^t
  \left[
    \frac{C_t^{1-\sigma}}{1-\sigma}
    -\chi\frac{L_t^{1+\psi}}{1+\psi}
  \right],
  \label{eq:hh_objective}
\end{equation}
where $\beta\in(0,1)$ is the discount factor,
$\sigma>0$ the inverse intertemporal elasticity
of substitution, $1/\psi$ the Frisch elasticity
of labour supply, and $\chi>0$ the disutility
weight. Endogenous labour supply allows changes
in AI productivity and climate policy to affect
hours worked, as in the quantitative climate--DSGE
literature
\parencite{fischer2011emissions,
annicchiarico_environmental_2015,
carattini_climate_2023,mourelon2024cpu}. The household owns the aggregate capital stock
and all firms. Its period budget constraint is
\begin{equation}
  C_t+I_t
  =
  W_tL_t+R_tK_t+T_t+\Pi_t^A,
  \label{eq:hh_budget}
\end{equation}
where $T_t$ denotes lump-sum transfers and
$\Pi_t^A$ GenAI profits
(Subsection~\ref{subsec:genai}).
Downstream profits are zero under perfect competition.
Capital accumulates according to
\begin{equation}
  K_{t+1}=(1-\delta)K_t+I_t.
  \label{eq:capital_accumulation}
\end{equation}

\paragraph{Data generation.}
Aggregate consumption generates a flow of usable data:
\begin{equation}
  D_t=C_t^\eta,\qquad \eta>0.
  \label{eq:data_generation}
\end{equation}
Following \textcite{jones2020nonrivalry}, data are
nonrival: the same aggregate flow can be used by
all GenAI providers without congestion.
Data are also unpriced, so households receive no
compensation for their contribution to AI production. Although consumption generates data in equilibrium,
individual households take the aggregate data flow
as given when making their consumption decisions.
They therefore do not internalize the effect of
aggregate consumption on data availability,
\begin{equation}
  \frac{\partial D_t}{\partial C_t}
  =
  \eta\frac{D_t}{C_t}.
  \label{eq:data_marginal_effect}
\end{equation}
This is the data externality
identified in the analytical benchmark.

\paragraph{Optimality conditions.}
The household's intertemporal choice satisfies
the Euler equation
\begin{equation}
  1
  =
  \beta\,\mathbb{E}_t
  \left[
    \left(\frac{C_{t+1}}{C_t}\right)^{-\sigma}
    \bigl(R_{t+1}+1-\delta\bigr)
  \right],
  \label{eq:euler}
\end{equation}
while its intratemporal labour-supply condition is
\begin{equation}
  \chi L_t^\psi=W_tC_t^{-\sigma}.
  \label{eq:labor_supply}
\end{equation}
Total labour supply is allocated across services,
manufacturing, and compute according to
the market-clearing condition
\eqref{eq:labor_market_clearing}.

\subsection{Final-Good Aggregation}
\label{subsec:finalgood}

A competitive final-good producer combines services $Y_t^S$ and
manufacturing $Y_t^M$ into the final consumption-investment good, with
a standard CES aggregator over sectoral goods, as in Armington-style
multisector environments:
\begin{equation}
  Y_t
  =
  \left[
    \omega (Y_t^S)^{\rho_Y}
    +(1-\omega)(Y_t^M)^{\rho_Y}
  \right]^{1/\rho_Y},
  \qquad 0<\omega<1,
  \label{eq:final_aggregator}
\end{equation}
with elasticity of substitution between services and manufacturing
\begin{equation}
  \sigma_Y \equiv \frac{1}{1-\rho_Y}.
  \label{eq:final_elasticity}
\end{equation}
The final-good producer chooses $Y_t^S$ and $Y_t^M$ to maximize
\begin{equation}
  P_t Y_t - P_t^S Y_t^S - P_t^M Y_t^M,
  \label{eq:final_profit}
\end{equation}
subject to \eqref{eq:final_aggregator}. Profit maximization yields the
sectoral demand schedules
\begin{align}
  Y_t^S
  &=
  \omega^{\sigma_Y}
  \left(\frac{P_t^S}{P_t}\right)^{-\sigma_Y}Y_t,
  \label{eq:services_final_demand}\\
  Y_t^M
  &=
  (1-\omega)^{\sigma_Y}
  \left(\frac{P_t^M}{P_t}\right)^{-\sigma_Y}Y_t.
  \label{eq:manufacturing_final_demand}
\end{align}
Zero profits imply the final-good price index
\begin{equation}
  P_t
  =
  \left[
    \omega^{\sigma_Y}(P_t^S)^{1-\sigma_Y}
    +(1-\omega)^{\sigma_Y}(P_t^M)^{1-\sigma_Y}
  \right]^{1/(1-\sigma_Y)},
  \label{eq:final_price_index}
\end{equation}
and the final good is the numeraire:
\begin{equation}
  P_t \equiv 1.
  \label{eq:numeraire}
\end{equation}
The elasticity $\sigma_Y$ governs how strongly sectoral composition responds to carbon-induced relative-price changes.

\subsection{Downstream Sectors: Services and Manufacturing}
\label{subsec:downstream}

There are two perfectly competitive downstream sectors,
services and manufacturing, indexed by $j\in\{S,M\}$.
In each sector, a representative firm combines capital,
labour, and a purchased AI service to produce output.
We model AI adoption as access to pretrained models through subscriptions or APIs, rather than in-house model development. The sectors differ in their
AI intensity ($\alpha_j$), capital intensity ($\beta_j$),
and emissions intensity ($\phi_E^j$).

This specification places market power upstream,
where AI-service providers capture both markup rents
and the returns to unpriced data. Appendix~\ref{app:modelA}
considers an alternative in which downstream firms
purchase compute at marginal cost and develop AI
in-house, so that data rents accrue downstream,
alongside any rents from downstream market power.

\paragraph{Technology.}
The representative firm in sector $j$ combines
purchased AI services $a_t^j$, capital $K_t^j$,
and labour $L_t^j$ using a Cobb--Douglas technology:
\begin{equation}
  Y_t^j
  =
  (1-\Gamma_t)
  \bigl(a_t^j\bigr)^{\alpha_j}
  \bigl(K_t^j\bigr)^{\beta_j}
  \bigl(L_t^j\bigr)^{1-\alpha_j-\beta_j},
  \qquad \alpha_j+\beta_j<1,
  \label{eq:downstream_production}
\end{equation}
where $\Gamma_t$ is the climate damage factor
(Subsection~\ref{subsec:climate}).
The exponent $\alpha_j$ measures the sector's
AI intensity and, under Cobb--Douglas, equals
the share of AI expenditure in effective revenue.
AI raises productivity through a purchased input
whose production requires capital, labour, and
generates emissions upstream.

The Cobb--Douglas specification imposes unit
elasticity of substitution between inputs.
This is broadly consistent with
\textcite{jerbashian2026elasticity}, who estimate
an elasticity of $1.19$ between labour and ICT
and IP capital, compared with $0.75$ for traditional
capital. Similarly, \textcite{herrendorf2015sectoral}
estimate capital--labour elasticities of $0.80$
in manufacturing and $0.75$ in services, and find
that Cobb--Douglas technologies capture the main
forces behind US structural change.

\paragraph{Emissions and abatement.}
Emissions in sector $j$ are proportional to gross
output, before climate damages, and decrease with
abatement effort $\mu_t^j\in[0,1]$:
\begin{equation}
  E_t^j
  =
  (1-\mu_t^j)\phi_E^j
  \frac{Y_t^j}{1-\Gamma_t},
  \label{eq:downstream_emissions}
\end{equation}
where $\phi_E^j$ denotes the sector's emissions
intensity. Emissions thus arise from production
before climate damages reduce output, as in
the DICE framework \parencite{nordhaus_projections_2018}
and the benchmark model (Section~\ref{sec:toy}).%
\footnote{\textcite{heutel_how_2012},
\textcite{carattini_climate_2023}, and
\textcite{mourelon2024cpu} instead link emissions
to output after climate damages,
$E_t^j=(1-\mu_t^j)\phi_E^jY_t^j$.
We retain this alternative as a robustness check;
it changes the social cost of carbon by approximately
one per cent.}

Abatement requires final-good resources and entails
convex costs, proportional to output after climate
damages:
\begin{equation}
  Z_t^j
  =
  \theta_1(\mu_t^j)^{\theta_2}Y_t^j,
  \qquad
  \theta_1>0,\quad\theta_2>1.
  \label{eq:downstream_abatement}
\end{equation}
This specification follows
\textcite{heutel_how_2012}, with emissions tied
to gross rather than damaged output. Abatement
expenditures are denominated in units of the
final good and therefore absorb aggregate resources.

\paragraph{Firm problem.}
The representative firm in sector $j$ chooses
$\{L_t^j,K_t^j,a_t^j,\mu_t^j\}$ to maximize
\begin{equation}
  \Pi_t^j
  =
  P_t^j Y_t^j
  -W_tL_t^j
  -R_tK_t^j
  -P_t^A a_t^j
  -\tau_t E_t^j
  -Z_t^j,
  \label{eq:downstream_profit}
\end{equation}
subject to
\eqref{eq:downstream_production}--\eqref{eq:downstream_abatement},
taking $\Gamma_t$, factor prices, the AI-service price, and the carbon
tax $\tau_t$ as given.

\paragraph{Optimality conditions.}
It is convenient to define the per-unit carbon cost of delivered output in
sector $j$ (the tax is paid on emissions $\phi_E^j/(1-\Gamma_t)$ per unit of damaged output),
\begin{equation}
  \mathcal{A}_t^j
  \equiv
  \tau_t\bigl(1-\mu_t^j\bigr)\frac{\phi_E^j}{1-\Gamma_t}
  +\theta_1\bigl(\mu_t^j\bigr)^{\theta_2},
  \label{eq:downstream_carbon_cost}
\end{equation}
and the \emph{effective output price}
\begin{equation}
  m_t^j
  \equiv
  P_t^j-\mathcal{A}_t^j,
  \label{eq:downstream_effective_price}
\end{equation}
the revenue a competitive firm retains per unit of output after the
carbon levy on residual emissions and abatement spending. The factor
demand conditions equate each input's marginal value product at the
effective price to its market price (derivation in Appendix~\ref{app:der_downstream}):
\begin{align}
  W_t
  &=
  m_t^j(1-\alpha_j-\beta_j)\frac{Y_t^j}{L_t^j},
  \label{eq:downstream_labor_demand}\\
  R_t
  &=
  m_t^j\beta_j\frac{Y_t^j}{K_t^j},
  \label{eq:downstream_capital_demand}\\
  P_t^A
  &=
  m_t^j\,\alpha_j\frac{Y_t^j}{a_t^j}.
  \label{eq:downstream_ai_demand}
\end{align}
Condition~\eqref{eq:downstream_ai_demand} is the
demand side of the AI market: each sector purchases
AI services until their marginal value product,
net of emissions and abatement costs, equals
the price $P_t^A$ set upstream.
For an interior solution with $\tau_t>0$, the
downstream firm chooses abatement to equate its
marginal cost with the savings in carbon-tax payments,
\begin{equation}
  \mu_t^j
  =
  \left(
    \frac{\tau_t\phi_E^j}{(1-\Gamma_t)\theta_1\theta_2}
  \right)^{1/(\theta_2-1)},
  \label{eq:downstream_abatement_foc}
\end{equation}
with $\mu_t^j=0$ at $\tau_t=0$.

\medskip
\noindent
Because the technology \eqref{eq:downstream_production} has constant
returns over the three priced inputs, the factor demand conditions
imply that payments exhaust effective revenue,
$W_tL_t^j+R_tK_t^j+P_t^Aa_t^j=m_t^jY_t^j$, so downstream profits are
zero:
\begin{equation}
  \Pi_t^j = 0, \qquad j\in\{S,M\}.
  \label{eq:downstream_zero_profit}
\end{equation}
All rents in this economy, from market power and from the unpriced
data input, therefore accrue upstream, where we turn next.

\subsection{The GenAI Sector: Compute, Data, and the AI Service}
\label{subsec:genai}

The GenAI sector is the model's core innovation, and it performs three
tasks: it \emph{produces compute} from capital and labour, it
\emph{assembles} compute and data into differentiated AI-service varieties,
and it \emph{prices} those varieties with market power.

\paragraph{Layer 1: compute production.}

Compute $X_t$ is produced from capital $K_t^X$ and labour $L_t^X$ with
a Cobb--Douglas technology,
\begin{equation}
  X_t
  =
  (1-\Gamma_t)A^X(L_t^X)^{\alpha_X}(K_t^X)^{1-\alpha_X},
  \qquad 0<\alpha_X<1,
  \label{eq:compute_production}
\end{equation}
where $A^X$ is compute-sector TFP. This is the resource cost of AI:
every unit of compute pulls capital and labour out of goods production.
Compute production also emits carbon, with abatement technology identical
in form to the downstream sectors:
\begin{align}
  E_t^X
  &=
  (1-\mu_t^X)\phi_E^X \frac{X_t}{1-\Gamma_t},
  \label{eq:compute_emissions}
  \\
  Z_t^X
  &=
  \theta_1(\mu_t^X)^{\theta_2}X_t.
  \label{eq:compute_abatement}
\end{align}
The emission intensity $\phi_E^X$ captures the carbon footprint of
data-centre production.

We state the compute technology in aggregate form. At the firm level,
each GenAI provider operates the same technology; under the symmetric
equilibrium considered below, firm-level capital, labour, and compute
aggregate to $K_t^X$, $L_t^X$, and $X_t$. Cost minimization under the Cobb--Douglas technology
(derivation in Appendix~\ref{app:der_compute_mc})
gives the unit factor cost
\begin{equation}
  c_t^X
  \equiv
  \left(\frac{W_t}{\alpha_X}\right)^{\alpha_X}
  \left(\frac{R_t}{1-\alpha_X}\right)^{1-\alpha_X},
  \label{eq:compute_unit_factor_cost}
\end{equation}
where $W_t$ and $R_t$ are the wage and rental rate
of capital, expressed in units of the final good.
Adding the carbon tax on residual emissions and
abatement costs, the marginal cost of compute,
also expressed in final-good units, is
\begin{equation}
  MC_t^X
  =
  \frac{c_t^X}{(1-\Gamma_t)A^X}
  + \mathcal{A}_t^X,
  \qquad
  \mathcal{A}_t^X
  \equiv
  \tau_t\frac{\phi_E^X}{1-\Gamma_t}(1-\mu_t^X)
  + \theta_1(\mu_t^X)^{\theta_2}.
  \label{eq:compute_marginal_cost}
\end{equation}
The first term captures capital and labour costs,
which rise with climate damages. The second captures
the cost of residual emissions and abatement.
Thus, both climate damages and carbon pricing
increase the cost of producing AI's compute input.

For $\tau_t>0$, the GenAI provider chooses abatement
to equate its marginal cost with the savings in
carbon-tax payments:
\begin{equation}
  \mu_t^X
  =
  \left(
    \frac{\tau_t\phi_E^X}{(1-\Gamma_t)\theta_1\theta_2}
  \right)^{1/(\theta_2-1)},
  \label{eq:compute_abatement_foc}
\end{equation}
with $\mu_t^X=0$ at $\tau_t=0$.
Cost minimization also gives the factor demands
\begin{align}
  W_t L_t^X
  &=
  \alpha_X
  \frac{c_t^X X_t}{(1-\Gamma_t)A^X},
  \label{eq:compute_labor_demand}
  \\
  R_t K_t^X
  &=
  (1-\alpha_X)
  \frac{c_t^X X_t}{(1-\Gamma_t)A^X}.
  \label{eq:compute_capital_demand}
\end{align}

\paragraph{Layer 2: assembling AI-service varieties.}

Each GenAI provider combines its own compute with the common, nonrival
aggregate data flow $D_t$ to produce a differentiated AI-service variety.
For provider $i$, the technology is
\begin{equation}
  a_t(i)
  =
  B_A
  \left[
    \kappa
    \left(\frac{X_t(i)}{\bar X}\right)^\rho
    +(1-\kappa)
    \left(\frac{D_t}{\bar D}\right)^\rho
  \right]^{1/\rho},
  \qquad
  0<\kappa<1,
  \label{eq:ai_bundle_variety}
\end{equation}
where $B_A>0$ is the productivity of the AI technology and
$\sigma^A=1/(1-\rho)$ is the elasticity of substitution between compute
and data. The constants $(\bar X,\bar D)$ are the laissez-faire benchmark
levels used to normalize the CES technology. Because data are nonrival,
every provider takes the same aggregate flow $D_t$ as given when choosing
its own compute input.

In the symmetric equilibrium, all providers choose the same compute input
and produce the same variety. With a unit mass of providers, the aggregate
AI-service composite therefore admits the representation
\begin{equation}
  A_t
  =
  B_A
  \left[
    \kappa
    \left(\frac{X_t}{\bar X}\right)^\rho
    +(1-\kappa)
    \left(\frac{D_t}{\bar D}\right)^\rho
  \right]^{1/\rho}.
  \label{eq:ai_bundle}
\end{equation}
The normalization implies $A=1$ at the benchmark when $B_A=1$ and makes
CES parameters comparable across elasticities
\parencite{klump2000,leon-ledesma2010}. In particular, $\kappa$ equals
compute's share of the bundle's marginal value at the benchmark.

The calibration imposes $\rho<0$, so $\sigma^A<1$: compute and data are
gross \emph{complements}, following the evidence in
\textcite{demirer_data_2024}. Economically, additional compute is more
valuable when more usable data are available, and additional data are more
valuable when there is sufficient compute to process them. Complementarity
also rules out the escape route in which AI providers substitute freely
available data for carbon-intensive compute: producing AI services requires
both inputs.

The parameter $B_A$ is the model's index of \emph{algorithmic efficiency}:
improvements in models and training methods that deliver more AI service
from the same compute and data. It is normalized to $B_A=1$ at the
calibration benchmark and is the scenario axis for the AI-productivity
counterfactuals.

\paragraph{Layer 3: market structure and pricing.}

The AI-service varieties produced in Layer 2 are
supplied under monopolistic competition. A unit mass
of GenAI providers $i\in[0,1]$ produces differentiated
varieties $a_t(i)$, which are aggregated into the
AI-service composite
\begin{equation}
  A_t
  =
  \left[
    \int_0^1
    a_t(i)^{(\varepsilon_A-1)/\varepsilon_A}\,di
  \right]^{\varepsilon_A/(\varepsilon_A-1)},
  \qquad \varepsilon_A>1,
  \label{eq:genai_variety_aggregator}
\end{equation}
where $\varepsilon_A$ is the elasticity of substitution
between varieties. The composite is purchased by
services and manufacturing, so AI-market clearing
requires
\begin{equation}
  A_t=a_t^S+a_t^M.
\end{equation}
Given the aggregate price index $P_t^A$, demand
for variety $i$ is
\begin{equation}
  a_t(i)
  =
  \left(\frac{p_t(i)}{P_t^A}\right)^{-\varepsilon_A}A_t.
\end{equation}

\paragraph{Firm problem.}
Each provider chooses its price $p_t(i)$ and compute
input $X_t(i)$ to maximize profits,
\begin{equation}
  \max_{p_t(i),X_t(i)}
  \quad
  p_t(i)a_t(i)-MC_t^X X_t(i),
  \label{eq:genai_firm_problem}
\end{equation}
subject to its AI-service production technology
\eqref{eq:ai_bundle_variety} and the variety demand
schedule above. The provider takes $P_t^A$, aggregate
demand $A_t$, the common data flow $D_t$, and the
marginal cost of compute $MC_t^X$ as given. The constant-elasticity demand schedule implies
that each provider charges a gross markup
\begin{equation}
  \nu_A
  \equiv
  \frac{\varepsilon_A}{\varepsilon_A-1}
  >1
  \label{eq:genai_markup}
\end{equation}
over the marginal cost of its AI-service variety. To characterize this marginal cost, define
\begin{equation}
  \Theta_t
  \equiv
  \frac{
    \kappa(X_t/\bar X)^\rho
  }{
    \kappa(X_t/\bar X)^\rho
    +(1-\kappa)(D_t/\bar D)^\rho
  },
  \label{eq:compute_share}
\end{equation}
which measures compute's contribution to the
marginal value of the AI-service bundle.
In symmetric equilibrium, the marginal product
of compute is
\begin{equation}
  \frac{\partial A_t}{\partial X_t}
  =
  \Theta_t\frac{A_t}{X_t}.
\end{equation}
Since providers take aggregate data as given,
expanding AI-service output requires additional
compute. The marginal cost of an AI service is
therefore $MC_t^X X_t/(\Theta_t A_t)$. Combining this marginal cost with the markup
condition yields the symmetric equilibrium
pricing equation
\begin{equation}
  P_t^A
  =
  \nu_A
  \frac{MC_t^X X_t}{\Theta_t A_t}.
  \label{eq:genai_pricing}
\end{equation}
The firm problem and derivation of the pricing
condition are detailed in
Appendix~\ref{app:der_pricing}. Equation~\eqref{eq:genai_pricing} determines the
supply side of the AI market, complementing
downstream demand
\eqref{eq:downstream_ai_demand}.
The markup raises the price of AI services above
marginal cost, restricting AI adoption and the
demand for carbon-intensive compute relative to
the no-markup benchmark.

\paragraph{Rents.}

GenAI profits equal revenue minus compute costs, since providers do not pay
for the aggregate data flow:
\begin{equation}
  \Pi_t^A
  =
  P_t^A A_t - MC_t^X X_t
  =
  \left(1-\frac{\Theta_t}{\nu_A}\right)P_t^A A_t.
  \label{eq:genai_profit}
\end{equation}
Using constant returns in the AI technology, these rents decompose into
two economically distinct parts:
\begin{equation}
  \Pi_t^A
  =
  \underbrace{
  \left(1-\frac{1}{\nu_A}\right)\Theta_t P_t^A A_t
  }_{\text{markup rent}}
  +
  \underbrace{
  \left(1-\Theta_t\right)P_t^A A_t
  }_{\text{data rent}}.
  \label{eq:genai_profit_decomposition}
\end{equation}
The decomposition is derived in
Appendix~\ref{app:der_rents}.
Equivalently, the two terms are
$(\nu_A-1)MC_t^X X_t$ and $P_t^A \partial_DA_t\,D_t$, respectively, where
$\partial_DA_t\equiv\partial A_t/\partial D_t$ is the marginal product of data in the
AI service.
The first is the rent generated by market power on the costly compute
margin; the second is the return to productive household-generated data
for which the provider pays no compensation. Both rents accrue upstream
and are rebated lump-sum to the household.

\subsection{Emissions, Abatement, and Climate}
\label{subsec:climate}

Total domestic emissions aggregate the three production activities:
\begin{equation}
  E_t = E_t^X + E_t^S + E_t^M.
  \label{eq:total_emissions}
\end{equation}

Following the one-stock pollution structure used in quantitative
climate--macro models
\parencite{heutel_how_2012,carattini_climate_2023},
the atmospheric carbon stock evolves according to
\begin{equation}
  M_{t+1}
  =
  \gamma M_t
  + E_t
  + \bar{E},
  \label{eq:climate_law_motion}
\end{equation}
where $\gamma\in(0,1)$ governs the persistence
of atmospheric carbon and $\bar E\geq0$ denotes
exogenous rest-of-world emissions. The model
represents the U.S. economy, while the carbon
stock is global. Emissions and the carbon stock
are expressed in consistent units, with one
unit of emissions adding one unit to the stock. The stock $M_t$ is predetermined at date $t$:
current emissions affect climate damages
from date $t+1$ onward. Damages reduce effective productivity in all three production
technologies through the common multiplicative factor $1-\Gamma_t$, with
\begin{equation}
  \Gamma_t
  =
  \Gamma(M_t)
  =
  c_\Gamma\,\bigl(M_t-M_{PI}\bigr)^2,
  \qquad c_\Gamma>0,
  \label{eq:damage_function}
\end{equation}
a quadratic schedule anchored at the pre-industrial stock $M_{PI}$, at
which damages are zero. This follows the standard reduced-form damage
specification of the DICE tradition \parencite{nordhaus2007review}, in the
recursive climate--macro implementation of
\textcite{carattini_climate_2023}. Parameters are restricted so that
$0\le\Gamma(M_t)<1$ along the equilibrium path. Because $\Gamma_t$ also
multiplies the compute technology \eqref{eq:compute_production}, climate
damages reduce compute productivity and thereby raise the cost of AI, a
feedback absent when technological progress is exogenous.

\medskip
\noindent
The government levies a common carbon tax $\tau_t$ on emissions from all
sectors and rebates revenues lump-sum to the household:
\begin{equation}
  T_t = \tau_t E_t.
  \label{eq:carbon_tax_rebates}
\end{equation}

\subsection{Equilibrium and Welfare}
\label{subsec:equilibrium}

Labour, capital, and AI-service markets clear:
\begin{align}
  L_t
  &=
  L_t^S + L_t^M + L_t^X,
  \label{eq:labor_market_clearing}\\
  K_t
  &=
  K_t^S + K_t^M + K_t^X,
  \label{eq:capital_market_clearing}\\
  A_t
  &=
  a_t^S + a_t^M.
  \label{eq:ai_market_clearing}
\end{align}
The final good is allocated to consumption, investment,
and abatement expenditures:
\begin{equation}
  Y_t
  =
  C_t + I_t + Z_t^X + Z_t^S + Z_t^M.
  \label{eq:aggregate_resource_constraint}
\end{equation}
The resource constraint follows from the household
and government budgets, firms' profit definitions,
and market clearing. GenAI profits are redistributed
to households, while abatement expenditures absorb
real resources.

\begin{definition}[Decentralized equilibrium]
  \label{def:decentralized_equilibrium}
  Given a carbon-tax sequence $\{\tau_t\}_{t\geq0}$
  and initial states $(K_0,M_0)$, a symmetric
  decentralized equilibrium consists of sequences
  of prices
  \[
  \{W_t,R_t,P_t^S,P_t^M,P_t^A\}_{t\geq0},
  \]
  allocations
  \[
  \{C_t,L_t,I_t,K_{t+1};\;
  L_t^j,K_t^j,a_t^j,\mu_t^j
  \text{ for }j\in\{S,M\};\;
  L_t^X,K_t^X,X_t,\mu_t^X\}_{t\geq0},
  \]
  and aggregate variables
  \[
  \{D_t,A_t,M_{t+1},T_t,\Pi_t^A\}_{t\geq0},
  \]
  such that:
  \begin{enumerate}
  \item The household maximizes utility given
  prices, transfers, profits, and aggregate
  data and pollution stocks.
  
  \item Downstream firms and the final-good
  producer maximize profits, while GenAI
  variety producers choose prices and inputs
  optimally, taking aggregate demand, the AI
  price index, and aggregate data as given.
  All firms take climate damages as given.
  
  \item Labour, capital, AI-service,
  sectoral-goods, and final-good markets clear.
  GenAI variety producers are symmetric
  in equilibrium.
  
  \item The government budget
  \eqref{eq:carbon_tax_rebates} holds.
  
  \item Aggregate data generation
  \eqref{eq:data_generation} and the
  climate law of motion
  \eqref{eq:climate_law_motion} hold.
  \end{enumerate}
  \end{definition}

\begin{remark}[The no-AI benchmark]
  \label{rem:no_ai_benchmark}
  As $\alpha_S,\alpha_M\to0$, demand for AI services
  vanishes and the GenAI sector shuts down. The
  economy then reduces to a two-sector climate--macro
  model with perfectly competitive production.
  Since market power in the baseline exists only in
  the GenAI sector, the no-AI economy has no markups.
  Comparing the AI economy with this competitive
  benchmark therefore captures both the productivity
  effects of AI and the market power associated with
  its provision.
  \end{remark}

\noindent
Lifetime welfare is the representative household's discounted utility,
inclusive of the disutility of work:
\begin{equation}
  \mathcal{W}_0
  =
  \sum_{t=0}^{\infty}\beta^t\,
    \left[
      \frac{C_t^{1-\sigma}}{1-\sigma}
      -\chi\,\frac{L_t^{1+\psi}}{1+\psi}
    \right].
  \label{eq:lifetime_welfare}
\end{equation}
We use $\mathcal{W}_0$ to rank decentralized equilibria and policy
counterfactuals, reporting consumption-equivalent variations both
leisure-inclusive and consumption-only; the latter does not credit
reduced hours as a welfare gain, and the two coincide only under
inelastic hours.

\section{Optimal Policy}
\label{sec:optimal_policy}

Section~\ref{sec:toy} established how AI market power and the
data externality affect optimal carbon taxation in the
analytical benchmark. We now extend the policy analysis to
the quantitative economy of Section~\ref{sec:model}, where
capital accumulates, abatement is endogenous, and carbon
policy affects the entire transition. We characterize the
social cost of carbon and the second-best carbon
tax, then show how the first-best allocation can be
decentralized.

\subsection{The First Best}
\label{subsec:first_best}

\paragraph{The planner's problem.}

As in the analytical benchmark, we first characterize the
efficient allocation. The social planner maximizes household
welfare by choosing consumption, labour supply, investment,
the allocation of factors and AI services across sectors,
and abatement:
\begin{equation}
  \max_{\{C_t,L_t,K_{t+1},
    \text{sectoral allocations},
    \mu_t^S,\mu_t^M,\mu_t^X\}_{t\geq 0}}
  \sum_{t=0}^{\infty}\beta^t
  \left[
    \frac{C_t^{1-\sigma}}{1-\sigma}
    -\chi\frac{L_t^{1+\psi}}{1+\psi}
  \right].
\end{equation}
The planner is subject to the production technologies,
resource constraint, and climate dynamics described in
Section~\ref{sec:model}. Appendix~\ref{app:planner}
provides the complete formulation and first-order
conditions.

Relative to the decentralized equilibrium, the planner
internalizes three distortions: the climate externality,
market power in GenAI production, and the externality
from household-generated data. These differences determine
the policy instruments required to implement the efficient
allocation.

Let $\lambda_t$ denote the multiplier on the resource
constraint, measuring the marginal welfare value of
the final good. As in Section~\ref{subsec:toy_first_best},
we normalize the remaining multipliers by $\lambda_t$
to express shadow values in final-good units.
Appendix~\ref{app:planner} provides the Lagrangian
and the associated first-order conditions.

\paragraph{The social cost of carbon.}

The social cost of carbon, $\mathrm{SCC}_t$, measures
the marginal welfare cost of an additional unit of
emissions at date $t$, expressed in final-good units.
Emissions increase next period's carbon stock and
thereby reduce productivity in downstream production
and compute. The planner's first-order conditions
yield
\begin{equation}
  \mathrm{SCC}_t
  =
  \beta\frac{\lambda_{t+1}}{\lambda_t}
  \left[
    \bigl(\gamma+g_{t+1}E_{t+1}\bigr)
    \mathrm{SCC}_{t+1}
    +\Phi_{t+1}
  \right],
  \qquad
  \Phi_t
  \equiv
  g_t\left(
    \sum_{j\in\{S,M\}}p_t^jY_t^j
    +p_t^XX_t
  \right),
  \qquad
  g_t\equiv
  \frac{\Gamma'(M_t)}{1-\Gamma_t},
  \label{eq:planner_stock_costate}
\end{equation}
where $\Phi_t$ captures the direct production
losses from climate damages, valued at the
planner's shadow prices. Here, $p_t^j$ denotes
the net shadow value of downstream output,
while $p_t^X$ is the factor cost of compute.

The recursion accounts for the persistence of
carbon in the atmosphere, governed by $\gamma$,
and an additional feedback arising from the
gross-emissions specification. Holding delivered
output fixed, greater climate damages require
more gross production and therefore more emissions.
This effect enters through $g_{t+1}E_{t+1}$.
\noindent
At a steady state, the recursion simplifies
to the following result.

\begin{proposition}[The Social Cost of Carbon]
\label{prop:scc}
At a steady state of the planner's problem,
the social cost of carbon is
\begin{equation}
  \boxed{
    \mathrm{SCC}
    =
    \frac{\beta\Phi}
    {1-\beta\gamma-\beta gE}
  },
  \label{eq:scc_steady_state}
\end{equation}
where $\Phi$, $g$, and $E$ are evaluated at
the planner's steady-state allocation.
\end{proposition}

As in the analytical benchmark, the SCC reflects
the present value of future production losses
caused by an additional unit of emissions.
In the quantitative model, these losses are
valued at the planner's shadow prices and
discounted using the endogenous returns to
capital. Outside the steady state, the SCC
therefore varies along the transition as
production, emissions, and discount rates adjust.
Appendix~\ref{app:planner} provides the
corresponding infinite-horizon representation
\eqref{eq:scc_path}.

\paragraph{Compute exposure and the SCC.}

The social cost of
carbon depends on the resources devoted to compute.
Combining the planner's first-order conditions with
the steady-state SCC yields
\begin{equation}
  \frac{\mathrm{SCC}}{Y}
  =
  \frac{\Lambda(1+\mathfrak s_X-z)}
       {1-\Lambda E^X},
  \qquad
  \Lambda
  \equiv
  \frac{\beta}{1-\beta\gamma}
  \frac{\Gamma'(M)}{1-\Gamma(M)},
  \label{eq:scc_closed_quant}
\end{equation}
where
\[
  \mathfrak s_X
  \equiv
  \frac{WL^X+RK^X}{Y},
  \qquad
  z\equiv\frac{Z^S+Z^M}{Y}.
\]
Here $\mathfrak s_X$ measures the factor cost of
compute relative to final output, while $z$
captures the resources spent on downstream
abatement.

This expression extends the resource-share
representation of the analytical benchmark
\eqref{eq:cd_scc_rs}. Compute raises the SCC
through its additional exposure to climate
damages, captured by $\mathfrak s_X$, and
through the emissions feedback $E^X$.
Endogenous abatement introduces a further term:
resources spent on reducing emissions are
deducted from the production value exposed to
climate damages. Appendix~\ref{app:planner}
provides the derivation. The expression applies to the planner's
steady-state allocation. In the second best,
the SCC must instead be evaluated at the
allocation induced by carbon policy, as
discussed in Section~\ref{subsec:second_best}.

\subsection{The Second Best}
\label{subsec:second_best}

\paragraph{The second-best carbon tax.}

We now consider a government seeking to capture the
productivity gains from AI while limiting its climate
costs. The government chooses a carbon tax to maximize
welfare, taking GenAI market power and uncompensated
household-generated data as given. Carbon taxation
reduces emissions but also affects compute use and
consumption, which are already distorted. In the
quantitative economy, these responses unfold along
the transition as capital adjusts. Carbon-tax revenues
are rebated lump-sum according to
\eqref{eq:carbon_tax_rebates}.

Differentiating welfare with respect to carbon policy
and using the decentralized equilibrium conditions
gives (Appendix~\ref{app:ramsey})
\begin{equation}
  \dd \mathcal{W}
  =
  \sum_{t=0}^{\infty}
  \beta^t C_t^{-\sigma}
  \Bigl[
    (\tau_t-\mathrm{SCC}_t^{SB})\dd E_t
    +
    (\nu_A-1)MC_t^X\,\dd X_t
    +
    v_{D,t}D_{C,t}\,\dd C_t
  \Bigr].
  \label{eq:perturbation_quant}
\end{equation}
Here, $\mathrm{SCC}_t^{SB}$ is the marginal
welfare cost of emissions in the Ramsey allocation.
The term $v_{D,t}$ measures the market value of
an additional unit of data in AI production,
$v_{D,t}=P_t^A\partial_D A_t$, while
$D_{C,t}$ captures the additional data generated
by consumption.

The three terms capture the climate externality,
GenAI market power, and uncompensated data,
respectively. The second-best SCC generally differs
from the first-best SCC derived above; its
definition and the welfare perturbation are
derived in Appendix~\ref{app:ramsey}.

The optimal carbon tax extends Corollary~\ref{cor:secondbest}
to the dynamic economy. Rather than evaluating the
distortions at a stationary allocation, the government
accounts for how emissions, compute, and consumption
respond throughout the transition. Let
$E_{\tau,t}$, $X_{\tau,t}$, and $C_{\tau,t}$
denote their equilibrium responses at date $t$
to a change in the constant carbon tax. Define
\begin{equation}
  \omega_t
  \equiv
  \frac{\beta^t C_t^{-\sigma}E_{\tau,t}}
       {\sum_{s\geq0}\beta^s C_s^{-\sigma}E_{\tau,s}},
  \qquad
  \langle z\rangle\equiv\sum_t\omega_t z_t,
  \label{eq:ramsey_weights}
\end{equation}
where $\omega_t$ measures the share of the
consumption-marginal-utility-weighted emissions
response occurring at date $t$. The welfare-maximizing constant carbon tax
then satisfies
\begin{equation}
  \boxed{
  \tau^{\ast}
  =
  \bigl\langle\mathrm{SCC}^{SB}\bigr\rangle
  -
  \Bigl\langle
    (\nu_A-1)MC^X\frac{X_\tau}{E_\tau}
  \Bigr\rangle
  -
  \Bigl\langle
    v_DD_C\frac{C_\tau}{E_\tau}
  \Bigr\rangle
  }.
  \label{eq:taustar_quant}
\end{equation}
The first term is the response-weighted social
cost of carbon at the second-best allocation.
The remaining terms capture the market-power
and data-externality corrections, respectively.
The optimal tax depends on the equilibrium responses it induces, so all terms are evaluated at the welfare-maximizing tax. We consider a constant carbon tax; Appendix~\ref{app:ramsey} derives the more general case in which the government can choose a different tax in each period.

\paragraph{Restoring the first best.}

The second-best carbon tax reflects the interaction of climate damages
with GenAI market power and unpriced data. If the government can also
address these two distortions directly, it can implement the planner's
allocation. As in the analytical benchmark, with a
carbon tax $\tau_t$, an output subsidy $s_{A,t}$ to the GenAI sector, a subsidy
$s_{D,t}$ per unit of data generated by household consumption, and lump-sum
transfers, the first-best allocation is decentralized by
\begin{equation}
  \boxed{
  \tau_t^{FB}=\mathrm{SCC}_t^{FB}
  },
  \qquad
  \boxed{
  s_{A,t}^{FB}=\nu_A-1
  },
  \qquad
  \boxed{
  s_{D,t}^{FB}
  =
  v_{D,t}\equiv p_t^A\partial_DA_t
  }.
  \label{eq:firstbest_policy_quant}
\end{equation}
Carbon-tax revenues and both subsidies are rebated or financed through
lump-sum transfers. The carbon tax now tracks the dynamic SCC in
\eqref{eq:scc_path}; the other instruments correct the same AI-related
wedges as in the benchmark. The carbon tax aligns the output-price and
abatement margins, the output subsidy removes the markup, and the data subsidy
compensates households for the productive data generated by consumption and
restores the missing private incentive. Neither
market power nor the data externality changes the Pigouvian rule when a
separate instrument is available for each distortion. Appendix~\ref{app:planner}
gives the proof, including the household's problem under the data subsidy and the
government budget.

\section{Quantitative Discipline}
\label{sec:calibration}

This section describes the calibration of the parameters of the quantitative model. 

\subsection{Parameters}
\label{subsec:calibration}

We calibrate the parameters to match some features of the US economy, where there is no AI diffusion, and no climate tax. To simulate the AI economy, we then set the AI expenditure by services ($\alpha_S$) and manufacturing ($\alpha_M$) above zero and
re-solve the model, with sectoral TFP at one so that AI can raise or lower output.
Every difference between the two economies, in investment, hours, emissions
or the social cost of carbon, is therefore a response to AI.

We further estimate key parameters of this economy, notably the elasticity of data generation $\eta$ and the elasticity of substitution between the two downstream sectors $\sigma_Y$.  The parameters fall into four categories. Fixed parameters (F) are set based on literature. Measured parameters (D) are constructed or estimated based on empirical data. Calibrated parameters (C) are chosen to match economic targets in the US economy.\footnote{Each target pins one parameter, so the model hits it exactly. There is no minimum-distance step, no weighting matrix and no free moments to fit. Fit is judged on moments we do not target (Section~\ref{subsec:fit}).} Scenario parameters (S) are objects the evidence
does not yet pin down. Table~\ref{tab:calibration} presents the parameters.

{\centering\footnotesize\renewcommand{\arraystretch}{1.02}\setlength{\tabcolsep}{3pt}
\begin{longtable}{@{}l l p{0.22\textwidth} c p{0.38\textwidth}@{}}
\caption{Baseline calibration.}
\label{tab:calibration}\\
\toprule
\textbf{Symbol} & \textbf{Value} & \textbf{Description} & \textbf{Category} & \textbf{Source}\\
\midrule
\endfirsthead
\toprule
\textbf{Symbol} & \textbf{Value} & \textbf{Description} & \textbf{Category} & \textbf{Source}\\
\midrule
\endhead
\bottomrule
\endfoot
\multicolumn{5}{@{}l}{\textit{Preferences and household}}\\
$\sigma$ & $2.00$ & Inverse IES & F & \textcite{stern_economics_2008}; \textcite{carattini_climate_2023}\\
$\beta$ & $0.96$ & Discount factor & F & $4\%$ real rate \parencite{nordhaus_projections_2018}\\
$\delta$ & $0.07$ & Capital depreciation & D & BEA Fixed Assets \parencite{bea2025fixedassets}\\
$1/\psi$ & $1.00$ & Frisch elasticity & F & climate--DSGE convention; varied in App.~\ref{app:frisch_gap}\\
$\chi$ & $1.25$ & Labour disutility weight & C & target: $L=1$\\
\cmidrule{1-5}
$\eta$ & $0.90$ & Data-generation elasticity & D & Consumer Expenditure Survey \parencite{bls2025cepumd}, App.~\ref{sec:eta-ce}\\
\midrule
\multicolumn{5}{@{}l}{\textit{Final good and downstream technology}}\\
$\beta_S$, \ $\beta_M$ & $0.32,\ 0.40$ & Capital shares & D & BEA--BLS KLEMS \parencite{bea2026klems}, App.~\ref{sec:growth-accounting}\\
$\rho_Y$ & $-0.36$ & Final-good CES curvature & D & Annual national accounts \parencite{oecd2026nama}, App.~\ref{sec:sigma-y} ($\sigma_Y{=}0.734$)\\
$\alpha_S/\alpha_M$ & $2.0$ & AI intensity ratio, services to manufacturing & D & BEA use tables, 2019--2023 \parencite{bea2025usetables}\\
$\omega$ & $0.876$ & Services weight in final good & C & target: services share of covered value added $0.811$ (KLEMS $2022$)\\
\midrule
\multicolumn{5}{@{}l}{\textit{GenAI sector and AI bundle}}\\
$\alpha_X$ & $0.39$ & Labour share in compute & F & \textcite{GuerronQuintana2024}\\
$\rho$ & $-1.27$ & Bundle curvature & F & \textcite{demirer_data_2024} ($\sigma^A{=}0.44$)\\
$\kappa$ & $0.50$ & Compute weight in bundle & F & Normalisation\\
$\nu_A$ & $1.12$ & GenAI markup, profit-share ($\varepsilon_A{=}9.3$) & D & BEA--BLS KLEMS \parencite{bea2026klems}, App.~\ref{app:genai_markup}\\
$B_A$ & $1.00, 1.5, 2.25$ & AI productivity per bundle & S & Algorithmic-efficiency range \parencite{ho2024algorithmic,hernandez2020algorithmic}\\
\midrule
\multicolumn{5}{@{}l}{\textit{Climate block and emissions}}\\
$\gamma$ & $0.9861$ & Carbon-stock persistence & F & \textcite{carattini_climate_2023}\\
$M_{PI},\ M_{\mathrm{ref}}$ & $29.0,\ 44.8$ & Pre-industrial, reference stock & F & \textcite{carattini_climate_2023}; $M_{\mathrm{ref}}$ also pins $\bar E$\\
$\theta_1,\ \theta_2$ & $0.70,\ 2.80$ & Abatement cost, curvature & F & \textcite{heutel_how_2012}\\
$\phi_E^M/\phi_E^S$ & $5.4$ & Manufacturing/services emission intensity & D & OECD ICIO footprints \parencite{oecd2025icioghg}, scope 1+2 over KLEMS value added \parencite{bea2026klems}, App.~\ref{app:emission_recheck}\\
$\phi_E^X/\phi_E^S$ & $1.3$ & Compute/services emission intensity & D & Data-centre electricity \parencite{guidi2024datacenters,shehabi2024datacenters}\\
$\phi_E^M,\ \phi_E^S,\ \phi_E^X$ & $0.2597,\ 0.0481,\ 0.0610$ & Emission intensities, level & C & target: US share of emission inflow $20\%$ \parencite{mourelon2024cpu}\\
$c_\Gamma$ & $1.484\times10^{-4}$ & Damage curvature & C & target: $\Gamma(M_{\mathrm{ref}})=3.7\%$ \parencite{carattini_climate_2023}\\
$\bar E$ & $0.498$ & Rest-of-world emissions & C & target: $M_{SS}=M_{\mathrm{ref}}$\\
\end{longtable}
}

\paragraph{Preferences and household.}
Preferences follow the climate--DSGE literature. Risk aversion $\sigma=2$ is standard and in line with \textcite{stern_economics_2008} and \textcite{weitzman_structural_2007}. The discount factor is set at $\beta=0.96$ in line with \textcite{nordhaus_projections_2018}. Depreciation $\delta=0.07$ is based on BEA Fixed Asset tables \parencite{bea2025fixedassets}.\footnote{BEA depreciation rates range from $0.054$ (all covered assets, including housing) to $0.095$ (excluding real estate). Our results are insensitive to $\delta$ between $0.07$ and $0.095$.} Labour supply is endogenous with a Frisch
elasticity $=1$, the medium-run convention in the climate-DSGE literature
\parencite{carattini_climate_2023,mourelon2024cpu,annicchiarico_environmental_2015}.
We set the labour disutility weight to $\chi=1.25$, the value at which hours equal one in the no-AI benchmark (Appendix~\ref{app:calib_closed_form}). 

\paragraph{Data generation.} A key parameter is the elasticity of data ($\eta=0.9$) with respect to consumption $D=C^{\eta}$. It defines the size of the data externality.  We estimate it
from an Engel curve for online spending, a proxy for how much data 
a purchase generates. On $52{,}936$ household interviews of the Consumer
Expenditure Survey, we take the conservative measure, expenditure net of the
categories in which online purchases are recorded
(equation~\eqref{eq:eta_core}). The estimate is
$\eta=0.894$ (standard error $0.089$, $95\%$ interval $[0.72,\,1.07]$). The literature usually assumes an elasticity of 1, see \textcite{jones2020nonrivalry}. Appendix~\ref{sec:eta-ce} reports the
data, the specifications and the limits of the measure.

\paragraph{Final good and downstream technology.} We set the capital shares to $\beta_S=0.32$ and $\beta_M=0.40$. They are capital's share of value added in the BEA–BLS industry production accounts (KLEMS) \parencite{bea2026klems}, net of pure profit \parencite{hall1988relation,barkai2020declining}; Appendix~\ref{sec:growth-accounting} gives the construction.
We choose the services weight in the final good, $\omega=0.876$, so that the model's services share of value added equals the US share of $0.811$ \parencite[BEA--BLS KLEMS, 2022;][]{bea2026klems}.

AI enters each sector as a purchased intermediate. We write $\alpha_j$ for the share of sector $j$'s gross output spent on it,\footnote{The accounts report AI expenditure over value added, $q_j=P^Aa_j/\mathrm{VA}_j$. With AI the only purchased intermediate, $\mathrm{VA}_j=P^jY^j(1-\alpha_j)$, so $\alpha_j=q_j/(1+q_j)$.} and discipline it in two steps. Purchases of data processing, software and computer-systems services were $2.4\%$ of services value added and $1.2\%$ of manufacturing value added over $2019$ to $2023$ (Figure~\ref{fig:fact_adoption}), so $(\alpha_S,\alpha_M)\approx(0.023,\,0.012)$, a ratio of two to one. The level at full diffusion is not observed. We set $(\alpha_S,\alpha_M)=(0.20,\,0.10)$, the same ratio at about eight times current adoption, following the moderate scenario of \textcite{wachter2026investment}. Table~\ref{tab:alpha_grid} varies it from $(0.10,\,0.05)$ to $(0.25,\,0.13)$ and reports the effect on output and emissions.

\paragraph{Final-good substitution.}
\label{subsec:estimated_elasticities}
We estimate services and manufactured goods as complements in final demand: $\sigma_Y=1/(1-\rho_Y)=0.734$ using sectoral value added for $41$ OECD economies over $1995$ to $2024$ (Appendix~\ref{sec:sigma-y}). We apply country and year effects, as well as a country-clustered standard error of $0.180$ and a $95\%$ interval of $[0.38,\,1.09]$. First differences give $0.394$ $(0.109)$, and household final expenditure $0.77$ and $0.50$; every specification lies below one. We rely on the levels estimate because our experiments compare steady states, which call for a long-run elasticity; first differences capture short-run adjustment \parencite{chirinko2008sigma,herrendorf2015sectoral}. Appendix~\ref{app:robust_grid} varies $\sigma_Y$ over $[0.39,\,1.09]$.

\paragraph{GenAI sector and AI bundle.}
We define the Generative AI sector as in
\textcite{GuerronQuintana2024}, NAICS~511, 514 and 5415, with labour share
$\alpha_X=0.39$. 

The AI service is produced from compute and data in a CES bundle \eqref{eq:ai_bundle}. We take the curvature $\rho=-1.27$ ($\sigma^A=0.44$) from the estimate of \textcite{demirer_data_2024} for services and use it for the bundle both sectors buy: compute and data are complements, so producing more AI requires more of both. The weight $\kappa$ is compute's share of the bundle's marginal value at the benchmark, $\kappa=0.50$.
We measure the GenAI markup with the profit-share method of \textcite{hall1988relation}, as used by \textcite{barkai2020declining} and \textcite{gutierrez_declining_2017}: gross output divided by the competitive cost of all inputs, with capital charged at its user cost. We apply it to BEA--BLS KLEMS and BEA Fixed Assets for the AI-service core, NAICS~511 and 514 (Appendix~\ref{app:genai_markup}), and find $\nu_A=1.12$.

AI productivity is highly uncertain. In the literature it ranges from modest aggregate gains \parencite{acemoglu2024simple} to transformative growth \parencite{korinek2026transformative}. Instead $B_A$, the output delivered by a given compute--data bundle, is a scenario axis with the values $1$ (skeptic), $1.5$ (productive) and $2.25$ (transformative). Raising $B_A$ raises the value of AI. The top of the range is about $1.2$ doublings of algorithmic efficiency, roughly one to one and a half years of progress at the pace of $8$ to $16$ months per halving of the compute needed for fixed performance \parencite{hernandez2020algorithmic,ho2024algorithmic,erdil2022algorithmic}.\footnote{Algorithmic efficiency is compute per unit of capability, whereas $B_A$ is value per bundle. The two coincide only if value is proportional to capability, so we treat the range as a bracket.}

\paragraph{Climate block and emissions.}
The carbon cycle follows \textcite{carattini_climate_2023} at annual
frequency, with persistence $\gamma=0.9861$; damages are quadratic in the
stock and zero at the pre-industrial level, with
$c_\Gamma$ calibrated so that damages at the reference stock equal $3.7\%$ of
gross output; abatement costs $(\theta_1,\theta_2)=(0.70,\,2.80)$ follow
\textcite{heutel_how_2012}. 
To calculate the emission intensities, emissions per unit of value added, we assign the emissions from generating electricity to the sectors that buy it. For manufacturing and services, each sector's emission intensity is its own combustion plus the emissions of the electricity it buys, divided by its value added (OECD inter-country accounts over KLEMS, $2018$ to $2021$; Appendix~\ref{app:emission_recheck}). Manufacturing is five times as emission-intensive as services. Compute's electricity is more difficult to assess, because data centres do not book their power as a purchase. We take the estimated consumption of each data centre from \textcite{guidi2024datacenters} and price it at the generation mix of the grid that supplies it: $548$ gCO$_2$e per kWh, $48\%$ above the national average.\footnote{\textcite{BonfiglioliEtAl2025} find that proximity to data centres shifts nearby generation toward fossil fuels, so the siting premium is causal.} Per unit of value added, compute is then $1.3$ times as emission-intensive as services.
The emissions are targeted at the domestic US emissions (20 per cent of global emissions) following \textcite{mourelon2024cpu}.  Rest-of-world emissions, $\bar E=0.498$, supply the remaining $80\%$ and hold the stock at its reference value $M_{\mathrm{ref}}$. Model units map into physical ones by a simple rescaling (Appendix~\ref{app:units}). One model emission unit is $20.3$ GtC. Dollar figures use the sectoral value added, $19.8$ trillion in $2022$ (KLEMS), as the output anchor, as in \textcite{carattini_climate_2023} and \textcite{mourelon2024cpu}.

\subsection{Validation}
\label{subsec:fit}

Table~\ref{tab:moments} compares the calibrated target economy, the same economy
with AI at full diffusion and every parameter held fixed, and US data to validate the model.  Overall, the model shows a good fit, where the no-AI economy matches US data on the capital--output ratio ($2.99$), the investment share ($20.9\%$) and the emission shares ($42$ and $58\%$ against $45$ and $55\%$). It misses on employment: services take $83.0\%$ of hours against $85$ to $90\%$ in the data.

\begin{table}[H]
\centering\small\renewcommand{\arraystretch}{1.12}\setlength{\tabcolsep}{4.5pt}
\begin{tabular}{@{}lccc@{}}
\toprule
\textbf{Moment} & \textbf{Target} & \textbf{AI Economy} & \textbf{US data}\\
\midrule
\multicolumn{4}{@{}l}{\textit{Aggregate economy}}\\
Capital--output ratio $K/Y$ & $2.99$ & $3.43$ & $2.5$--$3.5$\\
Investment share $I/Y$ & $20.9\%$ & $24.0\%$ & $17$--$22\%$\\
Labour supply $L^\dagger$ & $1.000$ & $0.952$ & ${\approx}1$\\
\midrule
\multicolumn{4}{@{}l}{\textit{Employment shares}}\\
Services & $83.0\%$ & $75.6\%$ & $85$--$90\%$\\
Manufacturing & $17.0\%$ & $18.3\%$ & $10$--$15\%$\\
\midrule
\multicolumn{4}{@{}l}{\textit{Emission shares (no carbon policy)}}\\
Services & $42.2\%$ & $38.5\%$ & $45\%$\\
Manufacturing & $57.8\%$ & $53.1\%$ & $55\%$\\
\bottomrule
\end{tabular}
\caption{Untargeted moments. \emph{Target} is the competitive no-AI
economy; \emph{AI} is the same economy
at full diffusion ($\alpha_S=0.20$, $\alpha_M=0.10$), and no carbon policy. $^\dagger$Hours are targeted to the no AI US Economy.}
\label{tab:moments}
\end{table}

\section{Quantitative Results}
\label{sec:results}

We use the calibrated model to quantify
the economic and environmental effects of AI
and evaluate their implications for optimal
carbon taxation. AI adoption is confined to
the United States, while economic activity
and emissions in the rest of the world
are held fixed.

\subsection{Impact of AI on the Economy}
\label{subsec:ai_adoption}

Table~\ref{tab:scenarios} compares the effects of AI adoption under
business as usual (BAU), without carbon policy,
and at the first best, across three productivity
scenarios: skeptic ($B_A=1$), productive
($B_A=1.5$), and transformative ($B_A=2.25$).
For each allocation, changes are measured
relative to the corresponding no-AI economy.

\paragraph{AI adoption under business as usual.}

Without carbon policy, the economic effects of
AI depend on its productivity. AI is not a
free lunch: producing compute requires capital
and labour that would otherwise be available
for downstream production. In the skeptic
scenario, the productivity gains from AI
do not compensate for these resource costs.
Output falls by 7.4 percent, while investment
in compute capital further reduces consumption,
which falls by 11.0 percent.

As AI becomes more productive, these gains
begin to outweigh the resources required
to produce it. Output rises by 1.4 percent
in the productive scenario and by 10.8 percent
in the transformative scenario. Consumption,
however, increases only in the latter.

Importantly, AI raises emissions in all
three scenarios, by 1.4, 9.9, and 19.0
percent. Even in the skeptic scenario, where AI reduces aggregate output, the additional emissions from compute production raise total emissions.

\paragraph{The first-best allocation.}

At the first best, the planner internalizes
climate damages and corrects the distortions
in AI production. This allows the economy
to realize larger gains from AI adoption.
In the skeptic scenario, output falls by
3.4 percent, compared with 7.4 percent
under BAU. In the transformative scenario,
output increases by 15.2 percent, compared
with 10.8 percent under BAU. Consumption
also improves across all three scenarios.

This reveals a trade-off between the economic
gains from AI and its environmental costs.
At the first best, emissions rise by 6.3,
14.4, and 22.9 percent across the three
scenarios, compared with 1.4, 9.9, and
19.0 percent under BAU. Correcting the
distortions in AI production allows the
economy to realize greater productivity
gains, but also increases compute use
and downstream production. For the welfare maximising planner, the
additional economic gains justify the
associated increase in emissions.

\begin{table}[H]
  \centering\small\renewcommand{\arraystretch}{1.05}\setlength{\tabcolsep}{4pt}
  \begin{tabularx}{\textwidth}{@{}l *{6}{>{\raggedleft\arraybackslash}X}@{}}
  \toprule
  & \multicolumn{2}{c}{skeptic} & \multicolumn{2}{c}{productive} & \multicolumn{2}{c}{transformative}\\
  & \multicolumn{2}{c}{\footnotesize$B_A{=}1$}
  & \multicolumn{2}{c}{\footnotesize$B_A{=}1.5$} & \multicolumn{2}{c}{\footnotesize$B_A{=}2.25$}\\
  \cmidrule(lr){2-3}\cmidrule(lr){4-5}\cmidrule(l){6-7}
  & BAU & FB & BAU & FB & BAU & FB\\
  \midrule
  \multicolumn{7}{@{}l}{\emph{Social cost of carbon}}\\
  Domestic SCC (\$/tCO$_2$; no AI 22.2) & -- & 24.2 & -- & 27.7 & -- & 31.7\\
  \quad $SCC/Y$ (change, \%) & -- & $+$12.7 & -- & $+$18.0 & -- & $+$23.8\\
  \qquad Compute exposure, $p_XX/Y$ (\%) & -- & 8.5 & -- & 8.7 & -- & 8.8\\
  \qquad Larger carbon stock, through $\mathcal K$ (\%) & -- & 3.8 & -- & 8.6 & -- & 13.8\\
  Global SCC, market rates (\$/tCO$_2$; no AI 116) & -- & 121 & -- & 129 & -- & 137\\
  Global SCC, PPP (\$/tCO$_2$; no AI 198) & -- & 207 & -- & 218 & -- & 230\\
  \midrule
  \multicolumn{7}{@{}l}{\emph{Emissions (change, \% of no-AI emissions)}}\\
  Total & $+$1.4 & $+$6.3 & $+$9.9 & $+$14.4 & $+$19.0 & $+$22.9\\
  \quad Compute, $E^X\Delta\ln X$ & $+$8.5 & $+$9.6 & $+$8.9 & $+$10.1 & $+$9.4 & $+$10.6\\
  \quad Rebound, $E^{\mathrm{dn}}\Delta\ln Y$ & $-$7.4 & $-$3.4 & $+$1.3 & $+$5.5 & $+$10.7 & $+$15.0\\
  \quad Reallocation, $\mathcal R\,\Delta\ln(Y^S/Y^M)$ & $+$0.3 & $+$0.1 & $-$0.9 & $-$1.0 & $-$2.1 & $-$2.3\\
  \quad Abatement, $\sum_j E^j\Delta\ln(1-\mu^j)$ & 0.0 & $-$0.3 & 0.0 & $-$0.9 & 0.0 & $-$1.5\\
  \quad Damage factor, $\sum_j E^j\Delta\ln\frac{1}{1-\Gamma}$ & $+$0.1 & $+$0.3 & $+$0.5 & $+$0.6 & $+$1.0 & $+$1.1\\
  \midrule
  \multicolumn{7}{@{}l}{\emph{Economy (deviation from the no-AI benchmark, \%)}}\\
  Output $Y$ & $-$7.4 & $-$3.4 & $+$1.4 & $+$5.5 & $+$10.8 & $+$15.2\\
  Consumption $C$ & $-$11.0 & $-$7.4 & $-$2.7 & $+$1.2 & $+$6.3 & $+$10.4\\
  Capital $K$ & $+$6.3 & $+$11.7 & $+$16.6 & $+$22.2 & $+$27.8 & $+$33.5\\
  Hours $L$ & $-$4.8 & $-$0.8 & $-$8.8 & $-$5.2 & $-$12.7 & $-$9.4\\
  Real wage & $-$24.5 & $-$24.3 & $-$13.7 & $-$13.5 & $-$1.4 & $-$1.2\\
  \bottomrule
  \end{tabularx}
  \caption{Effects of AI adoption at three levels of AI productivity. BAU: laissez-faire economy with AI against the laissez-faire economy without AI. FB: first-best steady state with AI against the first-best economy without AI. The first three emissions channels are those of the analytical decomposition (equation~\eqref{eq:toy_emissions_decomposition}).}
  \label{tab:scenarios}
  \end{table}

  \paragraph{Emissions channels.}

  To understand these results, we return to
  the three channels identified in
  Section~\ref{subsec:toy_first_best}:
  compute production, changes in aggregate
  output, and the reallocation of production
  between services and manufacturing.
  The quantitative model additionally accounts
  for abatement and the effect of climate
  damages on gross production.
  
  Compute production increases emissions
  in every scenario, contributing approximately
  9--11 percentage points relative to no-AI
  emissions. The contribution is similar
  under BAU and the first best. The scale
  effect, by contrast, depends strongly
  on AI productivity. In the skeptic scenario,
  the contraction in aggregate output moderates
  the increase in emissions. Under transformative
  AI, economic expansion amplifies emissions,
  with a larger scale effect at the first best
  than under BAU.
  
  AI also shifts production toward services,
  which are less emissions-intensive than
  manufacturing. This reallocation reduces
  emissions in the productive and transformative
  scenarios, although its contribution is
  smaller than that of compute and scale.
  
  Finally, higher abatement at the first best
  reduces emissions by 0.3--1.5 percentage
  points. The climate damage adjustment adds
  0.3--1.1 percentage points. Both effects
  remain small compared with compute and scale.

  \paragraph{Social cost of carbon.}

  These changes in economic activity and
  emissions also affect the social cost of
  carbon. As established in
  Proposition~\ref{prop:exposure}, AI adds
  compute production to the economic activity
  exposed to climate damages. Higher emissions
  also increase the atmospheric carbon stock,
  raising marginal climate damages. The domestic social cost of carbon rises
  from \$22.2 per tonne of CO$_2$ without AI
  to \$24.2, \$27.7, and \$31.7 across the three
  productivity scenarios. These estimates are
  comparable to the \$17 per tonne estimated
  by \textcite{carattini_climate_2023} for
  domestic damages.
  
  Accounting for climate damages worldwide
  raises the estimates to \$121--\$137 per
  tonne at market exchange rates and
  \$207--\$230 at purchasing power parity,
  of a similar order of magnitude to the
  \$185 of \textcite{rennert2022comprehensive}
  and the \$190 of \textcite{epa2023scc}.\footnote{
  The U.S. economy accounts for approximately
  one fifth of world output in 2022. Global
  damages are valued using the welfare weights
  described in Section~\ref{subsec:toy_first_best}.}
  
  Relative to aggregate output, the social
  cost of carbon rises by 12.7, 18.0, and
  23.8 percent across the three scenarios.
  The additional exposure from compute
  production accounts for 8.5--8.8 percent,
  while the increase in the atmospheric
  carbon stock contributes 3.8--13.8 percent.

\begin{figure}[H]
  \centering
  \includegraphics[width=0.75\textwidth]
  {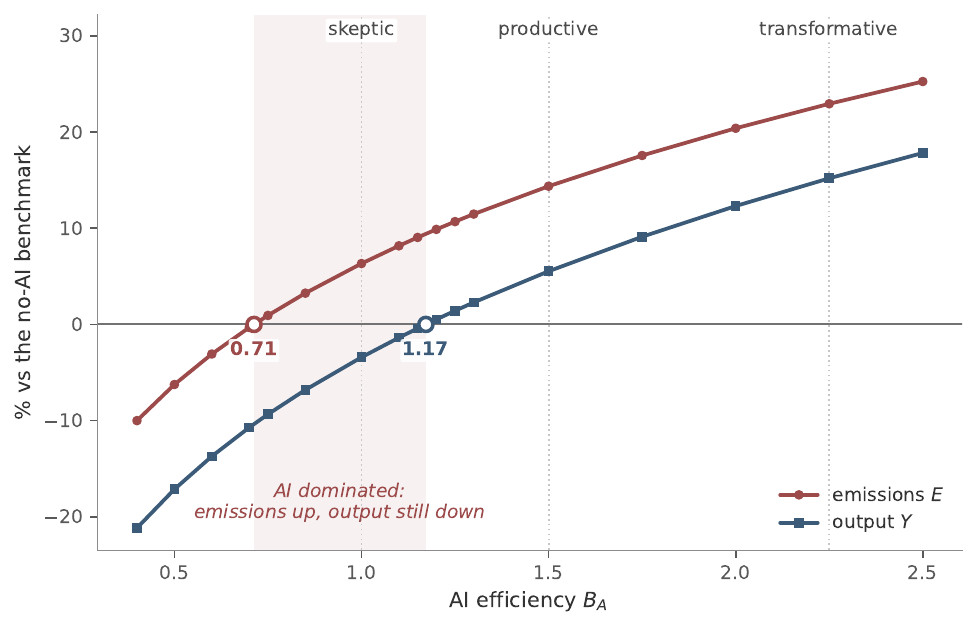}
  \caption{Emissions and output against AI productivity.
  Each point is a solved first-best steady state
  at a given level of AI productivity $B_A$
  and full AI intensity. Changes are measured
  relative to the first-best no-AI economy.}
  \label{fig:thresholds}
  \end{figure}

  \paragraph{Productivity thresholds.}
  At the first best,
  emissions exceed their no-AI level once
  AI productivity reaches $B_A=0.71$,
  while aggregate output rises above its
  no-AI level only for $B_A>1.17$
  (Figure~\ref{fig:thresholds}).
  Between these thresholds, AI increases
  emissions despite reducing aggregate output.
  Above $B_A=1.17$, AI raises both output
  and emissions.
  
\subsection{Optimal Carbon Taxation}
\label{subsec:optimal_policy}

\paragraph{The second-best carbon tax.}

\begin{figure}[H]
\centering
\includegraphics[width=0.82\textwidth]
{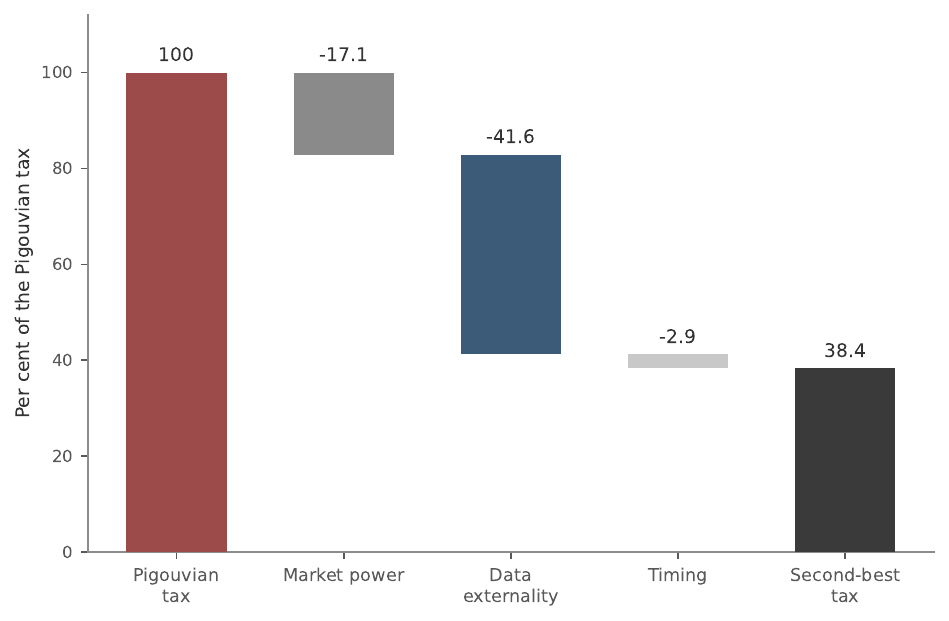}
\caption{Decomposition of the gap between
the first-best Pigouvian carbon tax and
the second-best tax (baseline,
$B_A=1$, full AI intensity).}
\label{fig:gap_waterfall}
\end{figure}

We now consider a U.S. government required
to introduce a domestic carbon tax, while
GenAI market power and the data externality
remain uncorrected. The government chooses
the tax that maximizes domestic welfare.
In the baseline scenario, the second-best tax
is only 38.4 percent of the first-best
social cost of carbon, leaving a gap of
approximately 62 percent
(Figure~\ref{fig:gap_waterfall}).

This gap reflects the trade-off identified
in Section~\ref{subsec:toy_ramsey}.
A higher carbon tax reduces emissions and
climate damages, but also raises the cost
of compute and reduces the generation of household data. Since both inputs are
already underprovided, the government
sets a tax below the Pigouvian benchmark.

To quantify the contribution of each
distortion, we recompute the tax gap
with market power and the data externality
in isolation.

\paragraph{Market power.}
Market power accounts for 17 percentage
points of the gap. The markup charged
by GenAI providers already restricts
the use of AI downstream. Carbon taxation
further raises the cost of compute,
reinforcing this distortion.

\paragraph{Data externality.}
The data externality accounts for
42 percentage points, making it the
larger component of the gap. Households
are not compensated for the data
generated through consumption.
By reducing labour supply and
consumption, carbon taxation can
further restrict data generation
and the productive use of AI.

\clearpage

\begin{figure}[H]

  \centering

  \includegraphics[width=\textwidth]{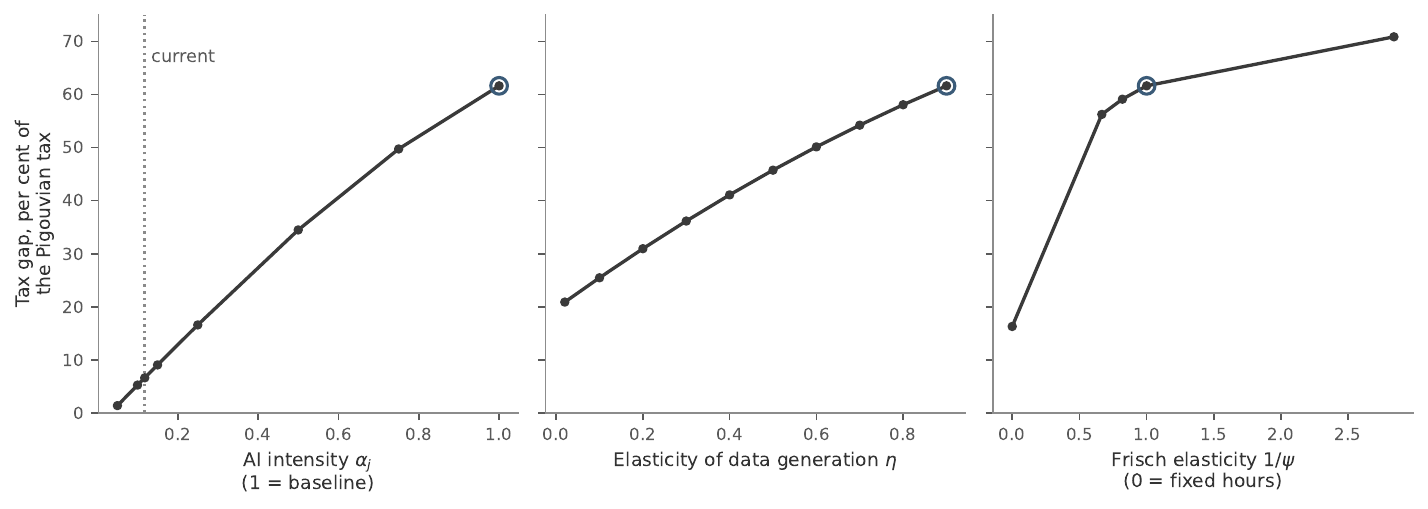}

  \caption{Tax gap: the Pigouvian tax minus the second-best constant carbon tax, in per
  cent of the Pigouvian tax, against AI intensity $\alpha_j$ (left), the
  elasticity of data generation $\eta$ (middle) and the Frisch elasticity of labour supply $1/\psi$
  (right), one parameter varied at a time ($B_A=1$). Circle: baseline, with $\alpha_j$ at full diffusion, $\eta=0.9$ and $1/\psi=1$.}

  \label{fig:tax_eta_frisch}

  \end{figure}

The more AI the economy uses, the wider the gap between the Pigouvian tax and the optimal tax chosen by the government: 
varying the AI-intensity parameter $\alpha$
while holding AI productivity fixed,
the gap increases from 7 to 62 percent
of the Pigouvian benchmark
(Figure~\ref{fig:tax_eta_frisch}).\footnote{Current use is the average share of output spent on AI-related services in 2019 to 2023, 2.4 per cent in services and 1.2 per cent in manufacturing, about an eighth of full diffusion.} The gap also widens with the elasticity of data generation, from 21 per cent at 0.02 to 62 per cent at the baseline of 0.9. The tax reaches data through hours: it lowers hours, and with them consumption and the data households generate. With fixed hours the gap is 16 per cent; at a Frisch elasticity of 2.84 it is 71 per cent. The gap falls slightly as AI becomes more productive: 62, 58 and 54 per cent of the Pigouvian tax for $B_A$ of 1, 1.5 and 2.25. The SCC rises with productivity, while AI spending stays near 18 per cent of output.\footnote{AI adoption is a domestic mechanism at this stage: only the US economy adopts AI. To speak to a global social cost of carbon, the model would have to be extended to an open economy.}

  The second-best carbon tax reduces
  emissions but leaves the distortions
  in AI production uncorrected. Compute
  and consumption remain 9.3 and
  3.7 percent below their first-best
  levels, respectively.

\clearpage

\paragraph{The policy mix.}
\label{subsec:welfare}

Restoring the first best requires two
additional instruments alongside the
carbon tax: a subsidy correcting the GenAI
markup and a payment compensating households
for the data they generate
(Proposition~\ref{prop:firstbest}).
The markup subsidy costs 2.2 percent of
output, while the data payment is equivalent
to an 11 percent consumption subsidy and
costs 9.3 percent of output
(Table~\ref{tab:ladder}).%
\footnote{Both subsidies are financed
through lump-sum taxation. The analysis
therefore abstracts from distortionary
financing costs.} The welfare gains from correcting these
distortions are substantial. The policy
mix raises welfare by 1.09 percent in
consumption-equivalent terms, compared
with 0.10 percent under the second-best
carbon tax. This is equivalent
to approximately \$152 billion in annual
U.S. consumption.%
\footnote{The dollar equivalent applies
the consumption-equivalent welfare gain
to benchmark annual consumption of
approximately \$14.0 trillion in 2022.
It represents an equivalent permanent
increase in consumption, not an actual
increase in consumption expenditure.}
Emissions fall by 2.6 percent under the
policy mix, compared with 4.0 percent
under the second-best carbon tax.

Implementing the data payment remains
a challenge. While the model identifies
the optimal compensation for household-generated
data, measuring and valuing
its contribution to AI production
requires further empirical work and is a current debate in the System of National Accounts, whose 2025 revision recognizes data as an asset \parencite{iswgna2025sna}.

\begin{table}[H]
  \centering
  \small
  \renewcommand{\arraystretch}{1.1}
  \setlength{\tabcolsep}{5pt}
  
  \begin{tabularx}{0.7\textwidth}
  {@{}l *{2}{>{\raggedleft\arraybackslash}X}@{}}
  \toprule
  & \multicolumn{1}{c}{Second-best tax}
  & \multicolumn{1}{c}{Policy mix}\\
  \midrule
  
  \multicolumn{3}{@{}l}{\emph{Policy instruments}}\\
  Carbon tax (\$/tCO$_2$)
      & 9.3 & 24.2\\
  Markup subsidy (\% of output)
      & -- & 2.2\\
  Data payment (\% of output)
      & -- & 9.3\\
  
  \midrule
  \multicolumn{3}{@{}l}{
  \emph{Change relative to no carbon policy (\%)}}\\
  Emissions
      & $-$4.0 & $-$2.6\\
  
  \midrule
  \multicolumn{3}{@{}l}{
  \emph{Welfare gain relative to no carbon policy (CEV, \%)}}\\
  Including leisure
      & $+$0.10 & $+$1.09\\
  
  \bottomrule
  \end{tabularx}
  
  \caption{Carbon policy and welfare in the AI economy:
  the second-best carbon tax compared with the
  first-best policy mix, in the baseline scenario
  ($B_A=1$, full AI intensity). Both columns are
  measured against the same reference, the AI economy
  without carbon policy. In the policy mix the carbon
  tax equals the first-best domestic social cost of
  carbon. Welfare is expressed as a consumption-equivalent
  variation including leisure.}
  \label{tab:ladder}
  \end{table}

\section{Conclusion}
\label{sec:conclusion}

This paper studies how AI adoption changes
emissions, the social cost of carbon, and
optimal carbon pricing. We develop a dynamic
general-equilibrium model in which AI services
are produced from carbon-intensive compute
and unpriced, household-generated data.
Combining an analytical benchmark with a quantitative model
calibrated to the United States, we establish
two main findings.

First, AI raises emissions and the social
cost of carbon, even when its economic
benefits are limited. AI is not a free lunch:
compute production requires capital and
labour that would otherwise be available
for downstream production. Under business
as usual, aggregate output falls in the
skeptic scenario, while emissions increase
across all three productivity scenarios.
At the first best, correcting the distortions
in AI production allows larger economic gains
from AI adoption, but also leads to greater
increases in emissions. The domestic social
cost of carbon rises from \$22.2 without AI
to \$24.2--\$31.7 per tonne of CO$_2$,
reflecting the additional exposure of
compute production to climate damages
and the increase in the atmospheric carbon
stock. Accounting for climate damages
worldwide raises the estimates to
\$121--\$137 at market exchange rates.

Second, the welfare-maximizing carbon tax
can be substantially below the social cost
of carbon. We consider a government required
to introduce a carbon tax while market power
and the data externality remain uncorrected.
Both distortions already restrict AI
production. Raising the carbon tax reduces
emissions and climate damages, but also
makes compute more expensive and, in our
calibration, reduces consumption and the
data households generate. The government
therefore faces a trade-off: reducing
emissions comes at the cost of further
restricting the productive use of AI.
In our baseline calibration, the second-best
tax is 62 percent below the first-best
Pigouvian benchmark, with the gap widening
as AI intensity increases. 
Correcting both distortions alongside carbon
pricing restores the first best and raises
welfare by 1.09 percent in consumption-equivalent
terms, equivalent to approximately \$152 billion
in annual U.S. consumption, compared with
0.10 percent under the second-best tax alone.

These findings highlight the importance
of considering the economic organisation
of AI production when designing climate
policy. Our analysis also has limitations.
The first-best policy mix relies on
lump-sum taxation to finance subsidies,
abstracting from the costs of distortionary
public finance. Moreover, AI adoption is
confined to the United States, while
economic activity and emissions elsewhere
are held fixed. An open-economy extension
could account for the concentration of AI
and compute production in a few countries,
while others rely on imported AI services.
Differences in AI adoption, data generation,
and energy mixes would then shape the
international distribution of economic
benefits and emissions. A further extension
would introduce markets for household-generated
data, allowing us to examine whether
market-based compensation can replace
the data subsidy and achieve comparable
welfare gains.

\clearpage

\printbibliography

\clearpage

\appendix

\numberwithin{table}{section}
\numberwithin{figure}{section}

\phantomsection
\addcontentsline{toc}{section}{Appendix}
\pdfbookmark[0]{Appendix}{appendixdivider}
\begin{center}
  \vspace*{0.3\textheight}
  {\LARGE\bfseries Appendix}
\end{center}

\section{First Best: Derivation of the Social Cost of Carbon}
\label{app:toy_scc_derivation}

This appendix provides the derivations underlying the first-best results in
Section~\ref{subsec:toy_first_best}. We derive the planner's first-order
conditions and the social cost of carbon, characterize the stationary
allocation under Cobb--Douglas technologies, and extend the analysis to CES
final-good and AI production. We then establish conditions for uniqueness
of the stationary first best. Appendix~\ref{app:golosov_benchmark} compares
the result with the no-AI benchmark, while
Appendix~\ref{app:toy_second_best} derives the second-best carbon tax.

\subsection{Planner problem and first-order conditions}
\label{subsec:app_fb_conditions}

\paragraph{Planner problem and normalized shadow values.}

Given $M_0$, the planner chooses
\[
\{C_t,L_t,L_t^S,L_t^M,L_t^X,a_t^S,a_t^M,Y_t^S,Y_t^M,X_t,D_t,M_{t+1}\}_{t\ge0}
\]
to maximize
\[
\sum_{t=0}^{\infty}
\beta^t
\left[
\log C_t
-
\chi\frac{L_t^{1+\psi}}{1+\psi}
\right]
\]
subject to
\begin{align}
C_t
&=
\mathcal Y(Y_t^S,Y_t^M),
\\
Y_t^j
&=
h(M_t)
(a_t^j)^{\alpha_j}
(L_t^j)^{1-\alpha_j},
\qquad j\in\{S,M\},
\\
X_t
&=
h(M_t)A^XL_t^X,
\\
a_t^S+a_t^M
&=
A(X_t,D_t),
\\
D_t
&=
C_t^\eta,
\\
L_t
&=
L_t^S+L_t^M+L_t^X,
\\
M_{t+1}
&=
\gamma M_t
+
\underbrace{
\left[
\phi_E^XA^XL_t^X+
\sum_j\phi_E^j(a_t^j)^{\alpha_j}(L_t^j)^{1-\alpha_j}
\right]
}_{E_t}
+
\bar E,
\end{align}
where
\[
h(M_t)=e^{-\zeta M_t}.
\]
Emissions are written on the inputs: they are proportional to gross output, so that
$E^j_t=\phi_E^jY^j_t/h(M_t)$ and $E^X_t=\phi_E^XX_t/h(M_t)$ at the optimum, but neither
$Y_t^j$ nor $X_t$ is an argument of $E_t$.

Premultiplying every normalized shadow value by the multiplier
$\lambda_t$ on the final-good constraint gives
\begin{align}
\mathcal L
=
\sum_{t=0}^{\infty}\beta^t
\Big\{
&U(C_t,L_t)
+\lambda_t[\mathcal Y(Y_t^S,Y_t^M)-C_t]
\notag\\
&+\lambda_t\sum_jP^j_t
\left[
h(M_t)(a_t^j)^{\alpha_j}(L_t^j)^{1-\alpha_j}
-Y_t^j
\right]
\notag\\
&+\lambda_tp_{X,t}
\left[
h(M_t)A^XL_t^X-X_t
\right]
\notag\\
&+\lambda_tp_{A,t}
\left[
A(X_t,D_t)-a_t^S-a_t^M
\right]
\notag\\
&+\lambda_tv_{D,t}
\left[
C_t^\eta-D_t
\right]
\notag\\
&+\lambda_tw_t
\left[
L_t-L_t^S-L_t^M-L_t^X
\right]
\notag\\
&+\lambda_tSCC^{FB}_t
\left[
M_{t+1}-\gamma M_t-E_t-\bar E
\right]
\Big\}.
\label{eq:app_toy_lagrangian}
\end{align}

All normalized multipliers are therefore measured in units of the
period-$t$ final good. The multiplier $\lambda_t$ is the planner's value of the final
good. Because consumption also generates data, \eqref{eq:app_toy_c} below gives
$\lambda_t=U'(C_t)/\Omega_t$ with $\Omega_t=1-v_{D,t}D_C(C_t)\le1$, so that $\lambda_t$ is
weakly above the household's marginal utility of consumption. Shadow values, and the
social cost of carbon, are in units of the final good valued at $\lambda_t$.

\paragraph{Intratemporal first-order conditions.}

Consumption and aggregate labour satisfy
\begin{align}
\frac1{C_t}
&=
\lambda_t
\left[
1-v_{D,t}D_C(C_t)
\right],
\qquad
D_C(C_t)=\eta\frac{D_t}{C_t},
\label{eq:app_toy_c}
\\
\chi L_t^\psi
&=
\lambda_tw_t.
\label{eq:app_toy_l}
\end{align}

The first-order condition for $Y_t^j$, in which emissions do not appear, sets the multiplier
on the sectoral output constraint equal to the marginal product of good $j$ in final
production,
\begin{equation}
\boxed{
P_t^j
=
\frac{\partial\mathcal Y}{\partial Y_t^j},
}
\label{eq:app_toy_pj}
\end{equation}
the formula for its market price. Write
\begin{equation}
m^j_t\equiv P_t^j-\frac{SCC^{FB}_t\phi_E^j}{h(M_t)},
\qquad
m^X_t\equiv p_{X,t}-\frac{SCC^{FB}_t\phi_E^X}{h(M_t)}
\label{eq:app_toy_q}
\end{equation}
for the value of a unit of output net of the social cost of the emissions of the gross
output it requires. Since $\phi_E^j(a^j)^{\alpha_j}(L^j)^{1-\alpha_j}=\phi_E^jY^j/h$, the
sectoral AI and labour conditions are
\begin{align}
p_{A,t}
&=
\alpha_j\frac{P_t^jY_t^j-SCC^{FB}_tE_t^j}{a_t^j}
=
\alpha_jm^j_t\frac{Y_t^j}{a_t^j},
\label{eq:app_toy_aj}
\\
w_t
&=
(1-\alpha_j)\frac{P_t^jY_t^j-SCC^{FB}_tE_t^j}{L_t^j}
=
(1-\alpha_j)m^j_t\frac{Y_t^j}{L_t^j}.
\label{eq:app_toy_lj}
\end{align}

The compute and data conditions are
\begin{align}
p_{A,t}\partial_XA_t
&=
p_{X,t},
\label{eq:app_toy_x}
\\
w_t
&=
p_{X,t}h(M_t)A^X-SCC^{FB}_t\phi_E^XA^X
=
m^X_th(M_t)A^X,
\label{eq:app_toy_lc}
\\
v_{D,t}
&=
p_{A,t}\partial_DA_t.
\label{eq:app_toy_d}
\end{align}

\paragraph{Carbon costate.}

Define
\[
\mathcal H_t
\equiv
\sum_jP^j_tY_t^j+p_{X,t}X_t.
\]
Because
\[
h'(M_t)=-\zeta h(M_t),
\]
the first-order condition for $M_t$, for $t\geq1$, is
\begin{equation}
\lambda_{t-1}SCC^{FB}_{t-1}
=
\beta\lambda_t
\left[
\zeta\mathcal H_t+\gamma SCC^{FB}_t
\right].
\end{equation}
Hence
\begin{equation}
SCC^{FB}_t
=
\beta
\frac{\lambda_{t+1}}{\lambda_t}
\left[
\zeta\mathcal H_{t+1}
+
\gamma SCC^{FB}_{t+1}
\right],
\end{equation}
and, under the transversality condition,
\begin{equation}
\boxed{
SCC^{FB}_t
=
\zeta
\sum_{k=1}^{\infty}
\beta^k\gamma^{k-1}
\frac{\lambda_{t+k}}{\lambda_t}
\mathcal H_{t+k}.
}
\label{eq:app_toy_pv}
\end{equation}

\subsection{The stationary social cost of carbon}
\label{subsec:app_fb_scc}

\paragraph{Production shadow values and exposure.}

Define
\begin{equation}
\theta_{j,t}
\equiv
\frac{P_t^jY_t^j}{Y_t},
\qquad
\bar\alpha_t
\equiv
\sum_j\alpha_j\theta_{j,t},
\qquad
\Theta_t
\equiv
\frac{\partial_XA_t\,X_t}{A_t}.
\end{equation}
Constant returns in the AI technology and
\eqref{eq:app_toy_aj} imply
\begin{equation}
p_{A,t}A_t
=
\sum_j\alpha_jm^j_tY_t^j
=
Y_t\bar\alpha_t-SCC^{FB}_tE_{\alpha,t},
\end{equation}
where
\[
E_{\alpha,t}
\equiv
\sum_j\alpha_jE_t^j.
\]

Multiplying \eqref{eq:app_toy_x} by $X_t$ gives
\begin{equation}
p_{X,t}X_t
=
\Theta_tp_{A,t}A_t ,
\end{equation}
and, by \eqref{eq:app_toy_lc}, $p_{X,t}X_t=w_tL_t^X+SCC^{FB}_tE_t^X$. With
$\sum_jP^j_tY^j_t=Y_t$,
\begin{align}
\mathcal H_t
&=
Y_t
+
\Theta_t
\left[
Y_t\bar\alpha_t-SCC^{FB}_tE_{\alpha,t}
\right]
\notag\\
&=
Y_t
\left[
1+\Theta_t\bar\alpha_t
\right]
-
SCC^{FB}_t\,\Theta_tE_{\alpha,t}.
\label{eq:app_toy_H}
\end{align}

At a stationary allocation,
\[
\mathcal K
\equiv
\frac{\beta\zeta}{1-\beta\gamma}
\]
and the costate equation becomes
\begin{equation}
\boxed{
\frac{SCC^{FB}}{Y}
=
\frac{
\mathcal K(1+\Theta\bar\alpha)
}{
1+\mathcal K\Theta E_\alpha
}
=
\mathcal K\left(1+\frac{p_XX}{Y}\right).
}
\label{eq:app_toy_stationary_scc}
\end{equation}
Without AI, $\mathcal H_t=Y_t$ and $\lambda_tY_t=1$ at every date.
At a stationary allocation, the SCC-to-output ratio reduces to $\mathcal K$,
as in Section~\ref{subsec:toy_first_best}. Along a nonstationary path, the
present-value expression in \eqref{eq:app_toy_pv} instead depends on future
output and shadow-value paths.

\paragraph{Cobb--Douglas final demand.}

Now impose
\[
Y=(Y^S)^\omega(Y^M)^{1-\omega},
\]
while retaining the CES compute--data technology. Then
\[
P^SY^S=\omega Y,
\qquad
P^MY^M=(1-\omega)Y,
\]
and
\[
\bar\alpha
=
\omega\alpha_S+(1-\omega)\alpha_M.
\]

Let
\[
R\equiv\frac{p_A}{w},
\qquad
z\equiv \frac{SCC^{FB}}{w},
\]
and define
\begin{equation}
d_j
\equiv
\alpha_j^{-\alpha_j}
(1-\alpha_j)^{-(1-\alpha_j)}.
\end{equation}
The sectoral factor conditions imply
\begin{equation}
m^j
=
\frac{w}{h}
d_jR^{\alpha_j}.
\end{equation}
Combining this expression with
$m^j=P^j-SCC^{FB}\phi_E^j/h$ \eqref{eq:app_toy_q} gives
\begin{equation}
P^j
=
\frac{w}{h}
\left[
d_jR^{\alpha_j}+z\phi_E^j
\right].
\end{equation}

Define
\begin{align}
a_j(R)
&\equiv
d_jR^{\alpha_j},
\\
g_j(R,z)
&\equiv
a_j(R)+z\phi_E^j.
\end{align}
The Cobb--Douglas final-good price index yields
\begin{equation}
G(R,z)
\equiv
\left(
\frac{g_S}{\omega}
\right)^\omega
\left(
\frac{g_M}{1-\omega}
\right)^{1-\omega},
\end{equation}
and hence
\begin{equation}
\boxed{
w=\frac{h}{G},
\qquad
SCC^{FB}=\frac{zh}{G}.
}
\label{eq:app_toy_w_scc}
\end{equation}
Furthermore,
\begin{equation}
\boxed{
\frac{Y^j}{Y}
=
\frac{\omega_jG}{g_j},
\qquad
\omega_S=\omega,\quad
\omega_M=1-\omega.
}
\label{eq:app_toy_yj_share}
\end{equation}

\paragraph{Dimensionless carbon wedges.}

Define
\begin{equation}
x_j
\equiv
\frac{z\phi_E^j}{a_j},
\qquad
x_X
\equiv
A^Xz\phi_E^X.
\end{equation}
Then
\[
\frac{a_j}{g_j}
=
\frac{1}{1+x_j}.
\]

It is useful to define the net social factor shares
\begin{align}
\tilde\alpha
&\equiv
\sum_j
\frac{\alpha_j\omega_j}{1+x_j},
\label{eq:app_toy_Hnet}
\\
Q-\tilde\alpha
&=
\sum_j
\frac{(1-\alpha_j)\omega_j}{1+x_j},
\label{eq:app_toy_Jnet}
\\
Q
&\equiv
\sum_j
\frac{\omega_j}{1+x_j}.
\label{eq:app_toy_Q}
\end{align}

By \eqref{eq:app_toy_aj}, $p_AA=\sum_j\alpha_jm^jY^j=\tilde\alpha Y$. The compute FOC implies
\begin{equation}
p_XX
=
\Theta p_AA,
\qquad
wL^X=m^XX=\frac{\Theta}{1+x_X}p_AA,
\end{equation}
since $p_X=m^X(1+x_X)$. Consequently the climate-exposed value of production can be written as
\begin{equation}
\frac{\mathcal H}{Y}
=
1
+
\Theta \tilde\alpha.
\label{eq:app_toy_exposure_wedges}
\end{equation}
The stationary SCC therefore admits the alternative exact
representation
\begin{equation}
\boxed{
\frac{SCC^{FB}}{Y}
=
\mathcal K
\left[
1+\Theta \tilde\alpha
\right].
}
\label{eq:app_toy_scc_wedges}
\end{equation}

This representation makes the comparison with the no-AI benchmark
transparent. The downstream carbon wedges affect the SCC through
the shadow value of the AI service, $\tilde\alpha\le\bar\alpha$. If the
current-production carbon wedges are shut down,
\[
x_S=x_M=x_X=0,
\]
then
\[
Q=1,
\qquad
\tilde\alpha=
\omega\alpha_S+(1-\omega)\alpha_M
\equiv\bar\alpha,
\]
and
\begin{equation}
\boxed{
\frac{SCC^{FB}}{Y}
=
\mathcal K
\left[
1+\Theta\bar\alpha
\right].
}
\label{eq:app_toy_clean_golosov}
\end{equation}

\paragraph{The CES compute share.}

For
\[
A
=
B_A
\left[
\kappa X^\rho+(1-\kappa)D^\rho
\right]^{1/\rho},
\]
let
\[
r\equiv\frac XD.
\]
Then
\begin{equation}
\Theta
=
\frac{\kappa r^\rho}
{\kappa r^\rho+1-\kappa},
\end{equation}
which can be inverted as
\begin{equation}
\boxed{
r(\Theta)
=
\left[
\frac{1-\kappa}{\kappa}
\frac{\Theta}{1-\Theta}
\right]^{1/\rho}.
}
\label{eq:app_toy_r_theta}
\end{equation}
Thus the CES technology itself does not create an additional
independent unknown once $\Theta$ is used as the state variable for
the compute--data mix.

\paragraph{Reduced stationary equilibrium.}

The data wedge is
\begin{equation}
\Omega
=
1-\eta(1-\Theta)\tilde\alpha.
\label{eq:app_toy_Omega}
\end{equation}
Define
\begin{equation}
B
\equiv
Q-\tilde\alpha+\frac{\Theta \tilde\alpha}{1+x_X},
\qquad
\mathbb T
\equiv
1+\Theta \tilde\alpha.
\end{equation}
The consumption and labour FOCs imply
\begin{equation}
Y
=
\frac{h}{G}\Lambda,
\qquad
\Lambda
\equiv
\left[
\chi B^\psi\Omega
\right]^{-1/(1+\psi)}.
\label{eq:app_toy_Y_reduced}
\end{equation}

Since
\[
\frac{SCC^{FB}}{Y}
=
\frac{z}{\Lambda}
=
\mathcal K\mathbb T,
\]
the carbon price in wage units is a function of the wedges alone,
\begin{equation}
\boxed{
z
=
\mathcal K\Lambda \mathbb T,
\qquad\text{that is}\qquad
x_X
=
A^X\phi_E^X\mathcal K\Lambda \mathbb T.
}
\label{eq:app_toy_z_reduced}
\end{equation}

The compute FOC $p_A\partial_XA=p_X$, with $p_A=Rw$, $p_X=w(1+x_X)/(hA^X)$ and
$\partial_XA=\Theta B_Af(r)/r$, then yields the damage factor,
\begin{equation}
\boxed{
h
=
\frac{
r(\Theta)(1+x_X)
}{
A^XR\,\Theta B_A f(r(\Theta))
},
}
\label{eq:app_toy_h_reduced}
\end{equation}
where
\[
f(r)
=
[\kappa r^\rho+(1-\kappa)]^{1/\rho}.
\]

The downstream carbon wedges must satisfy
\begin{equation}
\boxed{
x_j
=
\frac{
x_X\phi_E^j
}{
A^X\phi_E^Xd_jR^{\alpha_j}
},
\qquad j\in\{S,M\},
}
\label{eq:app_toy_xj_reduced}
\end{equation}

Finally, stationary emissions can be written without the scale of
output:
\begin{equation}
\boxed{
E
=
\frac{1}{\mathcal K\mathbb T}
\left[
\sum_j
\omega_j\frac{x_j}{1+x_j}
+
\frac{x_X\Theta \tilde\alpha}{1+x_X}
\right].
}
\label{eq:app_toy_E_reduced}
\end{equation}
Together with
\begin{equation}
h
=
\exp
\left[
-\frac{\zeta}{1-\gamma}
(E+\bar E)
\right],
\label{eq:app_toy_stock_reduced}
\end{equation}
and the AI-clearing condition, equations
\eqref{eq:app_toy_r_theta}--\eqref{eq:app_toy_stock_reduced}
determine the stationary allocation in the four dimensionless
unknowns
\[
\boxed{
(\Theta,x_X,x_S,x_M).
}
\]

The system generally cannot be collapsed by homogeneity to an equation
in $\Theta$ alone. Indeed,
\[
x_j
=
\frac{z\phi_E^j}{d_jR^{\alpha_j}}.
\]
A rescaling of $R$ that leaves both $x_S$ and $x_M$ unchanged would
require simultaneously
\[
z\propto R^{\alpha_S}
\qquad\text{and}\qquad
z\propto R^{\alpha_M}.
\]
Unless
\[
\alpha_S=\alpha_M,
\]
these two restrictions are distinct. Hence heterogeneous downstream AI
intensities make the carbon shadow price and the relative AI--labour
shadow price separate equilibrium objects.

This is why Cobb--Douglas final demand solves the sectoral expenditure
shares but does not, by itself, make the CES compute share $\Theta$ a
primitive parameter. If the AI aggregator were also Cobb--Douglas,
then $\Theta=\kappa$ and the corresponding technological share would
be constant.

\paragraph{Cobb--Douglas benchmark: an explicit solution.}
\label{subsec:cd_to_the_end}

\paragraph{Setting.}
Take final demand and the AI technology Cobb--Douglas,
\begin{equation}
Y=(Y^S)^{\omega}(Y^M)^{1-\omega},
\qquad
A=B_AX^{\kappa}D^{1-\kappa},
\qquad
D=Y^{\eta},
\label{eq:cd_setup}
\end{equation}
with damages $h=e^{-\zeta M}$ on $Y^S$, $Y^M$ and $X$ and emissions proportional to
gross output, as in \eqref{eq:app_toy_lagrangian}. Then $\Theta=\kappa$,
$\theta_j=\omega_j$ ($\omega_S=\omega$, $\omega_M=1-\omega$), and
$\bar\alpha=\omega\alpha_S+(1-\omega)\alpha_M$ is a primitive. Write
$\varsigma\equiv SCC^{FB}/Y$.

\paragraph{Equivalent representations of the SCC.}
The technology-share form, the resource-share form and the link between
them are
\begin{align}
\varsigma
&=
\frac{\mathcal K(1+\kappa\bar\alpha)}
{1+\mathcal K\kappa E_\alpha},
\label{eq:cd_scc_ts}
\\
\varsigma
&=
\frac{\mathcal K(1+\mathfrak s_X)}{1-\mathcal KE^X},
\label{eq:cd_scc_rs}
\\
\mathfrak s_X
&=
\kappa\bar\alpha-\varsigma\left(\kappa E_\alpha+E^X\right).
\label{eq:cd_link}
\end{align}
These representations are equivalent. Substituting
\eqref{eq:cd_link} into \eqref{eq:cd_scc_rs} yields
\begin{align}
\varsigma\left(1-\mathcal KE^X\right)
&=
\mathcal K\left[1+\kappa\bar\alpha-\varsigma\left(\kappa E_\alpha+E^X\right)\right]
\notag\\
\Longrightarrow\quad
\varsigma\left(1+\mathcal K\kappa E_\alpha\right)
&=
\mathcal K(1+\kappa\bar\alpha),
\end{align}
which recovers \eqref{eq:cd_scc_ts}. The equations below express the
emission levels and shadow values in terms of dimensionless carbon wedges.

\paragraph{Step 1: shadow prices from the sectoral conditions.}
Let $R\equiv p_A/w$ and $d_j\equiv\alpha_j^{-\alpha_j}(1-\alpha_j)^{-(1-\alpha_j)}$.
The AI and labour conditions \eqref{eq:app_toy_aj}--\eqref{eq:app_toy_lj} give
$a^j=\alpha_jm^jY^j/p_A$ and $L^j=(1-\alpha_j)m^jY^j/w$, with $m^j$ the value of
output net of the carbon cost of its gross output \eqref{eq:app_toy_q}. Substituting both
into $Y^j=h(a^j)^{\alpha_j}(L^j)^{1-\alpha_j}$ and cancelling $Y^j$,
\begin{equation}
1=h\,m^j\,\alpha_j^{\alpha_j}(1-\alpha_j)^{1-\alpha_j}
p_A^{-\alpha_j}w^{-(1-\alpha_j)}
\quad\Longrightarrow\quad
\boxed{\,m^j=\frac wh\,u_j,\qquad u_j\equiv d_jR^{\alpha_j}\,}
\label{eq:cd_pj}
\end{equation}
(This is $a_j(R)$ defined above.) Compute is produced with labour alone,
$w=m^XhA^X$ \eqref{eq:app_toy_lc}, so
\begin{equation}
m^X=\frac{w}{hA^X}.
\label{eq:cd_pX}
\end{equation}

\paragraph{Step 2: the carbon price, the wedges, the price index.}
Define the carbon price in wage units and the wedges
\begin{equation}
z\equiv\frac{SCC^{FB}}{w},
\qquad
x_j\equiv\frac{SCC^{FB}\,\phi_E^j}{h\,m^j}=\frac{z\,\phi_E^j}{u_j},
\qquad
x_X\equiv\frac{SCC^{FB}\,\phi_E^X}{h\,m^X}=A^X\phi_E^X\,z.
\label{eq:cd_wedge_def}
\end{equation}
The wedge $x_j$ is the social cost of the emissions of the gross output behind one unit
of output, $SCC^{FB}\phi_E^j/h$, as a share of its carbon-free unit cost ($x_X$ is the same
for compute). By \eqref{eq:app_toy_q}, \eqref{eq:cd_wedge_def} and \eqref{eq:cd_pj},
\begin{equation}
P^j=m^j(1+x_j)=\frac wh\,g_j,
\qquad
g_j\equiv u_j+z\phi_E^j .
\label{eq:cd_Pj}
\end{equation}
Cobb--Douglas final demand gives $P^jY^j=\omega_jY$, so
\begin{equation}
Y=\prod_j(Y^j)^{\omega_j}=\prod_j\left(\frac{\omega_jY}{P^j}\right)^{\omega_j}
\quad\Longrightarrow\quad
\prod_j\left(\frac{P^j}{\omega_j}\right)^{\omega_j}=1,
\end{equation}
and with $P^j=(w/h)g_j$,
\begin{equation}
\boxed{\,w=\frac hG,\qquad SCC^{FB}=\frac{zh}G,\qquad
G\equiv\prod_j\left(\frac{g_j}{\omega_j}\right)^{\omega_j}\,}
\label{eq:cd_w_scc}
\end{equation}
and $Y^j=\omega_jY/P^j=\omega_jYG/g_j$. Equation~\eqref{eq:cd_w_scc} is
\eqref{eq:app_toy_w_scc}.

\paragraph{Step 3: value shares net of the carbon cost.}
Since $P^j=m^j(1+x_j)$ and $P^jY^j=\omega_jY$,
\begin{equation}
\frac{m^jY^j}{Y}=\frac{\omega_j}{1+x_j},
\qquad
Q\equiv\sum_j\frac{\omega_j}{1+x_j},
\quad
\tilde\alpha\equiv\sum_j\frac{\alpha_j\omega_j}{1+x_j}.
\label{eq:cd_QHJ}
\end{equation}
Summing $p_Aa^j=\alpha_jm^jY^j$ over $j$ and using $\sum_ja^j=A$ gives the AI
service bill; the compute condition \eqref{eq:app_toy_x} times $X$, with
$\partial_XA\,X=\kappa A$, gives the value of compute, and $p_X=m^X(1+x_X)$ gives the
wage bill:
\begin{equation}
p_AA=\tilde\alpha Y,
\qquad
p_XX=\kappa\,p_AA=\kappa \tilde\alpha Y,
\qquad
wL^X=m^XX=\frac{\kappa \tilde\alpha}{1+x_X}\,Y,
\qquad
\mathfrak s_X=\frac{\kappa \tilde\alpha}{1+x_X}.
\label{eq:cd_pAA}
\end{equation}
($m^XX=wL^X$ because $X=hA^XL^X$ and \eqref{eq:cd_pX}.)

\paragraph{Step 4: the SCC in the wedges.}
The exposure is $\mathcal H=\sum_jP^jY^j+p_XX$. By \eqref{eq:cd_pAA},
\begin{equation}
\frac{\mathcal H}{Y}=1+\kappa \tilde\alpha\equiv \mathbb T,
\qquad
\boxed{\,\varsigma=\mathcal K\,\mathbb T=\mathcal K\left[1+\kappa\sum_j\frac{\alpha_j\omega_j}{1+x_j}\right]\,}
\label{eq:cd_scc_wedge}
\end{equation}
This specializes \eqref{eq:app_toy_scc_wedges} to $\Theta=\kappa$;
the next step verifies the equivalence with the other two forms.

\paragraph{Step 5: emission levels.}
From $E^j=\phi_E^jY^j/h$, $E^X=\phi_E^XX/h$ and the definitions of the wedges,
\begin{equation}
SCC^{FB}\,E^j=x_jm^jY^j=\frac{\omega_jx_j}{1+x_j}Y,
\qquad
SCC^{FB}\,E^X=x_Xm^XX=\frac{\kappa \tilde\alpha x_X}{1+x_X}Y .
\end{equation}
Dividing by $SCC^{FB}=\mathcal K\mathbb T Y$ \eqref{eq:cd_scc_wedge},
\begin{equation}
\boxed{\;
\mathcal KE^j=\frac{\omega_jx_j}{(1+x_j)\,\mathbb T},
\qquad
\mathcal KE^X=\frac{\kappa \tilde\alpha x_X}{(1+x_X)\,\mathbb T},
\qquad
\mathcal E\equiv\mathcal KE=\frac1{\mathbb T}\left[\sum_j\frac{\omega_jx_j}{1+x_j}+\frac{\kappa \tilde\alpha x_X}{1+x_X}\right]\;}
\label{eq:cd_emis}
\end{equation}
($E^j=\omega_jx_j/[(1+x_j)\varsigma]$). Emission levels are scale free in the wedges: output does not appear.
Three identities follow from $Q+\sum_j\omega_jx_j/(1+x_j)=1$,
$\tilde\alpha+\sum_j\alpha_j\omega_jx_j/(1+x_j)=\bar\alpha$ and \eqref{eq:cd_pAA}:
\begin{equation}
b\equiv\varsigma E^{\mathrm{dn}}=1-Q,
\qquad
\tilde\alpha=\bar\alpha-\varsigma E_\alpha,
\qquad
\kappa \tilde\alpha=\mathfrak s_X(1+x_X)=\mathfrak s_X+\varsigma E^X .
\label{eq:cd_identities}
\end{equation}
The second gives $\mathbb T=1+\kappa\bar\alpha-\kappa\varsigma E_\alpha$, so
$\varsigma=\mathcal K\mathbb T$ is \eqref{eq:cd_scc_ts}. The third gives
$\mathbb T=1+\mathfrak s_X+\varsigma E^X$, so $\varsigma=\mathcal K\mathbb T$ is \eqref{eq:cd_scc_rs}. So the three
forms coincide.

\paragraph{Step 6: labour from the household condition, and the data wedge.}
The planner's consumption and labour conditions are
$1/C=\lambda[1-v_DD_C]$ and $\chi L^\psi=\lambda w$
\eqref{eq:app_toy_c}--\eqref{eq:app_toy_l}, with $v_D=p_A\partial_DA$,
$\partial_DA\,D=(1-\kappa)A$ and $D_C=\eta D/C$, so
$v_DD_C=\eta(1-\kappa)p_AA/Y=\eta(1-\kappa)\tilde\alpha$. Hence
\begin{equation}
\Omega\equiv1-\eta(1-\kappa)\tilde\alpha,
\qquad
\boxed{\,w=\chi L^{\psi}\,Y\,\Omega\,}
\label{eq:cd_Omega}
\end{equation}
(not $w=\chi L^\psi Y$ unless $\eta=0$ or $\kappa=1$). Total labour income is
$wL=\sum_jwL^j+wL^X$ with $wL^j=(1-\alpha_j)m^jY^j=(1-\alpha_j)\omega_jY/(1+x_j)$, so
\begin{equation}
wL=BY,
\qquad
B\equiv Q-\tilde\alpha+\frac{\kappa \tilde\alpha}{1+x_X}.
\label{eq:cd_B}
\end{equation}
Dividing, $\chi L^{1+\psi}\Omega=wL/Y=B$, and with $w=h/G$ from
\eqref{eq:cd_w_scc},
\begin{equation}
\boxed{\,L=\left(\frac{B}{\chi\Omega}\right)^{\frac1{1+\psi}},
\qquad
Y=\frac{wL}{B}=\frac{h\Lambda}{G},
\qquad
\Lambda\equiv\frac LB=\left(\chi B^{\psi}\Omega\right)^{-\frac1{1+\psi}}\,}
\label{eq:cd_L}
\end{equation}
Labour is a function of the wedges only.

\paragraph{Step 7: the wedge equation.}
Equation~\eqref{eq:cd_scc_wedge} and $Y=h\Lambda/G$ give $SCC^{FB}=\mathcal K\mathbb Th\Lambda/G$.
Equating with $SCC^{FB}=zh/G$ of \eqref{eq:cd_w_scc}, the damage factor cancels:
\begin{equation}
\boxed{\,z=\frac{SCC^{FB}}{w}=\mathcal K\Lambda \mathbb T\,}
\label{eq:cd_h}
\end{equation}
The carbon price in wage units, and with it the wedge scale, is a function of the
wedges alone. Equivalently, with $\varsigma=\mathcal K\mathbb T$ and \eqref{eq:cd_Omega},
the wedges are the fixed point
\begin{equation}
x_j=\frac{\varsigma\,\phi_E^j}{\chi L^{\psi}\,\Omega\,u_j},
\qquad
x_X=\frac{\varsigma\,A^X\phi_E^X}{\chi L^{\psi}\,\Omega},
\label{eq:cd_wedge_fp}
\end{equation}
since $z=\varsigma Y/(\chi L^\psi Y\Omega)$. The wedge depends on $\varsigma$
itself, on $R$ through $u_j$, and on $L$ and $\Omega$, but not on $h$.

\paragraph{Step 8: compute, the compute--data ratio, and the damage factor.}
By $p_X=m^X(1+x_X)$, \eqref{eq:cd_pX} and $w=h/G$, $p_X=(1+x_X)/(GA^X)$, so
\eqref{eq:cd_pAA} gives
\begin{equation}
X=\frac{p_XX}{p_X}=\frac{A^X\kappa\,\tilde\alpha G}{1+x_X}\,Y,
\qquad
D=Y^{\eta},
\qquad
r\equiv\frac XD=\frac{A^X\kappa\,\tilde\alpha G}{1+x_X}\,Y^{1-\eta}.
\label{eq:cd_r}
\end{equation}
The AI service is $A=p_AA/p_A=\tilde\alpha Y/(Rw)=\tilde\alpha YG/(Rh)$. Equate with the technology,
$B_AX^\kappa D^{1-\kappa}=\tilde\alpha YG/(Rh)$, substitute \eqref{eq:cd_r}, and collect
the power of $Y$, $\kappa+\eta(1-\kappa)-1=-(1-\kappa)(1-\eta)$:
\begin{equation}
\boxed{\,R\,h\,\Upsilon=(\tilde\alpha G)^{1-\kappa}(1+x_X)^{\kappa}\,Y^{(1-\kappa)(1-\eta)},
\qquad\Upsilon\equiv B_A(\kappa A^X)^{\kappa}\,}
\label{eq:cd_AI}
\end{equation}
This is the compute margin $R\,B_A\kappa r^{\kappa-1}A^Xh=1+x_X$ written
without $r$. Using $Y=h\Lambda/G$ of \eqref{eq:cd_L}, it gives the damage factor as an
explicit function of the wedge pair $(R,z)$:
\begin{equation}
h^{\kappa+\eta(1-\kappa)}
=\frac{(\tilde\alpha G)^{1-\kappa}(1+x_X)^{\kappa}}{R\,\Upsilon}\left(\frac{\Lambda}{G}\right)^{(1-\kappa)(1-\eta)} .
\label{eq:cd_AI_wedge}
\end{equation}

\paragraph{Where $\eta$ enters.}
It enters exactly twice: in the data wedge $\Omega$ \eqref{eq:cd_Omega} (hence
in $L$, $\Lambda$ and the wedge equation \eqref{eq:cd_h}), and through $D=Y^\eta$ in
\eqref{eq:cd_r} and \eqref{eq:cd_AI}, which sets the power $\kappa+\eta(1-\kappa)$ of $h$
in \eqref{eq:cd_AI_wedge}. For $\eta=1$ the power of $Y$ in \eqref{eq:cd_AI} and in $r$
vanishes, so the compute--data ratio is a function of the wedges alone,
$r=A^X\kappa \tilde\alpha G/(1+x_X)$, and \eqref{eq:cd_AI_wedge} reads
$Rh\Upsilon=(\tilde\alpha G)^{1-\kappa}(1+x_X)^{\kappa}$.

\paragraph{Step 9: the stock equation.}
Stationary $M=(E+\bar E)/(1-\gamma)$ and $\mathcal K=\mathcal N\,\zeta/(1-\gamma)$,
$\mathcal N\equiv\beta(1-\gamma)/(1-\beta\gamma)$, give
$\zeta(E+\bar E)/(1-\gamma)=\mathcal E/\mathcal N+\zeta\bar E/(1-\gamma)$, so
\begin{equation}
\boxed{\,h=\bar h\,e^{-\mathcal E/\mathcal N},
\qquad\bar h\equiv e^{-\zeta\bar E/(1-\gamma)}\,}
\label{eq:cd_stock}
\end{equation}
with $\mathcal E$ the wedge-only object of \eqref{eq:cd_emis}. With $h$ from
\eqref{eq:cd_AI_wedge},
\begin{equation}
h(R,z)=\bar h\exp\left(-\frac{\mathcal E(R,z)}{\mathcal N}\right).
\label{eq:cd_stock_wedge}
\end{equation}

\paragraph{Step 10: Stationary equilibrium in two wedges.}
Every object above is an explicit function of $(R,z)$ and the primitives:
$u_j,g_j,x_j,x_X,G,Q,\tilde\alpha,\mathbb T,B,\Omega,\Lambda,\varsigma,L,h,Y,X,r,E^j,E^X$.
The planner's $(R,z)$ are pinned down by the two equations
\eqref{eq:cd_h} and \eqref{eq:cd_stock_wedge}. The first involves neither the damage
level nor $B_A$ or $\bar E$; the damage level enters only the second, through the
level of emissions. The denominator of \eqref{eq:cd_scc_ts} is set by this loop, but
it records only that the AI service is valued net of the downstream carbon its use
causes. Had emissions been tied to labour alone, it would vanish
(Remark~\ref{rem:labour_tied} in Appendix~\ref{app:golosov_benchmark}).

\begin{proposition}[Explicit inverse]
\label{prop:cd_inverse}
Let $(R,z)$ be any pair with $R>0$, $z>0$, and let $h\in(0,1]$ satisfy
$h\,e^{\mathcal E/\mathcal N}\leq1$, where $\mathcal E$ and the other wedge objects are the
explicit functions above. Then the allocation built from
\eqref{eq:cd_pj}--\eqref{eq:cd_stock} solves every first-order
condition and constraint of the planner for the primitives
\begin{equation}
\zeta=\frac{1-\beta\gamma}{\beta}\,\frac{z}{\Lambda \mathbb T},
\qquad
B_A=\frac{(\tilde\alpha G)^{1-\kappa}(1+x_X)^{\kappa}(\Lambda/G)^{(1-\kappa)(1-\eta)}}{R\,h^{\kappa+\eta(1-\kappa)}\,(\kappa A^X)^{\kappa}},
\qquad
\bar E=-\frac{1-\gamma}{\zeta}\left[\ln h+\frac{\mathcal E}{\mathcal N}\right],
\label{eq:cd_inverse}
\end{equation}
all other primitives arbitrary. Equivalently, the planner's solution is
explicit \emph{parametrically}: the three primitives $(\zeta,B_A,\bar E)$, which enter
only through $\mathcal K$ in \eqref{eq:cd_h}, through \eqref{eq:cd_AI} and through
\eqref{eq:cd_stock}, are explicit functions of the wedges and the damage factor.
\end{proposition}
\noindent
Existence of a stationary planner solution is shown only in the special case below;
uniqueness is treated in Appendix~\ref{subsec:uniq_fb}.

\paragraph{Exact closed forms under additional restrictions.}

\paragraph{Restriction A: $\alpha_S=\alpha_M=\alpha$ and $\phi_E^X=0$.}
Then $u_S=u_M=u\equiv dR^{\alpha}$ and $x_X=0$, so with $\tilde z\equiv z/u$
the wedges $x_j=\tilde z\phi_E^j$ depend on $\tilde z$ alone and
$g_j=u(1+x_j)$, $G=u\hat G$. Define
\begin{align}
Q(\tilde z)&=\sum_j\frac{\omega_j}{1+\tilde z\phi_E^j},
&
\hat G(\tilde z)&=\prod_j\left(\frac{1+\tilde z\phi_E^j}{\omega_j}\right)^{\omega_j},
\notag\\
\mathbb T&=1+\kappa\alpha Q,
&
B&=B_0Q,
\qquad
\Omega=1-c_\eta Q,
\label{eq:cd_restrA_defs}
\end{align}
with $B_0\equiv1-\alpha(1-\kappa)$ and $c_\eta\equiv\eta(1-\kappa)\alpha$.
Then $\mathbb T,B,\Omega$ and $\Lambda$ are functions of $\tilde z$ only, and the wedge equation
\eqref{eq:cd_h} gives $u=\mathcal K\Lambda \mathbb T/\tilde z$ explicitly. With
$\tilde\alpha G=\alpha Q\hat Gu$, $\Lambda/G=\Lambda/(u\hat G)$ and $R=(u/d)^{1/\alpha}$,
\eqref{eq:cd_AI_wedge} is a power law in $u$ and gives the damage factor explicitly,
\begin{equation}
h^{\kappa+\eta(1-\kappa)}
=\frac{d^{1/\alpha}(\alpha Q\hat G)^{1-\kappa}(\Lambda/\hat G)^{(1-\kappa)(1-\eta)}}{\Upsilon}\,
u^{-\Omega_0/\alpha},
\qquad
u=\frac{\mathcal K\Lambda \mathbb T}{\tilde z},
\label{eq:cd_scalar_u}
\end{equation}
with $\Omega_0\equiv1-c_\eta$. Since $\mathcal E=(1-Q)/\mathbb T$ by \eqref{eq:cd_emis}, the stock
equation becomes one scalar equation in $\tilde z$,
\begin{equation}
h(\tilde z)=\bar h\exp\left[-\frac{1-Q(\tilde z)}{\mathcal N\,(1+\kappa\alpha Q(\tilde z))}\right],
\label{eq:cd_scalar}
\end{equation}
with every ingredient explicit. For
$\phi_E^S\neq\phi_E^M$, $1/Q-1=\tilde z(\tilde\phi+\tilde z\phi_E^S\phi_E^M)/(1+\tilde z\bar\phi)$ with
$\bar\phi=\omega\phi_E^M+(1-\omega)\phi_E^S$ and
$\tilde\phi=\omega\phi_E^S+(1-\omega)\phi_E^M$.

\paragraph{Restriction B: A plus $\phi_E^S=\phi_E^M=\phi_E$.}
Now $x_S=x_M\equiv x=\tilde z\phi_E$, $Q=1/(1+x)$, $\hat G=(1+x)/k_\omega$ with
$k_\omega\equiv\omega^\omega(1-\omega)^{1-\omega}$, and it is convenient to work with the
emission level itself,
\begin{equation}
y\equiv\mathcal E=\mathcal KE=\frac{x}{1+x+\kappa\alpha}\in[0,1),
\qquad
x=\frac{(1+\kappa\alpha)\,y}{1-y}.
\label{eq:cd_restrB_y}
\end{equation}
Substitute step by step:
\begin{align}
\mathbb T&=\frac{1+x+\kappa\alpha}{1+x},
&
\Lambda&=V^{-\frac1{1+\psi}}(1+x),
\quad V\equiv\chi B_0^{\psi}(1+x-c_\eta),
\label{eq:cd_restrB_Y}\\
u&=\frac{\mathcal K\Lambda \mathbb T}{\tilde z}=\frac{\phi_E\mathcal K(1+x+\kappa\alpha)}{x\,V^{1/(1+\psi)}}=\frac{\phi_E\mathcal K}{y\,V^{1/(1+\psi)}},
&
Y&=\frac{h\Lambda}{G}=\frac{k_\omega\,h\,y}{\phi_E\mathcal K}.
\label{eq:cd_restrB_h}
\end{align}
Inserting $u$ in \eqref{eq:cd_scalar_u}, with $Q\hat G=1/k_\omega$, the exponents
on $V^{1/(1+\psi)}$ collect to $[\Omega_0-\alpha(1-\kappa)(1-\eta)]/\alpha=B_0/\alpha$, and
\begin{equation}
\boxed{\;
h=C_\star\left(\frac{y}{\phi_E\mathcal K}\right)^{\frac1{\mu_{\mathrm{cf}}-1}}\left[\chi B_0^{\psi}(1+x-c_\eta)\right]^{r_L}\;}
\label{eq:cd_h_x}
\end{equation}
where
\begin{equation}
\mu_{\mathrm{cf}}\equiv\frac{1+\kappa\alpha}{\Omega_0},\qquad
\mu_{\mathrm{cf}}-1=\frac{\alpha\big(\kappa+\eta(1-\kappa)\big)}{\Omega_0},\qquad
r_L\equiv\frac{B_0}{(1+\psi)\,\alpha\big(\kappa+\eta(1-\kappa)\big)},
\end{equation}
and the constant
$C_\star=\left[d^{1/\alpha}(\alpha/k_\omega)^{1-\kappa}k_\omega^{(1-\kappa)(1-\eta)}/\Upsilon\right]^{1/(\kappa+\eta(1-\kappa))}$.
By \eqref{eq:cd_stock} with $\mathcal E=y$, the stock equation is the single scalar equation
\begin{equation}
\boxed{\;
\left(\frac{y}{\phi_E\mathcal K}\right)^{\frac1{\mu_{\mathrm{cf}}-1}}\left[\chi B_0^{\psi}(1+x-c_\eta)\right]^{r_L}
\exp\left(\frac{y}{\mathcal N}\right)=\frac{\bar h}{C_\star},
\qquad x=\frac{(1+\kappa\alpha)\,y}{1-y},\;}
\label{eq:cd_xeq}
\end{equation}
and the planner's outputs are
\begin{equation}
\varsigma=\frac{\mathcal K(1+\kappa\alpha)}{1+\kappa\alpha\,y},
\qquad
SCC^{FB}=\frac{k_\omega\,h\,x}{\phi_E(1+x)},
\qquad
Y=\frac{k_\omega\,h\,y}{\phi_E\mathcal K},
\qquad
E=\frac{\phi_EY}{k_\omega h}=\frac{y}{\mathcal K} .
\label{eq:cd_scc_closed}
\end{equation}
For finite $\psi$ the labour bracket depends on $y$ through $x$, so
\eqref{eq:cd_xeq} is not a Lambert equation. Without AI the planner is explicit, with
no transcendental equation in the wedges (Appendix~\ref{subsec:noai_chain}).

\paragraph{Restriction C: B plus fixed labour, $L=\bar L$ (the limit $\psi\to\infty$ with $\chi=\bar L^{-(1+\psi)}$).}
Without a labour margin, $\Lambda=\bar L/B=\bar L(1+x)/B_0$ and $\Omega$ drops out of the
labour block, so $V^{1/(1+\psi)}$ is replaced by $B_0/\bar L$ and the bracket in
\eqref{eq:cd_h_x} by $\Psi_L\equiv(B_0/\bar L)^{B_0/[\alpha(\kappa+\eta(1-\kappa))]}$:
$h=C_\star(y/\phi_E\mathcal K)^{1/(\mu_{\mathrm{cf}}-1)}\Psi_L$. Equation~\eqref{eq:cd_xeq} becomes
$y\,e^{(\mu_{\mathrm{cf}}-1)y/\mathcal N}=\phi_E\mathcal K\,[\bar h/(C_\star\Psi_L)]^{\mu_{\mathrm{cf}}-1}$, solved by $W_0$ (Lambert function, principal branch, not the wage):
\begin{equation}
\boxed{\;
\mathcal KE=y=\frac{\mathcal N}{\mu_{\mathrm{cf}}-1}\,W_0\!\left(\frac{(\mu_{\mathrm{cf}}-1)\,\phi_E\mathcal K}{\mathcal N}\left[\frac{\bar h}{C_\star\Psi_L}\right]^{\mu_{\mathrm{cf}}-1}\right),
\qquad
\frac{SCC^{FB}}{Y}=\frac{\mathcal K(1+\kappa\alpha)}{1+\kappa\alpha\,y}\;}
\label{eq:cd_lambert}
\end{equation}
with $\mu_{\mathrm{cf}}-1=\alpha(\kappa+\eta(1-\kappa))/\Omega_0$ and $\Omega_0=1-\eta(1-\kappa)\alpha$.
This is the planner's SCC/Y in primitives up to one Lambert function, with no
zero-wedge approximation. CES final demand changes only $k_\omega$: replace $k_\omega^{-1}$ by
$(\sum_j\omega_j^{\sigma_Y})^{1/(1-\sigma_Y)}$.

\begin{proposition}[Uniqueness in the closed-form case]
\label{prop:cd_unique_lambert}
Under restrictions A to C, with $\Omega_0>0$, there is at most one stationary planner
solution. It exists if and only if the root $y$ of \eqref{eq:cd_lambert} satisfies $y<1$.
\end{proposition}
\begin{proof}
An interior optimum requires $\Omega>0$ in the household condition
\eqref{eq:cd_Omega}, so $\Omega_0>0$, and $\alpha>0$ gives $\mu_{\mathrm{cf}}-1>0$. The map
$y\mapsto ye^{(\mu_{\mathrm{cf}}-1)y/\mathcal N}$ is continuous and strictly increasing on
$[0,\infty)$, with value $0$ at $y=0$ and no upper bound. Hence for any
$c>0$ the equation $ye^{(\mu_{\mathrm{cf}}-1)y/\mathcal N}=c$ has exactly one root $y>0$, namely
\eqref{eq:cd_lambert}, and $c>0$ because $\bar h>0$. The carbon wedge
$x=\tilde z\phi_E\ge0$ is finite exactly when $y<1$, and
$y\mapsto x=(1+\kappa\alpha)y/(1-y)$ is a strictly increasing bijection of $[0,1)$ onto
$[0,\infty)$, so a root $y\ge1$ corresponds to no allocation. Every other object,
$\varsigma$, $SCC^{FB}$, $Y$, $E$, $L$, $h$ and $R$, is an explicit function of $x$ by
\eqref{eq:cd_scc_closed} and the chain of Steps~1 to 9. $\square$
\end{proof}

\paragraph{First-order approximation in carbon wedges.}

\paragraph{Zero-wedge reference economy.}
Evaluate the chain with the carbon wedges switched off in the allocation
($x_S=x_M=x_X=0$) but at the actual damage level $h$. Then $Q=1$, $\tilde\alpha=\bar\alpha$,
$\mathbb T=1+\kappa\bar\alpha$, $B_0=1-(1-\kappa)\bar\alpha$,
$\Omega_0=1-\eta(1-\kappa)\bar\alpha$,
$\Lambda_0=(\chi B_0^\psi\Omega_0)^{-1/(1+\psi)}$,
$G=C_GR^{\bar\alpha}$, $C_G\equiv\prod_j(d_j/\omega_j)^{\omega_j}$, and
\eqref{eq:cd_L}, \eqref{eq:cd_AI} are log-linear:
\begin{equation}
\ln Y=\ln h+\ln\Lambda_0-\ln C_G-\bar\alpha\ln R,
\qquad
\ln R=\ln\frac{(\bar\alpha\Lambda_0)^{1-\kappa}}{\Upsilon}-\kappa\ln h-\eta(1-\kappa)\ln Y ,
\label{eq:cd_zw_loglinear}
\end{equation}
so that, solving the two lines,
\begin{align}
Y_0&=Y_1\,h^{\mu_{\mathrm{cf}}},
&
\mu_{\mathrm{cf}}&=\frac{1+\kappa\bar\alpha}{\Omega_0},
&
Y_1&=\left[\frac{\Lambda_0\,\Upsilon^{\bar\alpha}}{C_G(\bar\alpha\Lambda_0)^{\bar\alpha(1-\kappa)}}\right]^{1/\Omega_0},
\label{eq:cd_zw_Y}\\
R_0&=R_1\,h^{-\rho_R},
&
\rho_R&=\kappa+\mu_{\mathrm{cf}}\,\eta(1-\kappa),
&
R_1&=\frac{(\bar\alpha\Lambda_0)^{1-\kappa}}{\Upsilon}\,Y_1^{-\eta(1-\kappa)},
\label{eq:cd_zw_R}
\end{align}
and
\begin{equation}
L^X_0=\kappa\bar\alpha\Lambda_0,
\quad
X_0=A^X\kappa\bar\alpha\Lambda_0\,h,
\quad
Y^j_0=\frac{\omega_j\Lambda_0\,h}{d_jR_0^{\alpha_j}} .
\label{eq:cd_zw_alloc}
\end{equation}
(The exponent of output on the damage factor is the exposure numerator of
\eqref{eq:cd_scc_ts}, amplified by the data feedback $1/\Omega_0$.) The zero-wedge
allocation is the same whether emissions follow gross or damaged output, since the
two economies differ only in the wedges. Zero-wedge emissions, which follow gross output,
are explicit powers of $h$,
\begin{equation}
E_0(h)=\Lambda_0\left[\phi_E^XA^X\kappa\bar\alpha
+\sum_j\frac{\omega_j\phi_E^j}{d_j}\,R_1^{-\alpha_j}\,h^{\alpha_j\rho_R}\right],
\qquad
S_0\equiv\kappa E_{\alpha,0}.
\label{eq:cd_zw_E}
\end{equation}
Only $h_0=\bar h\exp[-\mathcal KE_0(h_0)/\mathcal N]$, one monotone scalar equation,
is transcendental here.

\paragraph{The reduced form and its error.}
Define $\ell_\alpha\equiv\mathcal KS$ with $S\equiv\kappa E_\alpha$, the
denominator of \eqref{eq:cd_scc_ts}, so that exactly $\varsigma=\varsigma_G/(1+\ell_\alpha)$ with
$\varsigma_G\equiv\mathcal K(1+\kappa\bar\alpha)$. The wedges are of the order of
$\mathcal E=\mathcal KE$ (by \eqref{eq:cd_emis}, $x_j\approx\mathcal KE^j(1+\kappa\bar\alpha)/\omega_j$),
and $\mathcal E=\mathcal N d_E$ with $d_E\equiv\zeta E/(1-\gamma)$ the log damage of one year
of flow emissions, while $\ell_\alpha\le\kappa\max_j\alpha_j\,\mathcal E$. Then
\begin{align}
\varsigma&=\frac{\varsigma_G}{1+\ell_\alpha}=\varsigma_G\left[1-\ell_\alpha+O(\ell_\alpha^2)\right]
&&\text{(Golosov limit: error }-\ell_\alpha\text{)},
\label{eq:cd_fo_G}\\
\varsigma_{FO}&\equiv\frac{\mathcal K(1+\kappa\bar\alpha)}{1+\mathcal KS_0},
\qquad
\frac{\varsigma_{FO}}{\varsigma}-1=\frac{\mathcal K\,\Delta S}{1+\mathcal KS_0}=O(\ell_\alpha\,\mathcal E),
\label{eq:cd_fo}
\end{align}
where $\Delta S=S-S_0$ is the first-order wedge response of $S$ at fixed
$h$ (feedback through $h$ is of higher order). The fixed-$h$ responses use only
Steps~6 and~8, which are the same as in the zero-wedge chain. With
$z_0=\mathcal K(1+\kappa\bar\alpha)\Lambda_0$, $x_j^0=z_0\phi_E^j/(d_jR_0^{\alpha_j})$,
$x_X^0=A^X\phi_E^Xz_0$ and
\begin{align}
\delta \tilde\alpha&=-\sum_j\alpha_j\omega_jx_j^0,
&
\delta B&=-\sum_j(1-\alpha_j+\kappa\alpha_j)\omega_jx_j^0-\kappa\bar\alpha x_X^0,
\notag\\
\delta\Omega&=-\eta(1-\kappa)\,\delta \tilde\alpha,
&
\delta\ln\Lambda&=-\frac{\psi\,\delta B/B_0+\delta\Omega/\Omega_0}{1+\psi},
\notag
\end{align}
\begin{multline}
\delta\ln R=\frac{1}{\Omega_0}\Big[(1-\kappa)\frac{\delta \tilde\alpha}{\bar\alpha}+(1-\kappa)\eta\sum_j\omega_jx_j^0\\
+\kappa x_X^0+(1-\kappa)(1-\eta)\,\delta\ln\Lambda\Big],
\notag
\end{multline}
the responses are $\delta\ln Y^j=\delta\ln\Lambda-\alpha_j\delta\ln R-x_j^0$, hence
\begin{equation}
\Delta S=\kappa\sum_j\alpha_jE^j_0\,\delta\ln Y^j .
\label{eq:cd_fo_err}
\end{equation}
All terms are explicit in primitives given $h_0$. Evaluating $E_0$ at the
pivot $\bar h$ instead of $h_0$ adds a further $O(\ell_\alpha\,d_E)$.
The resource-share form with the zero-wedge compute share,
$\mathcal K(1+\kappa\bar\alpha)/(1-\mathcal KE^X_0)$, is only first-order
accurate: it drops the term $\varsigma(\kappa E_\alpha+E^X)$ which the link
\eqref{eq:cd_link} puts in $\mathfrak s_X$. The technology-share form is the one to
approximate.

\paragraph{Lambert form of the zero-wedge economy.}
If all terms of \eqref{eq:cd_zw_E} scale with one power of $h$, which holds iff
$\phi_E^X=0$ and $\alpha_S=\alpha_M=\alpha$ (then the power is $\alpha\rho_R=\mu_{\mathrm{cf}}-1$), then
$h_0=\bar h\exp[-\mathcal KE_1h_0^{\mu_{\mathrm{cf}}-1}/\mathcal N]$ with $E_1$ the coefficient, and
$\mathcal KE_0=[\mathcal N/(\mu_{\mathrm{cf}}-1)]\,W_0\!\left((\mu_{\mathrm{cf}}-1)\mathcal KE_1\bar h^{\mu_{\mathrm{cf}}-1}/\mathcal N\right)$, so
\begin{equation}
\varsigma_{FO}=\frac{\mathcal K(1+\kappa\alpha)}{1+\kappa\alpha\,[\mathcal N/(\mu_{\mathrm{cf}}-1)]\,W_0\!\left((\mu_{\mathrm{cf}}-1)\mathcal KE_1\bar h^{\mu_{\mathrm{cf}}-1}/\mathcal N\right)} .
\end{equation}
It has the functional form of \eqref{eq:cd_lambert}; the planner's argument
differs by the wedge correction contained in $C_\star$ and $\Psi_L$.

\subsection{CES extensions}
\label{subsec:app_fb_ces}

\paragraph{CES counterparts of the decentralized equilibrium.}
\label{subsec:ces_decentralized}

Section~\ref{sec:toy} uses Cobb--Douglas final demand and AI
production. We first state the relevant CES counterparts in the decentralized
equilibrium, then characterize the stationary first best under CES technologies.

\paragraph{Final good.}
With
\begin{equation}
Y=\left[\omega(Y^S)^{\rho_Y}+(1-\omega)(Y^M)^{\rho_Y}\right]^{1/\rho_Y},
\qquad
\sigma_Y=\frac1{1-\rho_Y},
\label{eq:ces_dec_final}
\end{equation}
marginal-product pricing gives $P^j=\omega_j(Y/Y^j)^{1-\rho_Y}$, the
expenditure shares are $\theta_j\equiv P^jY^j/Y=\omega_j^{\sigma_Y}(P^j)^{1-\sigma_Y}$
and relative demand is
\begin{equation}
\frac{Y^S}{Y^M}
=
\left(\frac{\omega}{1-\omega}\right)^{\sigma_Y}
\left(\frac{P^S}{P^M}\right)^{-\sigma_Y}.
\label{eq:ces_dec_relative}
\end{equation}
Substituting the prices $P^j=c_j+\tau\phi_E^j/h$ gives the sectoral composition,
and its response to the carbon tax at given unit costs and stock is
\begin{equation}
\frac{Y^S}{Y^M}
=
\left(\frac{\omega}{1-\omega}\right)^{\sigma_Y}
\left(\frac{c_S+\tau\phi_E^S/h}{c_M+\tau\phi_E^M/h}\right)^{-\sigma_Y},
\qquad
\frac{\partial\ln(Y^S/Y^M)}{\partial\tau}
=
\frac{\sigma_Y}{h}\left(\frac{\phi_E^M}{P^M}-\frac{\phi_E^S}{P^S}\right).
\label{eq:ces_dec_realloc}
\end{equation}
The direction is the same as in the Cobb--Douglas case,
$\phi_E^M/P^M\gtrless\phi_E^S/P^S$, and $\sigma_Y$ scales the magnitude. The
emission decomposition \eqref{eq:toy_hat_decomposition} holds with the
endogenous shares $\theta_j$ in place of $\omega_j$.

\paragraph{GenAI sector.}
With
\begin{equation}
A=B_A\left[\kappa X^\rho+(1-\kappa)D^\rho\right]^{1/\rho},
\label{eq:ces_dec_ai}
\end{equation}
the elasticity of substitution between compute and data is $1/(1-\rho)$, and the
compute share of the value of the AI service is
\begin{equation}
\Theta=\frac{\partial_XA\,X}{A}=\frac{\kappa(X/D)^\rho}{\kappa(X/D)^\rho+1-\kappa},
\qquad
\frac{\partial_DA\,D}{A}=1-\Theta .
\label{eq:ces_dec_theta}
\end{equation}
The compute margin $P^A\partial_XA=\nu_A\,MC^X$ implies the compute bill
$MC^XX=\Theta P^AA/\nu_A$, and profits split as in
\eqref{eq:toy_profit_split} with the data rent $P^A\partial_DA\,D=(1-\Theta)P^AA$. Under
Cobb--Douglas $\Theta=\kappa$. The data share $1-\Theta$ rises when data are
scarce relative to compute, which is the margin the Cobb--Douglas technology
holds fixed.

\paragraph{First best.}
The shares $\theta_{j,t}$ and $\Theta_t$ replace $\omega_j$ and $\kappa$, and
$\bar\alpha_t=\sum_j\alpha_j\theta_{j,t}$. The exposure, the
technology-share form, the resource-share form and the link keep their form,
\begin{equation}
\frac{SCC^{FB}}{Y}=\frac{\mathcal K(1+\Theta\bar\alpha)}{1+\mathcal K\Theta E_\alpha}
=\frac{\mathcal K(1+\mathfrak s_X)}{1-\mathcal KE^X},
\qquad
\mathfrak s_X=\Theta\bar\alpha-\frac{SCC^{FB}}{Y}\left(\Theta E_\alpha+E^X\right),
\label{eq:ces_dec_scc}
\end{equation}
The following derivation expresses $\theta_j$, $\Theta$, and emissions
in terms of carbon wedges.

\paragraph{Stationary first best with CES technologies.}
\label{subsec:ces_to_the_end}

\paragraph{Setting.}
\begin{equation}
Y=\Big[\omega(Y^S)^{\rho_Y}+(1-\omega)(Y^M)^{\rho_Y}\Big]^{1/\rho_Y},
\qquad
A=B_A\Big[\kappa X^{\rho}+(1-\kappa)D^{\rho}\Big]^{1/\rho},
\qquad
D=Y^\eta,
\label{eq:ces_setup}
\end{equation}
with $\sigma_Y\equiv1/(1-\rho_Y)$. Write $r\equiv X/D$, $f(r)\equiv[\kappa r^\rho+1-\kappa]^{1/\rho}$, so that
$A=B_ADf(r)$, $\partial_XA=B_A\kappa f^{1-\rho}r^{\rho-1}$ and
\begin{equation}
\Theta(r)=\frac{\kappa r^\rho}{\kappa r^\rho+1-\kappa}.
\end{equation}
Unlike the Cobb--Douglas case, $\Theta$ and the expenditure shares
$\theta_j=P^jY^j/Y$ are endogenous; consequently,
$\bar\alpha=\sum_j\alpha_j\theta_j$ also varies with the allocation.

\paragraph{Equivalent representations of the SCC.}
Identical in form to \eqref{eq:cd_scc_ts}--\eqref{eq:cd_link} with $\kappa\to\Theta$,
$\omega_j\to\theta_j$ (they use no functional form):
\begin{align}
\varsigma&=\frac{\mathcal K(1+\Theta\bar\alpha)}{1+\mathcal K\Theta E_\alpha},
\label{eq:ces_scc_ts}\\
\varsigma&=\frac{\mathcal K(1+\mathfrak s_X)}{1-\mathcal KE^X},
\label{eq:ces_scc_rs}\\
\mathfrak s_X&=\Theta\bar\alpha-\varsigma(\Theta E_\alpha+E^X).
\label{eq:ces_link}
\end{align}
The equivalence derivation of the Cobb--Douglas case goes through line by line
with $\Theta$ in place of $\kappa$.

\paragraph{Step 1: shadow prices.}
Unchanged: \eqref{eq:cd_pj}--\eqref{eq:cd_pX} use only the sectoral
technologies,
\begin{equation}
m^j=\frac wh\,u_j,\qquad u_j=d_jR^{\alpha_j},\qquad m^X=\frac w{hA^X}.
\label{eq:ces_pj}
\end{equation}

\paragraph{Step 2: wedges and the price index.}
The wedges are unchanged,
\begin{equation}
z=\frac{SCC^{FB}}{w},
\qquad
x_j=\frac{z\phi_E^j}{u_j},
\qquad
x_X=A^X\phi_E^Xz,
\qquad
P^j=\frac wh\,g_j,\quad g_j=u_j+z\phi_E^j.
\label{eq:ces_wedge_def}
\end{equation}
With CES final demand, the price index changes. The aggregator implies
$Y^j/Y=(\omega_j/P^j)^{\sigma_Y}$; inserting in the aggregator and using
$1+\sigma_Y\rho_Y=\sigma_Y$,
\begin{equation}
1=\sum_j\omega_j^{\sigma_Y}(P^j)^{1-\sigma_Y}
\;\Longrightarrow\;
\boxed{\,w=\frac hG,\qquad SCC^{FB}=\frac {zh}G,\qquad
G=\Big[\sum_j\omega_j^{\sigma_Y}g_j^{1-\sigma_Y}\Big]^{\frac1{1-\sigma_Y}}\,}
\label{eq:ces_w_scc}
\end{equation}
and the shares are
\begin{equation}
\theta_j=\omega_j^{\sigma_Y}\Big(\frac{g_j}{G}\Big)^{1-\sigma_Y},
\qquad
Y^j=\theta_j\frac{YG}{g_j}.
\label{eq:ces_theta}
\end{equation}
For $\sigma_Y\to1$ this is the Cobb--Douglas $G$ and
$\theta_j=\omega_j$.

\paragraph{Step 3: value shares.}
\begin{align}
\frac{m^jY^j}{Y}&=\frac{\theta_j}{1+x_j},
&
Q&=\sum_j\frac{\theta_j}{1+x_j},
&
\tilde\alpha&=\sum_j\frac{\alpha_j\theta_j}{1+x_j},
\notag\\
p_AA&=\tilde\alpha Y,
&
p_XX&=\Theta \tilde\alpha Y,
&
wL^X&=\frac{\Theta \tilde\alpha}{1+x_X}Y.
\label{eq:ces_QHJ}
\end{align}
($p_A\partial_XA\,X=\Theta p_AA$ replaces $\kappa p_AA$.)

\paragraph{Step 4: the SCC in the wedges.}
\begin{equation}
\boxed{\,\varsigma=\mathcal K\mathbb T,\qquad \mathbb T=1+\Theta \tilde\alpha\,}
\label{eq:ces_scc_wedge}
\end{equation}
and the identities \eqref{eq:cd_identities} hold with $\theta_j,\Theta$.

\paragraph{Step 5: emission levels.}
\begin{equation}
\mathcal KE^j=\frac{\theta_jx_j}{(1+x_j)\mathbb T},
\qquad
\mathcal KE^X=\frac{\Theta \tilde\alpha x_X}{(1+x_X)\mathbb T},
\qquad
\mathcal E=\frac1{\mathbb T}\left[\sum_j\frac{\theta_jx_j}{1+x_j}+\frac{\Theta \tilde\alpha x_X}{1+x_X}\right].
\label{eq:ces_emis}
\end{equation}

\paragraph{Step 6: labour and the data wedge.}
The data wedge now depends on the endogenous compute share:
$v_DD_C=\eta(1-\Theta)\tilde\alpha$ because $\partial_DA\,D=(1-\Theta)A$,
\begin{equation}
\Omega=1-\eta(1-\Theta)\tilde\alpha,
\quad
B=Q-\tilde\alpha+\frac{\Theta \tilde\alpha}{1+x_X},
\quad
L=\Big(\frac B{\chi\Omega}\Big)^{\frac1{1+\psi}},
\quad
\Lambda=\big(\chi B^\psi\Omega\big)^{-\frac1{1+\psi}},
\quad
Y=\frac{h\Lambda}{G}.
\label{eq:ces_L}
\end{equation}

\paragraph{Step 7: the wedge equation.}
Unchanged: $z=\mathcal K\Lambda \mathbb T$, with $\Theta,\theta_j$ inside $\mathbb T,B,\Omega,\Lambda$,
\begin{equation}
z=\mathcal K\Lambda \mathbb T,
\qquad
x_j=\frac{\varsigma\phi_E^j}{\chi L^\psi\Omega\,u_j}.
\label{eq:ces_h}
\end{equation}

\paragraph{Step 8: compute, the compute--data ratio, the damage factor.}
By \eqref{eq:ces_QHJ} and $p_X=(1+x_X)/(GA^X)$,
\begin{equation}
X=\frac{p_XX}{p_X}=\frac{A^X\,\Theta\,\tilde\alpha G}{1+x_X}\,Y,
\qquad r=\frac X{Y^\eta}.
\end{equation}
The compute--data ratio must now be determined jointly with the other
endogenous objects. Using $r/\Theta(r)=r+\frac{1-\kappa}{\kappa}r^{1-\rho}$,
\begin{equation}
\boxed{\,r+\frac{1-\kappa}{\kappa}\,r^{1-\rho}
=\frac{A^X\,G\,\tilde\alpha}{1+x_X}\,Y^{1-\eta},
\qquad Y=\frac{h\Lambda(\Theta(r))}{G}\,}
\label{eq:ces_r}
\end{equation}
The left side is strictly increasing in $r$ for $\rho<1$. For $\eta=1$ the right side
does not contain $r$, so for given $(R,z)$ there is a unique root, the inverse of an
explicit monotone function, in closed form for $\rho\in\{-1,\,\tfrac12\}$ where it is a
quadratic. For $\eta\neq1$, \eqref{eq:ces_r} is instead solved explicitly for $h$ at given
$(R,z,r)$. The compute margin $p_A\partial_XA=p_X$ replaces \eqref{eq:cd_AI}:
\begin{equation}
R\,h\,A^X\,B_A\,\kappa\,f(r)^{1-\rho}\,r^{\rho-1}=1+x_X .
\label{eq:ces_AI}
\end{equation}

\paragraph{Step 9: stock equation.}
Unchanged: $h=\bar h\,e^{-\mathcal E/\mathcal N}$ with $\mathcal E$ from \eqref{eq:ces_emis}.
\begin{equation}
h=\bar h\exp\Big(-\frac{\mathcal E}{\mathcal N}\Big).
\label{eq:ces_stock}
\end{equation}

\paragraph{Step 10: Reduced system and inverse.}
For the planner problem as posed in the primitives the unknowns are the
\emph{triple} $(R,z,r)$, with the three equations \eqref{eq:ces_h},
\eqref{eq:ces_r} and \eqref{eq:ces_stock}, once $h$ is read from
\eqref{eq:ces_AI}. The compute--data ratio $r$ (and hence
$\Theta$) is an additional unknown; CES final demand does not add another, since
$\theta_j$ is an explicit function of $(R,z)$.
\begin{proposition}[Explicit inverse, CES]
\label{prop:ces_inverse}
Let $\eta\neq1$. For any $(R,z,r)$ with $R,z,r>0$, let $h$ be the solution of
\eqref{eq:ces_r}, and suppose $h\,e^{\mathcal E/\mathcal N}\le1$. Then the allocation built
from \eqref{eq:ces_pj}--\eqref{eq:ces_h} solves all planner conditions for
\begin{equation}
\zeta=\frac{1-\beta\gamma}{\beta}\,\frac{z}{\Lambda \mathbb T},
\qquad
B_A=\frac{1+x_X}{R\,h\,A^X\,\kappa f(r)^{1-\rho}r^{\rho-1}},
\qquad
\bar E=-\frac{1-\gamma}{\zeta}\Big[\ln h+\frac{\mathcal E}{\mathcal N}\Big],
\label{eq:ces_inverse}
\end{equation}
all other primitives arbitrary. For $\eta=1$ the same holds with $r$ the root of
\eqref{eq:ces_r} and $h\in(0,1]$ a free parameter.
\end{proposition}

\paragraph{Special cases and the role of CES aggregation.}

\paragraph{Equal intensities remove $\sigma_Y$ from the closed form.}
Then $x_S=x_M=x$, $Q=1/(1+x)$ whatever the $\theta_j$ (they sum to one),
$\tilde\alpha=\alpha Q$, and $G=\kappa_G\,u(1+x)$ with
\begin{equation}
\kappa_G\equiv\Big[\sum_j\omega_j^{\sigma_Y}\Big]^{\frac1{1-\sigma_Y}}
\qquad\Big(\to k_\omega^{-1}\text{ as }\sigma_Y\to1\Big).
\label{eq:ces_kappaG}
\end{equation}
The expenditure shares leave every equation: the final-demand elasticity
enters only through the scalar $\kappa_G$. All Cobb--Douglas closed forms
\eqref{eq:cd_xeq}--\eqref{eq:cd_lambert} hold with $k_\omega\to\kappa_G^{-1}$.
With $\alpha_S\neq\alpha_M$ or $\phi_E^S\neq\phi_E^M$, $\theta_j(R,z)$ is not a
power law and the reductions above do not apply.

\paragraph{CES AI with $\eta=1$, equal $\alpha$ and $\phi_E$, $\phi_E^X=0$ and fixed labour.}
With $x_X=0$, $u=dR^\alpha$, $G=\kappa_Gu(1+x)$, $G\tilde\alpha=\kappa_G\alpha u$,
$\mathbb T=(1+x+\Theta\alpha)/(1+x)$, $B=(1-\alpha+\Theta\alpha)/(1+x)$, $\Lambda=\bar L/B$,
the right side of \eqref{eq:ces_r} at $\eta=1$ is $A^X\kappa_G\alpha u$,
independent of $r$ and $Y$. Then $u$ is an explicit function of $r$, and so is
everything else:
\begin{align}
u(r)&=\frac{r}{\Theta(r)\,A^X\kappa_G\alpha},
&
R&=\Big(\frac{u}{d}\Big)^{1/\alpha},
\label{eq:ces_param_u}\\
h(r)&=\frac{1}{R\,A^X\,B_A\,\kappa f(r)^{1-\rho}r^{\rho-1}},
&
x(r)&=\frac{\phi_E\mathcal K\bar L\,(1+\Theta\alpha)}{u(r)\,(1-\alpha+\Theta\alpha)-\phi_E\mathcal K\bar L},
\label{eq:ces_param_hx}\\
\bar E(r)&=-\frac{1-\gamma}{\zeta}\Big[\ln h(r)+\frac{x(r)}{\mathcal N\,(1+x(r)+\Theta(r)\alpha)}\Big],
&
\varsigma&=\frac{\mathcal K(1+x(r)+\Theta(r)\alpha)}{1+x(r)} ,
\label{eq:ces_param_E}
\end{align}
where $x(r)$ follows from the wedge equation $z=\mathcal K\bar L\mathbb T/B$ and is admissible
when its denominator is positive. This is a one-parameter explicit family in $r$; the planner solves the single
scalar equation $\bar E(r)=\bar E$. Since $\Theta(r)$ enters the emission level
$x/(1+x+\Theta\alpha)$ and the numerator, the Lambert
step of the Cobb--Douglas case has no analogue.

\paragraph{The role of the CES aggregators.}
(i) For $\rho\neq0$ the numerator $1+\Theta\bar\alpha$ is an endogenous
function of $(R,z,r)$; the exposure is not a primitive. (ii) The zero-wedge
reference economy is not log-linear: $\theta_j(R)$ and $\Theta(r)$ must be
solved, so there are no explicit powers $Y_1h^\mu_{\mathrm{cf}}$, no Lambert form and no
explicit $E_0(h)$. The first-order statements \eqref{eq:cd_fo_G}--\eqref{eq:cd_fo}
hold, since they use only \eqref{eq:ces_scc_ts} and smoothness, but their
inputs $E_0,E_{\alpha,0}$ require a two-unknown solve $(R,r)$ at each $h$.
(iii) The additional scalar is $r$; the wedge system has two unknowns with
Cobb--Douglas AI, under either final demand, and three with CES AI.
(iv) Where the CES aggregator matters quantitatively: $\Theta$ moves with data
scarcity, $\eta$ and $A^X$, and enters $\Omega=1-\eta(1-\Theta)\tilde\alpha$ and the data
wedge $v_D$; for the SCC ratio itself the numerator $1+\Theta\bar\alpha$ is confined to
$[1,1+\bar\alpha]$, so the whole range of $\Theta$ moves $\varsigma$ by at most
the factor $1+\bar\alpha$, and $\sigma_Y$ acts only through $\bar\alpha$ and
$\kappa_G$.

\subsection{Uniqueness of the stationary first best}
\label{subsec:uniq_fb}

We now consider uniqueness in the Cobb--Douglas benchmark.
Convexity yields at most one optimal path from a given initial carbon stock,
but does not by itself guarantee a unique stationary allocation. We show
uniqueness in the undiscounted-stock limit ($\mathcal N=1$) and establish
a sufficient condition on primitives that holds for the benchmark calibration
(Proposition~\ref{prop:uq4_main}). An example outside this condition,
under the alternative convention of emissions proportional to damaged output,
illustrates that multiple stationary allocations can arise
(Proposition~\ref{prop:uq2_counter}). These proofs do not establish a
general uniqueness result for CES technologies.

\paragraph{Uniqueness of the optimal path versus uniqueness of a steady state.}

Write $y_j=\ln Y^j$, $a_j=\ln a^j$, $l_j=\ln L^j$, $l_X=\ln L^X$,
$l=\ln L$, and let $\zeta$ be the damage coefficient, $h=e^{-\zeta M}$. The planner
maximises $\sum_t\beta^t\big[\omega y^S_t+(1-\omega)y^M_t-\chi e^{(1+\psi)l_t}/(1+\psi)\big]$
subject to
\begin{align}
y_{j}&\le-\zeta M+\alpha_ja_{j}+(1-\alpha_j)l_{j},
\quad
\ln X\le-\zeta M+\ln A^X+l_X,
\label{eq:uq2_lin}\\
\ln\!\big(e^{a_S}+e^{a_M}\big)&\le\ln B_A+\kappa \ln X+(1-\kappa)\eta\big(\omega y^S+(1-\omega)y^M\big),
\quad
\ln\!\big(e^{l_S}+e^{l_M}+e^{l_X}\big)\le l,
\label{eq:uq2_lse}\\
M'&\ge\gamma M+\Big(\phi_E^XA^Xe^{l_X}+\sum_j\phi_E^je^{\alpha_ja_j+(1-\alpha_j)l_j}\Big)+\bar E
\label{eq:uq2_stock}
\end{align}
in every period. Emissions are those of gross output, so the stock enters only
\eqref{eq:uq2_lin}. The objective is concave (strictly in $l$), \eqref{eq:uq2_lin} is
linear, \eqref{eq:uq2_lse} is log-sum-exp minus a linear function, hence convex, and
\eqref{eq:uq2_stock} is convex.

\begin{proposition}[Convex program and optimal path]
\label{prop:uq2_path}
(i) All inequalities in \eqref{eq:uq2_lin}--\eqref{eq:uq2_stock} bind at an optimum, so
the convex program is equivalent to the planner's problem. (ii) From each $M_0$ there is
at most one optimal path. (iii) A path that satisfies the first-order conditions with
constant multipliers is optimal from its own $M_0$. (iv) This does not imply a unique
stationary point.
\end{proposition}
\begin{proof}
(i) A slack constraint in \eqref{eq:uq2_lin} is removed by lowering $l_j$ or $l_X$,
which lowers $l$ and raises utility; slack in the AI constraint is removed by
lowering $\ln X$ and then $l_X$; slack in the labour constraint by lowering $l$; slack in
\eqref{eq:uq2_stock} by lowering $M'$, which raises all later capacities.
(ii) The midpoint of two optimal paths is feasible and hence optimal, so by strict
concavity in $l$ the two paths have the same $l_t$. Log-sum-exp is strictly convex
except along $\mathbf 1$, so at the midpoint $\mathbf l^1-\mathbf l^2=c_t\mathbf 1$ and equal $l_t$
gives $c_t=0$; likewise $\mathbf a^1-\mathbf a^2=\delta_t\mathbf 1$. Differencing the binding constraints
gives, with $\Delta M_t=M^1_t-M^2_t$,
\begin{equation}
\Delta\ln X_t=-\zeta\Delta M_t,\qquad
\Delta y^j_t=-\zeta\Delta M_t+\alpha_j\delta_t,\qquad
\Omega_0\,\delta_t=-\zeta\Delta M_t\,[\kappa+\vartheta],
\label{eq:uq2_diff}
\end{equation}
so the whole period-$t$ difference is proportional to $\Delta M_t$. Since
$\Delta M_0=0$, the period-$0$ inputs coincide, and since \eqref{eq:uq2_stock} binds,
$\Delta M_1=0$, and so on.
(iii) The Lagrangian is concave, the multipliers are constant and $\beta^t\to0$, so the
transversality term vanishes. (iv) Different $M_0$ give different optimal paths. $\square$
\end{proof}

\paragraph{The undiscounted limit and the static program.}

Let $c\equiv1-\gamma$. For a carbon price $p>0$ in utility units and a stock $M$,
let $\mathcal S(p,M)$ be the static program
\begin{multline}
\Psi(p,M)=\max\ \omega y^S+(1-\omega)y^M-\frac{\chi e^{(1+\psi)l}}{1+\psi}\\
-p\Big(\phi_E^XA^Xe^{l_X}+\sum_j\phi_E^je^{\alpha_ja_j+(1-\alpha_j)l_j}\Big)
\quad\text{s.t. \eqref{eq:uq2_lin}--\eqref{eq:uq2_lse} at }M,
\label{eq:uq2_static}
\end{multline}
with maximiser's emissions $E^*(p,M)$. The objective is concave and the
constraint set is jointly convex in (allocation, $M$), because $M$ enters only
linearly. Hence
\begin{equation}
\Psi\ \text{is concave in } M,\qquad \Psi\ \text{is convex in }p ,
\label{eq:uq2_curv}
\end{equation}
the second because $\Psi$ is a supremum of functions affine in $p$. The maximiser is
unique (the argument of Proposition~\ref{prop:uq2_path}(ii) applies verbatim with $M$
fixed; coercivity uses $\Omega_0>0$).

\begin{lemma}[Stationary solutions]
\label{lem:uq2_stat}
An allocation with constant multipliers satisfies all stationary first-order conditions
of the planner if and only if it solves $\mathcal S(p,M)$ for a pair $(p,M)$
with
\begin{equation}
(1-\beta\gamma)p=-\beta\,\Psi_M(p,M),
\qquad
(1-\gamma)M=E^*(p,M)+\bar E,
\label{eq:uq2_stat}
\end{equation}
where $\Psi_M$ exists. The utility price of carbon is $p=\varsigma/\Omega$, with
$\varsigma=SCC^{FB}/Y$ and $\Omega$ from \eqref{eq:cd_Omega}.
\end{lemma}
\begin{proof}
Put the multiplier $-p$ on \eqref{eq:uq2_stock}. Stationarity in the allocation
is the first-order condition of $\mathcal S(p,M)$, which is concave, so it is
also sufficient. Stationarity in $M_{t+1}$ with constant multipliers reads
$p-\beta\gamma p+\beta\partial_M(\text{period Lagrangian})=0$, and by the
envelope theorem the last derivative is $\Psi_M$. The stock equation is
\eqref{eq:uq2_stock} at a constant stock. The value of the final good is
$\lambda=1/(Y\Omega)$ from $1/C=\lambda[1-v_DD_C]$, which gives $p=\lambda\,SCC^{FB}$.
$\square$
\end{proof}

\begin{proposition}[The undiscounted limit $\mathcal N=1$]
\label{prop:uq2_golden}
At $\mathcal N=1$ the stationary system is the Karush--Kuhn--Tucker system of the convex program
$\mathcal P_1$: maximise $\omega y^S+(1-\omega)y^M-\chi e^{(1+\psi)l}/(1+\psi)$ over
(allocation, $M$) subject to \eqref{eq:uq2_lin}--\eqref{eq:uq2_lse} and
$(1-\gamma)M\ge\phi_E^XA^Xe^{l_X}+\sum_j\phi_E^je^{\alpha_ja_j+(1-\alpha_j)l_j}+\bar E$. The program has at
most one solution. Hence the stationary allocation is unique when $\mathcal N=1$.
\end{proposition}
\begin{proof}
With $\mathcal N=1$, $1-\beta\gamma=\beta c$, and the first equation of \eqref{eq:uq2_stat}
reads $c p=-\Psi_M$, which is stationarity of the Lagrangian of $\mathcal P_1$ in $M$
with multiplier $p$ on the stock constraint; the remaining conditions coincide.
Since $\mathcal P_1$ is convex, every KKT point is a maximiser. Let $\mathbf v^1,\mathbf v^2$ be two
maximisers. The midpoint is feasible, hence optimal, and the argument of
Proposition~\ref{prop:uq2_path}(ii) yields \eqref{eq:uq2_diff}: the two maximisers
have the same labour inputs, and their AI inputs differ by $\delta\mathbf 1$, so the
exponent of sector $j$'s emissions differs by $\alpha_j\delta$ and that of compute by
zero. Suppose $\Delta M\neq0$, so $\delta\neq0$. If some sector with $\phi_E^j>0$ has
$\alpha_j>0$, the exponentials in the stock constraint are strictly convex along the
segment, so at the midpoint the constraint is slack, because
$(1-\gamma)\bar M=\tfrac12\sum_i[E^i+\bar E]>E(\bar{\mathbf v})+\bar E$. Slack allows a
strictly lower $M$, which raises every $y^j$ and so the objective: a contradiction.
Otherwise the two maximisers have the same emissions, and the binding stock
constraints give $(1-\gamma)\Delta M=0$, again a contradiction.
Hence $\Delta M=0$ and, by \eqref{eq:uq2_diff}, $\mathbf v^1=\mathbf v^2$. $\square$
\end{proof}
\noindent
Proposition~\ref{prop:uq2_golden} says that multiplicity, when it occurs, is a feature of
$\mathcal N<1$, that is, of the mismatch between the discount factor and the persistence of the
stock.

Throughout, $0<\beta<1$, $0\le\gamma<1$, $\omega,\alpha_S,\alpha_M,\kappa\in(0,1)$,
$\psi\in[0,\infty]$, $\eta\ge0$, $\phi_E^X,\phi_E^S,\phi_E^M\ge0$, $\mathcal K,\zeta>0$,
$\bar E\ge0$. Write $\vartheta\equiv\eta(1-\kappa)$, $\bar\kappa\equiv\kappa+\vartheta$,
$\alpha_{\max}\equiv\max\{\alpha_S,\alpha_M\}$, $\Omega_0=1-\vartheta\bar\alpha$ and
$\lambda_u\equiv\bar\kappa/\Omega_0$.

\begin{proposition}[Uniqueness under bounded data returns]
\label{prop:uq4_main}
If
\begin{equation}
\bar\kappa\,\alpha_{\max}=\big(\kappa+\eta(1-\kappa)\big)\max\{\alpha_S,\alpha_M\}\ \le\ 1 ,
\label{eq:uq4_cond}
\end{equation}
then for every $\mathcal N\in(0,1]$, every $\psi\in[0,\infty]$, all emission intensities, all
$\mathcal K,\zeta,B_A>0$ and all $\bar E\ge0$ there is at most one stationary
first-best allocation. Condition \eqref{eq:uq4_cond} holds whenever $\eta\le1$, for any
$\kappa$, $\alpha_S$ and $\alpha_M$, and it implies $\Omega_0\ge\kappa\alpha_{\max}>0$.
\end{proposition}

\noindent
At the calibration ($\eta=0.9$, $\kappa=0.5$, $\alpha_S=0.2$, $\alpha_M=0.1$),
$\bar\kappa\alpha_{\max}=0.19$. The counterexample of
Proposition~\ref{prop:uq2_counter} has $\bar\kappa\alpha_{\max}=1.44$, and the
heterogeneous example in the remark that follows it has $\bar\kappa\alpha_{\max}\approx6$.
The proof takes four steps.

\paragraph{Step 1: Two effective prices.}

As above, $p$ is the utility price of a unit of emissions, and $m\equiv\zeta M$,
so $h=e^{-m}$. In the static program \eqref{eq:uq2_static} at $(p,M)$ and $B_A$, set
\begin{equation}
\mathfrak t_1\equiv\ln p,\qquad
\mathfrak t_2\equiv\frac{\ln B_A-\bar\kappa m}{\Omega_0},
\label{eq:uq4_theta}
\end{equation}
and change variables to $a_j=a_j'+\mathfrak t_2$, $y^j={y'}^j-m+\alpha_j\mathfrak t_2$,
$\ln X=\ln X'-m$. The output constraints keep their form with $M=0$, and the AI constraint
becomes $\ln(e^{a_S'}+e^{a_M'})\le\kappa \ln X'+\vartheta\bar y'$, because
$\Omega_0\mathfrak t_2=\ln B_A-\bar\kappa m$. Gross output, which carries the emissions, is
$e^{y^j+m}=e^{{y'}^j+\alpha_j\mathfrak t_2}$ in sector $j$ and $Xe^{m}=X'$ in compute, so the
stock leaves the emission term and the effective carbon price is the utility price
itself. Hence the static value equals
$-m+\bar\alpha\mathfrak t_2+\mathcal Z(\mathfrak t_1,\mathfrak t_2)$, where
\begin{equation}
\mathcal Z(\mathfrak t)=\max_{\mathbf v\in\mathcal C}\Big\{\bar y'(\mathbf v)-\frac{\chi e^{(1+\psi)l}}{1+\psi}
-\sum_{i\in\{X,S,M\}}\phi_E^i\exp\!\big(\mathfrak t_1+\hat\alpha_i\mathfrak t_2+y_i'(\mathbf v)\big)\Big\},
\qquad \hat\alpha_X\equiv0,\ \hat\alpha_j\equiv\alpha_j,\ y_X'\equiv \ln X',
\label{eq:uq4_W}
\end{equation}
and $\mathcal C$ is the feasible set of the program with $M=0$ and $B_A=1$. At
$M=0$ gross and damaged output coincide, so $\mathcal Z$ is the same function whether
emissions follow gross or damaged output; only the map from $(p,M)$ to $\mathfrak t$
depends on the convention. The set
$\mathcal C$ does not depend on $\mathfrak t$, and the bracket is jointly concave in
$(\mathbf v,\mathfrak t)$ because each exponent is linear in $(\mathbf v,\mathfrak t)$. Therefore $\mathcal Z$ is concave.
Let
\begin{equation}
\bar\varepsilon\equiv pE=-\partial_{\mathfrak t_1}\mathcal Z,\qquad
\varepsilon_\alpha\equiv pE_\alpha=p\sum_{j}\alpha_jE^j=-\partial_{\mathfrak t_2}\mathcal Z ,
\label{eq:uq4_eps}
\end{equation}
the emission bill in utility units and its AI-weighted part. Write
$\tilde m_j\equiv x_j/(1+x_j)$ and $\tilde m_X\equiv x_X/(1+x_X)$, with $x_j,x_X$ the wedges of \eqref{eq:cd_wedge_def}, and $M_\alpha\equiv\sum_j\alpha_j\omega_j\tilde m_j$. Then
\begin{equation}
\bar\varepsilon=\frac{\sum_j\omega_j\tilde m_j+\kappa \tilde m_X\tilde\alpha}{\Omega},\qquad
\varepsilon_\alpha=\frac{M_\alpha}{\Omega}=\frac{M_\alpha}{\Omega_0+\vartheta M_\alpha}.
\label{eq:uq4_epsform}
\end{equation}

\begin{lemma}[Curvature of the reduced program]
\label{lem:uq4_gamma}
$\mathcal Z$ is twice continuously differentiable, and
$\mathbf H\equiv\partial(\bar\varepsilon,\varepsilon_\alpha)/\partial\mathfrak t=
\begin{pmatrix}t&b\\ b&d\end{pmatrix}$ is symmetric positive semidefinite with
$t\le\bar\varepsilon$.
\end{lemma}
\begin{proof}
Smoothness is Lemma~\ref{lem:uq4_detA} below. $\mathbf H=-\nabla^2\mathcal Z$ is symmetric and, by concavity of $\mathcal Z$,
positive semidefinite. Recall that $p=e^{\mathfrak t_1}$. As a function of $p$, $\mathcal Z$ is a maximum of
functions affine in $p$, hence convex, so the normalised emissions
$\bar\varepsilon/p=-\partial \mathcal Z/\partial p$ are nonincreasing in $p$. Thus
$t-\bar\varepsilon=p\,\partial_{\mathfrak t_1}(\bar\varepsilon/p)\le0$. $\square$
\end{proof}

\paragraph{Step 2: The stationary system in $(\mathfrak t_1,\mathfrak t_2)$.}

By Lemma~\ref{lem:uq2_stat}, and since $\partial\mathfrak t_1/\partial m=0$ and
$\partial\mathfrak t_2/\partial m=-\lambda_u$, the derivative of the static value in $m$ at fixed
$p$ is $-a$, with
\begin{equation}
a\equiv1+\lambda_u(\bar\alpha-\varepsilon_\alpha)=\frac{\mathbb T}{\Omega}\ge1 ,
\label{eq:uq4_a}
\end{equation}
where $\mathbb T=1+\kappa \tilde\alpha$ and the bound uses $\mathbb T\ge1\ge\Omega$. The Euler equation
$(1-\beta\gamma)p=\beta\zeta a$ reads $p=\mathcal K a$, and the
stock equation reads $m=\bar\varepsilon/(\mathcal N a)+\bar m$ with $\bar m\equiv\zeta\bar E/(1-\gamma)
=-\ln\bar h$; note $\bar\varepsilon/a=\mathcal KE=\mathcal E$. Fix $B_A$. The map
$(p,M)\mapsto\mathfrak t$ in \eqref{eq:uq4_theta} is a bijection, with
$m(\mathfrak t_2)=(\ln B_A-\Omega_0\mathfrak t_2)/\bar\kappa$ and $\ln p=\mathfrak t_1$.
Stationary first-best allocations are therefore in one-to-one correspondence with the
solutions $\mathfrak t\in\mathbb R^2$ of
\begin{equation}
F_1(\mathfrak t)\equiv\mathfrak t_1-\ln a(\mathfrak t)=\ln\mathcal K,\qquad
F_2(\mathfrak t)\equiv m(\mathfrak t_2)-\frac{\bar\varepsilon(\mathfrak t)}{\mathcal N\,a(\mathfrak t)}=\bar m ,
\label{eq:uq4_F}
\end{equation}
because, given $\mathfrak t$, the static allocation is unique. Since $\nabla a=-\lambda_u\mathbf H e_2$,
$\nabla\bar\varepsilon=\mathbf H e_1$ and $m'(\mathfrak t_2)=-1/\lambda_u$, put
\begin{equation}
\mathcal X\equiv\lambda_u ab+\lambda_u^2\big[b^2+d(\bar\varepsilon-t)\big].
\label{eq:uq4_gq}
\end{equation}
A direct computation gives
\begin{equation}
\partial_{\mathfrak t_1}F_1=\frac{a+\lambda_u b}{a},\qquad
\det DF=-\frac{\mathcal N a(a+\lambda_u b)+\mathcal X}{\mathcal N\lambda_u a^2}.
\label{eq:uq4_det}
\end{equation}
At $\mathcal N=1$ the numerator is $(a+\lambda_u b)^2+\lambda_u^2d(\bar\varepsilon-t)\ge0$ by
Lemma~\ref{lem:uq4_gamma}, which is the local form of
Proposition~\ref{prop:uq2_golden}.

\begin{lemma}[What has to be signed]
\label{lem:uq4_reduce}
If $b\ge0$ at every $\mathfrak t$, then $\partial_{\mathfrak t_1}F_1>0$ and $\det DF<0$ at every
$\mathfrak t$, for every $\mathcal N>0$.
\end{lemma}
\begin{proof}
$a\ge1$ and $b\ge0$ give $a+\lambda_u b>0$, and $d\ge0$ and $t\le\bar\varepsilon$
(Lemma~\ref{lem:uq4_gamma}) give $\mathcal X\ge0$. Insert in \eqref{eq:uq4_det}. $\square$
\end{proof}

\noindent
The coefficient $b=\partial\varepsilon_\alpha/\partial\mathfrak t_1=\partial\bar\varepsilon/\partial\mathfrak t_2$
is the response of the AI-weighted emission bill to a higher effective carbon price, at a
given AI index. By \eqref{eq:uq4_epsform} its sign is that of
$\partial M_\alpha/\partial\mathfrak t_1$.

\paragraph{Step 3: The sign of $b$.}

Let $u$ and $v$ be the log-wedge coordinates of the preceding derivation, $u=\ln z$ and
$v=-\ln R$ up to constants, so that $\ln x_j=u+\alpha_jv+\mathrm{const}$ and
$\ln x_X=u+\mathrm{const}$. Write $\upsilon_j\equiv m^j/P^j=1/(1+x_j)=1-\tilde m_j$, $\varrho_j=\tilde m_j\upsilon_j$, $\varrho_X=\tilde m_X(1-\tilde m_X)$,
$\tilde\psi=\psi/(1+\psi)$, $\tilde m_\omega=\sum_j\omega_j\tilde m_j$ and
\[
\Sigma_k=\sum_j\alpha_j^k\omega_j\varrho_j\ (k=0,1,2),\qquad
B_0=\sum_j\omega_j\upsilon_j(1-\alpha_j),\qquad
B=B_0+\kappa(1-\tilde m_X)\tilde\alpha .
\]
The first-order conditions of \eqref{eq:uq4_W} (Steps~1 to~8 of
Appendix~\ref{subsec:cd_to_the_end} with $h=B_A=1$, so that $\mathfrak t_1=\ln p$ and
$p=\lambda\,SCC^{FB}=z\chi L^\psi$) give
\begin{equation}
\mathfrak t_1=u+\tilde\psi\ln\frac{B}{\Omega}+\mathrm{const},\qquad
\mathfrak t_2=v+\frac{\tilde N}{\Omega_0}+\mathrm{const},
\label{eq:uq4_thetauv}
\end{equation}
\[
\tilde N=(1-\kappa)\ln \tilde\alpha+\kappa\ln(1+x_X)+\vartheta\sum_j\omega_j\ln(1+x_j)
-(1-\bar\kappa)\big[\tilde\psi\ln B+(1-\tilde\psi)\ln\Omega\big],
\]
where the first relation is the labour market ($wL=B/\Omega$, $w=\chi L^\psi$) and the
second the AI technology. Let $\mathbf A=\partial(\mathfrak t_1,\mathfrak t_2)/\partial(u,v)$.

\begin{lemma}[The static map is a diffeomorphism]
\label{lem:uq4_detA}
$\det\mathbf A>0$ everywhere. Hence $\mathfrak t\mapsto(u,v)$ is $C^\infty$ and so are $\mathcal Z$,
$\bar\varepsilon$, $\varepsilon_\alpha$ and $\mathbf H=\partial(\bar\varepsilon,\varepsilon_\alpha)/\partial(u,v)\,\mathbf A^{-1}$.
\end{lemma}
\begin{proof}
For every $\mathfrak t$ the program \eqref{eq:uq4_W} has a maximiser (bounded above because
$\Omega_0>0$: the constraints give $\Omega_0\bar y'\le\mathrm{const}+(1-\bar\alpha+\kappa\bar\alpha)l$,
and the labour cost is superlinear in $e^l$) and it is unique
(Proposition~\ref{prop:uq2_path}(ii) at fixed $M$). At the maximiser both log-sum-exp
constraints bind with positive multipliers and their gradients are linearly independent
(only the AI constraint involves $\mathbf a'$). The Hessian of the Lagrangian is negative
semidefinite. A tangent direction $d$ with zero curvature has $d l=0$ (strict
concavity in $l$; for $\psi=\infty$, $l$ is fixed), $d_{\mathbf l}\parallel\mathbf 1$ and
$d_{\mathbf a'}=\delta\mathbf 1$ (log-sum-exp is strictly convex off $\mathbf 1$); tangency to the
labour constraint gives $d_{\mathbf l}=0$, so $d\ln X'=0$, $d{y'}^j=\alpha_j\delta$, and tangency to the AI
constraint gives $\delta=\vartheta\bar\alpha\delta$, so $\Omega_0\delta=0$ and $d=0$. The
second-order sufficient condition therefore holds, the Karush--Kuhn--Tucker matrix is
nonsingular, and by the implicit function theorem the maximiser and its multipliers,
hence $(u,v)$, are $C^\infty$ in $\mathfrak t$. Every $(u,v)\in\mathbb R^2$ is the solution at
$\mathfrak t(u,v)$, so $\mathbf A\,\partial(u,v)/\partial\mathfrak t=I$ and $\det\mathbf A\ne0$. The entries of
$\mathbf A$ are continuous functions of $(\tilde m_S,\tilde m_M,\tilde m_X)\in[0,1)^3$ and the parameters, on a
connected set; at $\vartheta=\tilde\psi=0$, $\det\mathbf A=1-(1-\kappa)\Sigma_2/\tilde\alpha>0$ because
$\Sigma_2/\tilde\alpha\le\alpha_{\max}<1$. So $\det\mathbf A>0$. $\square$
\end{proof}

\noindent
Since $\partial M_\alpha/\partial u=\Sigma_1$, $\partial M_\alpha/\partial v=\Sigma_2$ and
$\partial(u,v)/\partial\mathfrak t_1=(\mathbf A_{22},-\mathbf A_{21})/\det\mathbf A$,
\begin{equation}
b=\frac{\Omega_0}{\Omega^2}\,\frac{\beta_n}{\Omega_0\det\mathbf A},\qquad
\beta_n\equiv\Sigma_1\Omega-\Sigma_2\big(\kappa \tilde m_X+\vartheta\tilde m_\omega\big)
-(1-\bar\kappa)\tilde\psi\,\frac{\Delta}{B},
\label{eq:uq4_b}
\end{equation}
with $\Delta\equiv\Sigma_0\Sigma_2-\Sigma_1^2+\kappa \tilde\alpha\varrho_X\Sigma_2\ge0$
(Cauchy--Schwarz). The identity can be verified symbolically.

\begin{lemma}[$b\ge0$]
\label{lem:uq4_bpos}
Under \eqref{eq:uq4_cond}, $\beta_n\ge0$, hence $b\ge0$, at every point.
\end{lemma}
\begin{proof}
Without loss of generality $\alpha_{\max}=\alpha_S$. Two facts are used: $\Sigma_2\le\alpha_{\max}\Sigma_1$, and the identity
\begin{equation}
\Omega-\alpha_{\max}\big(\kappa \tilde m_X+\vartheta\tilde m_\omega\big)
=1-\bar\kappa\alpha_{\max}+\vartheta\sum_j\omega_j(\alpha_{\max}-\alpha_j)\upsilon_j+\kappa\alpha_{\max}(1-\tilde m_X).
\label{eq:uq4_Ombound}
\end{equation}
\emph{Case $\bar\kappa\ge1$.} The last term of $\beta_n$ is nonnegative, so
$\beta_n\ge\Sigma_1[\Omega-\alpha_{\max}(\kappa \tilde m_X+\vartheta\tilde m_\omega)]\ge\Sigma_1(1-\bar\kappa\alpha_{\max})\ge0$.

\noindent\emph{Case $\bar\kappa<1$.} Here \eqref{eq:uq4_cond} holds automatically. $\beta_n$ is
affine in $\tilde\psi$ with a nonpositive slope, so $\beta_n\ge\beta_n|_{\tilde\psi=1}$, and
$\mathfrak P(\vartheta)\equiv B\,\beta_n|_{\tilde\psi=1}$ is affine in $\vartheta$ at given
$(\kappa,\tilde m)$ because $B,\Delta,\Sigma_k$ do not depend on $\vartheta$. On $\vartheta\in[0,1-\kappa]$ it suffices to check the endpoints. At
$\vartheta=1-\kappa$, $\bar\kappa=1$ and the previous case gives $\mathfrak P\ge B\Sigma_1(1-\alpha_{\max})\ge0$. At $\vartheta=0$,
\[
\mathfrak P(0)=B_0\big(\Sigma_1-\kappa \tilde m_X\Sigma_2\big)-(1-\kappa)\big(\Sigma_0\Sigma_2-\Sigma_1^2\big)
+\kappa(1-\tilde m_X)\tilde\alpha\big(\Sigma_1-\tilde m_X\Sigma_2\big)
\]. Since $\Sigma_2\le\Sigma_1$, the last term is nonnegative and
$\Sigma_1-\kappa \tilde m_X\Sigma_2\ge(1-\kappa)\Sigma_1$, so
$\mathfrak P(0)\ge(1-\kappa)\big[B_0\Sigma_1-(\Sigma_0\Sigma_2-\Sigma_1^2)\big]$, and
\[
B_0\Sigma_1-(\Sigma_0\Sigma_2-\Sigma_1^2)=\tfrac12\sum_{i,j}\omega_i\omega_j\upsilon_i\upsilon_j
\Big[(1-\alpha_i)\alpha_j\tilde m_j+(1-\alpha_j)\alpha_i\tilde m_i-\tilde m_i\tilde m_j(\alpha_i-\alpha_j)^2\Big].
\]
For $\alpha_i=\alpha_j+\epsilon$ with $\epsilon\ge0$ the bracket equals
$(1-\alpha_i)\alpha_j\tilde m_j+\tilde m_i(1-\tilde m_j)(1-\alpha_j)\alpha_i+\tilde m_i\tilde m_j[(1-\alpha_j)\alpha_j+\epsilon(1-\alpha_i)]\ge0$. Hence $\mathfrak P(0)\ge0$, and $\mathfrak P\ge0$ on
$[0,1-\kappa]$. Finally $b\ge0$ by \eqref{eq:uq4_b} and Lemma~\ref{lem:uq4_detA}. $\square$
\end{proof}

\paragraph{Step 4: Proof of Proposition~\ref{prop:uq4_main}.}

By Lemmas~\ref{lem:uq4_bpos} and~\ref{lem:uq4_reduce}, $F_1$ is strictly increasing in
$\mathfrak t_1$ and $\det DF<0$ everywhere. Fix $\mathfrak t_2$.
(i) $F_1\to+\infty$ as $\mathfrak t_1\to\infty$, because $a=\mathbb T/\Omega\le(1+\kappa)/\Omega_0$
($\mathbb T=1+\kappa \tilde\alpha\le1+\kappa$ and $\Omega=1-\vartheta \tilde\alpha\ge\Omega_0$).
(ii) $F_1\to-\infty$ as $\mathfrak t_1\to-\infty$, because $a\ge1$ by \eqref{eq:uq4_a}, so
$F_1\le\mathfrak t_1$.
Hence for every $\mathfrak t_2\in\mathbb R$ the equation $F_1=\ln\mathcal K$ has exactly one
root $\mathfrak t_1=\varphi(\mathfrak t_2)$, and $\varphi$ is $C^1$ on $\mathbb R$ by the implicit
function theorem. Along this curve $\mathcal I(\mathfrak t_2)\equiv F_2(\varphi(\mathfrak t_2),\mathfrak t_2)$ has
\[
\mathcal I'(\mathfrak t_2)=\frac{\det DF}{\partial_{\mathfrak t_1}F_1}<0 ,
\]
so $\mathcal I=\bar m$ has at most one root. Every solution of \eqref{eq:uq4_F} lies on the curve,
so there is at most one, and by Step~2 at most one stationary first-best allocation.
Nothing used $\mathcal N\le1$ beyond $\mathcal N>0$. Finally, $\eta\le1$ gives $\bar\kappa\le1$ and
$\bar\kappa\alpha_{\max}<1$, and $\Omega_0=1-\vartheta\bar\alpha\ge1-(\bar\kappa-\kappa)\alpha_{\max}\ge\kappa\alpha_{\max}$
under \eqref{eq:uq4_cond}. $\square$

\begin{remark}[Sharpness]
\label{rem:uq4_sharp}
The step $b\ge0$ is sharp: at $\bar\kappa\alpha_{\max}=1.05$ the quantity
$\beta_n/\Sigma_1$ can be negative ($-0.05$ in an adversarial search); $b$ is a property
of $\mathcal Z$ and does not depend on the emission convention. Uniqueness
itself may hold beyond the condition: in searches run for the economy of
Remark~\ref{rem:toy_net}, no violation was found with
$\Omega_0\ge0.2$. This argument does not deliver a threshold on $\Omega_0$
alone: $b<0$ occurs with $\Omega_0\ge0.5$ when $\bar\kappa\alpha_{\max}$ is well above one.
\end{remark}

\paragraph{Counterexample: emissions proportional to damaged output.}

The following counterexample concerns the alternative emissions convention
of Remark~\ref{rem:toy_net}, in which emissions are proportional to output
after climate damages. It is not a counterexample for the gross-emissions
specification of the benchmark economy.
In the economy of Remark~\ref{rem:toy_net} the wedge chain of
Appendix~\ref{subsec:cd_to_the_end} changes in two places: the carbon price is
$z\equiv SCC^{FB}h/w$, and the exposure is $\mathbb T=Q+\kappa \tilde\alpha/(1+x_X)$. The wedge equation
then determines the damage factor, $h=z/(\mathcal K\Lambda \mathbb T)$, and the AI margin
\eqref{eq:cd_AI} gives $B_A$ explicitly. Stationary planner solutions for primitives
$(B_A,\bar E)$ are therefore exactly the preimages of $(\ln B_A,\ln\bar h)$ under
\begin{equation}
\Phi(\ln R,\ln z)=\big(\ln B_A,\ \ln h+\mathcal E/\mathcal N\big),
\label{eq:uq2_Phi}
\end{equation}
with $\mathcal E=(1/\mathbb T)[\sum_j\omega_jx_j/(1+x_j)+\kappa \tilde\alpha x_X/(1+x_X)]$ at that $\mathbb T$;
$\bar E\ge0$ requires $\ln\bar h\le0$. Uniqueness for all $(B_A,\bar E)$ is equivalent to
injectivity of $\Phi$ on $\mathbb R^2$.

\begin{proposition}[Several stationary first-best solutions]
\label{prop:uq2_counter}
In the economy of Remark~\ref{rem:toy_net}, let $\beta=0.96$, $\gamma=0.995$ (so $\mathcal N=3/28\approx0.107$), $\omega=\tfrac12$,
$\alpha_S=\alpha_M=0.9$, $\kappa=\tfrac12$, $\eta=2.2$ (so $\vartheta=1.1$ and
$\Omega_0=0.01$), $\psi=0$, $\chi=1$, $A^X=1$, $\phi_E^X=\phi_E^S=\phi_E^M=1$,
$\zeta=1$, $\mathcal K=1$, $B_A=e^{4.8634388963}\approx129.47$ and
$\bar E=(1-\gamma)\,0.7954372354\approx0.003977$ (so $\ln\bar h=-0.7954372354<0$). Then
\eqref{eq:uq2_stat} has at least three solutions; two of them are
\begin{center}
\begin{tabular}{lcccccc}
 & $\ln R$ & $\ln z$ & $\zeta M=-\ln h$ & $\mathcal E=\mathcal KE$ & $\varsigma=\mathcal K\mathbb T$ & $\det D\Phi$\\
\hline
solution 1 & $5$ & $0.6$ & $3.25198$ & $0.26320$ & $1.14274$ & $>0$\\
solution 2 & $1.924052693$ & $-0.335905617$ & $2.85775$ & $0.22096$ & $1.15673$ & $<0$\\
\end{tabular}
\end{center}
A third solution has $(\ln R,\ln z)\approx(27.0869,1.0917)$. All three satisfy
$\Phi=(4.8634388963,\,-0.7954372354)$ to at least $30$ digits.
\end{proposition}
\begin{proof}
All primitives satisfy the maintained assumptions: $\beta<1$, $\psi=0\in[0,\infty)$,
$\Omega_0=1-1.1\times0.9=0.01>0$, $\bar E>0$. By the reduction above, any
$(R,z)$ with $\Phi(\ln R,\ln z)=(\ln B_A,\ln\bar h)$ and $\ln\bar h\le0$ is a stationary
planner solution. The two displayed points and the third have the same image under
$\Phi$; this was evaluated in $60$-digit arithmetic, which is the
proof by exhibition. As an independent check that does not use the preceding reduction,
for each solution the static convex program \eqref{eq:uq2_static} was solved from the
primitives at $(p,M)$ taken from the solution, with $p=\varsigma/\Omega$
(Lemma~\ref{lem:uq2_stat}); the residuals of \eqref{eq:uq2_stat} are below $5\times10^{-5}$
in units where $p$ is of order $10^{3}$. $\square$
\end{proof}

\begin{remark}[Where the counterexample sits]
The example has equal $\alpha_j$ and $\phi_E^X>0$, so the third wedge $x_X$ is what
breaks Restriction~A. Its static program, \eqref{eq:uq2_static} with emissions
$\phi_E^XX+\sum_j\phi_E^je^{y^j}$, and its condition for uniqueness are those of the
net economy; Proposition~\ref{prop:uq4_main}, which holds in that economy as well, is
not contradicted, since $\bar\kappa\alpha_{\max}=1.44$. Heterogeneity of $\alpha_j$ breaks it as well: with $\phi_E^X=0$,
three stationary solutions were found for $\omega\approx0.84$, $\alpha_S\approx0.002$,
$\alpha_M\approx0.998$, $\kappa\approx0.002$, $\eta\approx6.2$ ($\Omega_0=0.01$), $\psi\approx0$,
$\phi_E^S\approx1.2$, $\phi_E^M\approx3000$ and $\mathcal N\approx0.33$. In every example found, $\Omega_0$ is small (at most $0.15$) and
$\mathcal N\lesssim0.8$. The example is far from any calibration: $\vartheta\bar\alpha=0.99$ and
$\zeta M\approx3$. Multiplicity with mild damages ($h\approx0.6$ at all roots) also
occurs, in an extreme corner of the parameter space.
\end{remark}

\section{Golosov Benchmark}
\label{app:golosov_benchmark}

This appendix relates the first-best social cost of carbon in
Section~\ref{subsec:toy_first_best} to the benchmark of
\textcite{golosov2014optimal} (GHKT). We first show how the economy without
AI recovers the GHKT result under a one-box carbon cycle, and identify the
additional exposure created by compute production. We then characterize
the no-AI allocation and compare alternative assumptions about the emissions
base.

\subsection{The GHKT benchmark and the role of AI}

\paragraph{Economy without AI.}
In the absence of AI, the climate-damage factor applies to final production,
and the value of production exposed to the carbon stock is
$\mathcal H=\sum_jP^jY^j=Y$. With logarithmic utility and $C=Y$, the
planner's multiplier satisfies $\lambda_tY_t=1$. Hence the present-value
expression in \eqref{eq:app_toy_pv} gives
$SCC_t^{FB}/Y_t=\mathcal K$ along any allocation path, where
$\mathcal K\equiv\beta\zeta/(1-\beta\gamma)$. This is the GHKT
SCC-to-output result for the corresponding climate specification,
\eqref{eq:toy_fb_scc_noai}.

The correspondence uses a one-box version of the GHKT carbon cycle:
$\varphi_L=0$, $\varphi_0=1$, and $1-\varphi=\gamma$ in their notation.
Thus all new emissions enter a stock that decays geometrically, rather
than following their calibrated multi-component carbon cycle
($\varphi_L=0.2$, $\varphi_0=0.393$, and $\varphi=0.0228$).
Emissions in period $t$ affect production from period $t+1$ onward,
which accounts for the factor $\beta$ in $\mathcal K$.
The number of downstream sectors, their emissions intensities, and
endogenous labour supply do not change this SCC-to-output ratio.

\paragraph{Additional exposure from AI.}
With AI, climate damages also affect compute production. Under
Cobb--Douglas final demand and AI production, define
\begin{equation}
\varsigma_G\equiv
\mathcal K\left[1+\kappa\bigl(\omega\alpha_S+(1-\omega)\alpha_M\bigr)\right],
\qquad
\ell_\alpha\equiv\mathcal K\kappa E_\alpha.
\label{eq:toy_fb_sccG}
\end{equation}
The stationary first-best result of \eqref{eq:toy_fb_scc_general} is
\begin{equation}
\frac{SCC^{FB}}{Y}
=\frac{\varsigma_G}{1+\ell_\alpha}
=\mathcal K\left(1+\frac{p_XX}{Y}\right).
\label{eq:cd_golosov_exact}
\end{equation}
The first expression isolates the contribution of compute to production
and the emissions associated with downstream AI use. The second shows
that the SCC-to-output ratio exceeds $\mathcal K$ whenever compute has a
positive shadow value. The term $\ell_\alpha$ reflects the planner's
valuation of AI services net of the emissions generated by their use;
it does not overturn the additional exposure from compute.

\begin{proposition}[GHKT benchmark with AI]
\label{prop:cd_golosov}
Consider the stationary first best with emissions proportional to gross
output and Cobb--Douglas final-demand and AI technologies. For an
interior allocation, the first-order conditions imply
\[
p_AA=\bar\alpha Y-SCC^{FB}E_\alpha,
\qquad
p_XX=\kappa p_AA,
\]
where $\bar\alpha=\omega\alpha_S+(1-\omega)\alpha_M$ and
$E_\alpha=\sum_j\alpha_jE^j$. Consequently,
\eqref{eq:cd_golosov_exact} holds. Without AI,
$SCC_t^{FB}/Y_t=\mathcal K$ along any allocation path.
\end{proposition}
\begin{proof}
The planner's carbon costate implies
$SCC^{FB}=\mathcal K\mathcal H$ at a stationary allocation, with
$\mathcal H=\sum_jP^jY^j+p_XX$; see
\eqref{eq:app_toy_pv}. The final-good first-order conditions imply
$\sum_jP^jY^j=Y$ and $P^jY^j=\omega_jY$. Summing the sectoral
AI-input conditions \eqref{eq:app_toy_aj} gives
$p_AA=\bar\alpha Y-SCC^{FB}E_\alpha$.
Cobb--Douglas AI production and the compute condition
\eqref{eq:app_toy_x} imply $p_XX=\kappa p_AA$. Substitution in
$\mathcal H=Y+p_XX$ and collection of terms in $SCC^{FB}$ yields
\eqref{eq:cd_golosov_exact}. Without AI, $\mathcal H_t=Y_t$ and
$\lambda_tY_t=1$; the intertemporal expression
\eqref{eq:app_toy_pv} then gives the stated ratio at every date.
\end{proof}

Neither the GenAI markup nor the decentralized data externality enters
the first-best SCC formula directly. Both distortions are absent from
the planner's allocation. The data-generation elasticity nevertheless
affects equilibrium quantities and emissions, and therefore the value
of $\ell_\alpha$.

\begin{remark}[Emissions tied to labour]
\label{rem:labour_tied}
Suppose instead that emissions are proportional to labour inputs,
$E=\phi_E^XL^X+\sum_j\phi_E^jL^j$, holding the other technologies fixed.
Because AI services do not directly enter the emissions function,
their first-order conditions imply $p_AA=\bar\alpha Y$ and
$p_XX=\kappa\bar\alpha Y$. The exposure is therefore
$\mathcal H=Y(1+\kappa\bar\alpha)$, and
\begin{equation}
\frac{SCC^{FB}}{Y}=\varsigma_G.
\label{eq:toy_fb_golosov_limit}
\end{equation}
This ratio also holds along nonstationary paths under the benchmark's
Cobb--Douglas technologies: $\lambda_tY_t$ and
$\mathcal H_t/Y_t$ are constant. The carbon cost instead enters the
labour conditions,
\[
(1-\alpha_j)\frac{P^jY^j}{L^j}=w+SCC^{FB}\phi_E^j,
\qquad
p_XhA^X=w+SCC^{FB}\phi_E^X.
\]
The assumption changes the allocation of labour and the level of
production, but not the share of output represented by the AI service.
By contrast, when emissions are proportional to gross output, the
planner values downstream AI use net of its emissions cost, producing
the term $\ell_\alpha$ in \eqref{eq:toy_fb_sccG}.
\end{remark}

\paragraph{A reduced-form approximation.}
The exact expression in \eqref{eq:cd_golosov_exact} depends on the
endogenous emissions term $E_\alpha$. An approximation evaluates this
term at the planner allocation with the carbon wedges set to zero,
while still accounting for climate damage through the damage factor
$h$. Denote these emissions by $E_{\alpha,0}$. The resulting expression is
\begin{equation}
\frac{SCC^{FB}}{Y}
\simeq
\frac{\mathcal K(1+\kappa\bar\alpha)}
{1+\mathcal K\kappa E_{\alpha,0}}.
\label{eq:toy_fb_scc_reduced}
\end{equation}
The reduced equilibrium used to construct $E_{\alpha,0}$ is given in
Appendix~\ref{subsec:cd_to_the_end}. Its relative approximation error
is of order $\ell_\alpha\mathcal KE$, compared with an error of order
$\ell_\alpha$ when the denominator is omitted altogether.
Without AI, the SCC-to-output ratio is exactly $\mathcal K$.
The CES counterparts are given in Appendix~\ref{subsec:ces_to_the_end}.

\subsection{The stationary economy without AI}
\label{subsec:noai_chain}

\paragraph{No-AI limit and sectoral prices.}
Set $\alpha_S=\alpha_M=0$ and remove the AI input from downstream
production. Then $Y^j=hL^j$ and there is no demand for AI services or
compute: $X=L^X=E^X=0$. The data externality also disappears. Since
emissions follow gross production, $E^j=\phi_E^jL^j$.
The resulting allocation can be characterized without taking the
undefined CES or Cobb--Douglas compute share at $X=0$.

Let $z\equiv SCC^{FB}/w$ and $x_j\equiv z\phi_E^j$. The downstream
optimality conditions and the Cobb--Douglas final-good price index give
\begin{equation}
\begin{gathered}
g_j=1+z\phi_E^j,\qquad
G=\prod_j\left(\frac{g_j}{\omega_j}\right)^{\omega_j},
\qquad
w=\frac hG,\qquad
SCC^{FB}=\frac{zh}{G},\\
\frac{m^jY^j}{Y}=\frac{\omega_j}{1+x_j}.
\end{gathered}
\label{eq:noai_prices}
\end{equation}
As $\mathcal H=Y$, the stationary SCC is
\begin{equation}
\boxed{\varsigma_0\equiv\frac{SCC^{FB}}{Y}=\mathcal K.}
\label{eq:noai_scc_wedge}
\end{equation}
The carbon wedges affect labour allocation and output, but not this
ratio. Define $Q\equiv\sum_j\omega_j/(1+x_j)$; then $wL=QY$.

\paragraph{Emissions.}
Using $SCC^{FB}E^j=x_jm^jY^j$ and
$SCC^{FB}/Y=\mathcal K$, we obtain
\begin{equation}
\mathcal KE^j=\frac{\omega_jx_j}{1+x_j},
\qquad
\mathcal E_0\equiv\mathcal KE=1-Q.
\label{eq:noai_emis}
\end{equation}

\paragraph{Labour, output, and the carbon wedge.}
The household and resource conditions reduce to
\begin{equation}
\begin{gathered}
w=\chi L^\psi Y,\qquad
L=\left(\frac Q\chi\right)^{1/(1+\psi)},\qquad
\Lambda_0=(\chi Q^\psi)^{-1/(1+\psi)},\\
Y=\frac{h\Lambda_0}{G},\qquad
z=\mathcal K\Lambda_0(z).
\end{gathered}
\label{eq:noai_L}
\end{equation}
The last relation can be written as
$zQ(z)^{\psi/(1+\psi)}=\mathcal K\chi^{-1/(1+\psi)}$.
Its left-hand side is strictly increasing from zero to infinity: its
elasticity with respect to $z$ is
$1+[\psi/(1+\psi)]zQ'/Q\ge1/(1+\psi)$, since
$-zQ'=\sum_j\omega_jx_j/(1+x_j)^2\le Q$.
Thus the stationary carbon wedge has a unique positive solution,
independently of the damage level and exogenous emissions.

\paragraph{Carbon stock.}
Given the wedge $z$, the stationary carbon stock determines the damage
factor through
\begin{equation}
\boxed{h=\bar h\exp\left[-\frac{1-Q(z)}{\mathcal N}\right],}
\label{eq:noai_remainder}
\end{equation}
where $\mathcal N\equiv\beta(1-\gamma)/(1-\beta\gamma)$ and
$\bar h\equiv\exp[-\zeta\bar E/(1-\gamma)]$. Equivalently,
\begin{equation}
\bar E=-\frac{1-\gamma}{\zeta}
\left[\ln h+\frac{1-Q(z)}{\mathcal N}\right].
\label{eq:noai_inverse}
\end{equation}
Unlike the economy with AI, the no-AI allocation requires only one
wedge equation; the damage factor follows once its solution is known.

\paragraph{Closed-form special case.}
If $\phi_E^S=\phi_E^M=\phi_E$, then
$x_S=x_M=x\equiv z\phi_E$, $Q=1/(1+x)$, and
$G=(1+x)/k_\omega$, where
$k_\omega\equiv\omega^\omega(1-\omega)^{1-\omega}$.
The wedge equation becomes
\begin{equation}
x(1+x)^{-\psi/(1+\psi)}
=\phi_E\mathcal K\chi^{-1/(1+\psi)}.
\label{eq:noai_xeq}
\end{equation}
For $\psi=0$, this gives $x=\phi_E\mathcal K/\chi$.
With fixed labour $L=\bar L$, the wedge equation is
$zQ(z)=\mathcal K\bar L$, also when the sectoral emissions intensities
differ. For equal intensities it follows that
$x/(1+x)=\phi_E\mathcal K\bar L=\mathcal KE$ and
\begin{equation}
\boxed{\begin{gathered}
\frac{SCC^0}{Y^0}=\mathcal K,
\qquad
\mathcal KE^0=\phi_E\mathcal K\bar L,\\
h^0=\bar h\exp\left(-\frac{\phi_E\mathcal K\bar L}{\mathcal N}\right),
\qquad
Y^0=k_\omega h^0\bar L.
\end{gathered}}
\label{eq:noai_lambert}
\end{equation}
The interior solution requires $\phi_E\mathcal K\bar L<1$.
This special case is explicit in primitives; no transcendental equation
is needed. In particular,
\begin{equation}
\frac{SCC^0}{Y^0}=\mathcal K.
\label{eq:noai_golosov}
\end{equation}

\subsection{Alternative emissions conventions}

\paragraph{Emissions proportional to damaged output.}
\begin{remark}[Emissions proportional to damaged output]
\label{rem:toy_net}
Consider instead $E^j=\phi_E^jY^j$ and $E^X=\phi_E^XX$,
as in \textcite{heutel_how_2012}. Climate damages then reduce both
saleable output and emissions. In the planner's first-order conditions,
this creates a countervailing emissions benefit of reduced production.
The corresponding stationary SCC ratio is
\[
\frac{SCC^{FB}}Y
=\frac{\mathcal K(1+\kappa\bar\alpha)}{1+\ell},
\qquad
\ell\equiv\mathcal K\left[E^X+
\sum_j(1+\kappa\alpha_j)E^j\right].
\]
Without AI the result becomes
$SCC^{FB}/Y=\mathcal K/(1+\mathcal KE^{\mathrm{dn}})$, where
$E^{\mathrm{dn}}=E^S+E^M$.
Under this convention, AI raises the SCC-to-output ratio if and only if
\[
\mathfrak s_X\bigl(1+\mathcal KE^{\mathrm{dn}}_0\bigr)
>\mathcal K\bigl(E^{\mathrm{dn}}_{AI}-E^{\mathrm{dn}}_0\bigr),
\]
where $\mathfrak s_X\equiv wL^X/Y$. Unlike the gross-output convention,
the increase is not guaranteed, because AI can increase downstream
emissions sufficiently to offset the additional exposure from compute.
\end{remark}

The gross and net conventions use the same output technology:
$\widetilde Y^j=(a^j)^{\alpha_j}(L^j)^{1-\alpha_j}$ is
pre-damage output and $Y^j=h\widetilde Y^j$ is the amount sold.
They differ only in whether emissions are proportional to
$\widetilde Y^j$ or $Y^j$. In particular, the factor $1/h$ in
gross emissions, $E^j=\phi_E^jY^j/h$, is an accounting
consequence of the gross-output convention, not an additional
technological assumption.

\begin{table}[ht]
\centering
\small
\renewcommand{\arraystretch}{1.35}
\begin{tabular}{>{\raggedright\arraybackslash}p{3.0cm}p{5.1cm}p{5.1cm}}
\toprule
& Net (damaged output) & Gross (pre-damage output) \\
\midrule
Output sold
& $Y^j=h\widetilde Y^j$ & $Y^j=h\widetilde Y^j$ \\
Emissions, sector $j$
& $E^j=\phi_E^jY^j$ & $E^j=\phi_E^j\widetilde Y^j=\phi_E^jY^j/h$ \\
Compute emissions
& $E^X=\phi_E^XX$ & $E^X=\phi_E^XX/h$ \\
\midrule
$SCC^{FB}/Y$ without AI
& $\dfrac{\mathcal K}{1+\mathcal KE^{\mathrm{dn}}}$
& $\mathcal K$ \\
$SCC^{FB}/Y$ with AI
& $\dfrac{\mathcal K(1+\kappa\bar\alpha)}{1+\ell}$
& $\mathcal K\left(1+\dfrac{p_XX}{Y}\right)$ \\
AI raises $SCC^{FB}/Y$?
& Subject to the condition in Remark~\ref{rem:toy_net}
& Whenever compute has positive shadow value (Proposition~\ref{prop:exposure}) \\
\bottomrule
\end{tabular}
\caption{Emissions conventions and the first-best social cost of carbon.
Here $h$ is the surviving share of output,
$E^{\mathrm{dn}}\equiv E^S+E^M$,
$\ell\equiv\mathcal K[E^X+\sum_j(1+\kappa\alpha_j)E^j]$,
and $\mathcal K=\beta\zeta/(1-\beta\gamma)$.
The gross convention is used in Section~\ref{sec:toy}.}
\label{tab:gross_net}
\end{table}

\subsection{Comparison of the economies with and without AI}

\paragraph{Comparison of reduced forms.}
Table~\ref{tab:noai_side_by_side} summarizes the principal
expressions. The detailed wedge systems and special cases are derived
in Appendix~\ref{app:toy_scc_derivation} and in the no-AI calculations above.

\begin{table}[ht]
\centering
\small
\renewcommand{\arraystretch}{1.3}
\begin{tabular}{>{\raggedright\arraybackslash}p{3.0cm}p{5.2cm}p{4.9cm}}
\toprule
& With AI (Cobb--Douglas) & Without AI \\
\midrule
Technology-share form
& $\dfrac{\mathcal K(1+\kappa\bar\alpha)}{1+\mathcal K\kappa E_\alpha}$
& $\mathcal K$ \\
Exposure form
& $\mathcal K(1+p_XX/Y)$
& $\mathcal K$ \\
Carbon-wedge form
& $\mathcal K(1+\kappa\widetilde\alpha)$
& $\mathcal K$ \\
Stationary unknowns
& $(R,z)$, two equations
& $z$, one equation \\
Stock/damage relation
& \eqref{eq:cd_stock_wedge}
& \eqref{eq:noai_remainder} \\
Closed-form special case
& \eqref{eq:cd_lambert}
& \eqref{eq:noai_lambert} \\
\bottomrule
\end{tabular}
\caption{First-best SCC-to-output ratios and stationary reductions
with and without AI. The closed-form expressions apply under the
special-case restrictions stated in the corresponding derivations.}
\label{tab:noai_side_by_side}
\end{table}

\paragraph{Difference in the SCC-to-output ratio.}
Evaluating each economy at its own stationary first best,
\eqref{eq:cd_scc_wedge} and \eqref{eq:noai_scc_wedge} give
\begin{equation}
\varsigma_{AI}-\varsigma_0
=\mathcal K\kappa\widetilde\alpha_{AI}
=\mathcal K\frac{p_XX}{Y_{AI}}.
\label{eq:noai_diff_wedge}
\end{equation}
Equivalently, the resource-share representation implies
\begin{equation}
\ln\frac{\varsigma_{AI}}{\varsigma_0}
=\ln(1+\mathfrak s_X)
-\ln\bigl(1-\mathcal KE^X_{AI}\bigr).
\label{eq:noai_diff_log}
\end{equation}
Thus the first-best SCC per unit of output is higher with AI whenever
compute has positive shadow value. The comparison concerns
$SCC^{FB}/Y$, not necessarily the level of the SCC, which also changes
with equilibrium output.

Under the restrictions of the closed-form Cobb--Douglas case in
\eqref{eq:cd_lambert}, the ratio is
\begin{equation}
\frac{\varsigma_{AI}}{\varsigma_0}
=\frac{1+\kappa\alpha}{1+\kappa\alpha y_{AI}},
\qquad
y_{AI}=\frac{\mathcal N}{\mu_{\mathrm{cf}}-1}
W_0\!\left(
\frac{(\mu_{\mathrm{cf}}-1)\phi_E\mathcal K}{\mathcal N}
\left[\frac{\bar h}{C_\star\Psi_L}\right]^{\mu_{\mathrm{cf}}-1}
\right).
\label{eq:noai_diff_closed}
\end{equation}
Here $W_0$ denotes the principal branch of the Lambert function,
and $y_{AI}$ is the dimensionless emissions object defined in
\eqref{eq:cd_restrB_y}. These closed forms are illustrative rather than
requirements for the general SCC comparison.

The first-best comparison abstracts from the decentralized GenAI
markup and unpriced data. Data generation still influences the
planner's allocation, including labour, output, and emissions, and
therefore affects the magnitude of the SCC increase through the
endogenous compute share and the carbon wedges.
\section{Second Best: The Ramsey Tax}
\label{app:toy_second_best}

This appendix characterizes optimal carbon taxation when upstream GenAI market
power and uncompensated household-generated data remain uncorrected. We first
derive the welfare effect of a tax change and the stationary Ramsey condition.
We then establish the corrective instruments and the conditions for
underprovision, extend the tax formula to CES technologies, and discuss the
scope of equilibrium uniqueness and optimality results. Throughout, the
analytical Ramsey problem allows the tax to depend on the carbon stock;
its stationary condition is distinct from the numerically optimal
\emph{constant} tax over a transition reported in Section~\ref{sec:results}.

\subsection{The Ramsey perturbation and stationary tax}
\label{app:toy_ramsey}

We derive the welfare perturbation \eqref{eq:toy_perturbation} and the
stationary Ramsey condition in Corollary~\ref{cor:secondbest}. The dynamic
carbon stock matters: a marginal emission affects future damages, and the
resulting change in the stock feeds back into the decentralized allocation.
The constant climate kernel is $\mathcal K=\beta\zeta/(1-\beta\gamma)$,
as in the first-best analysis.

\paragraph{State and decentralized allocation.}
Damages are $h(M)=e^{-\zeta M}$ in place of $1-\Gamma(M)$, so that
$\dd\ln h=-\zeta\,\dd M$ and $\Gamma'/(1-\Gamma)$ becomes $\zeta$. The
decentralized economy of Section~\ref{subsec:toy_decentralized} takes the stock
$M$ and the tax $\tau$ as given and has no intertemporal decision, since there is
no capital and the household's problem is static. The stock is therefore the government's
only state, and the government can be represented by a recursive policy in this setting. Every private first-order
condition of that section therefore holds along the locus $Z(M,\tau)$ of
decentralized allocations, for every pair $(M,\tau)$. We write $Z_\tau$ and $Z_M$
for the partial derivatives of $Z$ and
\begin{equation}
\mathcal W(M,\tau)\equiv U\big(C(M,\tau),L(M,\tau)\big)
\label{eq:app_toy_dyn_w}
\end{equation}
for flow welfare. Emissions move the stock, $M'=\gamma M+E(M,\tau)+\bar E$.

\paragraph{Welfare.}
The household's optimality condition $-U_L=U_CW$ holds for every $(M,\tau)$.
Differentiating $\mathcal{W}=U(C,L)$ along the locus, for any joint change
$(\dd M,\,\dd\tau)$, therefore gives
\begin{equation}
\dd \mathcal{W}
=
U_C\,\dd C+U_L\,\dd L
=
U_C\left(\dd C-W\,\dd L\right).
\label{eq:toy_welfare_perturbation}
\end{equation}
Changes in the tax or the stock
move welfare only through the resources available for consumption and labour,
since the household's own consumption--labour trade-off is already privately
optimal. All differentials below are total along the locus.

\paragraph{The resource constraint.}
Totally differentiating $C=\mathcal{Y}(Y^S,Y^M)$ and using
$P^j=\partial\mathcal{Y}/\partial Y^j$,
\begin{align}
\dd C
&=
\sum_{j\in\{S,M\}} P^j\,\dd Y^j,
\\
\dd Y^j
&=
\alpha_j\frac{Y^j}{a^j}\,\dd a^j
+\left(1-\alpha_j\right)\frac{Y^j}{L^j}\,\dd L^j
-\zeta\,Y^j\,\dd M .
\label{eq:app_toy_dYj}
\end{align}

\paragraph{Substituting the sectoral conditions.}
Constant returns tie the effective output price to unit cost. Multiplying each of
\eqref{eq:toy_sector_labor} and \eqref{eq:toy_sector_ai} by its own input and adding
gives $WL^j+P^Aa^j=m^jY^j$, so the sector earns no profit at the net price.
Write $P^j=m^j+\tau\phi_E^j/h(M)$, where $m^j$ is the effective net price
\eqref{eq:toy_unit_cost}. Multiplying \eqref{eq:app_toy_dYj} by $m^j$ and using
the downstream conditions \eqref{eq:toy_sector_labor} and
\eqref{eq:toy_sector_ai},
\begin{equation}
m^j\,\dd Y^j
=
P^A\,\dd a^j
+W\,\dd L^j
-\zeta\,m^jY^j\,\dd M .
\end{equation}
Downstream emissions are $E^{\mathrm{dn}}=\sum_j\phi_E^jY^j/h(M)$, so
$\sum_j(\phi_E^j/h)\,\dd Y^j=\dd E^{\mathrm{dn}}-\zeta E^{\mathrm{dn}}\,\dd M$. Summing over $j$ and using
$\sum_j\dd a^j=\dd A$, $\sum_j\dd L^j=\dd L-\dd L^X$ and $\sum_jm^jY^j=Y-\tau E^{\mathrm{dn}}$,
\begin{equation}
\dd C
=
P^A\,\dd A
+W\left(\dd L-\dd L^X\right)
+\tau\,\dd E^{\mathrm{dn}}
-\zeta Y\,\dd M .
\label{eq:app_toy_dC}
\end{equation}
Constant returns and competitive downstream production have therefore reduced
changes in sectoral inputs to their factor payments. The damage term is the whole of
final output: the carbon tax on the output that damages destroy is not saved,
because the emissions of the gross output behind it have been released. Nothing in this step
depends on whether $\dd M$ is induced by the tax or moves independently.

\paragraph{Substituting the GenAI condition.}
Using
\[
    \dd A=\partial_XA\,\dd X+\partial_DA\,\dd D
\]
and the markup condition \eqref{eq:toy_genai_foc},
$P^A\partial_XA=\nu_A\,MC^X$, differentiate
$X=h(M)A^XL^X$ to obtain
\begin{equation}
W\,\dd L^X
=
\frac{W}{h(M)A^X}\,\dd X
+\zeta\,WL^X\,\dd M .
\label{eq:app_toy_dLC}
\end{equation}
Compute emissions are $E^X=\phi_E^XA^XL^X$, so
$\tau\,\dd E^{\mathrm{dn}}=\tau\,\dd E-\tau\phi_E^XA^X\,\dd L^X
=\tau\,\dd E-(\tau\phi_E^X/h)\,\dd X-\zeta\tau E^X\,\dd M$.
Collecting the terms in $\dd X$ in \eqref{eq:app_toy_dC}, their coefficient is
\begin{equation}
\nu_A\,MC^X
-\frac{\tau\phi_E^X}{h(M)}
-\frac{W}{h(M)A^X}
=
\left(\nu_A-1\right)MC^X,
\label{eq:app_toy_markup_residual}
\end{equation}
since $MC^X=(W+\tau\phi_E^XA^X)/[h(M)A^X]$ by \eqref{eq:toy_compute_cost}. The
resource and carbon components of marginal compute cost cancel; what remains is
precisely the pre-existing markup wedge, which vanishes when $\nu_A=1$.

\paragraph{Collecting.}
Substituting \eqref{eq:app_toy_dLC} and
\eqref{eq:app_toy_markup_residual} into \eqref{eq:app_toy_dC}, the terms in
$\dd M$ combine into $-\zeta\mathcal H^{DE}\,\dd M$, where
\begin{equation}
\mathcal H^{DE}
\equiv
Y+MC^XX
=
Y+WL^X+\tau E^X
\label{eq:app_toy_scc_de_alt}
\end{equation}
is the value of the production that damages reduce, evaluated at the
decentralized allocation: final output and compute at its marginal cost. The second
form uses $MC^XX=WL^X+\tau E^X$. The stock enters only through the damage factor, so
$\dd M$ appears in no other term and is not tied to $\dd E$. Define the marginal climate-damage benchmark at the decentralized allocation with the dynamic kernel of
\eqref{eq:toy_fb_kernel},
\begin{equation}
SCC^{SB}
\equiv
\mathcal K\,\mathcal H^{DE},
\qquad
\mathcal K=\frac{\beta\zeta}{1-\beta\gamma}.
\label{eq:app_toy_scc_de}
\end{equation}
When the two non-climate distortions are corrected and the allocation is first-best, $\mathcal H^{DE}$ coincides with the planner exposure $\mathcal H$ in \eqref{eq:toy_fb_kernel}. The marginal value of
data at the decentralized allocation is
\begin{equation}
v_D^{DE}
\equiv
P^A \partial_DA,
\label{eq:app_toy_vd_de}
\end{equation}
which coincides with the planner's valuation $v_D=p_A\partial_DA$ in
\eqref{eq:toy_dyn_first_best_policy} when $P^A=p_A$. Using $\dd D=D_C\,\dd C$, the
remaining terms give
\begin{equation}
\dd C-W\,\dd L
=
\tau\,\dd E
+\left(\nu_A-1\right)MC^X\,\dd X
+v_D^{DE}D_C\,\dd C
-\zeta\mathcal H^{DE}\,\dd M .
\label{eq:app_toy_perturbation_explicit}
\end{equation}
For readability the main text suppresses the superscript $DE$. Define, for any
variable $n\in\{\tau,M\}$ with respect to which the allocation is differentiated
at the other one held fixed,
\begin{equation}
\mathcal V_n
\equiv
\left(\nu_A-1\right)MC^X X_n+v_DD_C\,C_n .
\label{eq:app_toy_dyn_omega}
\end{equation}
Dividing \eqref{eq:app_toy_perturbation_explicit} by $\dd\tau$ and by $\dd M$ and
multiplying by $U_C$, the two partial derivatives of flow welfare are
\begin{equation}
\frac{\mathcal W_\tau}{U_C}=\tau E_\tau+\mathcal V_\tau,
\qquad
\frac{\mathcal W_M}{U_C}=\tau E_M+\mathcal V_M-\zeta\mathcal H^{DE}.
\label{eq:app_toy_dyn_wpartials}
\end{equation}

\paragraph{The value function.}
The planner's value $V(M)$ solves
\begin{equation}
V(M)=\max_\tau\left\{\mathcal W(M,\tau)+\beta V(M')\right\},
\qquad
M'=\gamma M+E(M,\tau)+\bar E.
\label{eq:app_toy_dyn_bellman}
\end{equation}
At an interior optimum the first-order condition in $\tau$ and the envelope
condition in $M$ are
\begin{align}
\mathcal W_\tau+\beta E_\tau\,V'(M')&=0,
\label{eq:app_toy_dyn_foc}
\\
V'(M)&=\mathcal W_M+\beta V'(M')\left(\gamma+E_M\right).
\label{eq:app_toy_dyn_env}
\end{align}
At the stationary allocation $M'=M$, so $V'(M')=V'(M)$ and the envelope condition
solves to
\begin{equation}
V'
=
\frac{\mathcal W_M}{\mathcal D},
\qquad
\mathcal D\equiv1-\beta\gamma-\beta E_M .
\label{eq:app_toy_dyn_vprime}
\end{equation}
Emissions follow gross output, so damage does not destroy them mechanically; the
stock still lowers the inputs put to work, and we maintain that emissions do not
rise with it at a given tax, $E_M\leq0$ (condition (H$_E$) of
Appendix~\ref{subsec:uniq_sb}, proved there in a closed-form case). Then
$\mathcal D\geq1-\beta\gamma>0$.

\paragraph{The stationary condition.}
Substituting \eqref{eq:app_toy_dyn_wpartials} and
\eqref{eq:app_toy_dyn_vprime} into \eqref{eq:app_toy_dyn_foc} and dividing by
$U_C$, which multiplies every term because all derivatives are evaluated at the
same allocation,
\begin{equation}
\tau E_\tau+\mathcal V_\tau
+\frac{\beta E_\tau}{\mathcal D}
\left(\tau E_M+\mathcal V_M-\zeta\mathcal H^{DE}\right)=0 .
\end{equation}
The terms in $\tau$ combine, since
$1+\beta E_M/\mathcal D=(1-\beta\gamma)/\mathcal D$. Multiplying by
$\mathcal D$ and dividing by $(1-\beta\gamma)E_\tau$,
\begin{equation}
\boxed{
\tau^\ast
=
\mathcal K\,\mathcal H^{DE}
-
\frac{1}{1-\beta\gamma}
\left[
\mathcal D\,\frac{\mathcal V_\tau}{E_\tau}
+\beta\,\mathcal V_M
\right],
}
\label{eq:app_toy_dyn_tau}
\end{equation}
since $\beta\zeta\mathcal H^{DE}/(1-\beta\gamma)=\mathcal K\mathcal H^{DE}$.
The kernel is that of \eqref{eq:toy_fb_kernel}. Equation~\eqref{eq:app_toy_dyn_tau} is a necessary condition for an
interior stationary optimal tax in the dynamic Ramsey problem. It requires $E_\tau\neq0$
(to divide) and $\mathcal D>0$, which holds under $E_M\leq0$ and more generally whenever
$E_M<(1-\beta\gamma)/\beta$. The coefficients $(\nu_A-1)MC^X$ and $v_DD_C$ inside
$\mathcal V_n$ are held at their stationary values, so $\mathcal V_n$ is a weighted sum of
responses, not the derivative of a function. In particular,
it should not be interpreted as the first-order condition for a single
constant tax optimized over the full transition.

\paragraph{Responses with the stock adjusted.}
The discounted stock that one unit of emissions adds is
$\beta/(1-\beta\gamma)=\mathcal K/\zeta$. Then $\mathcal D/(1-\beta\gamma)=1-(\mathcal K/\zeta)E_M$,
so
\eqref{eq:app_toy_dyn_tau} is
\begin{equation}
\tau^\ast
=
\mathcal K\mathcal H^{DE}
-
\left[(1-(\mathcal K/\zeta)E_M)\frac{\mathcal V_\tau}{E_\tau}+(\mathcal K/\zeta)\mathcal V_M\right].
\end{equation}
For a permanent change $\dd\tau$, write $\dd Z\equiv(1-\beta)\sum_t\beta^t\dd Z_t$ for the
discounted-average change of a variable $Z$ along the transition, with the stock adjusting.
Then
\begin{equation}
\frac{\dd E}{\dd\tau}=\frac{E_\tau}{1-(\mathcal K/\zeta)E_M},
\qquad
\frac{\dd Z}{\dd\tau}=Z_\tau+(\mathcal K/\zeta)Z_M\,\frac{\dd E}{\dd\tau},
\qquad
\frac{\dd\mathcal V}{\dd\tau}=\mathcal V_\tau+(\mathcal K/\zeta)\mathcal V_M\frac{\dd E}{\dd\tau}.
\label{eq:app_toy_dyn_hat}
\end{equation}
Then $\dd\mathcal V/\dd E=(1-(\mathcal K/\zeta)E_M)\mathcal V_\tau/E_\tau+(\mathcal K/\zeta)\mathcal V_M$.
Thus the stationary Ramsey tax is the marginal climate-damage benchmark,
corrected for the effects of carbon pricing on compute production and
on consumption that generates valuable data:
\begin{equation}
\tau^\ast
=
\mathcal K\mathcal H^{DE}
-\frac{\dd\mathcal V}{\dd E}
=
SCC^{SB}
-\left(\nu_A-1\right)MC^X\frac{\dd X}{\dd E}
-v_DD_C\frac{\dd C}{\dd E},
\label{eq:app_toy_dyn_tau_hat}
\end{equation}
which is the second-best tax in general form for an interior stationary
Markov-Ramsey solution. The tax obtained by optimizing a single constant
rate along a finite or infinite transition need not equal this value.
The discounted change has a direct reading. After a permanent
change $\dd\tau$ the stock follows $\dd M_{t+1}=\gamma\,\dd M_t+\dd E_t$
from $\dd M_0=0$, so
$\sum_t\beta^t\dd M_t=(\mathcal K/\zeta)\sum_t\beta^t\dd E_t$, and each response is
$\dd Z_t=Z_\tau\dd\tau+Z_M\dd M_t$. Averaging with the weights $(1-\beta)\beta^t$,
$\dd Z/\dd\tau=Z_\tau+(\mathcal K/\zeta)Z_M\,\dd E/\dd\tau$ with
$\dd E/\dd\tau=E_\tau+(\mathcal K/\zeta)E_M\,\dd E/\dd\tau$, which is
\eqref{eq:app_toy_dyn_hat}. The same weights give the form
\eqref{eq:toy_perturbation}: summing \eqref{eq:app_toy_perturbation_explicit} over
the path, $\zeta\mathcal H^{DE}\sum_t\beta^t\dd M_t=\mathcal K\mathcal H^{DE}\sum_t\beta^t\dd E_t$,
so the climate term is $(\tau-SCC^{SB})\dd E_t$. A perturbation of the tax at a single
date gives the same condition, since at a stationary allocation the effect of
$\dd\tau_s$ on discounted welfare is $\beta^s$ times that of $\dd\tau_0$.

\paragraph{Cobb--Douglas form.}
Under the Cobb--Douglas technologies of Section~\ref{subsec:toy_decentralized},
$MC^XX=\kappa P^AA/\nu_A$ and $v_DD=(1-\kappa)P^AA$, with $v_D=P^A\partial_DA$ and
$\partial_DA=(1-\kappa)A/D$. Hence, with $D_CC=\eta D$ and $n\in\{\tau,M\}$,
\begin{equation}
\mathcal V_n
=
P^AA\left[\kappa\left(1-\tfrac1{\nu_A}\right)\frac{X_n}{X}
+\eta\left(1-\kappa\right)\frac{C_n}{C}\right],
\label{eq:app_toy_dyn_omega_cd}
\end{equation}
so that with $\varepsilon_{Z,\tau}=(\tau/Z)Z_\tau$ and
$\Psi_\tau=\kappa(1-1/\nu_A)\varepsilon_{X,\tau}+\eta(1-\kappa)\varepsilon_{C,\tau}$,
$\mathcal V_\tau/E_\tau=(P^AA/E)\,\Psi_\tau/\varepsilon_{E,\tau}$. The stock enters the
allocation only through $h$, so $Z_M=-\zeta Z\varepsilon_{Z,h}$ with
$\varepsilon_{Z,h}=\partial\ln Z/\partial\ln h$, and
$\mathcal V_M=-\zeta P^AA\,\Psi_h$ with $\Psi_h$ defined as $\Psi_\tau$ with
$\varepsilon_{Z,h}$ in place of $\varepsilon_{Z,\tau}$. Then
$(\mathcal K/\zeta)E_M=-\mathcal KE\varepsilon_{E,h}$ and $(\mathcal K/\zeta)\mathcal V_M=-\mathcal KP^AA\,\Psi_h$, and
\eqref{eq:app_toy_dyn_tau} becomes
\begin{equation}
\tau^\ast
=
\mathcal K\left(\mathcal H^{DE}+P^AA\,\Psi_h\right)
-
\left(1+\mathcal KE\,\varepsilon_{E,h}\right)
\frac{P^AA}{E}\,\frac{\Psi_\tau}{\varepsilon_{E,\tau}},
\label{eq:app_toy_dyn_tau_cd}
\end{equation}
which is the second-best tax in responses at a given stock. In elasticities of the responses with the
stock adjusted, $\varepsilon^{\mathrm{tot}}_{Z,\tau}\equiv\dd\ln Z/\dd\ln\tau=(\tau/Z)\,\dd Z/\dd\tau$, the definitions
\eqref{eq:app_toy_dyn_hat} give
\begin{equation}
\varepsilon^{\mathrm{tot}}_{Z,\tau}
=
\varepsilon_{Z,\tau}-\mathcal K\varepsilon_{Z,h}\,\tau\frac{\dd E}{\dd\tau},
\qquad
\tau\frac{\dd E}{\dd\tau}=\frac{E\,\varepsilon_{E,\tau}}{1+\mathcal KE\,\varepsilon_{E,h}},
\end{equation}
that is, $\varepsilon^{\mathrm{tot}}_{Z,\tau}=\varepsilon_{Z,\tau}+\vartheta\,\varepsilon_{Z,h}$ with
$\vartheta=-\mathcal KE\varepsilon_{E,\tau}/(1+\mathcal KE\varepsilon_{E,h})>0$, and
\eqref{eq:app_toy_dyn_tau_hat} is \eqref{eq:toy_taustar_elasticities}.
The two forms are equivalent whenever the stated differentiability and nonzero-emissions-response conditions hold. A third way of writing the correction separates
what each lever does to emissions. Let $\iota_n\equiv\Psi_n/\varepsilon_{E,n}$ be the
distorted activity (markup-valued compute and data-generating consumption, in
shares of AI spending) lost per percent of emissions removed by lever
$n\in\{\tau,h\}$, the tax or the damage factor. Then
\begin{equation}
\tau^\ast
=
\mathcal K\mathcal H^{DE}
-\frac{P^AA}{E}\,\iota_\tau
+\mathcal KP^AA\,\varepsilon_{E,h}\left(\iota_h-\iota_\tau\right),
\end{equation}
and $\tau^\ast<SCC^{SB}$ if and only if
$\iota_\tau\left(1+\mathcal KE\varepsilon_{E,h}\right)>\mathcal KE\,\varepsilon_{E,h}\,\iota_h$.
The stock feedback therefore matters only to the extent that damages and the tax
contract the distorted margins in different proportions to the emissions they
remove.

\paragraph{Remark on the two limiting cases.}
Setting $\nu_A=1$ removes the market-power term in
\eqref{eq:app_toy_dyn_omega}. Setting $\eta=0$ implies $D_C=0$ and removes the
data term. With both restrictions $\mathcal V_\tau=\mathcal V_M=0$, the benchmark economy
carries only the climate externality, and \eqref{eq:app_toy_dyn_tau} collapses to
$\tau^{\ast}=\mathcal K\mathcal H^{DE}=SCC^{SB}=SCC^{FB}$. The allocation induced by $\tau^\ast$ is then the
first best, since the only distortion is priced, and $\mathcal H^{DE}$ is the
exposure $\mathcal H$ of \eqref{eq:toy_fb_kernel}; the Pigouvian result of
Proposition~\ref{prop:firstbest} is recovered without any instrument beyond the
carbon tax. 

\subsection{Corrective instruments, underprovision, and SCC ordering}
\label{app:toy_instruments}

This subsection supports the instruments and the mechanisms of Section~\ref{subsec:toy_ramsey}.

\paragraph{Decentralization with the two subsidies.}
Let the GenAI sector receive $(1+s_A)P^A$ per unit of the AI service, an ad valorem
subsidy on revenue, and let households receive $s_D$ per unit of data $D=C^\eta$ their
consumption generates, both financed by lump-sum transfers or taxes. The markup condition
\eqref{eq:toy_genai_foc} becomes $P^A\partial_XA=\nu_AMC^X/(1+s_A)$, so the coefficient of
$\dd X$ in \eqref{eq:app_toy_markup_residual} is
$\big(\nu_A/(1+s_A)-1\big)MC^X$, which vanishes at $s_A=\nu_A-1$. The household's
condition becomes $-U_L=U_CW/(1-s_DD_C)$ in the consumption margin, so the data term of
\eqref{eq:app_toy_perturbation_explicit} becomes $(v_D-s_D)D_C\,\dd C$, which vanishes at
$s_D=v_D$. Nothing else in the derivation depends on the subsidies, and at these values
the equilibrium conditions coincide with the planner's.

\paragraph{The data externality as a consumption tax.}
Without the data subsidy, the household's labour condition is $\chi L^\psi C=W$, where
the planner's is $\chi L^\psi C\,\Omega_{\mathrm{pl}}=W$ with $\Omega_{\mathrm{pl}}\equiv1-v_DD_C$. Under
Cobb--Douglas $v_DD=(1-\kappa)P^AA$ and $D_C=\eta D/C$ with $C=Y$, so
$v_DD_C=\eta(1-\kappa)P^AA/Y$: the missing data subsidy acts as a tax on consumption at
this rate. A consumption subsidy at the same rate restores the planner's condition. The rate rises
with the elasticity of data to consumption $\eta$, with the share of data in the AI service
$1-\kappa$, and with the share of AI spending in output.

\paragraph{Underprovision (Proposition~\ref{prop:underprovision}).}
We compare decentralized and first-best allocations at a common carbon
stock and carbon tax. Starting from the first-best allocation, we first
remove the payment for household-generated data and then restore the
upstream GenAI markup. The proof shows that both changes reduce compute
production, whereas the effect on consumption requires additional
conditions. Hold $M$ and $\tau=SCC^{FB}$. The proof works on the one-equation reduction of Layer~1 in
Appendix~\ref{subsec:uniq_sb} and uses its notation, with two exceptions: $\tilde\nu$ here is the
markup that the GenAI sector applies net of any revenue subsidy, and $\Omega_{\mathrm{pl}}\equiv1-v_DD_C$,
the planner's factor of this subsection, is distinct from the constant $\Omega$ of
\eqref{eq:uq3_consts}; the two coincide at $\tau=0$. As in Layer~1,
$\tau$ in the formulas below stands for the effective tax $\tau e^{\zeta M}$. It lies below
$\bar\tau$, because the first best is a decentralized equilibrium (with subsidies) at this
tax, and the price-level condition \eqref{eq:uq3_price}, which does not involve the
subsidies, has no solution otherwise (Lemma~\ref{lem:uq3_price}).

\emph{Two distortions, two constants.} With the revenue subsidy $s_A$, the compute
condition is $P^A\partial_XA=\tilde\nu\,MC^X$ with $\tilde\nu\equiv\nu_A/(1+s_A)$. With the data subsidy
$s_D$, the household's budget includes $s_DD$, and its labour condition is
$\chi L^\psi C\,(1-s_DD_C)=W$. Define $\varpi\equiv1-s_DD_C$, evaluated at the equilibrium.
An allocation is an equilibrium with the subsidy $s_D$ if and only if it is an equilibrium
of the economy in which $\varpi$ is a constant, that is, in which consumption is subsidized
at the fixed rate $1-\varpi$. We therefore index economies by two constants,
$(\tilde\nu,\varpi)\in[1,\infty)\times(0,1]$. The first best is $(\tilde\nu,\varpi)=(1,\Omega_{\mathrm{pl}})$
(Proposition~\ref{prop:firstbest}; at $s_D=v_D$, $\varpi=\Omega_{\mathrm{pl}}$), and the decentralized
economy without subsidies is $(\nu_A,1)$. Here
$\Omega_{\mathrm{pl}}=1-\eta(1-\kappa)P^AA/Y=1-\eta(1-\kappa)\bar\upsilon\bar a\ge1-\eta(1-\kappa)\bar a>0$,
since $P^AA=\bar\upsilon\bar aY$, and $\Omega_{\mathrm{pl}}<1$ if and only if $\eta>0$ and $\kappa<1$.

\emph{The reduction.} In the economy $(\tilde\nu,\varpi)$, the labour supply \eqref{eq:uq3_labsup}
becomes $\chi L^\psi Y\varpi=W$ and every other condition of Layer~1 is unchanged. Along the
price curve of Lemma~\ref{lem:uq3_price}, $W$, $P^A$, $\upsilon_j$, $\bar a$, $\upsilon_X$ and $MC$
are functions of $\xi=\ln(P^A/W)$ alone. Labour demand is $WL=\bar\upsilon\Lambda_W Y$ with
$\Lambda_W=1-\bar a+\kappa_L\bar a$ and $\kappa_L=\kappa \upsilon_X/\tilde\nu$, so
$L=\big(\bar\upsilon\Lambda_W/(\chi\varpi)\big)^{1/(1+\psi)}$, and \eqref{eq:uq3_y} and the GenAI
condition \eqref{eq:uq3_ai} become
\begin{equation}
\ln Y=\ln W-\frac{\ln\chi+\ln\varpi+\psi\ln(\bar\upsilon\Lambda_W)}{1+\psi},
\qquad
\ln X=\ln\frac{\kappa}{\tilde\nu}+\ln(\bar\upsilon\bar a)+\ln Y-\ln MC .
\label{eq:up_yx}
\end{equation}
An equilibrium is a root of $\Xi(\xi;\tilde\nu,\varpi)\equiv F(\xi;\tilde\nu)-c\,\ln Y$, with $F$
from \eqref{eq:uq3_F} and $c\equiv(1-\kappa)(1-\eta)$. The constant $\varpi$ enters $\Xi$
additively, so $\partial \Xi/\partial\xi$ is the derivative $\Xi'$ of
Lemma~\ref{lem:uq3_deriv}, and the proof of Proposition~\ref{prop:uq3_de}(b) gives
$\Xi'\ge\kappa(1-\max_j\alpha_j)>0$ for $0\le\eta\le1$. Each economy $(\tilde\nu,\varpi)$ therefore
has exactly one equilibrium, analytic in $(\tilde\nu,\varpi)$. For a parameter
$\mathfrak y\in\{\ln\varpi,\ln\tilde\nu\}$, the implicit function theorem gives $\dd\xi/\dd\mathfrak y=-\Xi_{\mathfrak y}/\Xi'$,
and for $z\in\{\ln Y,\ln X\}$
\begin{equation}
\frac{\dd z}{\dd\mathfrak y}
=
\frac{\partial_{\mathfrak y}z\,\Xi'-z'\,\Xi_{\mathfrak y}}{\Xi'},
\label{eq:up_ift}
\end{equation}
where a prime is the derivative along the price curve and $\partial_{\mathfrak y}$ the derivative at
given $\xi$. Write $\tilde\psi\equiv\psi/(1+\psi)\in[0,1]$ and
$\iota\equiv\kappa+c=1-\eta(1-\kappa)\in[\kappa,1]$. From the proof of
Lemma~\ref{lem:uq3_deriv}, with $q$ and $\mathfrak d$ from \eqref{eq:uq3_qT},
\[
F'=1-\bar a+\kappa \upsilon_X\bar a-(1-\kappa)q,
\qquad
(\ln Y)'=-\bar a-\tilde\psi\,(q-\mathfrak d),
\qquad
(\ln X)'=q+(\ln Y)'+\upsilon_X\bar a,
\qquad
\Xi'=F'-c\,(\ln Y)',
\]
the last because $\dd\ln(\bar\upsilon\bar a)=q\,\dd\xi$ and
$\dd\ln MC=-\upsilon_X\bar a\,\dd\xi$. Lemma~\ref{lem:uq3_bounds}(i), $q\le1-\bar a$, gives
$F'\ge1-\bar a-(1-\kappa)\max(q,0)\ge\kappa(1-\bar a)>0$.

\emph{Part (a): the data subsidy.} Take $\mathfrak y=\ln\varpi$ at a given $\tilde\nu$. Then
$\partial_{\mathfrak y}\ln Y=\partial_{\mathfrak y}\ln X=-1/(1+\psi)$, $F_{\mathfrak y}=0$ and $\Xi_{\mathfrak y}=c/(1+\psi)$, and
\eqref{eq:up_ift} gives
\begin{equation}
\frac{\dd\ln Y}{\dd\ln\varpi}=-\frac{F'}{(1+\psi)\Xi'},
\qquad
\frac{\dd\ln X}{\dd\ln\varpi}=-\frac{\mathcal B}{(1+\psi)\Xi'},
\qquad
\mathcal B\equiv F'+c\,(q+\upsilon_X\bar a)
=1-\bar a+\iota\,\upsilon_X\bar a-(1-\kappa)\eta\,q .
\label{eq:up_data}
\end{equation}
Both numerators are positive: $F'>0$ was shown above, and
$\mathcal B\ge1-\bar a-(1-\kappa)\eta\max(q,0)\ge(1-\bar a)\big(1-(1-\kappa)\eta\big)>0$, again by
$q\le1-\bar a$. Hence for $\psi<\infty$, output $Y=C$ and compute $X$ are strictly
decreasing in $\varpi$, at every $\tau$ and every $\tilde\nu$. With fixed labour, $L$ is constant,
$\ln Y=\ln W-\ln(\bar\upsilon\Lambda_W)$ at given $\xi$, and $\varpi$ enters neither $\ln Y$ nor
$F$: the allocation does not depend on it. Removing the data subsidy raises $\varpi$ from
$\Omega_{\mathrm{pl}}$ (or from any value below one) to $1$, so it lowers $X$ and $C$, strictly if and
only if $\Omega_{\mathrm{pl}}<1$ and $\psi<\infty$, that is, if and only if $\eta>0$, $\kappa<1$ and
$\psi<\infty$. This proves (a).

\emph{Part (b): the markup.} Take $\mathfrak y=\ln\tilde\nu$ at a given $\varpi$. Since $\kappa_L$ is
proportional to $1/\tilde\nu$, $\partial_{\mathfrak y}\ln\Lambda_W=-\kappa_L\bar a/\Lambda_W=-\lambda_X$, where
\[
\lambda_X\equiv\frac{\kappa_L\bar a}{\Lambda_W}=\frac{WL^X}{WL}<1,
\]
the share of compute in the wage bill ($WL^X=\upsilon_XMC\,X=\kappa_L\bar\upsilon\bar aY$ and
$WL=\bar\upsilon\Lambda_W Y$). Hence $\partial_{\mathfrak y}\ln Y=\tilde\psi\lambda_X$,
$\partial_{\mathfrak y}\ln X=-1+\tilde\psi\lambda_X$, $F_{\mathfrak y}=-\kappa$ and $\Xi_{\mathfrak y}=-\kappa-c\tilde\psi\lambda_X$, and
\eqref{eq:up_ift} gives $\dd\ln Y/\dd\ln\tilde\nu=N_Y/\Xi'$ and $\dd\ln X/\dd\ln\tilde\nu=N_X/\Xi'$ with
\begin{align}
N_Y&\equiv\kappa (\ln Y)'+\tilde\psi\lambda_XF'
=-\kappa\bar a+\tilde\psi\big[\lambda_XF'+\kappa(\mathfrak d-q)\big],
\label{eq:up_NY}\\
N_X&\equiv q-(1-\bar a)+\iota\,(\ln Y)'+\tilde\psi\lambda_X\mathcal B
=(1-\tilde\psi)N_X^0+\tilde\psi N_X^1,
\label{eq:up_NX}
\end{align}
where $N_X^0\equiv-(1-\bar a-q)-\iota\bar a$ and
$N_X^1\equiv-(1-\iota)(1-\bar a-q)-\iota(1-\mathfrak d)+\lambda_X\mathcal B$. For \eqref{eq:up_NX}, expand
$(-1+\tilde\psi\lambda_X)(F'-c(\ln Y)')+(\kappa+c\tilde\psi\lambda_X)(\ln X)'$ and use
$(\ln X)'-(\ln Y)'=q+\upsilon_X\bar a$ and $\kappa(\ln X)'-F'=q-(1-\bar a)+\kappa (\ln Y)'$.

\emph{Compute falls at every tax.} We show $N_X<0$. First, $N_X^0<0$ since $q\le1-\bar a$
and $\iota\bar a>0$. Second, at a given $\xi$ the objects $q$, $\mathfrak d$, $\bar a$, $\upsilon_X$
and $\lambda_X$ do not depend on $\eta$, while $\iota$ and $\mathcal B$ are affine in $\eta$, so
$N_X^1$ is affine in $\eta$ and it suffices to sign it at $\eta=0$ and $\eta=1$. At
$\eta=0$, $\iota=1$ and $\mathcal B=1-\bar a+\upsilon_X\bar a$, so $N_X^1=-S$ with
$S\equiv1-\mathfrak d-\lambda_X(1-\bar a+\upsilon_X\bar a)$. At $\eta=1$, $\iota=\kappa$ and
$\mathcal B=F'=(1-\kappa)(1-\bar a-q)+\kappa(1-\bar a+\upsilon_X\bar a)$, so
$N_X^1=-(1-\kappa)(1-\lambda_X)(1-\bar a-q)-\kappa S$. Both are negative if $S>0$. From
\eqref{eq:uq3_qT} and $\Lambda_W'=-(1-\kappa_L)\bar a'-\kappa_L(1-\upsilon_X)\bar a^2$ (proof
of Lemma~\ref{lem:uq3_bounds}), the terms in $\upsilon_X$ cancel and
\[
1-S=\frac{\bar a'}{\bar a}+\frac{(1-\kappa_L)\bar a'+\kappa_L\bar a}{\Lambda_W}.
\]
Multiplying by $\Lambda_W>0$ and using $\Lambda_W+(1-\kappa_L)\bar a=1$ and
$\Lambda_W-\kappa_L\bar a=1-\bar a$, $S>0$ is equivalent to $\bar a'<\bar a(1-\bar a)$.
This holds: $\bar a'=\sum_j\pi_j(1-\upsilon_j)\delta_j^2$ with $1-\upsilon_j<1$, so $\bar a'$ is zero or strictly
below $\mathrm{Var}_\pi(\alpha)=\sum_j\pi_j\alpha_j^2-\bar a^2\le\bar a(1-\bar a)$, and
$\bar a(1-\bar a)>0$. Hence $N_X<0$ for every $\tau<\bar\tau$, every $\tilde\nu\ge1$, every
$\eta\in[0,1]$ and every $\psi$, fixed labour included: compute is strictly decreasing in
$\tilde\nu$, and $X$ is lower at $\nu_A>1$ than at $\tilde\nu=1$. At $\tau=0$, or with
$\alpha_S=\alpha_M$ and $\phi_E^X=0$, $q=\mathfrak d=0$ and $\upsilon_X=1$, so $\Xi'=\mathcal B=1-\bar a+\iota\bar a$
and the response is explicit,
\[
\frac{\dd\ln X}{\dd\ln\tilde\nu}=-\big(1-\tilde\psi\lambda_X\big)<0 .
\]

\emph{Consumption falls in the two cases of (b).} With $\alpha_S=\alpha_M$, at any $\tau$
and any $\phi_E^X\ge0$: $\delta_j=0$, so $q=\bar a'=0$, $\mathfrak d=\kappa_L(1-\upsilon_X)\bar a^2/\Lambda_W$
and $\lambda_XF'+\kappa \mathfrak d=(\kappa_L\bar a/\Lambda_W)(1-\bar a+\kappa\bar a)$. At $\tau=0$,
$\upsilon_j=1$ and $\upsilon_X=1$, so again $q=\mathfrak d=0$. In both cases \eqref{eq:up_NY} becomes
\[
N_Y=\kappa\bar a\Big[-1+\tilde\psi\,\frac{\upsilon_X(1-\bar a+\kappa\bar a)}{\tilde\nu(1-\bar a)+\kappa \upsilon_X\bar a}\Big]<0,
\]
because $\upsilon_X\le1\le\tilde\nu$ makes the fraction at most one and $\tilde\psi<1$ for $\psi<\infty$
(with fixed labour the inequality is weak at $\upsilon_X=\tilde\nu=1$ and strict otherwise). For
$\psi<\infty$ the bracket is at most $-(1-\tilde\psi)<0$ at $\tau=0$, and $N_Y$ and $\Xi'$ are
continuous in $\tau$ (Proposition~\ref{prop:uq3_de}(b)), so $N_Y<0$ also holds for $\tau$
small, uniformly over $\tilde\nu$ in $[1,\nu_A]$. This proves (b).

\emph{Assembling.} Move from the first best $(1,\Omega_{\mathrm{pl}})$ to the decentralized economy
$(\nu_A,1)$ in two legs: raise $\varpi$ from $\Omega_{\mathrm{pl}}$ to $1$ at $\tilde\nu=1$, then raise $\tilde\nu$
from $1$ to $\nu_A$ at $\varpi=1$. Compute falls on both legs, strictly on the first if
$\eta>0$, $\kappa<1$ and $\psi<\infty$ and strictly on the second if $\nu_A>1$, so
$X^{DE}<X^{FB}$ whenever a distortion is active. Consumption falls on the first leg always
and on the second under the conditions of (b), which gives \eqref{eq:toy_underprovision}.

\emph{Two limits.} First, with fixed labour the data externality is inactive for every
$\eta$: by \eqref{eq:up_data} the allocation does not depend on $\varpi$. Second, at a
general tax with $\alpha_S\ne\alpha_M$, consumption can rise with the markup. By
\eqref{eq:up_NY}, it falls if and only if $\tilde\psi[\lambda_XF'+\kappa(\mathfrak d-q)]<\kappa\bar a$,
which holds when labour supply is elastic enough ($\tilde\psi$ small) but not in general. With
fixed labour the failure has a simple form. Along the path from $\tilde\nu=1$, with $\dd L=0$ and
$\dd M=0$, \eqref{eq:app_toy_perturbation_explicit} gives
$(1-v_D^{DE}D_C)\,\dd C=\tau\,\dd E+(\tilde\nu-1)MC^X\dd X$. The last term vanishes at $\tilde\nu=1$, and
there $v_D^{DE}=v_D$, so
\[
C^{DE}-C^{FB}=\frac{\tau}{\Omega_{\mathrm{pl}}}\big(E^{DE}-E^{FB}\big)+O\big((\nu_A-1)^2\big).
\]
The markup raises the price of the AI service relative to the wage
($\dd\xi/\dd\ln\tilde\nu=-\Xi_{\mathfrak y}/\Xi'>0$) and with it the relative price of the AI-intensive
sector. If that sector is the cleaner one, output shifts toward the dirtier sector, emissions
can rise, and consumption then rises with them. The same can occur with elastic labour when
$\tilde\psi$ is above the threshold.

\paragraph{Responses to the tax and the four margins.}
For a permanent change in the tax, let $\dd Z\equiv(1-\beta)\sum_t\beta^t\dd Z_t$ be the
discounted-average change of a variable $Z$ along the transition, with the stock adjusting,
and $\dd\ln Z\equiv\dd Z/Z$. It differs from the response $Z_\tau\dd\tau$ at a given stock
by the stock's own effect on the allocation,
\begin{equation}
\frac{\dd Z}{\dd\tau}
=
Z_\tau+\frac{\mathcal K}{\zeta}\,Z_M\,\frac{\dd E}{\dd\tau},
\qquad
\frac{\dd E}{\dd\tau}
=
\frac{E_\tau}{1-(\mathcal K/\zeta)E_M},
\label{eq:toy_hat_response}
\end{equation}
where $\mathcal K/\zeta=\beta/(1-\beta\gamma)$ is the discounted stock that one unit of
emissions adds. The identity \eqref{eq:toy_emissions_decomposition} holds for any small
change, so it applies to the discounted-average changes too, with one addition. When the
stock moves, emissions move at given net output, since $E^j=\phi_E^jY^j/h$ and
$E^X=\phi_E^XX/h$: a lower stock lets each unit of output be produced with less gross
output. This adds $\zeta E\,\dd M$ to the identity, and along the path
$\dd M=(\mathcal K/\zeta)\,\dd E$, so that
\begin{equation}
\dd E
=
E^X\,\dd\ln X
+
E^{\mathrm{dn}}\,\dd\ln Y
+
\mathcal R\,\dd\Delta
+
\mathcal KE\,\dd E,
\label{eq:toy_hat_decomposition}
\end{equation}
where $\mathcal R$ is the reallocation coefficient of \eqref{eq:toy_emissions_decomposition} and
$\dd\Delta$ is the discounted-average change of $\ln(Y^S/Y^M)$. Dividing by
$\dd E$ splits the cut in emissions into four shares that sum to one:
$s_{E,X}\equiv E^X\,\dd\ln X/\dd E$ from less compute,
$s_{E,Y}\equiv E^{\mathrm{dn}}\,\dd\ln Y/\dd E$ from less output,
$s_{E,R}\equiv\mathcal R\,\dd\Delta/\dd E$ from the reallocation of output toward
services, and $s_{E,M}\equiv\mathcal KE$ from the lower stock.

\paragraph{When the signs hold.}
The signs in Corollary~\ref{cor:secondbest} are conditions. Emissions fall with the tax
whenever they do not rise with the stock at a given tax, $E_M\le0$: a lower stock then
restores part of the emissions that the tax removed, but never all of them
(Appendix~\ref{subsec:uniq_sb} proves $E_M<0$ in a closed-form case). For compute and
consumption the signs hold if this restoring effect is smaller than the direct fall.

\paragraph{Elasticity form.}
The general identity \eqref{eq:app_toy_dyn_tau_hat} does not depend on
Cobb--Douglas production. Under \emph{Cobb--Douglas AI production},
define $\varepsilon^{\mathrm{tot}}_{Z,\tau}\equiv\dd\ln Z/\dd\ln\tau$; then the elasticity form is
\begin{equation}
\tau^\ast
=
SCC^{SB}
-
\frac{P^AA}{E}\,
\frac{\kappa\left(1-1/\nu_A\right)\varepsilon^{\mathrm{tot}}_{X,\tau}
+\eta\left(1-\kappa\right)\varepsilon^{\mathrm{tot}}_{C,\tau}}
{\varepsilon^{\mathrm{tot}}_{E,\tau}}.
\label{eq:toy_taustar_elasticities}
\end{equation}

\paragraph{The ordering of the two social costs.}
Let $\tilde\alpha\equiv P^AA/Y$ be the share of AI spending in output, and $\bar\alpha$ its value
at $\tau=0$. The two conditions of Proposition~\ref{prop:ordering} are (C1)
$\tilde\alpha^{FB}\ge\bar\alpha/\nu_A$, equivalently $1-1/\nu_A\ge1-\tilde\alpha^{FB}/\bar\alpha$: the Lerner
index is at least the proportional fall in the AI spending share caused by the first-best
carbon tax; and (C2) $Y^{SB}\le Y^{FB}$. Under Cobb--Douglas technologies, $\mathcal H^{DE}=Y(1+\kappa\tilde\alpha/\nu_A)$, since $MC^XX=\kappa P^AA/\nu_A$. At the first best $\nu_A=1$ in this
expression, so dividing the two social costs of carbon gives
\begin{equation}
\frac{SCC^{SB}}{SCC^{FB}}
=
\frac{Y^{SB}}{Y^{FB}}\,
\frac{1+\kappa\tilde\alpha^{SB}/\nu_A}{1+\kappa\tilde\alpha^{FB}}.
\label{eq:toy_scc_ratio}
\end{equation}
Carbon charges can only lower the AI spending share, so $\tilde\alpha^{SB}\le\bar\alpha$ for
$\tau^\ast\ge0$, and (C1) gives $\tilde\alpha^{SB}/\nu_A\le\bar\alpha/\nu_A\le\tilde\alpha^{FB}$. The
second factor is then at most one, and (C2) bounds the first, which proves
Proposition~\ref{prop:ordering}. Condition (C2) is the one that binds. Write
\[
\ln\frac{Y^{SB}}{Y^{FB}}
=
\big[\ln Y^{DE}(M^{FB},\tau^{FB})-\ln Y^{FB}\big]
+\big[\ln Y^{DE}(M^{SB},\tau^\ast)-\ln Y^{DE}(M^{FB},\tau^{FB})\big].
\]
The first term is negative by Proposition~\ref{prop:underprovision}, under the conditions of its
part~(b). The second is the
effect of the lower tax and the higher stock, and it can be positive: the output
response to the tax is not monotone over the whole range of taxes in the quantitative
model, so (C2) is a condition, not a property.

\subsection{Extension to CES final demand and CES AI}
\label{subsec:ces_ramsey}

The welfare differential and Bellman argument above do not require
Cobb--Douglas final demand or AI production. With CES final demand,
sectoral expenditure shares $\theta_j=P^jY^j/Y$ are endogenous, but
$\sum_jP^jY^j=Y$ still follows from constant returns. Likewise, for
$A=B_A[\kappa X^\rho+(1-\kappa)D^\rho]^{1/\rho}$, the
compute first-order condition and the cancellation in
\eqref{eq:app_toy_markup_residual} remain valid. The only change in the
AI expenditure decomposition is that the compute share is endogenous.
Writing $\Theta\equiv(\partial_XA)X/A$, we have
\begin{equation}
MC^XX=\frac{\Theta P^AA}{\nu_A},
\qquad
v_DD=P^A\partial_DA\,D=(1-\Theta)P^AA.
\label{eq:ces_ramsey_shares}
\end{equation}
The general Ramsey identity \eqref{eq:app_toy_dyn_tau_hat} therefore
continues to hold with the CES decentralized allocation and
$\mathcal H^{DE}=Y+MC^XX$.

\paragraph{Elasticity representation.}
For $n\in\{\tau,h\}$, let
$\varepsilon_{Z,n}$ denote the elasticity of the decentralized
allocation with respect to the indicated argument, and define
$\Psi_n=\Theta(1-1/\nu_A)\varepsilon_{X,n}
+\eta(1-\Theta)\varepsilon_{C,n}$.
The stationary tax may then be expressed as
\begin{equation}
\begin{aligned}
\tau^*
&=\mathcal K\left(\mathcal H^{DE}+P^AA\,\Psi_h\right)
-\left(1+\mathcal KE\,\varepsilon_{E,h}\right)
\frac{P^AA}{E}\frac{\Psi_\tau}{\varepsilon_{E,\tau}}\\
&=SCC^{SB}-\frac{P^AA}{E}
\frac{\Theta(1-1/\nu_A)\varepsilon^{\mathrm{tot}}_{X,\tau}
+\eta(1-\Theta)\varepsilon^{\mathrm{tot}}_{C,\tau}}
{\varepsilon^{\mathrm{tot}}_{E,\tau}}.
\end{aligned}
\label{eq:ces_ramsey_tau}
\end{equation}
Here $\Theta$ is evaluated at the stationary allocation. Its variation
is reflected in the equilibrium responses of $X$, $C$, and $E$; no
separate derivative of $\Theta$ is required in the first-order
welfare differential. The stock-adjusted responses use
\eqref{eq:app_toy_dyn_hat}. Unlike Cobb--Douglas, however, both
$\Theta$ and the final-demand expenditure shares move with relative
prices. Consequently, the elasticities in \eqref{eq:ces_ramsey_tau}
depend on $\rho$ and $\sigma_Y$. The formula has the same structure,
but its sign restrictions and equilibrium uniqueness are not inherited
automatically from the Cobb--Douglas benchmark.

\subsection{Existence, uniqueness, and optimality}
\label{subsec:uniq_sb}

The stationary Ramsey condition characterizes a candidate optimum,
but does not by itself establish that the decentralized allocation is
unique, that the stationary candidate is unique, or that the candidate
is globally optimal. We distinguish these three questions below.

We first establish uniqueness of the decentralized allocation at a given
stock and tax. We then characterize stationary Ramsey candidates and
provide a sufficient condition for local optimality. Finally, we prove
uniqueness and global optimality in a restricted analytical case and
examine which conclusions persist nearby.

We work with the Cobb--Douglas benchmark of Section~\ref{sec:toy}: final demand
$Y=(Y^S)^{\omega}(Y^M)^{1-\omega}$, AI service $A=B_AX^{\kappa}D^{1-\kappa}$ with $D=C^{\eta}$,
logarithmic utility $U=\log C-\chi L^{1+\psi}/(1+\psi)$, damage factor $h(M)=e^{-\zeta M}$, a constant
markup $\tilde\nu\ge1$ ($\tilde\nu=\nu_A$ without the revenue subsidy), and parameters $\omega,\alpha_j,\kappa\in(0,1)$, $\phi_E^j>0$, $\phi_E^X\ge0$,
$\eta,\psi\ge0$, $\zeta,A^X,B_A,\chi>0$. Write $\omega_S=\omega$, $\omega_M=1-\omega$ and
\begin{equation}
\bar\tau\equiv\prod_{j}\left(\frac{\omega_j}{\phi_E^j}\right)^{\omega_j},
\qquad
\Omega\equiv1-\eta(1-\kappa)\bar\alpha,
\qquad
\bar\alpha\equiv\sum_j\omega_j\alpha_j,
\qquad
\bar\eta\equiv1+\frac{\kappa\,(1-\max_j\alpha_j)}{1-\kappa}.
\label{eq:uq3_consts}
\end{equation}

\paragraph{Status.}
\emph{Analytical results:} at each fixed carbon stock, the decentralized equilibrium exists, is unique and analytic for effective taxes
$\widetilde\tau\in[0,\bar\tau)$ whenever $\eta<\bar\eta$ (Proposition~\ref{prop:uq3_de}), and the condition cannot be dropped;
the stationary condition is a scalar equation with an exact counting rule, so uniqueness is equivalent to a sign
condition on the Euler residual at each root (Proposition~\ref{prop:uq3_count}); a negative definite Hessian at the
stationary point gives a strict local maximum in the sup norm (Proposition~\ref{prop:uq3_soc}), under the standing assumptions
stated in Layer~2. \emph{Proved in full:} for equal AI
intensities and emission-free compute the stationary point is unique and, when \eqref{eq:uq3_spexist} is strict, is the global optimum from its own stock for every
$\tilde\nu\ge1$ and $\eta$ with $\Omega>0$; if \eqref{eq:uq3_spexist} fails, zero tax is optimal from the no-tax stock
(Proposition~\ref{prop:uq3_special}). In a neighbourhood of such primitives, a unique stationary point with a strict local maximum
persists among stocks in a fixed compact range (Proposition~\ref{prop:uq3_persist}); this is neither global uniqueness nor global optimality.
\emph{Not established generally:} uniqueness and global optimality of the
stationary Ramsey solution for arbitrary Cobb--Douglas or CES primitives.
We therefore state the general counting and second-order results
conditionally and retain a complete global-optimality argument only
for the restricted analytical case.

\paragraph{The effective-tax convention.}
With gross-output emissions, firms face an effective tax
$\widetilde\tau\equiv\tau/h(M)=\tau e^{\zeta M}$ per unit of
sold downstream output or compute. The economically feasible domain of
the actual tax is $0\le\tau<\bar\tau h(M)$. To keep the original
closed-form decentralized-equilibrium argument readable, \emph{Layer~1
uses the symbol $\tau$ for the effective tax $\widetilde\tau$},
with $M$ fixed. Thus its bound $\tau<\bar\tau$ refers only to the
effective tax. From Layer~2 onward, $\tau$ again denotes the actual
tax, and the feasible set is explicitly
$\mathcal T=\{(M,\tau):0\le\tau<\bar\tau h(M)\}$.
In particular, the algebraic Layer~1 uniqueness theorem transfers to
the gross-emissions economy under this monotone change of tax units,
while signs of derivatives with respect to $M$ need not transfer.
For gross emissions $E=(\sum_j\phi_E^jY^j+\phi_E^XX)/h(M)$.

\subsubsection*{Layer 1: Decentralized equilibrium at a given stock and tax}

Given $(M,\tau)$, a decentralized equilibrium is a positive vector $(W,P^A,Y,L)$ that solves
\begin{align}
&\sum_j\omega_j\ln\frac{P^j}{\omega_j}=0,
\qquad P^j=c_j+\tau\phi_E^j,
\nonumber\\
&c_j=\frac{k_j}{h(M)}\,(P^A)^{\alpha_j}W^{1-\alpha_j},
\qquad k_j=\alpha_j^{-\alpha_j}(1-\alpha_j)^{-(1-\alpha_j)},
\label{eq:uq3_price}\\
&\chi L^{\psi}\,Y=W,
\label{eq:uq3_labsup}\\
&A=B_AX^{\kappa}Y^{\eta(1-\kappa)},
\qquad
A=\sum_ja^j,\quad a^j=\frac{\alpha_jc_jY^j}{P^A},\quad Y^j=\frac{\omega_jY}{P^j},
\nonumber\\
&X=\frac{\kappa P^AA}{\tilde\nu\,MC},
\qquad
MC=\frac{W}{h(M)A^X}+\tau\phi_E^X,
\label{eq:uq3_ai}\\
&L=\sum_j\frac{(1-\alpha_j)c_jY^j}{W}+\frac{X}{h(M)A^X},
\label{eq:uq3_labmkt}
\end{align}
that is, the price-level condition of the final-good producer, the household's labour supply with $C=Y$, the
GenAI first-order condition together with the AI technology and data $D=Y^{\eta}$, and labour-market
clearing. Emissions are $E=(\sum_j\phi_E^j Y^j+\phi_E^X X)/h(M)$. The constant $\bar\tau$ is the tax at which the
final good can no longer be produced at unit price ($\bar\tau=\prod_j(\omega_j/\phi_E^j)^{\omega_j}$ solves
$\sum_j\omega_j\ln(\tau\phi_E^j/\omega_j)=0$), so $\mathrm{DE}(M,\tau)$ exists only for $\tau<\bar\tau$.

\begin{proposition}[Decentralized equilibrium]
\label{prop:uq3_de}
Fix $M\in\mathbb R$ and let $\tau$ denote the \emph{effective} tax in $[0,\bar\tau)$, as above.
\begin{enumerate}
\item[(a)] If $\tau\ge\bar\tau$ there is no decentralized equilibrium.
\item[(b)] If $0\le\eta<\bar\eta$ there is exactly one decentralized equilibrium. The allocation and prices
are real-analytic functions of $(M,\tau)$ on $\mathbb R\times[0,\bar\tau)$ (and of a neighbourhood of it).
Note $\bar\eta\ge1$, so $0\le\eta\le1$ is always covered.
\item[(c)] At $\tau=0$ the equilibrium is unique for every $\eta$ with $\Omega>0$, that is for
$\eta<[(1-\kappa)\bar\alpha]^{-1}$, which exceeds $\bar\eta$.
\item[(d)] The condition in (b) cannot be replaced by $\Omega>0$ when $\tau>0$: for $\eta>\bar\eta$
there are admissible primitives with two decentralized equilibria (Remark~\ref{rem:uq3_counter}).
\end{enumerate}
\end{proposition}

The proof reduces \eqref{eq:uq3_price}--\eqref{eq:uq3_labmkt} to one equation in one unknown and bounds its
derivative. Write $\xi\equiv\ln(P^A/W)$.

\begin{lemma}[Price level]
\label{lem:uq3_price}
Fix $(M,\tau)$ with $0\le\tau<\bar\tau$ and $\xi\in\mathbb R$. Equation \eqref{eq:uq3_price} has exactly one
solution $W=W(\xi;M,\tau)>0$ (with $P^A=e^{\xi}W$); it is analytic, and along it
$\dd\ln W/\dd\xi=-\bar a$, $\dd\ln c_j/\dd\xi=\alpha_j-\bar a$, where
\begin{equation}
\upsilon_j\equiv\frac{c_j}{P^j}\in(0,1],\quad n_j\equiv\omega_j\upsilon_j,\quad
\bar\upsilon\equiv\sum_jn_j,\quad \bar a\equiv\frac{\sum_j\alpha_jn_j}{\bar\upsilon}\in\big[\min_j\alpha_j,\max_j\alpha_j\big].
\label{eq:uq3_theta}
\end{equation}
Here $\bar a$ is the AI intensity weighted by the cost shares $n_j$, unlike $\bar\alpha$, which uses the weights $\omega_j$.
\end{lemma}
\begin{proof}
Write $c_j=W\,b_j$, where $b_j=k_je^{\alpha_j\xi}/h(M)$ does not depend on $W$. The map
$w\mapsto\mathfrak f(w)\equiv\sum_j\omega_j\ln(e^{w}b_j+\tau\phi_E^j)$ is strictly increasing and analytic, with
$\mathfrak f'(w)=\sum_j\omega_j\upsilon_j=\bar\upsilon>0$, tends to $+\infty$ as $w\to\infty$ and to
$\sum_j\omega_j\ln(\tau\phi_E^j)$ (to $-\infty$ if $\tau=0$) as $w\to-\infty$. The target is
$\sum_j\omega_j\ln\omega_j$, which exceeds the lower limit exactly when $\tau<\bar\tau$. Hence a unique
root exists, and it is analytic by the implicit function theorem. Differentiating
$\sum_j\omega_j\ln P^j=\mathrm{const}$ with $\dd\ln P^j=\upsilon_j\,\dd\ln c_j$ and
$\dd\ln c_j=(1-\alpha_j)\dd\ln W+\alpha_j(\dd\ln W+\dd\xi)$ gives
$\bar\upsilon(\dd\ln W+\bar a\,\dd\xi)=0$.
\end{proof}

On the price curve the remaining quantities are explicit. Let $\upsilon_X\equiv W/(W+\tau\phi_E^X h\,A^X)\in(0,1]$ be the
labour share of the marginal cost of compute, $\kappa_L\equiv\kappa \upsilon_X/\tilde\nu\in(0,1)$, the compute wage bill per unit of AI spending ($WL^X=\kappa_LP^AA$), and
$\Lambda_W\equiv1-\bar a+\kappa_L\bar a$. Since $P^jY^j=\omega_jY$, the factor payments are
$P^AA=\bar\upsilon\bar aY$, $WL^{\mathrm{dn}}=(1-\bar a)\bar\upsilon Y$ ($L^{\mathrm{dn}}=L^S+L^M$) and
$MC\cdot X=\kappa P^AA/\tilde\nu$, $WL^X=\upsilon_X\,MC\,X$, so total labour demand is $WL=\bar\upsilon\Lambda_W Y$.
Then \eqref{eq:uq3_labsup} and \eqref{eq:uq3_labmkt} give
\begin{equation}
\ln Y=\ln W-\frac{\ln\chi+\psi\ln(\bar\upsilon\Lambda_W)}{1+\psi},
\label{eq:uq3_y}
\end{equation}
and the AI technology in \eqref{eq:uq3_ai} becomes
\begin{equation}
(1-\kappa)(1-\eta)\,\ln Y=F(\xi),\qquad
F\equiv\ln B_A+\kappa\ln\frac{\kappa}{\tilde\nu}-(1-\kappa)\ln(\bar\upsilon\bar a)-\kappa\ln MC+\ln P^A.
\label{eq:uq3_F}
\end{equation}
Define $\Xi(\xi)\equiv F(\xi)-(1-\kappa)(1-\eta)\,\ln Y(\xi)$, with $\ln Y(\xi)$ from \eqref{eq:uq3_y}. By
Lemma~\ref{lem:uq3_price} every decentralized equilibrium corresponds to exactly one root of $\Xi$ and conversely,
so uniqueness of $\mathrm{DE}(M,\tau)$ is uniqueness of the root of $\Xi$.

\begin{lemma}[Derivative]
\label{lem:uq3_deriv}
Let $1-\upsilon_j\in[0,1)$ be the tax share of the price of good $j$, $\delta_j\equiv\alpha_j-\bar a$,
$\pi_j\equiv n_j/\bar\upsilon$, and
\begin{gather}
q\equiv\frac{\dd\ln(\bar\upsilon\bar a)}{\dd\xi}=\sum_jw_j(1-\upsilon_j)\delta_j,\quad
w_j\equiv\frac{\alpha_jn_j}{\bar\upsilon\bar a},
\qquad
\bar a'\equiv\frac{\dd\bar a}{\dd\xi}=\sum_j\pi_j(1-\upsilon_j)\delta_j^2\ge0,
\nonumber\\
\mathfrak d\equiv\frac{\bar a'}{\bar a}-\frac{\Lambda_W'}{\Lambda_W}.
\label{eq:uq3_qT}
\end{gather}
With $b\equiv(1-\eta)\psi/(1+\psi)$,
\begin{equation}
\Xi'(\xi)=1-\bar a+\kappa \upsilon_X\bar a+(1-\kappa)\Big[(1-\eta)\bar a-(1-b)\,q-b\,\mathfrak d\Big].
\label{eq:uq3_Rprime}
\end{equation}
\end{lemma}
\begin{proof}
From Lemma~\ref{lem:uq3_price}, $\dd\ln\upsilon_j=(1-\upsilon_j)\,\dd\ln c_j=(1-\upsilon_j)\delta_j\,\dd\xi$, so
$\dd n_j=n_j(1-\upsilon_j)\delta_j\,\dd\xi$, which gives the formulas for $q$ and $\bar a'$ (use
$\sum_j\pi_j\delta_j=0$). Also $\dd\ln MC=\upsilon_X\,\dd\ln W=-\upsilon_X\bar a\,\dd\xi$ and
$\dd\ln P^A=(1-\bar a)\,\dd\xi$, so $F'=-(1-\kappa)q+\kappa \upsilon_X\bar a+1-\bar a$. From
\eqref{eq:uq3_y}, $(\ln Y)'=-\bar a-\psi r/(1+\psi)$ with $r\equiv\dd\ln(\bar\upsilon\Lambda_W)/\dd\xi$, and
$r-q=\Lambda_W'/\Lambda_W-\bar a'/\bar a=-\mathfrak d$. Collecting terms in $\Xi'=F'-(1-\kappa)(1-\eta)(\ln Y)'$ gives
\eqref{eq:uq3_Rprime}.
\end{proof}

\begin{lemma}[Two bounds]
\label{lem:uq3_bounds}
For $\tau\ge0$ (so $1-\upsilon_j\in[0,1)$) and $\tilde\nu\ge1$: (i) $q\le1-\bar a$; (ii) $0\le \mathfrak d\le1$.
\end{lemma}
\begin{proof}
(i) Since $1-\upsilon_j<1$, $q\le\sum_{j:\delta_j>0}w_j\delta_j$. If $\alpha_S=\alpha_M$ then $q=0$. Otherwise one sector, labelled $+$,
has $\delta_+>0$ and the other, labelled $-$, has $\delta_-<0$. Then $\pi_+\delta_+ +\pi_-\delta_-=0$ gives $\delta_+=\pi_-(\alpha_+ -\alpha_-)$.
Because $\bar a\ge\pi_+\alpha_+$, $w_+=\alpha_+\pi_+/\bar a\le1$, hence
$q\le\delta_+\le\pi_-(1-\alpha_-)\le\pi_+(1-\alpha_+)+\pi_-(1-\alpha_-)=1-\bar a$.

(ii) $\bar a'\ge0$ and, from $\Lambda_W=1-\bar a+\kappa_L\bar a$ with $\dd\ln \upsilon_X=-(1-\upsilon_X)\bar a\,\dd\xi$,
$\Lambda_W'=-(1-\kappa_L)\bar a'-\kappa_L(1-\upsilon_X)\bar a^2\le0$, so $\mathfrak d\ge0$. For the upper bound,
$\bar a'\le\sum_j\pi_j\delta_j^2=\mathrm{Var}_\pi(\alpha)\le\bar a(1-\bar a)$ (as $\alpha_j\in[0,1]$), hence $\bar a'/\bar a\le1-\bar a$, and
\[
-\frac{\Lambda_W'}{\Lambda_W}\le\frac{(1-\kappa_L)\bar a(1-\bar a)+\kappa_L\bar a^2}{1-\bar a+\kappa_L\bar a}\le\bar a .
\]
Adding, $\mathfrak d\le1$.
\end{proof}

\begin{proof}[Proof of Proposition~\ref{prop:uq3_de}]
(a) The price-level equation \eqref{eq:uq3_price} has no solution if $\tau\ge\bar\tau$ (Lemma~\ref{lem:uq3_price}).

(b) Insert $q\le1-\bar a$ and $0\le \mathfrak d\le1$ in \eqref{eq:uq3_Rprime}. If $0\le\eta\le1$ then $b\in[0,1-\eta]$ and
$1-b\in[0,1]$, so $-(1-b)q\ge-(1-b)(1-\bar a)$ and $-b\mathfrak d\ge-b$, and
\begin{align*}
\Xi'&\ge1-\bar a+\kappa \upsilon_X\bar a+(1-\kappa)\big[(1-\eta)\bar a-(1-b)(1-\bar a)-b\big]\\
&=\kappa(1-\bar a)+\kappa \upsilon_X\bar a+(1-\kappa)\bar a(1-\eta-b)\ \ge\ \kappa(1-\max_j\alpha_j)>0 .
\end{align*}
If $\eta>1$ then $b\in(1-\eta,0]$ and $-b\mathfrak d\ge0$, $-(1-b)q\ge-(1+|b|)(1-\bar a)$ with $|b|<\eta-1$, and
\[
\Xi'\ge\kappa(1-\bar a)+\kappa \upsilon_X\bar a-(1-\kappa)(\eta-1)\ \ge\ \kappa(1-\max_j\alpha_j)-(1-\kappa)(\eta-1)>0
\quad\text{iff }\eta<\bar\eta .
\]
In both cases $\Xi'$ is bounded below by a positive constant uniformly in $\xi$, so $\Xi$ is a strictly increasing bijection of $\mathbb R$ onto itself
and has exactly one root. Analyticity in $(M,\tau)$ follows from the implicit function theorem applied to
$\Xi(\xi;M,\tau)=0$, since $\Xi'>0$, and the other variables are analytic functions of $(\xi,M,\tau)$.

(c) At $\tau=0$, $\upsilon_j=1$, $\upsilon_X=1$, so $q=\mathfrak d=0$ and $\Xi'=1-\bar a+\kappa\bar a+(1-\kappa)(1-\eta)\bar a=\Omega$,
a constant: $\Xi$ is affine with slope $\Omega\ne0$, hence has a unique root for every $\eta$ with $\Omega\ne0$.

(d) See Remark~\ref{rem:uq3_counter}.
\end{proof}

\begin{remark}[Sharpness and a counterexample]
\label{rem:uq3_counter}
The role of $\tau>0$ is the tax shares $1-\upsilon_j$ and $1-\upsilon_X$ in $q$, $\mathfrak d$ and $\upsilon_X$; they are absent at
$\tau=0$. For $\eta>\bar\eta$ the derivative $\Xi'$ can change sign. Example (all numbers verified with an independent
residual check, errors below $10^{-15}$):
$\omega=0.7360$, $\alpha_S=0.8804$, $\alpha_M=0.2454$, $\phi_E^S=0.3341$, $\phi_E^M=6.5548$, $\phi_E^X=0.1521$, $A^X=9.620$,
$\kappa=0.7485$, $B_A=2.218$, $\tilde\nu=1$, $\chi=5.554$, $\psi=0$, $\zeta=0.2913$, $\eta=2.5047$ (so $\Omega=0.4455>0$ and
$\bar\eta=1.356$), $M=0.2989$, $\tau=0.1935=0.2527\,\bar\tau$. There are two decentralized equilibria,
$(W,P^A,Y,L)=(0.2947,0.1847,0.05306,0.06292)$ and $(0.02043,0.3036,0.003678,0.02077)$.
\end{remark}

\begin{remark}[Comparative statics used below]
\label{rem:uq3_signs}
Proposition~\ref{prop:uq3_de} makes $\mathcal W(M,\tau)=U(\mathrm{DE}(M,\tau))$ and $E(M,\tau)$ analytic. The Ramsey analysis
below uses in addition that emissions fall with the tax and with the stock, (H$_E$) below. We prove (H$_E$) only in the
case of Proposition~\ref{prop:uq3_special}. The sign $E_\tau<0$ can
be studied at a given stock through the effective-tax mapping, but
$E_M<0$ does not follow from that mapping because gross emissions
also include the stock-dependent factor $1/h(M)$. We therefore
maintain (H$_E$) as an explicit assumption outside the special case.
\end{remark}

\subsubsection*{Layer 2: Stationary Ramsey candidates}

From here on $\tau$ is the tax itself, and the domain is
$\mathcal T\equiv\{(M,\tau):0\le\tau<\bar\tau h(M)\}$. Let $\mathcal W(M,\tau)\equiv U(\mathrm{DE}(M,\tau))$ and $E(M,\tau)$ be the flow welfare and emissions of
Proposition~\ref{prop:uq3_de}, and consider the Ramsey problem
$\max\sum_{t\ge0}\beta^t\mathcal W(M_t,\tau_t)$ subject to $M_{t+1}=\gamma M_t+E(M_t,\tau_t)+\bar E$,
$(M_t,\tau_t)\in\mathcal T$, $M_0$ given (the initial stock; $M^{\mathrm{nt}}$ below is the stationary stock of the
economy without tax). Throughout Layer~2 and in Propositions~\ref{prop:uq3_count} and~\ref{prop:uq3_soc} we
maintain $\eta<\bar\eta$, so that $\mathcal W$ and $E$ are single-valued and analytic on $\mathcal T$
(Proposition~\ref{prop:uq3_de}), $\beta,\gamma\in(0,1)$ and $\bar E\ge0$, together with
\begin{equation*}
E_\tau<0\quad\text{and}\quad E_M<0\quad\text{on }\mathcal T.\qquad\text{(H$_E$)}
\end{equation*}
Then $\mathrm D_d\equiv1-\beta\gamma-\beta E_M>0$, and for each $M$ the map $\tau\mapsto E(M,\tau)$ is a strictly
decreasing bijection onto its range, so the tax that delivers $M'$ is unique: $\tau=\tau(M,M')$ solves
$\gamma M+E(M,\tau)+\bar E=M'$. The problem is therefore a one-state program with return
\begin{equation}
F(M,M')\equiv\mathcal W\big(M,\tau(M,M')\big),
\qquad
F_2=\frac{\mathcal W_\tau}{E_\tau},
\quad
F_1=\mathcal W_M-\frac{\mathcal W_\tau(\gamma+E_M)}{E_\tau},
\label{eq:uq3_F12}
\end{equation}
and its Euler equation at a stationary point, $F_2(M,M)+\beta F_1(M,M)=0$, is
\begin{equation}
\mathcal G(M,\tau)\equiv\mathrm D_d\,\frac{\mathcal W_\tau}{E_\tau}+\beta\,\mathcal W_M=0,
\qquad
E(M,\tau)+\bar E=(1-\gamma)M .
\label{eq:uq3_stat}
\end{equation}
By \eqref{eq:toy_welfare_perturbation} and the partials in Appendix~\ref{app:toy_ramsey},
$\mathcal G=U_C(1-\beta\gamma)\big[\tau-\tau^{\mathrm R}(M,\tau)\big]$, where $\tau^{\mathrm R}\equiv
\mathcal K\mathcal H^{DE}-\big[\mathrm D_d\mathcal V_\tau/E_\tau+\beta\mathcal V_M\big]/(1-\beta\gamma)$ is the right-hand
side of the stationary condition of Corollary~\ref{cor:secondbest}. So \eqref{eq:uq3_stat} is that corollary's
fixed-point condition, and the question is how many solutions it has.

Under (H$_E$) the stock equation is solved by a strictly decreasing curve $M\mapsto\tau_{ss}(M)$, with
$\tau_{ss}'=(1-\gamma-E_M)/E_\tau<0$. We assume in addition that the curve is defined on $(M_{lo},M^{\mathrm{nt}}]$,
that $M^{\mathrm{nt}}$ exists, with $\tau_{ss}(M^{\mathrm{nt}})=0$ (the stock of the economy without tax), and that
$\tau_{ss}/h\uparrow\bar\tau$ as $M\downarrow M_{lo}$. Monotonicity follows from (H$_E$); existence and the two
limits do not, and are proved only in the special case of Proposition~\ref{prop:uq3_special}. Put
\begin{equation}
g(M)\equiv\mathcal G\big(M,\tau_{ss}(M)\big)=\varphi(M),
\qquad
\varphi(M)\equiv F_2(M,M)+\beta F_1(M,M).
\label{eq:uq3_g}
\end{equation}
Interior stationary points are the zeros of $g$ on $(M_{lo},M^{\mathrm{nt}})$. A tax of zero is a candidate at stock $M^{\mathrm{nt}}$ (the Kuhn--Tucker sign condition holds) if
$g(M^{\mathrm{nt}})\ge0$; that is a necessary condition, not a proof of optimality. As the effective tax $\tau/h$ rises to $\bar\tau$ the wage and output vanish and welfare falls without bound, which makes the marginal
welfare cost of abatement unbounded; we use the consequence as a hypothesis,
\begin{equation*}
g(M)>0\quad\text{for }M\text{ close to }M_{lo}.\qquad\text{(H$_B$)}
\end{equation*}
These hypotheses are proved in the special case of
Proposition~\ref{prop:uq3_special}, but are not established for
the general gross-output-emissions economy.

\begin{proposition}[Counting criterion]
\label{prop:uq3_count}
Assume the standing assumptions of Layer~2 ($\eta<\bar\eta$, the stationary curve on $(M_{lo},M^{\mathrm{nt}}]$),
(H$_E$) and (H$_B$), that $g(M^{\mathrm{nt}})\neq0$, and that $g$ has finitely many zeros, all transversal. Then the number $N$ of
interior stationary points is odd if $g(M^{\mathrm{nt}})<0$ and even if $g(M^{\mathrm{nt}})>0$, and
\[
N=1+2\,\#\{\text{zeros of }g\text{ with }g'>0\}\quad(g(M^{\mathrm{nt}})<0).
\]
If $g(M^{\mathrm{nt}})<0$, equivalently $\tau^{\mathrm R}(M^{\mathrm{nt}},0)>0$ (the right side of Corollary~\ref{cor:secondbest} is positive at the no-tax stationary state), at least one interior stationary point exists. In particular the stationary point is unique if and only if every zero of $g$ satisfies $g'<0$, that is
\begin{equation}
\varphi'(M^*)=F_{22}+\beta F_{11}+(1+\beta)F_{12}<0
\label{eq:uq3_phip}
\end{equation}
at each stationary point, all derivatives evaluated at $(M^*,M^*)$. Writing $\Phi(M,E)$ for static
second-best welfare as a function of the stock and of emissions ($\Phi_E=\mathcal W_\tau/E_\tau$,
$\Phi_M=\mathcal W_M-\mathcal W_\tau E_M/E_\tau$),
\begin{equation}
\varphi'=(1-\gamma)(1-\beta\gamma)\,\Phi_{EE}+(1+\beta-2\beta\gamma)\,\Phi_{ME}+\beta\,\Phi_{MM}.
\label{eq:uq3_phip_Phi}
\end{equation}
\end{proposition}
\begin{proof}
$g$ is continuous with $g>0$ near $M_{lo}$ by (H$_B$); at $M^{\mathrm{nt}}$ it is negative or positive. Between zeros a
transversal $g$ alternates in direction of crossing, which gives the count and the parity. By
\eqref{eq:uq3_g}, $g'=\varphi'$ along the diagonal, and differentiating $\varphi(M)=F_2(M,M)+\beta F_1(M,M)$
gives \eqref{eq:uq3_phip}. For \eqref{eq:uq3_phip_Phi} write $F(M,M')=\Phi\big(M,M'-\gamma M-\bar E\big)$ and
differentiate.
\end{proof}

\begin{remark}[Why local]
\label{rem:uq3_local}
Uniqueness is thus a condition on the sign of $\varphi'$ at the stationary point. For a concave $F$ this
is the statement that the stable root of the linearized Euler equation,
$\beta F_{12}\lambda_s^2+(F_{22}+\beta F_{11})\lambda_s+F_{12}=0$, is below one (when $F_{12}>0$; when $F_{12}\le0$ and
$F$ is strictly concave, $\varphi'<0$ holds automatically). Concavity of $F$ alone does not give it: the strictly
concave quadratic return $F=-\tfrac12M^2-\tfrac14{M'}^2+\tfrac23MM'+dM+eM'$ with $\beta=\tfrac12$ has
$\varphi'\equiv0$, so its Euler residual is constant and the stationary set is either empty or a continuum.
\end{remark}

\subsubsection*{Local optimality}

\begin{proposition}[Second-order condition]
\label{prop:uq3_soc}
Let $(M^*,\tau^*)$ be an interior stationary point and let $H=\begin{pmatrix}F_{11}&F_{12}\\F_{12}&F_{22}\end{pmatrix}$ be the
Hessian of $F$ at $(M^*,M^*)$; $F$ is $C^2$ near this point because $\tau^*>0$ and $\eta<\bar\eta$. If $H$ is
negative definite, the constant path $M_t\equiv M^*$ is a strict local
maximizer of $\sum_t\beta^tF(M_t,M_{t+1})$ among feasible paths with $M_0=M^*$ and $\sup_t|M_t-M^*|<\varepsilon$ for some
$\varepsilon>0$ (a local maximum in the sup norm; paths leaving the tube are not covered), and the quadratic form
$\sum_t\beta^tx_t^\top Hx_t$, with $x_t=(\Delta M_t,\Delta M_{t+1})$ and $\Delta M_0=0$, is negative on bounded
nonzero sequences. Moreover the Riccati equation $\beta P^2+(F_{22}-\beta F_{11})P+F_{12}^2-F_{11}F_{22}=0$ has exactly one root with
$P<0$ and $F_{22}+\beta P<0$, and the linearized optimal policy $\Delta M_{t+1}=\lambda_s\Delta M_t$ has
$\lambda_s=-F_{12}/(F_{22}+\beta P)$, $|\lambda_s|<\beta^{-1/2}$.
\end{proposition}
\begin{proof}
Strict concavity of the quadratic form $q(x,x')=\tfrac12(F_{11}x^2+2F_{12}xx'+F_{22}{x'}^2)$ makes the
linear-quadratic problem $\max\sum\beta^tq(\Delta M_t,\Delta M_{t+1})$ strictly concave, its first-order
condition at $0$ is satisfied, so $0$ is its unique maximizer. For the original problem, $H$ is continuous in
$(M,M')$, so there are $c,\varepsilon>0$ with $H(\xi)\preceq-c\,I$ whenever $|\xi-(M^*,M^*)|<\sqrt2\,\varepsilon$.
Take a feasible path with $M_0=M^*$ and $\sup_t|M_t-M^*|<\varepsilon$, and write $x_t=(\Delta M_t,\Delta M_{t+1})$.
Taylor's theorem gives $F(M_t,M_{t+1})=F^*+F_1\Delta M_t+F_2\Delta M_{t+1}+\tfrac12x_t^\top H(\xi_t)x_t$, and
$F_2=-\beta F_1$ at a stationary point, so the first-order terms telescope:
$\sum_{t=0}^T\beta^t(F_1\Delta M_t+F_2\Delta M_{t+1})=-\beta^{T+1}F_1\Delta M_{T+1}\to0$ because $\Delta M_0=0$ and the path is
bounded. Hence $\sum_t\beta^t[F(M_t,M_{t+1})-F^*]\le-\tfrac c2\sum_t\beta^t|x_t|^2<0$ unless $x_t=0$ for all $t$, that is, unless
the path is constant. This is a local maximum in the sup norm only. The Riccati equation is the Bellman equation of the LQ problem with value
$\tfrac12P x^2$, and the root conditions select the concave value function; $|\lambda_s|<\beta^{-1/2}$ is the transversality
condition.
\end{proof}

\subsubsection*{A tractable case: uniqueness and global optimality}

We next establish uniqueness and global optimality under equal
downstream AI intensities and emission-free compute. These restrictions
allow welfare and emissions to be expressed through a single emissions
variable. We first establish concavity of the implied welfare--emissions
relationship, then use it to characterize the stationary solution and
its optimality.

The general sign of $\varphi'$ is not proved. It is proved when the two downstream sectors have the same AI
intensity and compute is emission-free,
\begin{equation}
\alpha_S=\alpha_M=\alpha,\qquad\phi_E^X=0,
\label{eq:uq3_special}
\end{equation}
for every $\tilde\nu\ge1$, every $\eta\ge0$ with $\Omega=1-\alpha\eta(1-\kappa)>0$, every $\psi\ge0$,
every $\beta,\gamma\in(0,1)$ and $\bar E\ge0$ (these enter $z(E)$, $M_{lo}=\bar E/(1-\gamma)$ and the bound $M_t\ge0$ in part~(e)),
$\omega,\kappa,\zeta$ and every pair $\phi_E^S,\phi_E^M>0$ (the stock-loading of emissions is normalised to one, which loses no generality because any loading can be absorbed by rescaling the emission intensities $\phi_E$). Condition \eqref{eq:uq3_special} makes the two sectors
share a unit cost $c$, so the price level fixes $c$ as a function of $\tau$ alone and the equilibrium is available
in closed form. Notation: $\mathfrak c\equiv\Omega^{-1}-\mathfrak r$, with
\begin{gather}
\hat\zeta\equiv\frac{\zeta(1+\kappa\alpha)}{\Omega},\quad
\hat\zeta_E\equiv\hat\zeta-\zeta=\frac{\zeta\alpha\big(\kappa+\eta(1-\kappa)\big)}{\Omega},\quad
b\equiv\frac{(1-\eta)\psi}{1+\psi},\quad
\mathfrak r\equiv\frac{\alpha(1-\kappa)(1-b)}{\Omega}+\frac{\psi}{1+\psi},
\nonumber\\
\mathfrak c=\frac{1-\alpha(1-\kappa)}{(1+\psi)\Omega},\quad
\mathfrak l\equiv\frac{1-\alpha+\kappa\alpha/\tilde\nu}{1+\psi},
\label{eq:uq3_spconsts}
\end{gather}
and for the emission-weighted tax shares
$\tilde m_j(\lambda)\equiv\lambda\phi_E^j/(1+\lambda\phi_E^j)\in[0,1)$ with $\lambda\equiv\tilde\tau/c\in[0,\infty)$ and $\tilde\tau=\tau/h(M)$ the effective tax,
$\mu_k\equiv\sum_j\omega_j\tilde m_j^k$, $\bar\upsilon=1-\mu_1$, $\mathfrak a\equiv\mu_1-\mu_2$, $V\equiv(\mu_2-\mu_1^2)/\mu_1$,
$\delta\equiv(\mu_1\mu_3-\mu_2^2)/\mu_1$. By Cauchy--Schwarz $V,\delta\ge0$, and $0<\mathfrak a<\mu_1$.
Moreover $\mathfrak c>0$, $\mathfrak l\le\mathfrak c\,\Omega\le\mathfrak c$ because $\tilde\nu\ge1$, and
$0<\hat\zeta_E<\hat\zeta$.

\begin{proposition}[A case with a unique, optimal stationary point]
\label{prop:uq3_special}
Under \eqref{eq:uq3_special}, $\tilde\nu\ge1$ and $\Omega>0$:
\begin{enumerate}
\item[(a)] \emph{Closed form.} $\mathrm{DE}(M,\tau)$ is unique for every $(M,\tau)\in\mathcal T$ (including $\eta>\bar\eta$), and
\begin{equation}
\mathcal W(M,\tau)=-\hat\zeta M+\hat{\mathcal U}(\lambda),\qquad
E(M,\tau)=e^{-\hat\zeta_E M}\hat E(\lambda),
\label{eq:uq3_sep}
\end{equation}
where $\lambda$ solves $\tau e^{\zeta M}=\lambda c(\lambda)$, a strictly increasing bijection $[0,\infty)\to[0,\bar\tau)$, and, up to additive constants,
$\hat{\mathcal U}=-\Omega^{-1}\mathfrak g-\mathfrak r\ln\bar\upsilon-\mathfrak l\,\bar\upsilon$, $\ln\hat E=-(\Omega^{-1}-1)\mathfrak g-\mathfrak r\ln\bar\upsilon+\ln \mathfrak g'$,
$\mathfrak g(\lambda)=\sum_j\omega_j\ln(1+\lambda\phi_E^j)$. In particular (H$_E$) holds: $E_\tau<0$, and
$E_M<0$ because $\hat E$ falls with $\lambda$, which rises with $M$ at a given tax, and $\hat\zeta_E>0$.
\item[(b)] \emph{Concavity of the tax-cost curve.} Put $z\equiv\ln\hat E(\lambda)$, a strictly decreasing function
of $\lambda$, and $Q(z)\equiv\hat{\mathcal U}(\lambda(z))$ on $z\le z_{\max}\equiv\ln\hat E(0)$. Then $Q''<0$, and $0<Q'<1$ for
$z<z_{\max}$ ($\lambda>0$); at $z_{\max}$ the one-sided derivative satisfies $0\le Q'(z_{\max})<1$, and it is $0$ when
$\tilde\nu=1$ and $\eta=0$.
\item[(c)] \emph{Reduced return.} $F(M,M')=Q(z)-\hat\zeta M$ with $z=\ln(M'-\gamma M-\bar E)+\hat\zeta_E M$.
$F$ extends to a concave function on $\{M'>\gamma M+\bar E\}$ and has a negative definite Hessian wherever $\tau>0$.
\item[(d)] \emph{Stationary point.} Interior stationary points solve
\begin{equation}
Q'\big(z(E)\big)=\frac{\beta\hat\zeta E}{(1-\beta\gamma)+\beta\hat\zeta_E E},
\qquad z(E)=\ln E+\hat\zeta_E\,\frac{E+\bar E}{1-\gamma},
\label{eq:uq3_spstat}
\end{equation}
with $z(E)\le z_{\max}$ (the $\tau\ge0$ constraint). The left side is strictly decreasing and the right side strictly
increasing in $E$, so there is at most one solution. A solution with $\tau\ge0$ exists if and only if
\eqref{eq:uq3_spexist} below holds; it is interior ($\tau^*>0$) if and only if the inequality is strict, and with equality
the solution is $E=E_0$, that is $\tau=0$:
\begin{equation}
\frac{\mathfrak c-\mathfrak l}{\mathfrak c+\mathrm{CV}_\phi^2}\ \le\ \frac{\beta\hat\zeta E_0}{(1-\beta\gamma)+\beta\hat\zeta_E E_0},
\qquad
\mathrm{CV}_\phi^2\equiv\frac{\mathrm{Var}_\omega(\phi)}{(\mathbb E_\omega\phi)^2},
\label{eq:uq3_spexist}
\end{equation}
where $E_0=E(M^{\mathrm{nt}},0)$ is the emission level of the economy without tax. If the inequality fails, the stationary equation has no solution
with $\tau\ge0$, and part~(f) shows that $\tau^*=0$ is then optimal from $M^{\mathrm{nt}}$. The left side is $Q'(z_{\max})$, the marginal welfare value of emissions at $\tau=0$; it is $0$ when $\tilde\nu=1$ and $\eta=0$, so the first best always has an interior tax.
\item[(e)] \emph{Optimality.} When \eqref{eq:uq3_spexist} holds strictly, the interior stationary point is the unique maximizer of
$\sum\beta^tF(M_t,M_{t+1})$ from $M_0=M^*$ (global optimality is shown from this initial stock only); $g'<0$ and $\varphi'<0$ at it,
and its Hessian is negative definite. With equality the stationary point is the corner $\tau=0$, its Hessian is not
negative definite, and (e) is not claimed.
\item[(f)] \emph{Corner.} If \eqref{eq:uq3_spexist} fails, that is, if the left side exceeds the right side, then the constant path $M_t\equiv M^{\mathrm{nt}}$ with $\tau_t=0$ maximizes
$\sum\beta^tF(M_t,M_{t+1})$ over all feasible paths ($\tau_t\ge0$) from $M_0=M^{\mathrm{nt}}$.
\end{enumerate}
\end{proposition}

\begin{proof}
(a) With $\alpha_S=\alpha_M$ the unit costs coincide, $c_S=c_M=c$, and \eqref{eq:uq3_price} reads
$\sum_j\omega_j\ln(c+\tilde\tau\phi_E^j)=\sum_j\omega_j\ln\omega_j$ in the effective tax $\tilde\tau=\tau/h$. Put $\lambda=\tilde\tau/c$:
$\ln c=\ln c_0-\mathfrak g(\lambda)$ with $c_0=\prod_j\omega_j^{\omega_j}$, and
$\dd\ln\tilde\tau/\dd\lambda=\sum_j\omega_j/[\lambda(1+\lambda\phi_E^j)]>0$, so $\lambda\mapsto\tilde\tau$ is a strictly
increasing bijection $[0,\infty)\to[0,\bar\tau)$. Then $\upsilon_j=1/(1+\lambda\phi_E^j)=1-\tilde m_j$, $\bar a=\alpha$, and with
$\phi_E^X=0$ one has $\upsilon_X=1$, $\Lambda_W=\Lambda_{W,0}\equiv1-\alpha+\kappa\alpha/\tilde\nu$. Because $c$ depends on $\lambda$ only, \eqref{eq:uq3_y}
and \eqref{eq:uq3_F} are linear in $\ln W$, with coefficient
$(1-\kappa)(1-\eta)+\kappa+(1-\alpha)/\alpha=\Omega/\alpha\ne0$; the equilibrium is unique and
$\ln Y=\Omega^{-1}\big[(1+\kappa\alpha)\ln h+\ln c\big]-\mathfrak r\ln\bar\upsilon+\mathrm{const}$. Since
$\chi L^{1+\psi}=WL/Y=\bar\upsilon\Lambda_{W,0}$, $\mathcal W=\ln Y-\bar\upsilon\Lambda_{W,0}/(1+\psi)$. Finally
$E=(Y/h)\sum_j\omega_j\phi_E^j/P^j=Y(1-\bar\upsilon)/(h\tilde\tau)=e^{\zeta M}Y\,\mathfrak g'(\lambda)/c$, which gives $\ln\hat E$ and
the exponent $-(\hat\zeta-\zeta)M$. This is \eqref{eq:uq3_sep}. At a given $\tau$, $\lambda$ rises with $M$ because
$\tilde\tau=\tau e^{\zeta M}$ does, so $E_M=-\hat\zeta_EE+e^{-\hat\zeta_EM}\hat E'(\lambda)\,\partial_M\lambda<0$ once
$\hat E'<0$ is shown below.

Write $'=\dd/\dd\ln\lambda$. Since $\tilde m_j'=\tilde m_j(1-\tilde m_j)$, $\mu_1'=\mathfrak a$, $\mu_2'=2B$ with
$B\equiv\mu_2-\mu_3$, $\bar\upsilon'=-\mathfrak a$, and $\lambda \mathfrak g'=\mu_1$,
\begin{align}
\hat{\mathcal U}'&=-\frac{\mu_1}{\Omega}+\frac{\mathfrak r \mathfrak a}{\bar\upsilon}+\mathfrak l \mathfrak a,
\qquad
(\ln\hat E)'=-\Big(\frac1\Omega-1\Big)\mu_1+\frac{\mathfrak r \mathfrak a}{\bar\upsilon}-\frac{\mu_2}{\mu_1},
\nonumber\\
\hat{\mathcal U}'-(\ln\hat E)'&=V+\mathfrak l \mathfrak a\equiv\mathcal J>0 .
\label{eq:uq3_dU}
\end{align}
Using $\mu_1-\mathfrak a/\bar\upsilon=\mu_1V/\bar\upsilon$,
\begin{equation}
-(\ln\hat E)'=\mathfrak q\equiv V\,\mathfrak u+\mathfrak c\mu_1>0,\qquad \mathfrak u\equiv1+\frac{\mathfrak r\mu_1}{\bar\upsilon}\ge1 .
\label{eq:uq3_D}
\end{equation}
So $\ln\hat E$ is strictly decreasing in $\lambda$, hence $E_\tau<0$ and $E_M<0$ in (a), and
\begin{equation}
Q'(z)=\frac{\hat{\mathcal U}'}{(\ln\hat E)'}=1-\mathfrak h,\qquad\mathfrak h\equiv\frac{\mathcal J}{\mathfrak q}=\frac{V+\mathfrak l \mathfrak a}{V\mathfrak u+\mathfrak c\mu_1}.
\label{eq:uq3_Qp}
\end{equation}

(b) $\mathfrak h<1$ because $V\le V\mathfrak u$ and $\mathfrak l \mathfrak a<\mathfrak c\mu_1$ ($\mathfrak l\le\mathfrak c$, $\mathfrak a<\mu_1$), and $\mathfrak h>0$; so $0<Q'<1$.
Because $z$ is decreasing in $\lambda$, $Q''<0$ is equivalent to $\mathfrak h'<0$, with $\mathfrak h'\mathfrak q^2=\mathcal J'\mathfrak q-\mathcal J\mathfrak q'$.
Only $\mu_1,\mu_2,\mu_3$ enter. With
$\mathfrak a'=\mathfrak a-2B$, $V'=[2B-2\mu_1\mathfrak a-V\mathfrak a]/\mu_1$ and $\mathfrak u'=\mathfrak r \mathfrak a/\bar\upsilon^2$, three identities hold
(they follow by expanding, using $B=\mu_2\mathfrak a/\mu_1-\delta$ and $V+\mathfrak a/\mu_1=\bar\upsilon$):
\[
V'\mu_1-V\mathfrak a=-2\delta,\qquad
\mathfrak a'\mu_1-\mathfrak a^2=2\mu_1\delta-\mathfrak a\mu_2,\qquad
\mathfrak a'V-\mathfrak a V'=2\delta\,\bar\upsilon-\mathfrak a V\mu_2/\mu_1 .
\]
Hence, expanding $\mathcal J'\mathfrak q-\mathcal J\mathfrak q'$ with $\mathfrak q'=V'\mathfrak u+V\mathfrak u'+\mathfrak c \mathfrak a$ and $\mathcal J'=V'+\mathfrak l \mathfrak a'$,
\begin{align}
\mathfrak h'\mathfrak q^2
&=2\delta\big[-\mathfrak c+\mathfrak l(\bar\upsilon+\mathfrak r\mu_1)+\mathfrak l\mathfrak c\mu_1\big]
-V^2\mathfrak u'-\mathfrak l \mathfrak u\,\frac{\mathfrak a V\mu_2}{\mu_1}-\mathfrak l \mathfrak a V\mathfrak u'-\mathfrak l\mathfrak c \mathfrak a\mu_2 .
\label{eq:uq3_wr}
\end{align}
Every term other than the first is $\le0$, and $-\mathfrak l\mathfrak c \mathfrak a\mu_2<0$. For the first, $\mathfrak r+\mathfrak c=\Omega^{-1}$ and
$\mathfrak l\le\mathfrak c\Omega$ give $\mathfrak l(\bar\upsilon+\mu_1\Omega^{-1})\le\mathfrak c\Omega\bar\upsilon+\mathfrak c\mu_1\le\mathfrak c$, so the bracket is $\le0$
(using $\Omega\le1$, $\bar\upsilon+\mu_1=1$), and $\delta\ge0$. Hence $\mathfrak h'<0$ and $Q''<0$.

(c) Extend $Q$ linearly beyond $z_{\max}$, $\tilde Q(z)=Q(z_{\max})+Q'(z_{\max})(z-z_{\max})$ for $z>z_{\max}$; $\tilde Q$ is
nondecreasing, concave and $C^1$, and equals $Q$ on the feasible set $\{\tau\ge0\}=\{z\le z_{\max}\}$. Now
$z=\ln w+\hat\zeta_E M$ with $w=M'-\gamma M-\bar E>0$ is concave (the logarithm of an affine function plus a linear term), so
$\tilde F=\tilde Q\circ z-\hat\zeta M$ is concave on the convex set $\{w>0\}$. Its Hessian is
$\tilde Q''\nabla z\nabla z^\top-\tilde Q'\,\nabla w\nabla w^\top/w^2$ with $\nabla w=(-\gamma,1)^\top$ and $\nabla z=\nabla w/w+(\hat\zeta_E,0)^\top$, which is not
parallel to $\nabla w$ because $\hat\zeta_E>0$. On $\{z<z_{\max}\}$ both terms are negative semidefinite with independent
kernels, so the Hessian is negative definite there.

(d) With $F=Q(z)-\hat\zeta M$: $F_2=Q'/w$, $F_1=Q'(\hat\zeta_E-\gamma/w)-\hat\zeta$, and $F_2+\beta F_1=0$
gives $Q'=\beta\hat\zeta w/[(1-\beta\gamma)+\beta\hat\zeta_E w]$. At a stationary point $M'=M$, so $w=E=(1-\gamma)M-\bar E$, and
$z=\ln E+\hat\zeta_E M$ with $M=(E+\bar E)/(1-\gamma)$: this is \eqref{eq:uq3_spstat}. $z(E)$ is strictly increasing, $Q'$ is strictly
decreasing in $z$ by (b), the right side is strictly increasing in $E$: at most one root. As $E\downarrow0$, $z\to-\infty$,
$\lambda\to\infty$, $\tilde m_j\to1$, $\mathfrak a,V,\mathcal J\to0$, $\mathfrak q\to\mathfrak c$, so $Q'\to1>$ the right side. The constraint $\lambda\ge0$ is $E\le E_0$ with
$z(E_0)=z_{\max}=\ln\hat E(0)$; a root with $\lambda\ge0$ exists iff left $\le$ right at $E_0$, and it has $\lambda>0$ iff the inequality is
strict (at equality the root is $E_0$ itself). At $\lambda\to0$, $\tilde m_j\approx\lambda\phi_E^j$, $\mathfrak u\to1$,
$V\approx\lambda\,\mathrm{Var}_\omega(\phi)/\mathbb E_\omega\phi$, $\mathfrak a\approx\lambda\mathbb E_\omega\phi$, so
$\mathfrak h(0)=(\mathrm{CV}_\phi^2+\mathfrak l)/(\mathrm{CV}_\phi^2+\mathfrak c)$ and $Q'(z_{\max})=1-\mathfrak h(0)=(\mathfrak c-\mathfrak l)/(\mathfrak c+\mathrm{CV}_\phi^2)$. If
$\tilde\nu=1$ and $\eta=0$ then $\mathfrak l=\mathfrak c\Omega=\mathfrak c$.

(e) By (d), along the curve $g(M)=[(1-\beta\gamma)/w+\beta\hat\zeta_E]\,\big(Q'(z(E))-\tilde\rho(E)\big)$ with $E=(1-\gamma)M-\bar E$,
$w=E$ and $\tilde\rho$ the right side of \eqref{eq:uq3_spstat}. The bracket is positive and the difference is strictly decreasing in $E$, hence in $M$,
so $g'<0$ at the zero, that is $\varphi'<0$. The root is interior, and the Hessian of (c) is negative definite there,
only if \eqref{eq:uq3_spexist} is strict. For optimality use $\tilde F$ of (c). Let $x^*=(M^*,M^*)$. Concavity gives
$F(M_t,M_{t+1})\le F(x^*)+F_1(M_t-M^*)+F_2(M_{t+1}-M^*)$ on every feasible path, and, as $F_2=-\beta F_1$ at the stationary point,
$\sum_{t=0}^T\beta^t[F(M_t,M_{t+1})-F(x^*)]\le F_1(M_0-M^*)-\beta^{T+1}F_1(M_{T+1}-M^*)$. For $M_0=M^*$ the right side tends
to $0$ because feasible stocks are bounded: $M_0=M^*>0$ and $\bar E\ge0$ give $M_t\ge0$ for all $t$, hence
$E\le\hat E(0)e^{-\hat\zeta_EM_t}\le\hat E(0)$ and $M_{t+1}\le\gamma M_t+\hat E(0)+\bar E$.
Hence the constant path is optimal. It is the only optimal path: every segment from $x^*$ contains a piece on which
the Hessian is negative definite, so the tangent inequality is strict for any other feasible path.

(f) Let $E_{\max}(M)\equiv\hat E(0)e^{-\hat\zeta_EM}$ be the emissions at $\tau=0$ and stock $M$. A feasible path has
$M_{t+1}=\gamma M_t+\bar E+e^{z_t-\hat\zeta_EM_t}$ with $z_t\le z_{\max}$ and flow return $Q(z_t)-\hat\zeta M_t$. Relax the
transition to the inequality $c_t\equiv M_{t+1}-\gamma M_t-\bar E-e^{z_t-\hat\zeta_EM_t}\ge0$. The function $e^{z-\hat\zeta_EM}$ is
convex in $(M,z)$, so the relaxed feasible set is convex, and the objective is concave ($Q''<0$ by (b), $-\hat\zeta M$ linear).
The nonconvexity of the original feasible set in $(M,M')$ thus disappears in these variables, and every original path is relaxed-feasible with $c_t=0$.
At the candidate $(M^{\mathrm{nt}},z_{\max})$ one has $e^{z_{\max}-\hat\zeta_EM^{\mathrm{nt}}}=E_0$. Define
$\mu\equiv\beta\hat\zeta/[(1-\beta\gamma)+\beta\hat\zeta_EE_0]>0$ and $\nu\equiv Q'(z_{\max})-\mu E_0$. Then $\mu E_0$ is the right side of
\eqref{eq:uq3_spexist}, so $\nu>0$ exactly when it fails. For any feasible path with $M_0=M^{\mathrm{nt}}$ (it satisfies the relaxed constraint with $c_t=0$), write $\Delta$ for deviations from the candidate.
Concavity of $Q$ gives $Q(z_t)-Q(z_{\max})\le Q'(z_{\max})\Delta z_t$; convexity of the exponential gives
$0\le c_t\le\Delta M_{t+1}-\gamma\Delta M_t-E_0(\Delta z_t-\hat\zeta_E\Delta M_t)$. Adding $\mu$ times the second to the first,
and using $\Delta z_t\le0$, $\nu\ge0$,
\[
\big[Q(z_t)-\hat\zeta M_t\big]-\big[Q(z_{\max})-\hat\zeta M^{\mathrm{nt}}\big]
\le\nu\,\Delta z_t+\mu\,\Delta M_{t+1}+\big(-\hat\zeta-\mu\gamma+\mu\hat\zeta_EE_0\big)\Delta M_t .
\]
By the definition of $\mu$, $-\beta(\hat\zeta+\mu\gamma-\mu\hat\zeta_EE_0)+\mu=0$, so the coefficients of $\Delta M_t$ telescope when weighted by
$\beta^t$, and with $\Delta M_0=0$, $\sum_{t=0}^T\beta^t[\cdots]\le\beta^T\mu\,\Delta M_{T+1}$. Stocks are bounded as in (e)
($M_t\ge0$ and $E\le\hat E(0)$), so the right side tends to $0$ and no feasible path does better than the candidate. (The relaxation is used only for the two
tangent inequalities; the boundedness argument applies to the original, not the relaxed, paths.)
This proves optimality from $M^{\mathrm{nt}}$ only; it does not give uniqueness, and says nothing about other initial stocks.
\end{proof}

\begin{remark}[Where this leaves the first best]
\label{rem:uq3_fb}
At $\tilde\nu=1$, $\eta=0$ the decentralized equilibrium with tax $\tau$ is the planner's allocation under an
emission constraint, so $F=F^{FB}$ and $\tau^*=\mathcal K\mathcal H$. The log-convex program of the first-best
analysis shows $F^{FB}$ is jointly concave in $(M,M')$ for every parameter vector; Proposition~\ref{prop:uq3_special}
adds uniqueness and the sign $\varphi'<0$ in the case \eqref{eq:uq3_special}, and extends it to $\tilde\nu\ge1$, $\eta\ge0$ there.
\end{remark}

\subsubsection*{Persistence near the tractable case}

\begin{proposition}[Persistence away from the closed-form case]
\label{prop:uq3_persist}
Let primitives $\mathfrak p_0$ satisfy \eqref{eq:uq3_special}, $\tilde\nu\ge1$, $\Omega>0$, $\eta<\bar\eta$ at $\mathfrak p_0$, and
strict inequality in \eqref{eq:uq3_spexist}, so that the stationary point $(M^*,\tau^*)$ of Proposition~\ref{prop:uq3_special}
is interior, unique, with $g'<0$ and $H\prec0$. Let $M^{\mathrm{nt}}$ be the no-tax stock at $\mathfrak p_0$. Fix a stock $M_a\in(M_{lo},M^*)$,
that is, an effective tax at $\mathfrak p_0$ above that of the stationary point, and put $I\equiv[M_a,M^{\mathrm{nt}}+\varepsilon_1]$. For
$\varepsilon_1,\varepsilon_2>0$ small enough, let $B$ be the compact tube
$\{(M,\tilde\tau):M\in I,\ |\tilde\tau-\tilde\tau_{ss}(M;\mathfrak p_0)|\le\varepsilon_2\}$ in the effective tax $\tilde\tau=\tau e^{\zeta M}$,
which lies in the domain of analyticity of Proposition~\ref{prop:uq3_de}. There is a neighbourhood $\mathcal N$ of $\mathfrak p_0$, in the space of all
primitives with $\eta<\bar\eta$ (in particular with $\alpha_S\neq\alpha_M$, $\phi_E^X>0$), such that for every $\mathfrak p\in\mathcal N$:
(H$_E$) holds on $B$; the stationary curve $\tau_{ss}(\cdot;\mathfrak p)$ stays in $B$ over $I$ and the no-tax stock
$M^{\mathrm{nt}}(\mathfrak p)\in I$ is continuous in $\mathfrak p$; and there is exactly one stationary point with stock in
$[M_a,M^{\mathrm{nt}}(\mathfrak p)]$, that is with $\tau\ge0$ and stock at least $M_a$. It satisfies $g'<0$ and $H\prec0$.
Nothing is claimed about stationary points with stock below $M_a$, about (H$_E$) outside $B$, or about global
optimality for $\mathfrak p\neq\mathfrak p_0$.
\end{proposition}
\begin{proof}
By Proposition~\ref{prop:uq3_de}, $\mathcal W$ and $E$ are analytic in $(M,\tau)$ and in the primitives (the
implicit function theorem applies because $\Xi'>0$ uniformly). At $\mathfrak p_0$, (H$_E$) holds strictly on $\mathcal T$ by
Proposition~\ref{prop:uq3_special}(a), in particular at $\tau=0$, so it holds on $B$ for $\varepsilon_1,\varepsilon_2$ small, and by continuity on the compact $B$
it persists for $\mathfrak p$ near $\mathfrak p_0$. By the implicit function theorem, $\tau_{ss}(M;\mathfrak p)$ solving
$E+\bar E=(1-\gamma)M$ is $C^1$ in $(M,\mathfrak p)$ and stays in $B$ for $\mathfrak p$ near $\mathfrak p_0$; it is strictly decreasing in $M$ because
$\tau_{ss}'=(1-\gamma-E_M)/E_\tau<0$, so $M^{\mathrm{nt}}(\mathfrak p)$, where it vanishes, is continuous. Hence $g(\cdot;\mathfrak p)$ is $C^1$ in
$(M,\mathfrak p)$ on $I$. At $\mathfrak p_0$, $g>0$ on $(M_{lo},M^*)$ and $g<0$ on $(M^*,M^{\mathrm{nt}}]$, by the proof of
Proposition~\ref{prop:uq3_special}(e), strictly at $M^{\mathrm{nt}}$ because \eqref{eq:uq3_spexist} is strict, and $g'(M^*)<0$. Choose
$\delta>0$ and, shrinking $\varepsilon_1$, such that $g'<0$ on $[M^*-\delta,M^*+\delta]$, $g\ge c>0$ on $[M_a,M^*-\delta]$ and
$g\le-c<0$ on $[M^*+\delta,M^{\mathrm{nt}}+\varepsilon_1]$. These are conditions on fixed compact intervals, open in the $C^1$ topology, so they
hold for $\mathfrak p$ near $\mathfrak p_0$, and then $M^{\mathrm{nt}}(\mathfrak p)>M^*+\delta$. A $C^1$ function that is positive, then strictly
decreasing through the middle interval, then negative has exactly one zero, and it lies in
$[M^*-\delta,M^*+\delta]\subset[M_a,M^{\mathrm{nt}}(\mathfrak p)]$. The Hessian $H$ is continuous in $(M,\mathfrak p)$, hence still negative definite.
\end{proof}

The proposition is qualitative: it gives no explicit neighbourhood. It does not exclude stationary points with stock
below $M_a$ (a higher effective tax); (H$_B$) fixes only the sign of $g$ near $M_{lo}$ and does not rule out further zeros in between.
It also gives local, not global, uniqueness and no global optimality away from $\mathfrak p_0$.

\subsubsection*{Scope of the general results}
\label{app:uq3_num}

The decentralized-equilibrium uniqueness result is analytical. For the
general stationary Ramsey problem, the counting criterion and local
second-order condition are conditional on the stated emission-response
and boundary assumptions. The unrestricted economy has no general
uniqueness or global-optimality theorem here; the special-case result
and compact-domain persistence proposition delimit the established
claims.

\subsubsection*{Extension of the uniqueness discussion to CES technologies}

The one-state Ramsey reduction, the stationary counting criterion of
Proposition~\ref{prop:uq3_count}, and the sufficient second-order
condition of Proposition~\ref{prop:uq3_soc} extend to CES technologies
\emph{provided} a smooth decentralized allocation exists and the
assumptions on emission responses and boundary behavior hold. The
Cobb--Douglas proof of decentralized-equilibrium uniqueness, however,
uses fixed final-demand and AI expenditure shares. Under CES these
shares are endogenous, so the derivative bounds in the Cobb--Douglas
proof do not directly apply. Nor does the separable closed-form proof
of Proposition~\ref{prop:uq3_special} carry over automatically.
Accordingly, this appendix does not claim a general uniqueness theorem
for the CES stationary Ramsey optimum.

\section{Derivations for the Quantitative Model}
\label{app:derivations}

This appendix derives the optimality conditions stated in
Section~\ref{sec:model}: downstream factor demands and
abatement, compute marginal cost, GenAI pricing, and
the decomposition of GenAI rents.

\subsection{Downstream Factor Demands and Abatement}
\label{app:der_downstream}

Substituting the emissions and abatement technologies
\eqref{eq:downstream_emissions}--\eqref{eq:downstream_abatement}
into the profit function \eqref{eq:downstream_profit},
the representative firm in sector $j$ solves
\begin{equation}
\begin{aligned}
\max_{L_t^j,K_t^j,a_t^j,\mu_t^j}\quad
&\left[
P_t^j
-\tau_t(1-\mu_t^j)\frac{\phi_E^j}{1-\Gamma_t}
-\theta_1(\mu_t^j)^{\theta_2}
\right]Y_t^j\\
&\quad-W_tL_t^j-R_tK_t^j-P_t^Aa_t^j,
\end{aligned}
\label{eq:der_downstream_problem}
\end{equation}
where $Y_t^j$ is given by
\eqref{eq:downstream_production}. The bracketed
term is the effective output price
$m_t^j=P_t^j-\mathcal{A}_t^j$, defined in
\eqref{eq:downstream_effective_price}.

\paragraph{Abatement.}
The first-order condition with respect to
$\mu_t^j$, for an interior solution, is
\begin{equation}
\left[
\tau_t\frac{\phi_E^j}{1-\Gamma_t}
-\theta_1\theta_2(\mu_t^j)^{\theta_2-1}
\right]Y_t^j
=0.
\label{eq:der_abatement_foc}
\end{equation}
Solving gives the abatement rule
\eqref{eq:downstream_abatement_foc} for
$\tau_t>0$. At $\tau_t=0$, the marginal
benefit of abatement is zero, and the corner
solution $\mu_t^j=0$ obtains.

Since abatement enters profits only through
the effective output price, its choice is
separable from the input decisions. By the
envelope theorem, input demands can therefore
be derived using the optimized $m_t^j$.

\paragraph{Inputs.}
The Cobb--Douglas technology implies
\begin{align*}
\frac{\partial Y_t^j}{\partial L_t^j}
&=(1-\alpha_j-\beta_j)\frac{Y_t^j}{L_t^j},\\
\frac{\partial Y_t^j}{\partial K_t^j}
&=\beta_j\frac{Y_t^j}{K_t^j},\\
\frac{\partial Y_t^j}{\partial a_t^j}
&=\alpha_j\frac{Y_t^j}{a_t^j}.
\end{align*}
Equating each marginal product, valued at
the effective output price $m_t^j$, to its
corresponding input price gives
\eqref{eq:downstream_labor_demand}--
\eqref{eq:downstream_ai_demand}.

\paragraph{Zero profits.}
Multiplying the three input conditions by
$L_t^j$, $K_t^j$, and $a_t^j$, respectively,
and summing yields
\begin{equation}
\begin{aligned}
W_tL_t^j+R_tK_t^j+P_t^Aa_t^j
&=m_t^j
\bigl[(1-\alpha_j-\beta_j)
+\beta_j+\alpha_j\bigr]Y_t^j\\
&=m_t^jY_t^j.
\end{aligned}
\label{eq:der_zero_profit}
\end{equation}
Thus, factor payments exhaust effective
revenue and downstream profits are zero:
$\Pi_t^j=m_t^jY_t^j-m_t^jY_t^j=0$,
as in \eqref{eq:downstream_zero_profit}.

\subsection{Compute Marginal Cost}
\label{app:der_compute_mc}

Each GenAI provider produces compute using
capital and labour. We derive the cost function
in aggregate terms, using symmetry across
providers.

For a given level of compute $X_t$, cost
minimization requires
\begin{equation}
\begin{aligned}
\min_{L_t^X,K_t^X}\quad
&W_tL_t^X+R_tK_t^X\\
\text{subject to}\quad
&(1-\Gamma_t)A^X
(L_t^X)^{\alpha_X}
(K_t^X)^{1-\alpha_X}\geq X_t.
\end{aligned}
\label{eq:der_compute_costmin}
\end{equation}
The producer takes factor prices $(W_t,R_t)$
and the climate damage factor $\Gamma_t$
as given.

Let $\psi_t$ denote the multiplier on the
output constraint. The first-order conditions
imply
\begin{equation}
W_tL_t^X=\psi_t\alpha_X X_t,
\qquad
R_tK_t^X=\psi_t(1-\alpha_X)X_t.
\label{eq:der_compute_foc}
\end{equation}
Substituting the implied factor demands into
the binding production constraint gives
\[
X_t
=
(1-\Gamma_t)A^X\,\psi_t X_t
\left(\frac{\alpha_X}{W_t}\right)^{\alpha_X}
\left(\frac{1-\alpha_X}{R_t}\right)^{1-\alpha_X},
\]
and therefore
\begin{equation}
\psi_t
=
\frac{c_t^X}{(1-\Gamma_t)A^X},
\end{equation}
where $c_t^X$ is the Cobb--Douglas unit
factor cost defined in
\eqref{eq:compute_unit_factor_cost}.

The multiplier $\psi_t$ is the marginal
factor cost of compute, expressed in units
of the final good. Constant returns imply
total factor payments of
$W_tL_t^X+R_tK_t^X=\psi_tX_t$.
Substituting $\psi_t$ into
\eqref{eq:der_compute_foc} gives the factor
demands
\eqref{eq:compute_labor_demand}--
\eqref{eq:compute_capital_demand}.

Compute production also entails emissions
and abatement costs. From
\eqref{eq:compute_emissions}, one unit of
delivered compute generates
$(1-\mu_t^X)\phi_E^X/(1-\Gamma_t)$
units of emissions, on which the producer
pays the carbon tax $\tau_t$.
Abatement costs per unit of compute are
$\theta_1(\mu_t^X)^{\theta_2}$.
The additional per-unit cost is therefore
\begin{equation}
\mathcal{A}_t^X
=
\tau_t\frac{\phi_E^X}{1-\Gamma_t}
(1-\mu_t^X)
+\theta_1(\mu_t^X)^{\theta_2}.
\end{equation}
Adding this cost to $\psi_t$ gives the
marginal cost of compute
\eqref{eq:compute_marginal_cost}. The provider chooses abatement to minimize
$\mathcal{A}_t^X$. For an interior solution,
the first-order condition is
\begin{equation}
\theta_1\theta_2
(\mu_t^X)^{\theta_2-1}
=
\tau_t\frac{\phi_E^X}{1-\Gamma_t},
\end{equation}
which yields \eqref{eq:compute_abatement_foc}.
At $\tau_t=0$, optimal abatement is zero.
The abatement rates are restricted to
$[0,1]$, so the upper bound applies if
the interior solution exceeds one.

\subsection{AI-Service Marginal Cost and Pricing}
\label{app:der_pricing}

\paragraph{Marginal cost of AI services.}

Each GenAI provider combines its own compute
with the common, nonrival data flow $D_t$
according to \eqref{eq:ai_bundle_variety}.
The provider takes aggregate data as given
and expands its variety by using additional
compute. Differentiating the symmetric AI-service
technology \eqref{eq:ai_bundle} with respect
to compute yields
\begin{equation}
\begin{aligned}
\frac{\partial A_t}{\partial X_t}
&=
\frac{B_A}{\bar X}
\left[
\kappa(X_t/\bar X)^\rho
+(1-\kappa)(D_t/\bar D)^\rho
\right]^{1/\rho-1}
\kappa(X_t/\bar X)^{\rho-1}\\
&=
\frac{
\kappa(X_t/\bar X)^\rho
}{
\kappa(X_t/\bar X)^\rho
+(1-\kappa)(D_t/\bar D)^\rho
}
\frac{A_t}{X_t}\\
&=
\Theta_t\frac{A_t}{X_t},
\end{aligned}
\label{eq:der_dAdX}
\end{equation}
where $\Theta_t$ is defined in
\eqref{eq:compute_share}. Since data are available without payment,
the provider's marginal production cost
is the compute expenditure required to
produce one additional unit of its variety.
Under symmetry, this gives
\begin{equation}
MC_t^A
=
\frac{MC_t^X}{\partial A_t/\partial X_t}
=
\frac{MC_t^XX_t}{\Theta_tA_t}.
\label{eq:der_MCA}
\end{equation}

\paragraph{Firm problem and pricing.}

Each provider $i$ chooses its variety price
$p_t(i)$ and compute input $X_t(i)$ to
maximize profits:
\begin{equation}
\max_{p_t(i),X_t(i)}
\quad
p_t(i)a_t(i)-MC_t^XX_t(i),
\label{eq:der_genai_problem}
\end{equation}
subject to its production technology
\eqref{eq:ai_bundle_variety} and the
variety demand schedule
\begin{equation}
a_t(i)
=
\left(
\frac{p_t(i)}{P_t^A}
\right)^{-\varepsilon_A}A_t.
\label{eq:der_genai_demand}
\end{equation}
The provider takes the aggregate AI
composite $A_t$, the price index $P_t^A$,
the nonrival data flow $D_t$, and the
marginal cost of compute $MC_t^X$
as given. The demand elasticity $\varepsilon_A>1$
implies marginal revenue of
\begin{equation}
MR_t(i)
=
p_t(i)
\left(1-\frac{1}{\varepsilon_A}\right)
=
\frac{p_t(i)}{\nu_A},
\end{equation}
where
$\nu_A=\varepsilon_A/(\varepsilon_A-1)$
is the gross markup defined in
\eqref{eq:genai_markup}.

An additional unit of compute increases
the provider's variety output by
$\partial a_t(i)/\partial X_t(i)$.
Equating the marginal revenue generated
by this additional output to its compute
cost gives
\begin{equation}
\frac{p_t(i)}{\nu_A}
\frac{\partial a_t(i)}{\partial X_t(i)}
=
MC_t^X.
\label{eq:der_genai_foc}
\end{equation}
Equivalently,
\begin{equation}
p_t(i)
=
\nu_A
\frac{MC_t^X}{
\partial a_t(i)/\partial X_t(i)
}.
\end{equation}
In symmetric equilibrium,
$p_t(i)=P_t^A$ and $a_t(i)=A_t$.
Using \eqref{eq:der_dAdX}, the pricing
condition becomes
\begin{equation}
P_t^A
=
\nu_A
\frac{MC_t^XX_t}{\Theta_tA_t},
\end{equation}
which is the pricing rule
\eqref{eq:genai_pricing}. The elasticity $\varepsilon_A$ determines
the markup across differentiated varieties,
while the compute--data technology determines
the marginal cost of producing each variety.

\subsection{GenAI Rent Decomposition}
\label{app:der_rents}

GenAI profits are revenue minus total
compute costs, since the providers do
not compensate households for data:
\begin{equation}
\Pi_t^A
=
P_t^AA_t-MC_t^XX_t.
\end{equation}
Because compute production has constant
returns, $MC_t^XX_t$ includes factor
payments, carbon-tax liabilities, and
abatement expenditures. Using the pricing rule
\eqref{eq:genai_pricing},
\[
MC_t^XX_t
=
\frac{\Theta_t}{\nu_A}P_t^AA_t.
\]
Substitution gives
\begin{equation}
\Pi_t^A
=
P_t^AA_t
-\frac{\Theta_t}{\nu_A}P_t^AA_t
=
\left(1-\frac{\Theta_t}{\nu_A}\right)
P_t^AA_t,
\label{eq:der_profit}
\end{equation}
which is \eqref{eq:genai_profit}. To distinguish the two sources of
rents, note that
\[
1-\frac{\Theta_t}{\nu_A}
=
\left(1-\frac{1}{\nu_A}\right)\Theta_t
+(1-\Theta_t).
\]
Consequently,
\begin{equation}
\Pi_t^A
=
\underbrace{
\left(1-\frac{1}{\nu_A}\right)
\Theta_tP_t^AA_t
}_{\text{markup rent}}
+
\underbrace{
(1-\Theta_t)P_t^AA_t
}_{\text{data rent}},
\end{equation}
as in \eqref{eq:genai_profit_decomposition}. The decomposition follows from Euler's
theorem for the constant-returns
compute--data technology:
\begin{equation}
A_t
=
\frac{\partial A_t}{\partial X_t}X_t
+
\frac{\partial A_t}{\partial D_t}D_t.
\end{equation}
Compute accounts for the fraction
$\Theta_t$ of the bundle's marginal
value, while data account for
$1-\Theta_t$. The first component of profits is the
difference between the revenue attributed
to compute and its full production cost:
\begin{equation}
\Theta_tP_t^AA_t-MC_t^XX_t
=
(\nu_A-1)MC_t^XX_t.
\end{equation}
This is the markup rent.

The second component is the value
attributed to the unpriced data input:
\begin{equation}
(1-\Theta_t)P_t^AA_t
=
P_t^A\frac{\partial A_t}{\partial D_t}D_t.
\end{equation}
This is the data rent. At $\nu_A=1$, the markup rent vanishes,
but the data rent remains positive
whenever data contribute to AI production.
Thus, market power and uncompensated
data are distinct sources of GenAI rents.

\section{An Alternative Market Structure: In-House AI}
\label{app:modelA}

The quantitative baseline of Section~\ref{sec:model}
places market power in the upstream GenAI sector.
Providers combine compute and data into AI services
sold at a markup $\nu_A$, while downstream firms
operate under perfect competition. This appendix considers an alternative in which
downstream firms purchase compute at marginal cost
and develop AI in-house using aggregate data.
Market power instead arises in downstream production,
through sectoral markups $\nu_S$ and $\nu_M$.
Consequently, both markup rents and the returns
to unpriced data accrue to downstream firms
rather than GenAI providers. The comparison illustrates how the location of
market power and the ownership of data rents
affect emissions, the social cost of carbon,
and optimal carbon taxation.

\begin{table}[H]
\centering
\small
\renewcommand{\arraystretch}{1.25}
\begin{tabular}{@{}p{0.20\textwidth}p{0.36\textwidth}p{0.36\textwidth}@{}}
\toprule
& \textbf{Baseline}
& \textbf{In-house variant (this appendix)}\\
\midrule

Who makes AI
& GenAI providers combine compute and data
  and sell AI services at $P^A$
& Downstream firms purchase compute $x^{X,j}$
  and assemble their own AI bundles $a^j$\\

AI market
& Economy-wide AI-service composite,
  $A=a^S+a^M$
& Sector-specific AI bundles $a^S,a^M$\\

Market power
& Upstream: GenAI providers charge $\nu_A$;
  downstream firms are competitive
& Downstream: firms charge $\nu_j$;
  compute is supplied at marginal cost\\

Rents
& Markup and data rents accrue upstream
  \eqref{eq:genai_profit_decomposition}
& Markup and data rents accrue downstream
  \eqref{eq:A_profit_decomposition}\\

No-AI limit ($\alpha_j\to0$)
& Competitive benchmark
  (Remark~\ref{rem:no_ai_benchmark})
& Marked-up benchmark:
  downstream markups persist\\

\bottomrule
\end{tabular}
\caption{Baseline versus the in-house AI variant.}
\label{tab:modelA_glance}
\end{table}

The household, final-good, and climate blocks
are unchanged from Section~\ref{sec:model},
except that downstream profits
$\Pi_t^S+\Pi_t^M$ replace GenAI profits
$\Pi_t^A$ in the household budget constraint
\eqref{eq:hh_budget}.
We describe the production and market structures
that differ from the baseline.

\paragraph{Downstream sectors under monopolistic competition.}

Each downstream sector $j\in\{S,M\}$ consists
of a unit mass of firms producing differentiated
varieties $y_t^j(i)$, $i\in[0,1]$.
These varieties are aggregated into a sectoral
composite using a Dixit--Stiglitz technology:
\begin{equation}
  Y_t^j
  =
  \left[
    \int_0^1
    y_t^j(i)^{(\varepsilon_j-1)/\varepsilon_j}\,di
  \right]^{\varepsilon_j/(\varepsilon_j-1)},
  \qquad \varepsilon_j>1,
  \label{eq:A_variety_aggregator}
\end{equation}
where $\varepsilon_j$ is the elasticity of
substitution between varieties. The corresponding sectoral price index is
\[
P_t^j
=
\left[
\int_0^1 p_t^j(i)^{1-\varepsilon_j}\,di
\right]^{1/(1-\varepsilon_j)},
\]
and demand for variety $i$ is
\[
y_t^j(i)
=
\left(
\frac{p_t^j(i)}{P_t^j}
\right)^{-\varepsilon_j}Y_t^j.
\]
The constant-elasticity demand schedule
implies a gross markup
\begin{equation}
  \nu_j
  \equiv
  \frac{\varepsilon_j}{\varepsilon_j-1}
  >1.
  \label{eq:A_markup}
\end{equation}

\paragraph{Technology.}

Each downstream variety producer purchases
compute $x_t^{X,j}(i)$ at price $p_t^X$
and combines it with the common, nonrival
data flow $D_t$ to produce its own AI bundle.
Taking aggregate data as given, the firm
produces according to
\begin{align}
  y_t^j(i)
  &=
  (1-\Gamma_t)
  \bigl(a_t^j(i)\bigr)^{\alpha_j}
  \bigl(k_t^j(i)\bigr)^{\beta_j}
  \bigl(\ell_t^j(i)\bigr)^{1-\alpha_j-\beta_j},
  \label{eq:A_production}\\
  a_t^j(i)
  &=
  \left[
    \kappa_j
    \bigl(x_t^{X,j}(i)\bigr)^{\rho_j}
    +(1-\kappa_j)D_t^{\rho_j}
  \right]^{1/\rho_j},
  \label{eq:A_bundle}
\end{align}
where $\kappa_j$ and $\rho_j$ govern the
relative contribution and substitutability
of compute and data. As in the baseline,
$\rho_j<0$ implies complementarity between
the two inputs
\parencite{demirer_data_2024}. Emissions and abatement follow
\eqref{eq:downstream_emissions}--
\eqref{eq:downstream_abatement},
applied at the variety level.

\paragraph{Firm problem and optimality.}

Each variety producer chooses its price,
labour, capital, compute, and abatement
to maximize profits:
\begin{equation}
\begin{aligned}
\max_{\{
p_t^j(i),\ell_t^j(i),k_t^j(i),
x_t^{X,j}(i),\mu_t^j(i)
\}}
\quad
\Pi_t^j(i)
={}&p_t^j(i)y_t^j(i)
-W_t\ell_t^j(i)\\
&-R_tk_t^j(i)
-p_t^Xx_t^{X,j}(i)\\
&-\tau_t e_t^j(i)-z_t^j(i),
\end{aligned}
\label{eq:A_profit}
\end{equation}
subject to its production technology,
emissions and abatement functions,
and variety demand. The firm takes aggregate data, climate
damages, factor and compute prices,
and the carbon tax as given.
Under symmetric monopolistic competition,
marginal revenue equals $P_t^j/\nu_j$.
The effective output price relevant
for input choices is therefore
\begin{equation}
  m_t^j
  \equiv
  \frac{P_t^j}{\nu_j}
  -\mathcal{A}_t^j,
  \label{eq:A_effective_price}
\end{equation}
where $\mathcal{A}_t^j$ is the per-unit
carbon-tax and abatement cost defined in
\eqref{eq:downstream_carbon_cost}. Relative to the competitive downstream
sector of the baseline
\eqref{eq:downstream_effective_price},
the markup lowers the marginal revenue
from additional output. To characterize compute demand, define
the compute share of the sectoral AI bundle:
\begin{equation}
  \Theta_t^j
  \equiv
  \frac{
    \kappa_j(x_t^{X,j})^{\rho_j}
  }{
    \kappa_j(x_t^{X,j})^{\rho_j}
    +(1-\kappa_j)D_t^{\rho_j}
  },
  \qquad
  s_t^{D,j}\equiv1-\Theta_t^j.
  \label{eq:A_compute_share}
\end{equation}
The term $s_t^{D,j}$ measures the
contribution of data to the marginal
value of the AI bundle.

In symmetric equilibrium, the factor
demand conditions are
\begin{align}
  W_t
  &=
  m_t^j(1-\alpha_j-\beta_j)
  \frac{Y_t^j}{L_t^j},
  \label{eq:A_labor_demand}\\
  R_t
  &=
  m_t^j\beta_j
  \frac{Y_t^j}{K_t^j},
  \label{eq:A_capital_demand}\\
  p_t^X
  &=
  m_t^j\alpha_j
  \frac{Y_t^j}{x_t^{X,j}}
  \Theta_t^j.
  \label{eq:A_compute_demand}
\end{align}
The abatement condition is unchanged
from \eqref{eq:downstream_abatement_foc},
since the firm balances the marginal
cost of abatement against the carbon
tax savings from reducing emissions.

\paragraph{Profits: markup rents and data rents.}

The factor demand conditions imply that
payments to priced inputs equal
$m_t^j(1-\alpha_j s_t^{D,j})Y_t^j$.
After accounting for carbon-tax and
abatement expenditures, sectoral profits are
\[
\Pi_t^j
=
(P_t^j-\mathcal{A}_t^j)Y_t^j
-m_t^j(1-\alpha_j s_t^{D,j})Y_t^j.
\]
The compute--data technology attributes
a share $\alpha_j s_t^{D,j}$ of the
marginal value of output to unpriced data.
Using this relationship and
\eqref{eq:A_effective_price},
profits decompose into
\begin{equation}
  \Pi_t^j
  =
  \underbrace{
    \left(1-\frac{1}{\nu_j}\right)
    \bigl(1-\alpha_j s_t^{D,j}\bigr)
    P_t^jY_t^j
  }_{\text{markup rents}}
  +
  \underbrace{
    \bigl(P_t^j-\mathcal{A}_t^j\bigr)
    \alpha_j s_t^{D,j}Y_t^j
  }_{\text{data rents}}.
  \label{eq:A_profit_decomposition}
\end{equation}

The first term captures rents from
downstream market power on priced inputs.
The second captures the productive value
of data for which firms pay no compensation.
At $\nu_j=1$, markup rents vanish, while
data rents remain whenever data contribute
positively to production. This is the downstream counterpart of
\eqref{eq:genai_profit_decomposition}.
Both specifications generate markup and
data rents, but their recipients differ:
they accrue upstream in the baseline and
downstream in the in-house variant.
Profits are rebated lump-sum to households.

\paragraph{Competitive compute supply.}

A representative compute producer operates
the technologies
\eqref{eq:compute_production}--
\eqref{eq:compute_abatement}
of the baseline, but sells compute under
perfect competition. The compute price
therefore equals marginal cost:
\begin{equation}
  p_t^X
  =
  MC_t^X
  =
  \frac{c_t^X}{(1-\Gamma_t)A^X}
  +\mathcal{A}_t^X,
  \qquad
  \Pi_t^X=0,
  \label{eq:A_compute_pricing}
\end{equation}
where $c_t^X$ and $\mathcal{A}_t^X$
are defined in
\eqref{eq:compute_unit_factor_cost}--
\eqref{eq:compute_marginal_cost}. Factor demands follow
\eqref{eq:compute_labor_demand}--
\eqref{eq:compute_capital_demand},
and aggregate compute market clearing requires
\begin{equation}
  X_t=x_t^{X,S}+x_t^{X,M},
\end{equation}
replacing the AI-service market-clearing
condition \eqref{eq:ai_market_clearing}
of the baseline.

\paragraph{Implications for the comparison.}

The main distinction between the two
specifications is where AI is produced
and market power exercised. In the baseline,
GenAI providers combine compute and data
and sell AI services at a markup.
In the in-house variant, compute is supplied
competitively, while downstream firms
assemble AI and charge markups on
their sectoral output. This distinction also changes the appropriate
no-AI benchmark. As $\alpha_j\to0$,
downstream markups persist in the in-house
variant, whereas the baseline converges
to a competitive economy
(Remark~\ref{rem:no_ai_benchmark}).
Consequently, each specification must be
evaluated relative to its own no-AI benchmark. Finally, downstream markups distort the
prices of services and manufacturing directly,
whereas upstream market power operates through
the price of AI services. These different
channels can change how carbon taxation
interacts with existing distortions.

\section{Quantitative Model: The First-Best Planner}
\label{app:planner}

This appendix states the social planner's problem for the quantitative model of
Section~\ref{sec:model} and derives the first-order conditions reported in
Section~\ref{subsec:first_best}, including the social cost of carbon of
Proposition~\ref{prop:scc}.

\subsection{Problem and Lagrangian}

The planner chooses
$\{C_t,L_t,K_{t+1},M_{t+1},X_t,D_t\}$ together with
$\{L_t^j,K_t^j,a_t^j,\mu_t^j,Y_t^j\}_{j\in\{S,M\}}$ and
$\{L_t^X,K_t^X,\mu_t^X\}$ to maximize \eqref{eq:hh_objective} subject to the
technologies and resource constraints of Section~\ref{sec:model}. Substituting
the abatement-cost functions \eqref{eq:downstream_abatement} and
\eqref{eq:compute_abatement} into the resource constraint
\eqref{eq:aggregate_resource_constraint}, and emissions
\eqref{eq:downstream_emissions}, \eqref{eq:compute_emissions} and
\eqref{eq:total_emissions} into the climate law of motion
\eqref{eq:climate_law_motion}, the Lagrangian is
\begin{align}
  \mathcal{L}
  =\;
  &\sum_{t=0}^{\infty}\beta^t
  \Bigg\{
    \frac{C_t^{1-\sigma}}{1-\sigma}
    -\chi\frac{L_t^{1+\psi}}{1+\psi}
  \notag\\[2pt]
  &\quad
  +\lambda_t
  \Bigg[
    \mathcal{Y}\bigl(Y_t^S,Y_t^M\bigr)
    -C_t
    -K_{t+1}+(1-\delta)K_t
    -\theta_1\bigl(\mu_t^X\bigr)^{\theta_2}X_t
    -\sum_{j}\theta_1\bigl(\mu_t^j\bigr)^{\theta_2}Y_t^j
  \Bigg]
  \notag\\[2pt]
  &\quad
  +\lambda_t\sum_{j}p_t^j
  \Bigl[
    (1-\Gamma_t)\bigl(a_t^j\bigr)^{\alpha_j}\bigl(K_t^j\bigr)^{\beta_j}
    \bigl(L_t^j\bigr)^{1-\alpha_j-\beta_j}-Y_t^j
  \Bigr]
  \notag\\[2pt]
  &\quad
  +\lambda_tp_t^X\Bigl[(1-\Gamma_t)A^X(L_t^X)^{\alpha_X}(K_t^X)^{1-\alpha_X}-X_t\Bigr]
  +\lambda_tp_t^A\Bigl[A(X_t,D_t)-a_t^S-a_t^M\Bigr]
  \notag\\[2pt]
  &\quad
  +\lambda_tv_{D,t}\Bigl[C_t^{\eta}-D_t\Bigr]
  \notag\\[2pt]
  &\quad
  +\lambda_tW_t\Bigl[L_t-L_t^S-L_t^M-L_t^X\Bigr]
  +\lambda_tR_t\Bigl[K_t-K_t^S-K_t^M-K_t^X\Bigr]
  \notag\\[2pt]
  &\quad
  +\lambda_t\mathrm{SCC}_t
  \Bigl[
    M_{t+1}-\gamma M_t
    -\Bigl(
      (1-\mu_t^X)\frac{\phi_E^X}{1-\Gamma_t}X_t
      +\textstyle\sum_{j}(1-\mu_t^j)\frac{\phi_E^j}{1-\Gamma_t}Y_t^j
    \Bigr)
    -\bar{E}
  \Bigr]
  \Bigg\},
  \label{eq:app_planner_lagrangian}
\end{align}
with $\Gamma_t=\Gamma(M_t)$, $\mathcal{Y}(\cdot)$ the final-good aggregator
\eqref{eq:final_aggregator}, and
$A(X_t,D_t)\equiv B_A\bigl[\kappa (X_t/\bar X)^{\rho}+(1-\kappa)(D_t/\bar D)^{\rho}\bigr]^{1/\rho}$
the AI bundle \eqref{eq:ai_bundle}, with marginal products $\partial_XA_t$ and
$\partial_DA_t$. As in the benchmark model (Appendix~\ref{app:toy_scc_derivation}), each
multiplier is written as $\lambda_t$, the multiplier on the resource constraint,
times a shadow value in final-good units: $p_t^j$, $p_t^X$ and $p_t^A$ for
sector output, compute and the AI service, $v_{D,t}$ for data, $W_t$ and $R_t$
for labour and capital, and $\mathrm{SCC}_t$ for the carbon stock, the social cost of
carbon \eqref{eq:planner_stock_costate}, so every appearance
of the climate multiplier is a price per unit of emissions.

\subsection{Static Conditions}

\paragraph{Sectoral output.}
$Y_t^j$ enters the final-good aggregator, its own technology constraint, the
abatement bill, and emissions. Collecting,
\begin{equation}
  p_t^j
  =
  P_t^j
  -\mathrm{SCC}_t\bigl(1-\mu_t^j\bigr)\frac{\phi_E^j}{1-\Gamma_t}
  -\theta_1\bigl(\mu_t^j\bigr)^{\theta_2},
  \qquad
  P_t^j\equiv\frac{\partial\mathcal{Y}}{\partial Y_t^j},
  \label{eq:planner_sector_value}
\end{equation}
so that sectoral output is worth its marginal
product in final-good production, net of the climate cost of the emissions it
carries (per unit of damaged output, $\phi_E^j/(1-\Gamma_t)$) and of the resources its abatement absorbs.

\paragraph{Abatement.}
Differentiating in $\mu_t^j$, the resource cost and the emission saving balance,
\begin{equation}
  \lambda_t\theta_1\theta_2\bigl(\mu_t^j\bigr)^{\theta_2-1}Y_t^j
  =
  \lambda_t\,\mathrm{SCC}_t\,\frac{\phi_E^j}{1-\Gamma_t}Y_t^j
  \qquad\Longrightarrow\qquad
  \mu_t^j
  =
  \left[\frac{\mathrm{SCC}_t\phi_E^j}{(1-\Gamma_t)\theta_1\theta_2}\right]^{1/(\theta_2-1)},
  \label{eq:planner_abatement}
\end{equation}
and identically for $\mu_t^X$ with $\phi_E^X$. This is the private condition
\eqref{eq:downstream_abatement_foc} with $\tau_t$ replaced by
$\mathrm{SCC}_t$, so the abatement margin is decentralized by the carbon tax
alone.

\paragraph{Factors.}
Differentiating in $L_t^j$, $K_t^j$, $L_t^X$ and $K_t^X$,
\begin{align}
  W_t
  &=
  p_t^j\bigl(1-\alpha_j-\beta_j\bigr)\frac{Y_t^j}{L_t^j}
  =
  p_t^X\,\alpha_X\frac{X_t}{L_t^X},
  \label{eq:app_planner_labour_prices}\\
  R_t
  &=
  p_t^j\,\beta_j\frac{Y_t^j}{K_t^j}
  =
  p_t^X\bigl(1-\alpha_X\bigr)\frac{X_t}{K_t^X}.
  \label{eq:app_planner_capital_prices}
\end{align}
Constant returns in compute then give
$p_t^XX_t=W_tL_t^X+R_tK_t^X$, the full factor cost of compute,
which is the object that appears in the social cost of carbon.

\paragraph{The AI service and compute.}
Differentiating in $a_t^j$ equates the marginal value of the AI service across
its two users,
\begin{equation}
  p_t^A
  =
  p_t^j\,\alpha_j\frac{Y_t^j}{a_t^j},
  \qquad j\in\{S,M\},
  \label{eq:app_planner_ai_demand}
\end{equation}
and differentiating in $X_t$, which enters the AI bundle, its own technology,
the abatement bill and emissions,
\begin{equation}
  p_t^A\partial_XA_t
  =
  p_t^X
  +\mathrm{SCC}_t\bigl(1-\mu_t^X\bigr)\frac{\phi_E^X}{1-\Gamma_t}
  +\theta_1\bigl(\mu_t^X\bigr)^{\theta_2},
  \label{eq:planner_compute}
\end{equation}
the planner's value of the AI service equals the full social cost of compute: its unit
factor cost, the climate cost of the emissions it generates, and its abatement resources.

\subsection{Intertemporal Conditions}

\paragraph{Consumption and the data wedge.}
Consumption enters utility, the resource constraint, and the data flow. The
first-order condition in $D_t$ gives $v_{D,t}=p_t^A\partial_DA_t$, the value of one
more unit of data in producing the AI service, and the one in $C_t$ gives
\begin{equation}
  C_t^{-\sigma}
  =
  \lambda_t
  \Bigl[1-v_{D,t}\,D_{C,t}\Bigr],
  \qquad
  v_{D,t}=p_t^A\partial_DA_t,
  \qquad
  D_{C,t}=\eta\frac{D_t}{C_t},
  \label{eq:app_planner_consumption}
\end{equation}
the counterpart of \eqref{eq:app_toy_c}. The planner's
marginal utility of consumption falls short of the shadow value of the good
because consuming also produces data. The decentralized household, which takes
$D_t$ as given, sets $C_t^{-\sigma}=\lambda_t$ instead, and this gap is what the
data subsidy of \eqref{eq:firstbest_policy_quant} closes.

\paragraph{Labour.}
Differentiating in $L_t$,
\begin{equation}
  \chi L_t^{\psi}=\lambda_tW_t
  =
  \frac{C_t^{-\sigma}W_t}{1-v_{D,t}D_{C,t}},
  \label{eq:app_planner_labour}
\end{equation}
against the private condition \eqref{eq:labor_supply},
$\chi L_t^{\psi}=C_t^{-\sigma}W_t$. The planner works more at a given wage,
because additional hours finance the consumption that generates data.

\paragraph{Capital.}
Differentiating in $K_{t+1}$ gives the Euler equation
\begin{equation}
  \lambda_t=\beta\lambda_{t+1}\bigl[(1-\delta)+R_{t+1}\bigr].
  \label{eq:app_planner_euler}
\end{equation}

\subsection{The Carbon Costate and the Social Cost of Carbon}

The stock $M_{t+1}$ appears in the date-$t$ climate constraint and, one period
later, in the damage factor $1-\Gamma(M_{t+1})$ multiplying all three
production technologies as well as in the date-$(t+1)$ climate constraint.
Since
$\partial Y_{t+1}^j/\partial M_{t+1}=-g_{t+1}Y_{t+1}^j$ with
$g_t\equiv\Gamma'(M_t)/(1-\Gamma_t)$, and likewise for $X_{t+1}$, and since gross-output
emissions depend on the stock directly, $\partial E_{t+1}/\partial M_{t+1}=g_{t+1}E_{t+1}$
for every emitter, compute included, the first-order condition in $M_{t+1}$ is
$\lambda_t\mathrm{SCC}_t=\beta\lambda_{t+1}\bigl[(\gamma+g_{t+1}E_{t+1})\mathrm{SCC}_{t+1}+\Phi_{t+1}\bigr]$, that is
\begin{equation}
  \mathrm{SCC}_t
  =
  \beta\,\frac{\lambda_{t+1}}{\lambda_t}
  \Bigl[\bigl(\gamma+g_{t+1}E_{t+1}\bigr)\mathrm{SCC}_{t+1}+\Phi_{t+1}\Bigr],
  \qquad
  \Phi_t
  \equiv
  g_t
  \left[\sum_{j}p_t^jY_t^j+p_t^XX_t\right],
  \label{eq:app_planner_costate}
\end{equation}
which is \eqref{eq:planner_stock_costate}. Each period contributes the damage
flow $\Phi$ done to downstream production and to compute production, valued at
shadow prices; the term in $(\gamma+g_{t+1}E_{t+1})\mathrm{SCC}_{t+1}$ carries the surviving stock
forward, with the second part pricing the extra emissions that a higher stock induces
because damages do not destroy the emissions already produced.

\paragraph{Solving the costate forward.}
Iterating \eqref{eq:app_planner_costate} forward and imposing the transversality
condition $\lim_{k\to\infty}(\beta\gamma)^k\lambda_{t+k}\mathrm{SCC}_{t+k}=0$,
\begin{equation}
  \mathrm{SCC}_t
  =
  \sum_{k=0}^{\infty}\beta^{\,k+1}
  \Bigl[\prod_{i=1}^{k}\bigl(\gamma+g_{t+i}E_{t+i}\bigr)\Bigr]
  \frac{\lambda_{t+1+k}}{\lambda_t}\,\Phi_{t+1+k},
  \label{eq:app_costate_forward}
\end{equation}
so the shadow value of the stock is the discounted stream of damage the
marginal tonne does over its atmospheric lifetime: a fraction $\gamma^k$ of it
survives $k$ periods (the emission feedback $g E$ adds to the decay factor), and each
surviving unit destroys $\Phi$. Here $\Phi$ is
already in final-good units, because the shadow values inside it are.

Use the Euler equation \eqref{eq:app_planner_euler} to write
$\lambda_{t+1+k}/\lambda_t=\prod_{i=1}^{k+1}
\bigl[\beta(1-\delta+R_{t+i})\bigr]^{-1}$. The discount factors $\beta$ cancel,
\begin{equation}
  \mathrm{SCC}_t
  =
  \sum_{k=0}^{\infty}
  \left[\prod_{i=1}^{k}\bigl(\gamma+g_{t+i}E_{t+i}\bigr)\right]
  \left[
    \prod_{i=1}^{k+1}\frac{1}{1-\delta+R_{t+i}}
  \right]
  \Phi_{t+1+k}.
  \label{eq:scc_path}
\end{equation}
Future damages are therefore discounted at the return on capital, not at the
rate of time preference. Here $R_{t+i}$ is the planner's shadow return, which
equals the market return when the first best is decentralised. Damages are
further attenuated by
carbon decay. This is the discrete-time counterpart of the costate
representation in GHKT and
\textcite{bourany2025inequality}: there the corresponding object is an
integral in which a pulse decays at $\delta_s$ and is discounted at $r^{\ast}$
net of growth, here a sum in which it decays at $\gamma$ and is discounted at
$1-\delta+R$.\footnote{Two structural differences from that lineage are worth
recording. First, damages there run through a temperature state, so the carbon
costate is driven by a second costate on temperature; here $\Gamma$ is a
function of the stock directly, and the chain has one stage rather than two.
Second, damages there fall on utility as well as on production, so the damage
flow carries a consumption term alongside an output term; here $\Gamma$
multiplies the three production technologies only, which is why $\Phi_t$
contains three production terms and no consumption term.}

\paragraph{Normalization.}
The social cost of carbon \eqref{eq:planner_stock_costate} is expressed in units of
the final good, the unit of $\lambda_t$, not in units of the marginal utility
of consumption. The two differ here by the data wedge, since
\eqref{eq:app_planner_consumption} gives
$C_t^{-\sigma}=\lambda_t[1-v_{D,t}D_{C,t}]$, and they coincide only when
$\eta=0$. The final good is the right numeraire because the carbon tax is
levied in units of it, which is what makes $\tau^{FB}=\mathrm{SCC}$ in
\eqref{eq:firstbest_policy_quant} an identity rather than an
approximation. In models without an unpriced consumption externality the
distinction does not arise.

\paragraph{Steady state.}
At a steady state $\Phi_{t}=\Phi$ and $1-\delta+R=1/\beta$, so
\eqref{eq:scc_path} collapses to a geometric sum and
\eqref{eq:app_planner_costate} solves to
Proposition~\ref{prop:scc}:
\begin{equation}
  \mathrm{SCC}
  =
  \frac{\beta}{1-\beta\gamma}\,
  \frac{\Gamma'(M)}{1-\Gamma(M)}
  \left[
    \sum_{j}p^jY^j+p^XX+E\,\mathrm{SCC}
  \right],
  \label{eq:app_scc_steady}
\end{equation}
$\blacksquare$

\paragraph{The closed form.}
Substituting \eqref{eq:planner_sector_value} into
\eqref{eq:app_scc_steady}, using $\sum_jP^jY^j=Y$, $\sum_j\theta_1(\mu^j)^{\theta_2}Y^j=Z^S+Z^M$,
$\sum_j(1-\mu^j)\phi_E^jY^j/(1-\Gamma)=E^S+E^M$, $E=E^S+E^M+E^X$ and
$p^XX=WL^X+RK^X$ (compute's carbon bill sits in $p^A\partial_XA$, not in $p^XX$), the
downstream carbon bill $\mathrm{SCC}(E^S+E^M)$ cancels and the social cost of carbon
appears on both sides with compute's emissions only,
\begin{equation}
  \mathrm{SCC}
  =
  \Lambda\Bigl[Y+WL^X+RK^X-\bigl(Z^S+Z^M\bigr)+\mathrm{SCC}\,E^X\Bigr],
  \qquad
  \Lambda\equiv\frac{\beta}{1-\beta\gamma}\frac{\Gamma'(M)}{1-\Gamma(M)},
\end{equation}
and solving the fixed point, $\mathrm{SCC}=\Lambda(Q-Z^S-Z^M)/(1-\Lambda E^X)$ with
$Q=Y+WL^X+RK^X$, and dividing by output gives
\eqref{eq:scc_closed_quant}. Replacing $\Gamma'/(1-\Gamma)$ by the damage parameter $\zeta$ of the benchmark
model (Section~\ref{sec:toy}), so that $\Lambda$ becomes the kernel
$\mathcal K=\beta\zeta/(1-\beta\gamma)$, setting $\beta_j=0$ and $\alpha_X=1$ so that both
technologies use labour only, and setting $\mu^j=\mu^X=0$ recovers the
resource-share expression \eqref{eq:cd_scc_rs},
$\mathcal K(1+\mathfrak s_X)/(1-\mathcal KE^X)$: the quantitative formula is its counterpart with the
downstream abatement term $z$ added.

\subsection{Decentralization}

Comparing the planner's conditions with those of
Section~\ref{sec:model} gives \eqref{eq:firstbest_policy_quant}.
Condition \eqref{eq:planner_sector_value} coincides with the effective
output price \eqref{eq:downstream_effective_price}, and
\eqref{eq:planner_abatement} with the private abatement rule
\eqref{eq:downstream_abatement_foc}, when $\tau_t=\mathrm{SCC}_t$, with the effective charge per unit of delivered output
$\tau_t\phi_E^j/(1-\Gamma_t)$ on both sides. Condition \eqref{eq:planner_compute} coincides with the GenAI pricing rule
\eqref{eq:genai_pricing} when in addition the output subsidy satisfies
$1+s_{A,t}=\nu_A$, which removes the markup (the provider receives
$(1+s_{A,t})P_t^A$ per unit sold). Condition
\eqref{eq:app_planner_consumption} coincides with the household's optimality
condition when the data subsidy is set to $s_{D,t}=v_{D,t}$. The household's
marginal value of income is then $\lambda_t$, so the subsidy also restores the
labour-supply condition \eqref{eq:app_planner_labour} and the Euler equation
\eqref{eq:app_planner_euler}, which are written in terms of that value. With all three
instruments the decentralized equilibrium reproduces the planner's allocation;
with the carbon tax alone, only the first pair of conditions is restored, which
is the second-best problem of Section~\ref{subsec:second_best}.

\paragraph{The household under the data subsidy.}
The household receives $s_{D,t}$ per unit of data its own consumption generates,
$s_{D,t}D_t^i$ in addition to the income in \eqref{eq:hh_budget}, and takes the
aggregate flow as given except for this own contribution, whose marginal
effect is $\partial D_t^i/\partial C_t^i=D_{C,t}$ \eqref{eq:data_marginal_effect}. With
$\mu_t$ the household's marginal value of income, its first-order conditions are
\begin{equation}
  C_t^{-\sigma}=\mu_t\bigl[1-s_{D,t}D_{C,t}\bigr],
  \qquad
  \chi L_t^{\psi}=\mu_tW_t,
  \qquad
  \mu_t=\beta\mu_{t+1}\bigl[(1-\delta)+R_{t+1}\bigr].
\end{equation}
Setting $s_{D,t}=v_{D,t}$ gives $\mu_t=\lambda_t$, and the three conditions are
\eqref{eq:app_planner_consumption}, \eqref{eq:app_planner_labour} and
\eqref{eq:app_planner_euler}. Without the subsidy, $s_{D,t}=0$ and $\mu_t=C_t^{-\sigma}$,
which are the private conditions \eqref{eq:euler} and \eqref{eq:labor_supply}.

\paragraph{The government budget.}
The GenAI provider receives $(1+s_{A,t})P_t^A$ per unit sold, so the output subsidy
$s_{A,t}P_t^AA_t$ enters its profits $\Pi_t^A$, which the household owns. The
government budget balances each period,
\begin{equation}
  \tau_tE_t
  =
  s_{A,t}P_t^AA_t+s_{D,t}D_t+T_t,
\end{equation}
so the lump-sum transfer is $T_t=\tau_tE_t-s_{A,t}P_t^AA_t-s_{D,t}D_t$, which
replaces \eqref{eq:carbon_tax_rebates} and reduces to it when both subsidies are
zero. All three items are transfers between the government and the household, so
they leave the resource constraint unchanged: the decentralized equilibrium
satisfies the planner's constraints, and together with the matched first-order
conditions above it reproduces the planner's allocation.

\section{Quantitative Model: The Ramsey Carbon Tax}
\label{app:ramsey}

This appendix derives the perturbation \eqref{eq:perturbation_quant} behind
\eqref{eq:taustar_quant}.

\paragraph{The problem.}
The Ramsey planner chooses a tax path to maximize household welfare subject to
the requirement that the allocation it induces be a competitive equilibrium,
\begin{equation}
  \max_{\{\tau_t\}_{t\geq0}}\;
  \sum_{t=0}^{\infty}\beta^{t}
  \left[
    \frac{C_t^{1-\sigma}}{1-\sigma}-\chi\frac{L_t^{1+\psi}}{1+\psi}
  \right]
  \qquad\text{subject to}\qquad
  \bigl\{C_t,L_t,K_{t+1},\dots\bigr\}_{t\geq0}
  \in
  \mathcal{E}\bigl(\{\tau_t\}\bigr),
  \label{eq:app_ramsey_problem}
\end{equation}
where $\mathcal{E}(\{\tau_t\})$ is the set of allocations satisfying
Definition~\ref{def:decentralized_equilibrium} given the tax path and the
lump-sum rebate \eqref{eq:carbon_tax_rebates}. The data subsidy and the GenAI
output subsidy of \eqref{eq:firstbest_policy_quant} are set to zero and
are unavailable, which is what distinguishes \eqref{eq:app_ramsey_problem} from
the first-best problem of Appendix~\ref{app:planner}. Every private
first-order condition of Section~\ref{sec:model} therefore holds along the
path, and this is what the derivation below substitutes.

\paragraph{Method.}
We derive the first-order condition of \eqref{eq:app_ramsey_problem} by perturbation: welfare is
differentiated along the competitive equilibrium and the private optimality
conditions are substituted directly. The alternative is the primal approach of
\textcite{bourany2025agreements,bourany2025inequality}, which attaches a
multiplier to each private optimality condition and lets the planner choose the
allocation subject to them. The two deliver the same first-order condition, and
the choice between them turns on where the wedges come from.

In a model with heterogeneous agents the primal approach is the natural one,
because a single instrument must serve agents the planner would treat
differently: each agent's optimality condition then carries its own shadow
price, the multipliers sum to zero across agents, and the wedges emerge as
covariances between those shadow prices and agents' characteristics. Here there
is no heterogeneity to covary. The wedges arise instead from two distorted
margins, the GenAI markup and the unpriced data flow. The perturbation argument
extracts the effect of those two directly, and it makes the cancellations
legible: abatement drops out because the private abatement rule already
equates marginal cost to the tax, and capital drops out because the
household's Euler equation holds.

The cost of this choice is one regularity assumption. We take
$\mathcal{E}(\cdot)$ to be single-valued and differentiable in a neighbourhood
of the optimum, so that the equilibrium responses $E_{\tau,t}$, $X_{\tau,t}$
and $C_{\tau,t}$ of \eqref{eq:taustar_quant} are well defined.
The primal approach, which never differentiates the equilibrium mapping, does
not need it.

\paragraph{Welfare.}
The household's intratemporal condition \eqref{eq:labor_supply} holds at every
tax, so
\begin{equation}
  \dd W
  =
  \sum_{t}\beta^{t}\bigl[U_{C,t}\dd C_t+U_{L,t}\dd L_t\bigr]
  =
  \sum_{t}\beta^{t}C_t^{-\sigma}\bigl[\dd C_t-W_t\,\dd L_t\bigr].
  \label{eq:app_ramsey_welfare}
\end{equation}

\paragraph{Abatement and emissions cancel.}
For each activity, $Z^j=\theta_1(\mu^j)^{\theta_2}Y^j$ and
$E^j=(1-\mu^j)\phi_E^jY^j/(1-\Gamma)$, so
$\phi_E^jY^j\dd\mu^j/(1-\Gamma)=(1-\mu^j)\phi_E^j\dd Y^j/(1-\Gamma)+g\,E^j\dd M-\dd E^j$. Using the private
abatement rule \eqref{eq:downstream_abatement_foc} in the form
$\theta_1\theta_2(\mu^j)^{\theta_2-1}=\tau\phi_E^j/(1-\Gamma)$,
\begin{equation}
  \dd Z^j
  =
  \mathcal{A}^j\,\dd Y^j-\tau\,\dd E^j+\tau\,g\,E^j\dd M ,
  \label{eq:app_ramsey_abatement}
\end{equation}
and identically for compute. At the margin the resources spent abating and the
tax saved offset exactly, which is why abatement leaves no separate term, up to the
last term: the stock raises the emissions per unit of output, and that effect is carried
with the climate terms below.

\paragraph{Sectoral output.}
Writing $P^j=m^j+\mathcal{A}^j$ and using the downstream factor demands
\eqref{eq:downstream_labor_demand} to \eqref{eq:downstream_ai_demand},
constant returns give
\begin{equation}
  m^j\,\dd Y^j
  =
  P^A\dd a^j+R\,\dd K^j+W\,\dd L^j
  -m^j\frac{\Gamma'(M)}{1-\Gamma}\,Y^j\,\dd M .
\end{equation}
Summing over $j$, using the final-good producer's first-order condition
$\dd Y=\sum_jP^j\dd Y^j$, adding \eqref{eq:app_ramsey_abatement}, and using market
clearing \eqref{eq:labor_market_clearing} and
\eqref{eq:capital_market_clearing} in the form
$\dd L^S+\dd L^M=\dd L-\dd L^X$ and $\dd K^S+\dd K^M=\dd K-\dd K^X$,
\begin{align}
  \dd Y-\dd Z^S-\dd Z^M
  =\;&
  P^A\dd A
  +W\dd L+R\,\dd K
  -\bigl(W\dd L^X+R\,\dd K^X\bigr)
  \notag\\
  &-g\sum_j m^jY^j\,\dd M
  +\tau\bigl(\dd E^S+\dd E^M\bigr)-g\tau\bigl(E^S+E^M\bigr)\dd M.
  \label{eq:app_ramsey_dY}
\end{align}

\paragraph{Compute, and the markup residual.}
Let $\kappa^X\equiv c^X/[(1-\Gamma)A^X]$ be the unit factor cost of compute, so
that $MC^X=\kappa^X+\mathcal{A}^X$ by \eqref{eq:compute_marginal_cost} and
$W L^X+RK^X=\kappa^XX$ by constant returns. Differentiating
\eqref{eq:compute_production},
\begin{equation}
  W\dd L^X+R\,\dd K^X
  =
  \kappa^X\dd X+\kappa^Xg\,X\,\dd M .
  \label{eq:app_ramsey_compute_factors}
\end{equation}
With $\dd A=\partial_XA\dd X+\partial_DA\dd D$ and the GenAI pricing rule
\eqref{eq:genai_pricing}, $P^A\partial_XA=\nu_A MC^X$, the terms in $\dd X$ in
\eqref{eq:app_ramsey_dY}, net of \eqref{eq:app_ramsey_abatement} for compute
and of \eqref{eq:app_ramsey_compute_factors}, carry the coefficient
\begin{equation}
  \nu_A MC^X-\mathcal{A}^X-\kappa^X
  =
  \bigl(\nu_A-1\bigr)MC^X .
  \label{eq:app_ramsey_markup_residual}
\end{equation}
Every term proportional to the marginal cost of compute cancels; the markup
does not. As in the benchmark model, this residual is the whole of the market-power
wedge and vanishes if and only if $\nu_A=1$.

\paragraph{Capital cancels through the Euler equation.}
Collecting, and using $\dd I_t=\dd K_{t+1}-(1-\delta)\dd K_t$, the capital
terms in \eqref{eq:app_ramsey_welfare} are
\begin{equation}
  \sum_t\beta^{t}C_t^{-\sigma}
  \Bigl[\bigl(R_t+1-\delta\bigr)\dd K_t-\dd K_{t+1}\Bigr].
\end{equation}
The household's Euler equation \eqref{eq:euler} is
$C_t^{-\sigma}=\beta C_{t+1}^{-\sigma}(R_{t+1}+1-\delta)$, so the term in
$\dd K_{t+1}$ at date $t$ is exactly the term in $\dd K_{t+1}$ at date $t+1$
with the opposite sign. Under the transversality condition
\begin{equation}
  \lim_{T\to\infty}\beta^{T}C_T^{-\sigma}\,\dd K_{T+1}=0,
  \label{eq:app_ramsey_transversality}
\end{equation}
the sum therefore telescopes to
$C_0^{-\sigma}(R_0+1-\delta)\dd K_0=0$, since $K_0$ is predetermined. Capital
contributes nothing: the household already prices it correctly at every tax,
and \eqref{eq:app_ramsey_transversality} is the condition under which that
pricing holds in the limit as well as period by period.

\paragraph{The climate terms.}
A unit change in $E_t$ raises $M_{t+1+k}$ by $\gamma^{k}$ for every
$k\geq0$, where $E_t$ is total emissions including the response to the stock.
The stock therefore enters through the flow below and not through a separate
feedback factor: the extra emissions a higher stock requires appear as the
term $\tau E$, valued at the tax. The stock effects collected above carry the
coefficient $g\,[\sum_jm^jY^j+\kappa^XX+\tau E]$. Collecting the coefficients on $\dd E_t$ across dates and dividing by
$\beta^{t}C_t^{-\sigma}$,
\begin{equation}
  \tau_t
  -
  \sum_{k\geq0}\gamma^{k}
  \frac{\beta^{k+1}C_{t+1+k}^{-\sigma}}{C_t^{-\sigma}}
  g_{t+1+k}
  \left[\sum_j m^jY^j+\kappa^XX+\tau E\right]_{t+1+k}
  =
  \tau_t-\mathrm{SCC}_t^{SB} ,
\end{equation}
where the household's Euler equation converts
$\beta^{k+1}C_{t+1+k}^{-\sigma}/C_t^{-\sigma}$ into
$\prod_{i=1}^{k+1}(1-\delta+R_{t+i})^{-1}$, exactly as in
Appendix~\ref{app:planner}. Using $m^j=P^j-\mathcal{A}^j$,
$\mathcal{A}^jY^j=\tau E^j+Z^j$, $\sum_jP^jY^j=Y$ and $\kappa^XX=WL^X+RK^X$, the
bracket equals $Y-Z^S-Z^M+WL^X+RK^X+\tau E^X$, and the second term is the
second-best social cost of carbon
\begin{equation}
  \mathrm{SCC}_t^{SB}
  \equiv
  \sum_{k=0}^{\infty}\gamma^{k}
  \left[\prod_{i=1}^{k+1}\frac{1}{1-\delta+R_{t+i}}\right]
  g_{t+1+k}\bigl[Y-Z^S-Z^M+WL^X+RK^X+\tau E^X\bigr]_{t+1+k}.
  \label{eq:scc_sb}
\end{equation}
It is the shadow value of the stock at the allocation the tax induces. It differs
from the planner's \eqref{eq:scc_path} in one respect: the extra emissions that a
higher stock requires are valued at the tax $\tau$, which is what firms pay, and not
at the social cost of carbon. The two coincide when $\tau_s=\mathrm{SCC}_s$ at all
later dates, in particular at the first best.

\paragraph{Collecting.}
With $\dd D_t=D_{C,t}\dd C_t$ and $v_{D,t}=P_t^A\partial_DA_t$, substituting the four
preceding steps into \eqref{eq:app_ramsey_welfare} gives
\eqref{eq:perturbation_quant}. Restricting the perturbation to a constant tax,
setting $\dd W/\dd\tau=0$ and dividing by
$\sum_t\beta^{t}C_t^{-\sigma}E_{\tau,t}$ gives
\eqref{eq:taustar_quant}. The perturbation holds for any change in the tax path,
so leaving the tax free at each date and setting the derivative of welfare with
respect to each $\tau_t$ to zero gives one condition per date,
\begin{equation}
  \sum_{s\geq0}
  \beta^s C_s^{-\sigma}
  \left[
    (\tau_s-\mathrm{SCC}_s^{SB})
    \frac{\partial E_s}{\partial\tau_t}
    +
    (\nu_A-1)MC_s^X
    \frac{\partial X_s}{\partial\tau_t}
    +
    v_{D,s}D_{C,s}
    \frac{\partial C_s}{\partial\tau_t}
  \right]
  =
  0,
  \qquad t\geq0,
  \label{eq:ramsey_system}
\end{equation}
and the constant-tax condition is their sum over $t$. $\blacksquare$

\paragraph{Limiting cases.}
Setting $\nu_A=1$ removes the second term of \eqref{eq:taustar_quant} and
setting $\eta=0$ removes the third, so
$\tau^{\ast}=\langle\mathrm{SCC}^{SB}\rangle$. With carbon the only distortion, the
optimal constant tax is therefore the emission-response-weighted average of the
$\mathrm{SCC}^{SB}$ path. It equals the Pigouvian benchmark of
\eqref{eq:firstbest_policy_quant} at every date only if the $\mathrm{SCC}^{SB}$ path is
constant; the time-varying system \eqref{eq:ramsey_system} recovers the
benchmark exactly.
Setting in addition $\beta_j=0$, $\alpha_X=1$ and $\mu^j=\mu^X=0$, and starting
at the stationary allocation so that the SCC, marginal cost and marginal
utility are constant, returns Corollary~\ref{cor:secondbest} of the benchmark
model.

\section{Calibration and Estimation}
\label{app:calibration}
This appendix provides the details underlying the calibration and estimation
in Section~\ref{sec:calibration}. We describe the calibration procedure,
the construction of parameters from industry data, the estimation of the
substitution and data-generation elasticities, and the conventions used
to express model quantities in physical and monetary units.

\subsection{Order of Operations}
\label{app:calib_order}
The calibration proceeds in five steps. We first fix parameters taken
from the literature or measured in the data. We then calibrate the
remaining parameters to targets in the competitive no-AI economy without
carbon policy ($\tau=0$). Finally, we introduce AI and solve for the
resulting equilibrium, holding the calibrated parameters fixed.

\begin{enumerate}
\item \textbf{Fix externally determined parameters.}
Set the preference and technology parameters drawn from the literature,
the empirically estimated elasticities, the GenAI markup, the carbon-cycle
parameters $(\gamma,M_{PI},M_{\mathrm{ref}})$, the emission-intensity
ratios $\phi_E^M/\phi_E^S$ and $\phi_E^X/\phi_E^S$, and the abatement-cost
parameters (Table~\ref{tab:calibration}). The inverse Frisch elasticity
is $\psi=1$. The labour disutility weight $\chi$ is determined by the
hours target below.
\item \textbf{Pin the damage curvature.} The quadratic damage
schedule \eqref{eq:damage_function} has one free parameter, which the
damage target identifies directly:
\begin{equation}
 c_\Gamma
 =
 \frac{\Gamma^{\ast}}{(M_{\mathrm{ref}}-M_{PI})^2},
 \qquad \Gamma^{\ast}=3.7\%,
 \label{eq:app_cgamma}
\end{equation}
giving $c_\Gamma=1.484\times10^{-4}$ at
$(M_{PI},M_{\mathrm{ref}})=(29.0,\,44.8)$.
\item \textbf{Solve the scale block in closed form} ($\chi$ and
$\bar{E}$, together with the services weight $\omega$, inside a bisection on the common level of the emission intensities;
Subsection~\ref{app:calib_closed_form}).
\item \textbf{Anchor the dollar axis.} Set the GDP anchor to the
measured value added of the covered sectors, \$19.8 trillion
(Appendix~\ref{app:units}). The social cost of carbon of the
competitive no-AI steady state, equation \eqref{eq:app_scc} below,
then converts to \$23.4/tCO$_2$ at laissez-faire (the \$22.2 of
Section~\ref{sec:results} is the first-best no-AI economy, where the tax has
lowered the stock).
\item \textbf{Switch on AI at frozen parameters.} The baseline inherits
the entire climate block and the dollar anchor unchanged;
the only new ingredients are $\alpha_S=0.20$, $\alpha_M=0.10$, the
bundle $(\kappa,\rho,B_A)$, and the markup $\nu_A$. The CES bundle is
then normalized at the baseline's own laissez-faire steady state
(Subsection~\ref{app:calib_normalization}).
\end{enumerate}

\noindent
Conditional on the emission-intensity scale, the targeted labour supply
and steady-state carbon stock are obtained directly from the benchmark
allocation. The common emission-intensity scale is determined by a
one-dimensional search. We use the resulting parameters in all AI
scenarios. The re-solved benchmark reproduces $L=1$, $M=M_{\mathrm{ref}}$ and
$\Gamma=\Gamma^{\ast}$ to machine precision, with steady-state residuals of
order $10^{-16}$. The services weight $\omega=0.876$ is solved jointly with
these, so that the services share of value added in the competitive no-AI
economy equals $0.811$.

\subsection{Closed-Form Calibration of \texorpdfstring{$\chi$ and $\bar{E}$}{chi and E-bar}}
\label{app:calib_closed_form}
Once the damage level is fixed at its target $\Gamma^{\ast}$, the no-AI economy at laissez-faire solves in
closed form \emph{per unit of labour}. With damages fixed, the Euler
equation pins the rental rate, $R=\beta^{-1}-(1-\delta)$; with
Cobb--Douglas technologies and CES aggregation, all factor ratios,
prices, and per-labour quantities
$(W,\,C/L,\,Y^j/L,\,K/L)$ follow recursively without solving a
fixed point. Constant returns are what buys this: the per-labour
allocation does not depend on the scale $L$, so the scale can be
imposed. The calibration then requires three
moves:

\begin{enumerate}
\item Evaluate the per-labour allocation at $\Gamma^{\ast}$ and set
its scale to the labour target, $L=1$. This delivers the benchmark
levels $(W,\,C,\,Y^S,\,Y^M,\,K)$ directly.
\item Read the labour disutility off the household's intratemporal
condition at that allocation, so that the imposed scale is in fact an
equilibrium:
\begin{equation}
 \chi
 =
 \frac{W\,C^{-\sigma}}{L^{\psi}}
 \Big|_{L=1}
 \;=\;
 W\,C^{-\sigma}
 \;=\;1.25 ,
 \label{eq:app_chi}
\end{equation}
at the baseline inverse Frisch elasticity $\psi=1$. Hours are
therefore a target: the household \emph{chooses}
$L=1$ in the benchmark, and is free to choose otherwise once AI is
switched on, which is what makes the hours response of
Table~\ref{tab:moments} an equilibrium object.
\item Set rest-of-world emissions so the steady-state stock equation
\eqref{eq:climate_law_motion} holds exactly at the reference stock:
\begin{equation}
 \bar{E}
 =
 M_{\mathrm{ref}}\,(1-\gamma)
 -
 \bigl(E^S+E^M\bigr)
 \;=\;0.498 ,
 \label{eq:app_ebar}
\end{equation}
where $E^S$ and $E^M$ are the benchmark emission flows implied by the
allocation of step 1 (there is no compute sector in the no-AI
economy).
\end{enumerate}

\noindent
By construction the economy re-solved at $(\chi,\bar{E})$ delivers
$L=1$ and $M=M_{\mathrm{ref}}$, hence $\Gamma=\Gamma^{\ast}$, closing
the circle with step 1 without any iteration. Because $\chi$ is a deep
preference parameter it is frozen along with the climate block, so the
AI economies inherit the \emph{same} disutility of work and their lower
hours are a response to the wage. The
inelastic-hours variant of Appendix~\ref{app:frisch_gap} replaces
step 2 by the restriction $L_t\equiv1$, which leaves steps 1 and 3
unchanged.

\paragraph{The common level of the emission intensities.}
Emissions are measured in carbon-stock units, so they enter the stock one
for one. One target remains: modelled (taxable) emissions should account for
$20\%$ of the total carbon-stock inflow, the US share of global
emissions, with the remainder supplied by $\bar{E}$. The ratios
$\phi_E^M/\phi_E^S$ and $\phi_E^X/\phi_E^S$ are data
(Subsection~\ref{app:emission_recheck}); the common level is not. Scale
the base pattern $(0.0587,\,0.0464,\,0.250)$ by a factor $\lambda$. The
realized taxable share,
\begin{equation}
 \text{share}(\lambda)
 =
 \frac{E^S+E^M}
 {E^S+E^M+\bar{E}(\lambda)},
 \label{eq:app_taxable_share}
\end{equation}
is monotone in $\lambda$ (each trial value re-pins $\chi$ and $\bar{E}$
by \eqref{eq:app_chi} and \eqref{eq:app_ebar}, so the targets $L=1$ and
$M=M_{\mathrm{ref}}$ hold along the search), and a scalar bisection
delivers $\lambda=1.0388$, that is
$(\phi_E^X,\phi_E^S,\phi_E^M)=(0.0610,\,0.0481,\,0.2597)$. The intensities are
measured per unit of \emph{observed} (damaged) value added, while the model emits
$\phi_E^k/(1-\Gamma)$ per unit of it. At the calibration point the gross
intensities are therefore $\phi^{\mathrm{gross}}=\phi^{\mathrm{net}}(1-\Gamma_{\mathrm{ref}})$ with
$\Gamma_{\mathrm{ref}}=3.7\%$, the same emissions as when emissions follow damaged output
(the net levels were $0.0633,\,0.0500,\,0.2697$). Without this
step the domestic flow would be negligible against $\bar{E}$ and a carbon
tax could not move the stock at all.

\subsection{CES Normalization and \texorpdfstring{$B_A$}{B_A}}
\label{app:calib_normalization}
CES parameters are not invariant to units: the weight $\kappa$ in
$[\kappa X^{\rho}+(1-\kappa)D^{\rho}]^{1/\rho}$ has no interpretation
independent of the point at which the function is evaluated, and
comparing economies across curvatures $\rho$ without a common
benchmark point conflates substitution with scale
\parencite{klump2000,leon-ledesma2010}. We therefore normalize the
bundle at each model's own laissez-faire steady state: inputs enter
relative to their benchmark levels,
\begin{equation}
 A_t
 =
 B_A
 \left[
 \kappa\Bigl(\frac{X_t}{\bar{X}}\Bigr)^{\rho}
 +(1-\kappa)\Bigl(\frac{D_t}{\bar{D}}\Bigr)^{\rho}
 \right]^{1/\rho},
 \label{eq:app_normalized_ces}
\end{equation}
with $(\bar{X},\bar{D})$ the laissez-faire values, so that $A=1$ at
the benchmark when $B_A=1$. Under this normalization $\kappa$ equals
the compute share of the bundle's marginal value at the benchmark
point, an interpretable expenditure-share object, and the
symmetric baseline $\kappa=0.50$ is a transparent default pending a
direct moment. All first-order conditions of
Section~\ref{subsec:genai} are unaffected, with the share $\Theta_t$
evaluated at the normalized arguments.

\medskip

\noindent
The bundle productivity $B_A$ is Hicks-neutral \emph{on the bundle}:
it multiplies the normalized CES aggregate but leaves the share
$\Theta_t$, and hence the calibration of $\kappa$, untouched. This
separation is deliberate. It allows the AI-productivity scenarios of
Section~\ref{sec:results} to scale what a unit of compute-plus-data
delivers, the model's measure of algorithmic efficiency, without
contaminating the benchmark calibration, exactly as a TFP shifter
scales a production function without redefining its factor shares.

\subsection{Climate Block Calibration}
\label{app:calib_climate}
The climate block is the recursive annual reduced form used in the
climate-macro literature, and each ingredient has a direct
counterpart there.

\begin{figure}[H]
\centering
\includegraphics[width=0.72\textwidth]{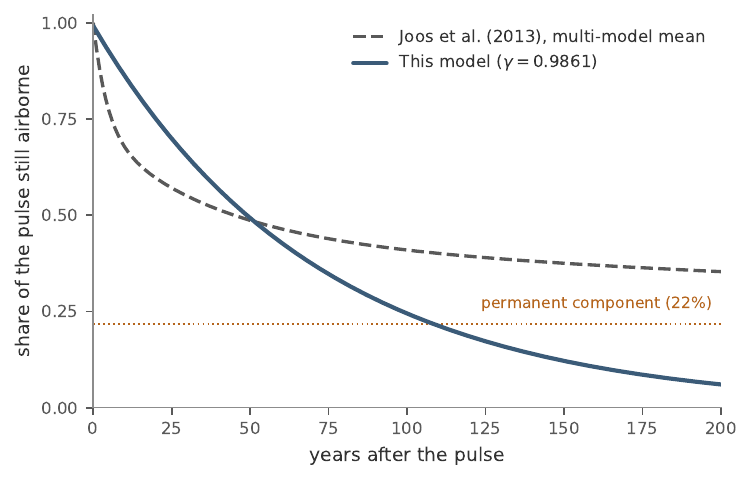}
\caption{Impulse response of atmospheric carbon to a one-off pulse.
Solid: the model's one-box carbon cycle, $\gamma=0.9861$ at annual
frequency. Dashed: the multi-model mean of \textcite{joos2013carbon}.
The dotted line marks the permanent component of the benchmark, the
share of a pulse that does not decay on policy-relevant horizons.}
\label{fig:carbon_pulse}
\end{figure}

\paragraph{Carbon cycle.}
The one-box stock dynamics \eqref{eq:climate_law_motion} with
persistence $\gamma=0.9861$ follows
\textcite{carattini_climate_2023} at annual frequency; the same
one-box reduced form underlies \textcite{heutel_how_2012}. The
implied atmospheric half-life of a carbon impulse is
$\ln 2/(1-\gamma)\approx50$ years, consistent with the medium-decay
component of the DICE carbon cycle \parencite{nordhaus2007review} and
with the depreciation structure in GHKT.
Figure~\ref{fig:carbon_pulse} shows how far that correspondence
extends.

\paragraph{A pulse experiment.}
The half-life is the right summary of the first fifty years and the
wrong summary of the next hundred and fifty, in both directions.
Figure~\ref{fig:carbon_pulse} releases a one-off carbon pulse and
traces the share still airborne against the multi-model mean impulse
response of \textcite{joos2013carbon}, the physical benchmark to which
DICE and GHKT are themselves calibrated. Our
one-box cycle misses two features of that benchmark, and they pull in
opposite directions. It is too fat early: the benchmark loses about a
third of a pulse to the ocean within a decade, where a single
geometric decay loses only a seventh ($68\%$ against $86\%$ still
airborne at ten years). It is too thin late: a geometric decay has no
permanent component, so the $22\%$ of a pulse that never leaves the
atmosphere on policy-relevant horizons is absent by construction
($35\%$ against $6\%$ at two hundred years). The two errors cross near
mid-century, where the paths are almost indistinguishable ($48.7\%$
against $49.3\%$ at fifty years) and the half-lives differ by four.
Which error dominates is a question about discounting, and at our
discount rate it is the early one. The social cost of carbon scales
with the discounted stream of stock that a marginal tonne leaves
behind, $1/(1-\beta\gamma)$ here against the discounted Joos
response there. At $\beta=0.96$ that stream is $18.6$ under our carbon
cycle and $16.2$ under the benchmark, so the one-box form
\emph{overstates} the social cost of carbon by about $15\%$ rather
than understating it. The margin narrows to $5\%$ at a two per cent
discount rate and reverses at one per cent, where the missing
permanent component finally dominates and our cycle falls $14\%$
below the benchmark. The specification errs against us only for a
planner considerably more patient than ours.\footnote{The bias is not
absorbed by the calibration. The damage curvature $c_\Gamma$ is pinned
to the damage \emph{level} at the reference stock,
$\Gamma(M_{\mathrm{ref}})=3.7\%$, so a mis-specified carbon cycle passes
through to the reported SCC. It passes
through to the Ramsey tax as well, which is solved on the same carbon
block, so the \emph{gap} between the two is far less exposed than
either level.}

\paragraph{Damages.}
The quadratic-in-stock schedule
$\Gamma(M)=c_\Gamma(M-M_{PI})^2$, zero at the pre-industrial stock,
is the standard DICE reduced form; the $3.7\%$-of-output anchor at
the current reference stock is the damage level in the
\textcite{carattini_climate_2023} calibration lineage. Damages
multiply gross output in all three technologies, including compute, so the climate feeds back into the price of AI, a channel absent
when technology is exogenous.

\paragraph{The unilateral-policy convention.}
Calibrating $\bar{E}$ as rest-of-world emissions (with the domestic
economy at $20\%$ of the flow) means the model prices \emph{unilateral}
policy: a domestic carbon tax controls only one fifth of the inflow,
so its leverage on the global stock, and hence the welfare gain
from unilateral taxation, is structurally capped. This is why the
optimal-tax analysis is organized around the social cost of carbon
(the Pigouvian price of the marginal tonne).

\paragraph{The social cost of carbon.}
The SCC used throughout is the \emph{domestic} social cost of carbon: the present
value of the damage that one emission unit does to the modelled economy, that is, to
covered output, evaluated at the steady state. It is the
\textcite{golosov2014optimal} formula applied to that economy, with rest-of-world
emissions $\bar E$ exogenous, as in \textcite{carattini_climate_2023}, who calibrate to a
US-sized economy and compare their efficient tax with the social-cost literature.
One unit of emissions raises next period's stock by one unit; the impulse then
decays at rate $\gamma$ and is discounted at $\beta$. A marginal
stock unit destroys output $\Gamma'(M)\,Q/(1-\Gamma)$, where $Q=Y+WL^X+RK^X$ is
total damaged production (compute is an intermediate and is damaged too) and the
division by $1-\Gamma$ converts damaged into gross output. Emissions follow gross
output, so a higher stock does not destroy the emissions already produced, which adds
compute's own emissions to the fixed point. Summing
the geometric damage stream and solving, the exact steady-state value is
\begin{equation}
 \mathrm{SCC}
 =
 \frac{\Lambda\,(Q-Z^S-Z^M)}{1-\Lambda E^X},
 \qquad
 \Lambda=\frac{\beta}{1-\beta\gamma}\,\frac{\Gamma'(M)}{1-\Gamma},
 \quad
 \Gamma'(M)=2c_\Gamma\,(M-M_{PI}),
 \label{eq:app_scc}
\end{equation}
which is equation \eqref{eq:scc_closed_quant} multiplied by $Y$ (derivation in
Appendix~\ref{app:planner}). The first-best tax equals this social cost of
carbon; the second-best tax falls below it (Corollary~\ref{cor:secondbest}), by the
amounts decomposed in Section~\ref{subsec:optimal_policy}. The exogenous rest of the
world limits the leverage of a domestic tax on the stock, not the level of the social cost of carbon.
World-damage versions, which sum the damage over all countries, are larger and are reported as scalings.
The persistence-discount factor $1/(1-\beta\gamma)\approx19$ is what
makes the SCC economically large even though a domestic tax moves the
global stock only a little. Equation \eqref{eq:app_scc} is
evaluated in every economy on the same dollar anchor
(Appendix~\ref{app:units}), so cross-model SCC comparisons are
level-comparable by construction.
Because the constant $\beta/(1-\beta\gamma)$ is fixed across
economies, the response of the SCC to AI adoption splits additively into a
carbon-stock channel, an output-scale channel, and a damage-amplification term, plus
the change in the small factor $(1-z_Q)/(1-\Lambda E^X)$ collected in $\Delta\ln\varrho$
(abatement share $z_Q=(Z^S+Z^M)/Q$ and compute emissions),
\begin{equation}
 \Delta\ln\mathrm{SCC}
 =
 \Delta\ln(M-M_{PI})
 +\Delta\ln Q
 -\Delta\ln(1-\Gamma)
 +\Delta\ln\varrho,
 \label{eq:scc_decomposition}
\end{equation}
the split used to read the scenario SCC row of
Table~\ref{tab:scenarios} in the main text: the added exposure of compute and
the higher stock raise the SCC in every scenario, and output scale adds to them
once AI is productive enough to expand output (Section~\ref{subsec:ai_adoption}).

\subsection{Mapping Model Sectors to Industry Data}
\label{app:calib_sectors}
The sectoral moments in Tables~\ref{tab:calibration}
and~\ref{tab:moments} rest on a mapping of 3-digit NAICS industries
to the three model sectors, following the grouping in
\textcite{GuerronQuintana2024} based on BEA use tables.

\begin{table}[H]
 \centering
 \small
 \begin{tabularx}{\textwidth}{>{\bfseries}l X X}
 \toprule
 Model sector & Representative NAICS industries & Interpretation \\
 \midrule
 GenAI (upstream) &
 511 (Publishing, software);
 514 (Data processing, internet);
 5415 (Computer systems design) &
 AI-intensive digital industries supplying compute, models, and AI
 services. \\
 Services &
 42 (Wholesale);
 44--45 (Retail);
 521--525 (Finance and insurance);
 531--533 (Real estate, leasing);
 5412--5419 (Professional services);
 61 (Education);
 711--713 (Arts, entertainment);
 81 (Other services) &
 AI-adopting service activities relying on upstream digital
 inputs. \\
 Manufacturing &
 11--23 (Agriculture, mining, construction);
 311--339 (Manufacturing);
 22 (Utilities);
 48--49 (Transportation, warehousing) &
 Capital- and energy-intensive production with low AI exposure. \\
 \bottomrule
 \end{tabularx}
 \caption{Mapping of NAICS 3-digit industries to model sectors.}
 \label{tab:sector_mapping}
\end{table}

\subsection{Emission Intensities}
\label{app:emission_recheck}

\paragraph{Identification.}
Only the ratios of $(\phi_E^X,\phi_E^S,\phi_E^M)$ are data. The common level is
pinned by the taxable share (Subsection~\ref{app:calib_closed_form}): scaling
the three intensities by any factor and re-running the bisection returns the
same calibrated intensities, so no result depends on the starting level. The
data must therefore discipline the two ratios, $\phi_E^M/\phi_E^S$ and
$\phi_E^X/\phi_E^S$. The final column of Table~\ref{tab:phi_construction}
gives the base pattern, normalized at $\phi_E^M=0.250$; the calibration
multiplies it by the common factor $1.0388$.

\paragraph{Construction.}
A sector's emissions are its own combustion plus the electricity it
buys. Because the model contains no electricity sector, generation
emissions have nowhere to sit: they must be assigned to the purchaser.
The accounting basis is therefore implied by the model's structure, and each
intensity is
\begin{equation}
\phi_E^k \;\propto\;
\frac{\text{direct combustion by }k \;+\; \text{electricity bought by }k}
     {\text{value added of }k},
\label{eq:phi_construction}
\end{equation}
with electricity and gas supply removed from the sectoral mapping on
both sides, so that its carbon reaches the model only through the
second term and its value added does not inflate any denominator.
Emissions are the direct and purchased-electricity components of the
OECD inter-country accounts; value added is BEA--BLS KLEMS on the
grouping of Table~\ref{tab:sector_mapping}.\footnote{The intensities use a
narrower sample than the sector mapping. Manufacturing covers manufacturing
proper (ISIC C) and transport (H49--H53); services include education and health
(P, Q). Utilities (D) are dropped from both
numerator and denominator, and agriculture, mining and construction fall
outside the three sectors, so none of them enters an intensity.} Supply-chain emissions are
excluded: they are other industries' output and would be counted twice.

\begin{table}[H]
 \centering\small
 \begin{tabular}{@{}llrrrr@{}}
 \toprule
 & Activities & Emissions & Value added & Intensity & $\phi_E^k$\\
 & & (MtCO$_2$e) & (\$bn) & (t/\$m) & \\
 \midrule
 Manufacturing & \texttt{C10T12--C31T33}, & $1{,}787$ & $2{,}929$ & $610$ & $0.250$\\
 \quad and transport & \texttt{H49--H53} & & & &\\
 Services & \texttt{G, I, J61, K, L,} & $1{,}434$ & $12{,}674$ & $113$ & $0.046$\\
 & \texttt{M, N, P, Q, R, S} & & & &\\
 Compute & \texttt{J58T60, J62\_63} & $138$ & $973$ & $142$ & $0.059$\\
 \bottomrule
 \end{tabular}
 \caption{Construction of the emission intensities, United States,
 mean of $2018$--$2021$. Emissions are OECD ICIO direct plus
 purchased-electricity emissions, with electricity and gas supply
 (\texttt{D}) excluded from both columns. The final column gives the
 base pattern, normalized at $\phi_E^M=0.250$, before the common level is set.}
 \label{tab:phi_construction}
\end{table}

\paragraph{Sample.}
The intensities are averaged over $2018$--$2021$. The manufacturing-to-services ratio is stable across those
years at $5.2$, $5.4$, $5.7$ and $5.3$, and the services share of
downstream emissions at $44.4$, $44.1$, $44.2$ and $45.3$ per cent. We
exclude $2022$, the final year available: the services scope-2 series
falls $38\%$ in that vintage while direct emissions are flat, driven
almost entirely by real estate (\texttt{L}) dropping from $357$ to $93$
MtCO$_2$e, with several small activities rising by more than $170\%$.
That pattern is a reclassification, and
carrying it alone would read the ratio as $6.2\times$. As a coverage
check, the three sectors account for $58\%$ of United States direct
emissions in each year; the remainder is households, government,
agriculture and construction, which the model does not contain.

\paragraph{Compute emissions.}
For manufacturing and services the second term of
\eqref{eq:phi_construction} is observed, because those industries buy
electricity and book it as electricity. Data centres do not. Colocation
providers bill power as part of a service contract and hyperscalers
book their own use to whichever industry the parent is classified in.
The accounts consequently record $8.8$ MtCO$_2$e of purchased-electricity
emissions for computer and information services against the $105.6$
that \textcite{guidi2024datacenters} estimates, a factor of
twelve. Compute's electricity term is therefore taken from that
measurement. \textcite{guidi2024datacenters} matches each data centre's
estimated demand to the balancing authority that dispatches power to it
and prices that electricity at the authority's own generation mix,
using average plant emission factors. This puts
data-centre carbon intensity near $548$ gCO$_2$e per kWh, some $48\%$
above the national average. The premium is geographic: roughly nine tenths of data-centre load sits in
balancing authorities above the national average, and Virginia alone,
served by PJM at $535$ gCO$_2$e per kWh, accounts for a fifth of it.
The successor study by
the same team, spanning $4{,}819$ plants and excluding only units below
$25$ MW, returns $545$. Its denominator is the value added of the same
industries that discipline $\alpha_X$. Everything else in
Table~\ref{tab:phi_construction} is unchanged accounting.\footnote{Estimates of
data-centre energy use have a history of overstatement when
extrapolated from equipment counts rather than built up from
utilisation and efficiency \parencite{masanet2020recalibrating}. We
therefore anchor on measured national totals rather than projections.
The implied footprint is corroborated from the economics side by
\textcite{muller2026datacenters}, who price the associated air-quality
and greenhouse-gas damages at some \$25 billion a year. Appendix~\ref{app:robust_grid}
treats the sensitivity to $\phi_E^X$ explicitly; over a grid-intensity
range of $370$ to $600$ gCO$_2$e per kWh the intensity moves between
$0.042$ and $0.063$.}

\paragraph{Estimates.}
On a scope-1 basis the ratio of manufacturing to services is $21\times$,
because the model's manufacturing aggregate carries the whole power sector:
of the $3{,}190$ MtCO$_2$e charged to it in $2022$, $854$ are
manufacturing's own combustion, $1{,}578$ are power plants and $758$ are
transport. Services show $604$ MtCO$_2$e because the carbon of the electricity
they consume sits in that $1{,}578$, and charging compute a grid-electricity
intensity on top of this would book the same tonne twice. Assigning
generation emissions to purchasers avoids the double count and gives a
manufacturing-to-services ratio of $5.4\times$. The services share of
downstream emissions is $42\%$ in the model against $45\%$ in the data on
the same basis; on a scope-1 basis the model would give $15\%$ against
$11\%$.

\begin{figure}[H]
\centering
\includegraphics[width=0.95\textwidth]{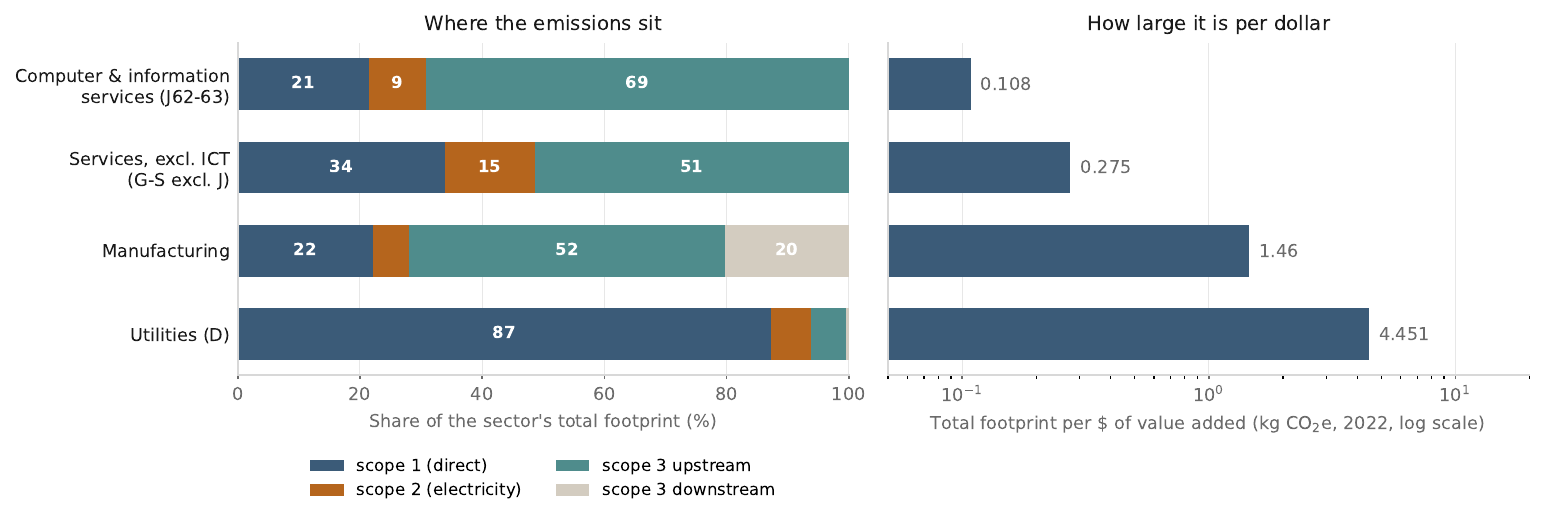}
\caption{Where a sector's emissions sit, and how large they are.}
\label{fig:scope_decomposition}
\vspace{2pt}
\centering\begin{minipage}{0.92\textwidth}
\footnotesize\emph{Note.} Left: each group's total greenhouse-gas
footprint split by scope. Scope~1 is emitted directly, scope~2 is
purchased electricity and heat, and scope~3 covers emissions embodied
in purchased inputs (upstream) and in the use of the group's output
(downstream). Right: the total footprint per dollar of value added, on
a logarithmic scale. Computer and information services is ISIC
J62--63, which is broader than data centres; services is the
all-services aggregate less information and communication (ISIC G--S
excluding J), the same set of industries as the services line in
Figure~\ref{fig:fact_adoption}; utilities (ISIC D) are shown for
scale. The decomposition is an accounting identity. \emph{Sources:} OECD ICIO greenhouse-gas footprints, 2025
edition, United States, 2022; BEA--BLS KLEMS value added; author's
calculations.
\end{minipage}
\end{figure}

\paragraph{Scope decomposition of compute.}
Computer and information services are among the \emph{cleanest}
industries in scope-1, which is the reason the compute channel cannot
be read off a direct-emissions account at all.
Figure~\ref{fig:scope_decomposition} shows the composition behind that
choice. Barely a fifth of the footprint of computer and information
services is emitted directly; purchased electricity carries a further
tenth, and the remaining seven tenths are embodied in bought-in inputs.
The sector is therefore clean on its own books and much less so in
total, which is the pattern the model reproduces by loading compute's
carbon onto its electricity use.
Per dollar of value added the total footprint is $0.11$ kilograms of
CO$_2$e, against $0.28$ in services excluding information and computer
services and $1.46$ in manufacturing.

\subsection{The GenAI-Sector Markup \texorpdfstring{$\nu_A$}{nu_A}}
\label{app:genai_markup}
The GenAI markup is calibrated to the GenAI-upstream sector itself. We use the profit-share
(accounting) markup of \textcite{hall1988relation}, in the form used by
\textcite{barkai2020declining} and \textcite{gutierrez_declining_2017}:
a markup shows up as gross output in excess of the \emph{competitive}
cost of every input,
\begin{equation}
 \nu_A \;=\; \frac{\text{GO}}{\;\text{II} + wL + (r+\delta)\,P_K K\;},
 \label{eq:profit_share_markup}
\end{equation}
where gross output GO, intermediate inputs II (energy, materials and
purchased services) and labour compensation $wL$ are BEA--BLS KLEMS
current-dollar values for the mapped industries, $P_K K$ is the BEA
current-cost net stock of fixed assets, and $\delta$ is the
industry-specific economic depreciation rate (BEA current-cost
depreciation over net stock). We cannot read the markup directly off
KLEMS because its capital compensation is a residual that exhausts
value added ($\text{GO}\equiv\text{II}+wL+\text{capital comp}$); it is
the replacement of that residual by an \emph{external} competitive user
cost that isolates the markup. The required return enters only through
the real rate $r$; because these are short-lived software and
equipment assets ($\delta\approx0.20$), the user cost is
depreciation-dominated and $\nu_A$ is nearly invariant to $r$, as the
range column shows.
Table~\ref{tab:genai_markup} reports the result (2024, KLEMS $+$ BEA
Fixed Assets). The baseline uses the AI-service core, NAICS~511 and 514
(cloud and model providers); computer systems design (5415) is AI
integration and consulting, is close to competitive
($\nu_A\approx0.97$), and dilutes the aggregate. The full three-industry mapping ($1.07$), software
publishing alone ($1.23$) and the economy-wide average of
\textcite{deloecker2020} ($1.20$) bracket a $1.07$--$1.23$ range around
the $1.12$ baseline. As a validity check the same method gives
$\nu\approx0.95$ for regulated, capital-intensive utilities. The
figure is an average markup and so folds any fixed costs and
under-measured intangible capital into pure profit; BEA capitalizes
software and R\&D, which limits the latter.

\begin{table}[H]
 \centering\small
 \begin{tabular}{@{}lccc@{}}
 \toprule
 GenAI-sector grouping & $\nu_A$ ($r{=}5\%$) & range ($r\in[3,7]\%$) & $\delta$ \\
 \midrule
 GenAI service core (511+514) --- \emph{baseline} & 1.12 & 1.10--1.14 & 0.21 \\
 GenAI full mapping (511+514+5415) & 1.07 & 1.05--1.08 & 0.22 \\
 \addlinespace
 \quad Software publishing (511) & 1.23 & 1.21--1.26 & 0.20 \\
 \quad Data processing \& info.\ services (514) & 1.05 & 1.03--1.07 & 0.21 \\
 \quad Computer systems design (5415) & 0.97 & 0.97--0.98 & 0.30 \\
 \midrule
 Economy-wide average \parencite{deloecker2020} & 1.20 & --- & --- \\
 \bottomrule
 \end{tabular}
 \caption{Profit-share markup for the GenAI-upstream sector, 2024.
 $\nu_A=\text{GO}/(\text{II}+wL+(r+\delta)P_K K)$ from BEA--BLS KLEMS
 and BEA Fixed Assets. Baseline $\nu_A=1.12$; the range column varies
 the required real return $r$ over $[3,7]\%$.}
 \label{tab:genai_markup}
\end{table}

\paragraph{Benchmarks.}
The GenAI core is marked up more than manufacturing. Five of the
twenty-six sectors we compute exceed its $1.12$, and chemicals is the
only manufacturing industry among them; motor vehicles come in at
$1.01$ (Table~\ref{tab:markup_benchmarks}). Software publishing, the
layer that prices the service, carries $1.23$, above chemicals as a
whole, while data processing and hosting at $1.05$ dilutes the core,
as basic chemicals dilute pharmaceuticals' $1.29$ to $1.20$.
The estimate is a floor. Equation~\eqref{eq:profit_share_markup}
charges a competitive return on software and intellectual property
depreciating at $\delta=0.21$, twice the manufacturing rate, and the
charge binds: the core's surplus over
intermediates and labour is $0.32$ of gross output against $0.13$ in
motor vehicles. The same charge sends computer and electronic products
to $0.86$. An average markup net of fixed costs also sits below the
marginal markup that production-function estimates recover, and fixed
costs dominate model training.

\begin{table}[H]
 \centering\small
 \begin{tabular}{@{}lcccc@{}}
 \toprule
 Sector & $\mu$ ($r{=}5\%$) & range ($r\in[3,7]\%$) & $\delta$ & $II/GO$ \\
 \midrule
 \textbf{GenAI service core (511+514)} & 1.12 & 1.10--1.14 & 0.21 & 0.37 \\
 \quad \emph{of which} software publishing (511) & 1.23 & 1.21--1.26 & 0.20 & 0.32 \\
 \quad \emph{of which} data processing and hosting (514) & 1.05 & 1.03--1.07 & 0.21 & 0.41 \\
 \addlinespace
 Chemical products (325, incl.\ pharma) & 1.20 & 1.16--1.25 & 0.10 & 0.45 \\
 \quad \emph{of which} pharmaceuticals (3254)$^\dagger$ & 1.29 & 1.25--1.33 & 0.10 & 0.41 \\
 Machinery (333) & 1.10 & 1.08--1.11 & 0.10 & 0.52 \\
 Motor vehicles and parts (3361--3363) & 1.01 & 1.00--1.02 & 0.16 & 0.76 \\
 Computer and electronic products (334) & 0.86 & 0.84--0.89 & 0.19 & 0.27 \\
 \textbf{Manufacturing (31--33)} & 1.08 & 1.06--1.10 & 0.11 & 0.60 \\
 \midrule
 Economy-wide average \parencite{deloecker2020} & 1.20 & --- & --- & --- \\
 \bottomrule
 \end{tabular}
 \caption{The same markup for manufacturing benchmarks, 2024.
 Equation~\eqref{eq:profit_share_markup} on BEA--BLS KLEMS and BEA
 Fixed Assets, identical method and year to
 Table~\ref{tab:genai_markup}, whose GenAI rows are repeated here for
 comparison; $II/GO$ is the intermediate share of gross output.
 $^\dagger$ Pharmaceuticals cannot be separated: BEA publishes no
 capital stock below the 63-industry breakdown, where 3254 sits inside
 chemicals. The row combines pharma's own gross output, intermediates
 and labour from the BEA detailed 2017 use table with the chemicals
 aggregate's capital-output ratio ($1.30$) and depreciation rate
 ($0.101$), and is illustrative; pharma would
 have to be more capital-intensive than chemicals by a factor of $1.6$
 before its markup fell to the GenAI core's.}
 \label{tab:markup_benchmarks}
\end{table}

\subsection{Growth Accounting}
\label{sec:growth-accounting}
Section~\ref{sec:facts} claims that AI has changed what services
production is made of without yet changing what it produces. This
appendix reports the decomposition behind that claim, in two parts: the
composition of production itself, which needs no price index, and the
contribution of each input to growth, which does.

\paragraph{Method.}
For each sector we decompose output growth into input contributions and a
residual,
\begin{equation}
\Delta\ln Q_{j,t}
= \sum_i \bar{s}_{ij,t}\,\Delta\ln X_{ij,t} + \Delta\ln \mathrm{TFP}_{j,t},
\end{equation}
with T\"ornqvist weights $\bar{s}$, the average of adjacent-year cost
shares. The account is the BEA--BLS integrated production account
(KLEMS), which carries a quantity index and a compensation series for
each of ten inputs, so the decomposition is exact. As a check, the residual computed this way reproduces the
published \emph{Integrated TFP Index} for all $63$ industries over
$1997$--$2024$ ($1{,}701$ industry-year growth rates) with a correlation
of $1.0000$ and a maximum absolute discrepancy of $0.00026$. Sectors are
aggregated by summing nominal costs across member industries and
building T\"ornqvist quantity aggregates, so sector shares are
cost-weighted averages of industry shares.

\paragraph{Composition of production.}
Table~\ref{tab:composition_shares} reports the three cost shares that
correspond to the model's Cobb--Douglas exponents. They sum to one by
construction and require no price assumption: the shares \emph{are} the
composition. Services roughly doubled the share of costs going to AI
inputs, from $1.1$ to $2.3$ per cent between $1997$ and $2023$, and shed seven and a half points of labour
share. Manufacturing's AI share is where it was in $1997$. The compute
sector spends about a tenth of its costs on AI inputs, buying its own
sector's output.

\begin{table}[H]
\centering\small
\begin{tabular}{@{}lrrrr@{}}
\toprule
& $1997$ & $2005$ & $2015$ & $2023$\\
\midrule
\multicolumn{5}{@{}l}{\textit{Services (excluding information and computer services)}}\\
\quad AI inputs & $1.11$ & $1.35$ & $2.17$ & $2.31$\\
\quad Capital   & $37.95$ & $39.15$ & $42.22$ & $44.25$\\
\quad Labour    & $60.94$ & $59.49$ & $55.61$ & $53.43$\\
\midrule
\multicolumn{5}{@{}l}{\textit{Manufacturing}}\\
\quad AI inputs & $1.15$ & $1.36$ & $1.22$ & $1.20$\\
\quad Capital   & $40.66$ & $44.81$ & $49.16$ & $51.72$\\
\quad Labour    & $58.19$ & $53.83$ & $49.62$ & $47.08$\\
\midrule
\multicolumn{5}{@{}l}{\textit{Compute ($511$, $514$, $5415$)}}\\
\quad AI inputs & $12.09$ & $9.95$ & $8.70$ & $10.00$\\
\quad Capital   & $22.20$ & $31.63$ & $33.06$ & $35.28$\\
\quad Labour    & $65.71$ & $58.42$ & $58.24$ & $54.72$\\
\bottomrule
\end{tabular}
\caption{Composition of production: cost shares in per cent, summing to
$100$ by construction.}
\label{tab:composition_shares}
\vspace{2pt}
\centering\begin{minipage}{0.92\textwidth}
\footnotesize\emph{Note.} Shares of the model-relevant cost base, AI
inputs plus capital plus labour, so that materials, energy and non-AI
purchased services are netted out of both numerator and denominator,
matching a technology that uses no other intermediate. AI inputs are
purchases of data processing and hosting ($514$), software publishing
($511$) and computer-systems design ($5415$) from the BEA use tables;
capital and labour compensation from KLEMS. Capital compensation is the
KLEMS residual and therefore includes pure profit. With a markup $\nu=1.2$ on
revenue, the AI and labour elasticities are $\nu$ times their measured shares
and capital is the remainder, $\beta=1-\nu\,(\text{AI share}+\text{labour
share})$. On the $2019$--$2023$ averages this gives $0.32$ for services and
$0.40$ for manufacturing; Section~\ref{subsec:calibration} sets
$\beta_S=0.32$ and $\beta_M=0.40$. NAICS $525$ is excluded, its value
added being too small relative to its purchases for the ratio to be
meaningful. \emph{Sources:} BEA--BLS KLEMS; BEA summary use tables;
author's calculations.
\end{minipage}
\end{table}

\paragraph{Contributions to growth.}
Table~\ref{tab:growth_contributions} compares the two most recent
decades. Services growth accelerated by $0.8$ percentage points a year,
and the acceleration sits almost entirely in two rows: other bought-in
services and the residual. The contribution of AI inputs is below a tenth
of a point in both periods and does not rise. Manufacturing's decline is
a materials and energy story with nothing AI-shaped in it. The compute
sector is where both output and the residual accelerate.

\paragraph{Measurement.}
Two features of the deflator push the measured AI contribution down.
First, only data processing ($514$) can be deflated: the Bureau of Labor
Statistics publishes no price index for computer-systems design, and the
publishing index stops in $2022$, so those purchases stay in the
residual services category. Second,
the index that does exist rises by about $0.9$ per cent a year over the
sample. \textcite{byrne_corrado_sichel_2018} construct cloud-computing
prices that fall far faster than the official indexes, and
\textcite{byrne_corrado_2017} make the same case for ICT service prices
generally. If they are right, real AI input growth, and its contribution,
are larger than reported here.
The conclusion is nonetheless robust to a wide correction. For AI to
account for the $+0.49$ acceleration in bought-in services, real AI input
growth would have to have accelerated by roughly $36$ percentage points a
year. A deflator that falls $10$ per cent a year, roughly the
Byrne--Corrado--Sichel correction, raises the AI contribution only to about
$0.19$ points.

\begin{table}[H]
\centering\small
\begin{tabular}{@{}lrrr@{}}
\toprule
& $2005$--$15$ & $2015$--$24$ & change\\
\midrule
\multicolumn{4}{@{}l}{\textit{Services (excluding information and computer services)}}\\
\quad Output growth & $+1.81$ & $+2.64$ & $+0.82$\\
\quad AI inputs, narrow ($514$) & $+0.05$ & $+0.06$ & $+0.01$\\
\quad AI inputs, broad ($514,511,5415$) & $+0.09$ & $+0.08$ & $-0.01$\\
\quad Other purchased services & $+0.65$ & $+1.14$ & $+0.49$\\
\quad IT and software capital & $+0.18$ & $+0.19$ & $+0.01$\\
\quad Other capital & $+0.29$ & $+0.35$ & $+0.06$\\
\quad Labour & $+0.48$ & $+0.48$ & $+0.00$\\
\quad Energy and materials & $+0.09$ & $+0.10$ & $+0.01$\\
\quad TFP (residual) & $+0.08$ & $+0.37$ & $+0.28$\\
\midrule
\multicolumn{4}{@{}l}{\textit{Manufacturing}}\\
\quad Output growth & $-0.07$ & $-0.25$ & $-0.18$\\
\quad AI inputs, broad & $+0.00$ & $+0.01$ & $+0.01$\\
\quad IT and software capital & $+0.05$ & $+0.02$ & $-0.04$\\
\quad Other capital & $+0.25$ & $+0.36$ & $+0.11$\\
\quad Labour & $-0.13$ & $+0.05$ & $+0.19$\\
\quad Energy and materials & $-0.19$ & $-0.81$ & $-0.62$\\
\quad TFP (residual) & $+0.16$ & $+0.15$ & $-0.02$\\
\midrule
\multicolumn{4}{@{}l}{\textit{Compute ($511$, $514$, $5415$)}}\\
\quad Output growth & $+5.57$ & $+9.54$ & $+3.96$\\
\quad AI inputs, broad & $+0.20$ & $+0.68$ & $+0.48$\\
\quad IT and software capital & $+0.96$ & $+1.38$ & $+0.42$\\
\quad Labour & $+1.26$ & $+1.33$ & $+0.07$\\
\quad TFP (residual) & $+1.77$ & $+3.61$ & $+1.83$\\
\bottomrule
\end{tabular}
\caption{Contributions to output growth, percentage points per year.}
\label{tab:growth_contributions}
\vspace{2pt}
\centering\begin{minipage}{0.92\textwidth}
\footnotesize\emph{Note.} Within each sector the component rows sum to
output growth; the two AI rows are alternative measures of the same
object and the broad one is used in the sum. The AI rows end in $2023$,
the last year of the BEA use tables. AI inputs are deflated with the
producer price index for data processing ($5182$); the residual services
price is backed out of the KLEMS services bucket net of the AI component.
\emph{Sources:} BEA--BLS KLEMS; BEA summary use tables; BLS
\texttt{PCU51825182}; author's calculations.
\end{minipage}
\end{table}

\paragraph{Implications for $B_A$.}
Services total factor productivity contributes $0.37$ percentage points a
year over $2015$--$2024$, against $0.08$ over the preceding decade. That
is a small acceleration measured over a window containing only two
post-$2022$ years, and it is not separable from anything else in a Solow
residual. The accounts do not yet record an AI productivity effect in adopting
sectors, and cannot estimate one. That asymmetry is why $B_A$ enters as a scenario axis
(Section~\ref{sec:results}), and why the baseline sets $B_A=1$.

\subsection{The Final-Good Elasticity
\texorpdfstring{$\sigma_Y$}{sigma_Y}}
\label{sec:sigma-y}
Services and manufactured goods are complements in final demand: every
estimate of $\sigma_Y$ is below one, and the preferred one is $0.734$.
Section~\ref{subsec:estimated_elasticities} reports that estimate; this
appendix gives the data, the specifications and a second estimate on
household final expenditure.

\begin{table}[H]
\centering\small
\begin{tabular}{@{}lrrrr@{}}
\toprule
Specification & $\sigma_Y$ & s.e. & $95\%$ CI & $N$\\
\midrule
\emph{Value added by industry}\\
\quad Panel, levels, country and year effects (\emph{preferred}) & $0.734$ & $0.180$ & $[0.38,\,1.09]$ & $1{,}156$\\
\quad Panel, first differences, country and year effects & $0.394$ & $0.109$ & $[0.18,\,0.61]$ & $1{,}115$\\
\qquad including information and communication & $0.396$ & $0.109$ & $[0.18,\,0.61]$ & $1{,}115$\\
\quad Panel, five-year differences & $0.417$ & $0.128$ & $[0.17,\,0.67]$ & $951$\\
\quad Panel, ten-year differences & $0.442$ & $0.149$ & $[0.15,\,0.73]$ & $746$\\
\quad United States alone, first differences & $0.625$ & $0.181$ & $[0.27,\,0.98]$ & $27$\\
\midrule
\emph{Household final expenditure}\\
\quad Panel, levels, country and year effects & $0.768$ & $0.172$ & $[0.43,\,1.11]$ & $941$\\
\quad Panel, first differences, country and year effects & $0.503$ & $0.090$ & $[0.33,\,0.68]$ & $941$\\
\quad Panel, five-year differences & $0.626$ & $0.098$ & $[0.43,\,0.82]$ & $771$\\
\quad Panel, ten-year differences & $0.633$ & $0.137$ & $[0.36,\,0.90]$ & $601$\\
\quad United States alone, first differences & $0.491$ & $0.296$ & $[-0.09,\,1.07]$ & $29$\\
\bottomrule
\end{tabular}
\caption{The final-good elasticity of substitution, estimated on
equation~\eqref{eq:sigma_y}.}
\label{tab:sigma_y}
\vspace{2pt}
\centering\begin{minipage}{0.92\textwidth}
\footnotesize\emph{Note.} Ordinary least squares, standard errors
clustered by country. The value-added panel has $41$ countries and the
final-expenditure panel $34$, both for $1995$--$2024$. The US-only rows have
$27$ and $29$ annual observations and are shown for comparison with
single-country work.
\emph{Sources:} OECD annual national accounts \parencite{oecd2026nama}.
\end{minipage}
\end{table}
The two measures agree. In levels the elasticity is $0.73$ on value added and
$0.77$ on final expenditure; in first differences it is $0.39$ and $0.50$.
The preferred interval, $[0.38,\,1.09]$, includes one, and the first
differences exclude it.

\paragraph{Data.}
The data are annual national accounts published by the OECD
\parencite{oecd2026nama}: gross value added at current prices and in
chain-linked volumes (dataflow \texttt{DSD\_NAMAIN10@DF\_TABLE6}) and
employment in persons by detailed activity (\texttt{DF\_TABLE7}), by ISIC
Rev.~4 section, $1995$--$2024$. Manufacturing is section C; services are
market services excluding information and communication (G, H, I, K, L, M,
N, P, Q, R, S), matching the ``excluding ICT'' convention used for
$\alpha_j$ and keeping the AI-producing sector out of the AI-buying one.
Public administration, households and extraterritorial bodies are excluded
as non-market. After dropping country aggregates and countries observed for
fewer than ten years, the panel has $1{,}156$ country-years across $41$
countries, against $28$ annual observations for the United States alone.

\paragraph{Construction.}
Chain-linked volumes are not additive across activities, so a sector's
volume growth is the average of its component sections' log growth rates,
weighted by their nominal shares in the current and previous year (a
T\"ornqvist index). The index is normalised to one in each country's first
year, so only within-country movement is informative, and the specifications
are in differences or carry country effects.

\paragraph{Specification.}
The final-good aggregator implies
\begin{equation}
\ln\!\left(\frac{Y_S}{Y_M}\right)
=
\sigma_Y\ln\!\left(\frac{\omega}{1-\omega}\right)
-
\sigma_Y\ln\!\left(\frac{P_S}{P_M}\right),
\label{eq:sigma_y}
\end{equation}
so $\sigma_Y$ is minus the slope of log relative quantity on log relative
price. We estimate equation~\eqref{eq:sigma_y} by OLS, in levels with country and
year effects (preferred) and in one-, five- and ten-year differences, with
standard errors clustered by country. The five- and ten-year differences
overlap, and carry country and year effects as well.

\paragraph{Final expenditure.}
Value added counts everything an industry produces, including what goes to
investment, exports and other industries, whereas the model's final good is
demanded by households and for investment.
\textcite{herrendorf2013structural} estimate the same aggregator on US time
series with a share system that allows non-homothetic terms, and show that the
choice between value-added and final-expenditure categories moves the US
elasticity from $0.002$ to $0.85$. We therefore estimate our equation on
household final consumption expenditure, split into goods (durable,
semi-durable and non-durable) and services, from the same OECD accounts
(dataflow \texttt{DF\_TABLE5\_T117}). The goods volume is a T\"ornqvist index of
its three components, and each price is the ratio of current-price to
chain-linked expenditure.

\paragraph{Levels and differences.}
A levels regression on trending series is informative only if its residuals
are stationary \parencite{herrendorf2015sectoral}. The Kao
\parencite{kao1999spurious} panel test on the levels residuals does not reject
the absence of cointegration for value added ($p=0.13$) and rejects it for
final expenditure at the $10\%$ level ($p=0.08$). Long differences, which
interpolate between the two specifications, give $0.42$ and $0.44$ on value
added at five and ten years and $0.63$ on final expenditure. The baseline
$\sigma_Y=0.734$ is the value-added levels estimate, close to the
final-expenditure levels estimate ($0.77$) and above the long differences on
value added.

\subsection{The Data-Generation Elasticity
\texorpdfstring{$\eta$}{eta}}
\label{sec:eta-ce}
The data externality runs through $D=C^{\eta}$
(equation~\eqref{eq:toy_data}): consumption creates data that households
do not internalise, and $\eta$ is the elasticity of the data flow to
consumption. Most of the literature assumes proportionality.
\textcite{jones2020nonrivalry} assume that each unit of consumption
creates one unit of data, and \textcite{farboodi2021model} treat data as a
by-product of each transaction. We know of no published estimate.
\textcite{freeman2023data} set the exponent on output at $0.2$ by hand.
\textcite{abis2024changing} estimate $0.56$ for data produced by
data-management labour. This appendix estimates an Engel curve for online
spending, the relationship between online spending and total expenditure,
as the observable closest to the data a purchase generates, and asks whether
it is consistent with proportionality. We call total
expenditure less spending in the categories that carry the survey's online
question \emph{net expenditure}.

\begin{table}[H]
\centering\small
\begin{tabular}{@{}lrrrr@{}}
\toprule
Specification & $\hat\eta$ & s.e. & $95\%$ CI & $N$\\
\midrule
\emph{Core:} online spending on net expenditure, PPML & $0.894$ & $0.089$ & $[0.72,\,1.07]$ & $52{,}936$\\
\midrule
\multicolumn{5}{@{}l}{\emph{Robustness of the core}}\\
\quad 2018--19 only & $1.230$ & $0.161$ & $[0.91,\,1.55]$ & $16{,}291$\\
\quad 2023--25 only & $0.867$ & $0.096$ & $[0.68,\,1.05]$ & $36{,}645$\\
\quad Trimming the top $1\%$ of expenditure & $0.832$ & $0.107$ & $[0.62,\,1.04]$ & $52{,}406$\\
\quad Unweighted & $0.938$ & $0.080$ & $[0.78,\,1.09]$ & $52{,}936$\\
\midrule
\multicolumn{5}{@{}l}{\emph{Total expenditure, which includes the purchases being explained}}\\
\quad PPML & $1.395$ & $0.073$ & $[1.25,\,1.54]$ & $52{,}936$\\
\midrule
\multicolumn{5}{@{}l}{\emph{Margins of the core}}\\
\quad Extensive: probability of any online purchase (logit) & $0.474$ & $0.023$ & --- & $52{,}936$\\
\quad Intensive: $\ln$ online spending, online $>0$ (OLS) & $0.445$ & $0.031$ & --- & $8{,}254$\\
\midrule
\multicolumn{5}{@{}l}{\emph{Aggregate check: growth of online retail sales on growth of retail sales (OLS)}}\\
\quad Four-quarter growth & $0.707$ & $0.353$ & $[0.01,\,1.40]$ & $103$\\
\quad Four-quarter growth, with a time trend & $0.824$ & $0.322$ & $[0.19,\,1.45]$ & $103$\\
\quad Four-quarter growth, excluding 2020--21 & $1.082$ & $0.252$ & $[0.59,\,1.58]$ & $95$\\
\quad Annual growth & $0.669$ & $0.386$ & $[-0.09,\,1.43]$ & $25$\\
\bottomrule
\end{tabular}
\caption{Elasticity of online spending to expenditure}
\label{tab:eta_ce}
\vspace{2pt}
\centering\begin{minipage}{0.92\textwidth}
\footnotesize\emph{Note.} PPML is Poisson pseudo-maximum likelihood.
Weights are \texttt{FINLWT21}; standard errors are clustered by consumer
unit. Controls: log family size, age of the reference person and its
square, education, region, population-size class and quarter. The logit
entry is the weighted-average elasticity of the probability. The aggregate
panel uses quarterly data, $1999$Q4 to $2026$Q2, and Newey--West standard
errors.
\emph{Sources:} U.S.\ Bureau of Labor Statistics, Consumer Expenditure
Surveys, Interview Survey public-use microdata, $2018$--$2024$
\parencite{bls2025cepumd}; U.S.\ Census Bureau retail e-commerce sales and
advance retail sales, via FRED \parencite{census2026ecom,census2026retail}.
\end{minipage}
\end{table}
The core interval, $[0.72,\,1.07]$, contains one, and the variants range from
$0.8$ to $1.2$. The aggregate check gives $0.7$ to $1.1$. A proportional
response, as in \textcite{jones2020nonrivalry}, is consistent with the data.
We therefore set $\eta=0.9$, the core estimate rounded. Two limits apply. The
measure covers $0.4\%$ of consumption and assumes that a dollar spent online
creates a fixed amount of data, with online purchases standing in for all data
generation. And it compares households with different spending, whereas the
model scales consumption up for everyone; the two coincide under proportional
scaling. The sensitivity analysis varies $\eta$ over a range wider than the
interval.

\paragraph{Data.}
The data are the public-use microdata of the Consumer Expenditure Interview
Survey, published by the U.S.\ Bureau of Labor Statistics
\parencite{bls2025cepumd}: the annual files for $2018$ to $2024$, with the
Bureau's data dictionary and user guide
\parencite{bls2025cedict,bls2025ceguide}. The survey interviews a rotating
panel of consumer units, up to four times each, and records every expense for
the three months before the interview. We use three tables. The household
table (FMLI) gives total expenditure, family income, the survey weight and
demographics. The expense table (MTBI) gives the cost of every expense record.
For some categories the detail files record the answer to ``was this purchased
online or in person?'': appliances and household equipment, clothing,
household repairs and service contracts, home furnishings, food and beverage
expenditure patterns, family care and education, subscriptions, memberships and
entertainment, utilities, and miscellaneous expenses. We call these the flagged
categories. The Bureau asked the question in $2018$Q3 to $2019$Q1 and from
$2023$Q2 to $2025$Q1. $2018$Q2 is a roll-out quarter with $189$ flagged records
and we drop it; the categories carry no flag from $2019$Q2 to $2023$Q1. We
exclude vehicle purchases and operating expenses, which are lumpy and almost
never made online. The aggregate check uses the Census Bureau's quarterly retail
e-commerce sales and advance retail sales, $1999$Q4 to $2026$Q2
\parencite{census2026ecom,census2026retail}.

\paragraph{Merge.}
The online answer sits in the detail file and the cost in MTBI. We link them on
the household interview and the record number, and sum cost by purchase mode
for each household interview: online spending (code $1$), in-person spending
and other modes, with flagged spending as their sum. Total expenditure is the
sum of the previous-quarter and current-quarter expenditure variables in the
household table, which together cover the three-month recall. The estimation
sample is $52{,}936$ household interviews from $26{,}566$ consumer units.
Flagged spending is $1.2\%$ of total expenditure on average and online spending
$0.4\%$; $36\%$ of flagged spending is online, and $16\%$ of interviews report
any online purchase.

\paragraph{Core specification.}
For household $i$ we estimate
\begin{equation}
\mathbb{E}\!\left[o_i\mid c_i^{\mathrm{net}},Z_i\right]
=\exp\!\left(\alpha+\eta\,\ln c_i^{\mathrm{net}}+Z_i'\gamma\right),
\qquad
c_i^{\mathrm{net}}=c_i-f_i,
\label{eq:eta_core}
\end{equation}
where $o_i$ is online spending, $c_i$ total expenditure, $f_i$ flagged spending
and $Z_i$ the controls in the table note. We use Poisson pseudo-maximum
likelihood \parencite{santossilva2006log}. Most households report no online
purchase in the quarter, which a regression in logs would discard, and the
estimator is consistent for the conditional mean whatever the distribution of
$o_i$, so $\eta$ is the elasticity of mean online spending. The regressor is net
expenditure because online purchases are part of total expenditure: a household
that buys a laptop online raises both sides of the regression with the same
dollars, which pulls the slope upward, and the estimator weights most heavily
the households with large online purchases. Net expenditure removes that link.

\paragraph{Robustness.}
The core estimate is stable across the variants in the table. It is $0.83$ with
the top percentile of expenditure trimmed, $0.89$ in the full sample and $0.94$
unweighted; it is $0.87$ in the recent period and $1.23$ in the earlier one,
whose interval contains the others. The regression that keeps flagged
spending in the regressor gives $1.40$; the gap to the core measures the
mechanical link. Measurement error in total expenditure would bias the core
downward, so $0.89$ does not overstate the elasticity on that count. The two
margins add to $0.92$, close to the core estimate: the probability of any online purchase has an elasticity of
$0.47$ and the amount spent given a purchase $0.45$. The aggregate series, in
growth rates, gives elasticities between $0.67$ and $1.08$ with wide intervals;
the rise of online retail from $0.8\%$ of retail sales in $2000$ to about
$18\%$ is a trend, and the growth specifications remove it.

\subsection{Units and Conversions}
\label{app:units}
\label{app:carbon_tax_mapping}
The model is solved in normalized units; all reported dollar and
tonne figures are conversions. This subsection states each convention
once, so that no conversion is ever applied twice.

\paragraph{Carbon stock.}
The stock $M_t$ is in model units, normalized so that the
pre-industrial stock is $M_{PI}=29.0$ and the present-day reference
is $M_{\mathrm{ref}}=44.8$. The map to physical units uses the
pre-industrial atmospheric carbon content of $588$~GtC: one model
unit is $588/M_{PI}\approx20.3$~GtC, so
$M_{\mathrm{ref}}\approx908$~GtC, the current atmospheric stock.
Stock outcomes are reported as percentage changes, which are
invariant to this scale.

\paragraph{Emissions.}
Sectoral emissions $E_t^k=(1-\mu_t^k)\phi_E^k y_t^k/(1-\Gamma_t)$ (with $y^S=Y^S$,
$y^M=Y^M$, $y^X=X$) are model-unit flows denominated in output units;
they enter the stock one for one
(equation \eqref{eq:climate_law_motion}). Because the raw levels
carry the output normalization, emissions are reported only as
percentage changes, never in raw model units.

\paragraph{Carbon tax and the SCC.}
Internally, $\tau$ is denominated in final-good units per model
emission unit. The dollar conversion has three steps. First, dollars per model
emission unit,
\begin{equation}
 \tau_{\$/\text{unit}}
 =
 \tau\cdot
 \frac{\mathrm{GDP}_{\mathrm{anchor}}}
 {Y^{\mathrm{bench}}_{LF}}.
 \label{eq:app_tax_conversion}
\end{equation}
Second, one model emission unit is $588/M_{PI}\approx20.3$~GtC, so dividing by
$(588/M_{PI})\cdot10^{9}$ gives dollars per tonne of carbon. Third, dividing
by $44/12\approx3.67$ gives dollars per tonne of CO$_2$
\parencite[footnote~16]{carattini_climate_2023}. Here $Y^{\mathrm{bench}}_{LF}$ is benchmark laissez-faire output and
$\mathrm{GDP}_{\mathrm{anchor}}$ is the dollar value assigned to it.
We set the anchor to \emph{measured} output.
\textcite{carattini_climate_2023} fix aggregate output at US GDP
(\$20 trillion) and read the carbon price off it;
\textcite{mourelon2024cpu} use the same conversion. Because our sectors
cover services, manufacturing and compute, the anchor is their measured value added, \$19.8 trillion (BEA-BLS
KLEMS, $2022$), which excludes utilities, construction, farms, mining
and government. Three consequences follow. First, all economies, no-AI,
baseline, the in-house variant, convert on the \emph{same} anchor, so
cross-model dollar statements are comparable by construction. Second,
the benchmark SCC is an \emph{output} of the model:
equation \eqref{eq:app_scc} evaluated at the competitive no-AI steady
state gives \$23.4/tCO$_2$. The \$22.2 of Section~\ref{sec:results} is the
first-best no-AI economy, where the tax has lowered the stock.
The scale carries no allocative content, and
we have verified this directly: re-solving at anchors of \$9.7,
\$19.8 and \$38.3 trillion leaves emissions, output, hours,
consumption and the carbon stock identical to machine precision, while
every dollar figure scales one-for-one with the anchor. Third, every
dollar figure is per tonne of CO$_2$: the carbon-to-CO$_2$ factor
($44/12\approx3.67$) is applied once, in the last step of the conversion
above, and nowhere downstream.
\textcite{carattini_climate_2023} report a benchmark SCC of
\$17.2/tCO$_2$ on this construction. The \$48.4 that appears in the
same lineage is not their social cost of carbon but the tax
\textcite{mourelon2024cpu} require to cut emissions by $20\%$, a
quantity target taken from the American Clean Energy and Security Act.
The two are different objects, and we anchor on neither.

\paragraph{Damages.}
$\Gamma_t$ is a dimensionless share of gross output ($3.7\%$ at
$M_{\mathrm{ref}}$); it needs no conversion.

\paragraph{Welfare.}
Welfare comparisons are reported as consumption-equivalent variations
(CEV). Let $\{C_t,L_t\}$ be the path (or constant steady state) being
evaluated, $(C^0,L^0)$ the reference, and write
$u(C)=C^{1-\sigma}/(1-\sigma)$ and $v(L)=\chi L^{1+\psi}/(1+\psi)$ for
the two components of period welfare
\eqref{eq:lifetime_welfare}. Because hours are endogenous, we report
two measures and lead with the first.
The \emph{leisure-inclusive} CEV is the model's own welfare criterion.
It is the permanent proportional increase $\lambda$ in reference
consumption, with reference hours held at $L^0$, that equates
annuitized lifetime utility:
\begin{equation}
 u\!\left((1+\lambda)\,C^{0}\right)-v(L^{0})
 \;=\;
 \frac{\sum_t\beta^t\bigl[u(C_t)-v(L_t)\bigr]}
      {\sum_t\beta^t}.
 \label{eq:app_cev_leisure}
\end{equation}
The \emph{consumption-only} CEV drops the labour term from both sides,
\begin{equation}
 u\!\left((1+\lambda_C)\,C^{0}\right)
 \;=\;
 \frac{\sum_t\beta^t\,u(C_t)}{\sum_t\beta^t},
 \label{eq:app_cev_consumption}
\end{equation}
so it measures the consumption cost alone and does not credit hours
released by AI as a gain. The two coincide when hours are unchanged and
diverge whenever AI moves the labour margin, which it does in every
scenario; reporting both keeps the size of that wedge visible rather
than buried in a choice of criterion. Under the inelastic-hours variant
of Appendix~\ref{app:frisch_gap} the labour term is constant by
construction and the two measures collapse to
\eqref{eq:app_cev_consumption}. The CEV is reported at two
horizons: the \emph{long-run} comparison holds each steady state
forever, while the \emph{transition} comparison evaluates the full
perfect-foresight adoption path against a no-further-AI reference,
thereby pricing in the front-loaded capital build-out and discounting
the slowly accumulating climate damage. The two horizons answer
different questions and are kept separate throughout; steady-state
and transition numbers are never mixed in a single comparison.

\section{Robustness Checks}
\label{app:robust_grid}

This appendix examines how the quantitative results of
Section~\ref{sec:results} depend on the calibration. We vary one parameter
at a time, holding the remaining parameters at their baseline values and
re-solving the relevant equilibrium. Two outcomes are of interest: the
change in emissions and the domestic social cost of carbon (SCC) following
AI adoption, and the difference between the Pigouvian and second-best
carbon taxes.

Unless otherwise indicated, AI economies are evaluated at their
first-best steady states and compared with the first-best no-AI economy.
The SCC is reported in dollars per tonne of CO$_2$; the no-AI benchmark
is \$22.2/tCO$_2$. The Pigouvian tax is the first-best SCC of the
corresponding AI economy. The second-best tax is the welfare-maximizing
constant carbon tax when GenAI market power and uncompensated data
remain uncorrected. We express the tax gap as a percentage of the
Pigouvian tax. Its decomposition is measured in percentage points of
that tax. Tax-gap sensitivities below use the skeptic scenario
($B_A=1$), except where otherwise stated.

\subsection{Environmental Effects of AI}
\label{app:robust_environment}

\paragraph{AI intensity.}
The AI input shares at full diffusion are uncertain. We therefore vary
$(\alpha_S,\alpha_M)$ around the baseline $(0.20,0.10)$ and re-solve all
three AI-productivity scenarios. Table~\ref{tab:alpha_grid} shows that
emissions and the SCC rise relative to the no-AI first best in all nine
cases. The size of the increase is sensitive to AI intensity: in the
skeptic scenario, the emissions response ranges from 2.0 to 8.8 per
cent, while the SCC ranges from \$22.7 to \$25.1/tCO$_2$. At high AI
intensity and transformative productivity, emissions rise by 32.3 per
cent and the SCC reaches \$36.2/tCO$_2$. The sign of the output response
is less robust: with low AI intensity, output still falls by 0.6 per
cent in the productive scenario.

\begin{table}[htbp]
\centering\small
\renewcommand{\arraystretch}{1.10}
\setlength{\tabcolsep}{4pt}
\begin{tabular}{@{}lrrrrrrrrrr@{}}
\toprule
& \multicolumn{3}{c}{Skeptic} & \multicolumn{3}{c}{Productive}
& \multicolumn{3}{c}{Transformative} & \\
\cmidrule(lr){2-4}\cmidrule(lr){5-7}\cmidrule(lr){8-10}
$(\alpha_S,\alpha_M)$ & $Y$ & $E$ & SCC & $Y$ & $E$ & SCC
& $Y$ & $E$ & SCC & Gap\\
\midrule
$(0.10,0.05)$ & $-4.4$ & $+2.0$ & 22.7 & $-0.6$ & $+5.4$ & 24.1
& $+3.4$ & $+8.8$ & 25.6 & 34.5\\
$(0.20,0.10)$ & $-3.4$ & $+6.3$ & 24.2 & $+5.5$ & $+14.4$ & 27.7
& $+15.2$ & $+22.9$ & 31.7 & 61.6\\
$(0.25,0.13)$ & $-2.3$ & $+8.8$ & 25.1 & $+10.1$ & $+20.1$ & 30.1
& $+23.8$ & $+32.3$ & 36.2 & 70.6\\
\bottomrule
\end{tabular}
\caption{Robustness to sectoral AI intensities. Output ($Y$) and emissions
($E$) are percentage deviations from the first-best no-AI steady state;
SCC is in \$/tCO$_2$. The final column reports the tax gap at $B_A=1$,
as a percentage of the Pigouvian tax. The productivity scenarios have
$B_A=1$, $1.5$, and $2.25$, respectively.}
\label{tab:alpha_grid}
\end{table}

\paragraph{Compute emissions.}
The carbon intensity of electricity used for compute is an important
source of uncertainty. Table~\ref{tab:phi_ec_ladder} compares the
baseline with a zero-emissions compute sector and a higher-intensity
case corresponding approximately to a coal-dominated electricity mix.
With clean compute, emissions fall by 2.8 per cent in the skeptic
scenario, rather than rising as in the baseline. They still rise in the
productive and transformative scenarios, reflecting the expansion of
downstream activity. The SCC, however, exceeds its no-AI value even
when compute produces no emissions, because compute remains an
additional input exposed to climate damages. Thus the SCC result is
more robust than the sign of the emissions response.

\begin{table}[htbp]
\centering\small
\renewcommand{\arraystretch}{1.10}
\begin{tabular}{@{}lrrrrrrr@{}}
\toprule
& \multicolumn{2}{c}{Skeptic} & \multicolumn{2}{c}{Productive}
& \multicolumn{2}{c}{Transformative} & \\
\cmidrule(lr){2-3}\cmidrule(lr){4-5}\cmidrule(lr){6-7}
$\phi_E^X$ & $E$ & SCC & $E$ & SCC & $E$ & SCC & Gap\\
\midrule
$0$ (clean compute) & $-2.8$ & 23.1 & $+4.8$ & 26.4 & $+13.0$ & 30.2 & 57.1\\
$0.0587$ (baseline, pre-scaling) & $+6.3$ & 24.2 & $+14.4$ & 27.7
& $+22.9$ & 31.7 & 61.6\\
$0.081$ (high intensity) & $+9.7$ & 24.6 & $+17.8$ & 28.1
& $+26.5$ & 32.2 & 62.4\\
\bottomrule
\end{tabular}
\caption{Robustness to compute emission intensity. Emissions are
percentage deviations from the first-best no-AI economy; SCC is in
\$/tCO$_2$. The gap is evaluated at $B_A=1$. The intensity grid uses
the pre-scaling values; the calibrated baseline intensity is $0.0610$
(Appendix~\ref{app:calib_closed_form}).}
\label{tab:phi_ec_ladder}
\end{table}

\paragraph{Final-good substitution.}
Changing the elasticity of substitution between services and manufacturing
from $\sigma_Y=0.39$ to $1.09$ has little effect on the baseline AI
scenario. Emissions rise by 6.2--6.6 per cent, the domestic SCC remains
approximately \$24.2/tCO$_2$, and the second-best tax ranges
from 37.7 to 39.7 per cent of the Pigouvian tax. These values bracket
the calibrated elasticity of $0.734$ (Appendix~\ref{sec:sigma-y}).

\subsection{Sensitivity of the Carbon-Tax Gap}
\label{app:robust_taxgap}

\paragraph{Baseline and interpretation.}
Table~\ref{tab:taxgap} records the benchmark tax gap in the three
AI-productivity scenarios. At $B_A=1$, the Pigouvian tax is
\$24.2/tCO$_2$ and the second-best constant tax is \$9.3/tCO$_2$,
or 38.4 per cent of the Pigouvian benchmark. The remaining 61.6 per
cent is attributed to market power (17.1 percentage points), unpriced
data (41.6 points), and a residual timing component (2.9 points).
The latter arises from comparing a constant tax optimized over the
transition with a Pigouvian tax evaluated at the steady state; it is
not an additional production distortion. The gap declines with higher
AI productivity, though it remains above one half of the Pigouvian tax.
The decline comes mostly from the data component, which falls from
41.6 to 32.6 points; market power falls from 17.1 to 15.0 points.

\begin{table}[htbp]
\centering\small
\renewcommand{\arraystretch}{1.10}
\begin{tabular}{@{}lrrr@{}}
\toprule
& Skeptic & Productive & Transformative\\
& $B_A=1$ & $B_A=1.5$ & $B_A=2.25$\\
\midrule
Pigouvian tax (\$/tCO$_2$) & 24.2 & 27.7 & 31.7\\
Second-best constant tax (\$/tCO$_2$) & 9.3 & 11.7 & 14.7\\
Second-best tax (\% of Pigouvian) & 38.4 & 42.3 & 46.3\\
Tax gap (\% of Pigouvian) & 61.6 & 57.7 & 53.7\\
\quad Market power (points) & 17.1 & 16.0 & 15.0\\
\quad Data externality (points) & 41.6 & 37.1 & 32.6\\
\quad Timing (points) & 2.9 & 4.6 & 6.1\\
\bottomrule
\end{tabular}
\caption{The tax gap across productivity scenarios. The Pigouvian tax
is the domestic first-best SCC. The gap is measured relative to this
tax; its Shapley decomposition, in percentage points of the Pigouvian
tax, is reported for each scenario.}
\label{tab:taxgap}
\end{table}

\paragraph{Market power and the data-generation elasticity.}
A larger GenAI markup widens the gap. Raising $\nu_A$ from $1.07$ to
$1.23$, the range supported by the sectoral markup estimates
(Appendix~\ref{app:genai_markup}), reduces the second-best tax from 43.2
to 29.8 per cent of the Pigouvian benchmark. At $\nu_A=1.40$, the
corresponding share falls to 20.8 per cent. The first-best SCC does not
change with the markup, because the planner corrects this distortion.

The contribution of unpriced data depends on its elasticity with
respect to consumption. At $\eta=0.02$, the data component of the gap
is 1.2 percentage points; at $\eta=0.56$ it is 28.7 points, and at the
baseline $\eta=0.90$ it is 41.6 points. Over the estimated interval
$[0.72,1.07]$ (Appendix~\ref{sec:eta-ce}), the second-best tax ranges from
45.0 to 32.9 per cent of the Pigouvian tax. The finding that the data
externality accounts for a substantial share of the gap therefore
extends beyond the baseline estimate, although its quantitative
contribution is sensitive to $\eta$.
\phantomsection\label{app:data_part_eta}

\paragraph{Labour supply.}
\phantomsection\label{app:frisch_gap}
The data mechanism operates partly through the response of consumption
and labour supply to carbon taxation. Recalibrating the disutility of
work to preserve benchmark hours, we obtain a second-best tax equal to
83.7 per cent of the Pigouvian benchmark with fixed hours, compared
with 38.4 per cent at the baseline Frisch elasticity of one. The data
component of the gap is approximately zero with fixed hours, but
reaches 49.9 percentage points at a Frisch elasticity of 2.84. The
market-power component is comparatively stable. This confirms the role
of the endogenous labour margin in the second-best mechanism.

\paragraph{Climate damages.}
Varying damages at the reference carbon stock from 1.2 to 7.9 per cent
changes the level of the SCC considerably, but not the sign of the
AI-induced SCC increase. Across these calibrations, AI raises the SCC
by 8.3--9.4 per cent and emissions by 5.9--6.7 per cent in the skeptic
scenario. By contrast, the second-best tax increases from 12.8 to 60.0 per
cent of the Pigouvian benchmark. Thus the environmental result is
relatively stable across these damage calibrations, while the magnitude
of the second-best tax gap is not.

Table~\ref{tab:robust_tax_sensitivity} summarizes these sensitivities.
Each row changes only the indicated parameter; the tax gap is computed
at $B_A=1$. The table reports representative endpoints and the baseline,
not a joint uncertainty exercise.

\begin{table}[htbp]
\centering\small
\renewcommand{\arraystretch}{1.10}
\begin{tabular}{@{}llrrr@{}}
\toprule
Parameter & Value & Pigouvian & Second-best tax & Gap \\
& & (\$/tCO$_2$) & (\% of Pigouvian) & (\%)\\
\midrule
GenAI markup $\nu_A$ & 1.07 & 24.2 & 43.2 & 56.8\\
& 1.12 (baseline) & 24.2 & 38.4 & 61.6\\
& 1.23 & 24.2 & 29.8 & 70.2\\
& 1.40 & 24.2 & 20.8 & 79.2\\
\addlinespace
Data elasticity $\eta$ & 0.02 & 22.9 & 79.1 & 20.9\\
& 0.56 & 23.6 & 51.6 & 48.4\\
& 0.72 & 23.9 & 45.0 & 55.0\\
& 0.90 (baseline) & 24.2 & 38.4 & 61.6\\
& 1.07 & 24.5 & 32.9 & 67.1\\
\addlinespace
Frisch elasticity & Fixed hours & 24.3 & 83.7 & 16.3\\
& $2/3$ & 24.2 & 43.7 & 56.3\\
& 1 (baseline) & 24.2 & 38.4 & 61.6\\
& 2.84 & 24.1 & 29.1 & 70.9\\
\addlinespace
Damage at $M_{\mathrm{ref}}$ & 1.2\% & 7.9 & 12.8 & 87.2\\
& 3.7\% (baseline) & 24.2 & 38.4 & 61.6\\
& 7.9\% & 51.8 & 60.0 & 40.0\\
\bottomrule
\end{tabular}
\caption{Sensitivity of the second-best tax gap. Each block varies one
parameter at a time in the skeptic scenario ($B_A=1$). The Pigouvian
tax is the first-best domestic SCC. The second-best-tax column reports the
welfare-maximizing constant tax as a percentage of that benchmark; the
gap is its complement. Values are rounded.}
\label{tab:robust_tax_sensitivity}
\end{table}

Overall, the SCC exceeds its no-AI level throughout the reported
parameter checks, including when compute is emissions-free. The
emissions response is less uniform: in the skeptic scenario, clean
compute reduces emissions. The second-best tax remains below the
Pigouvian tax, but the size of the gap depends materially on the
markup, data generation, the labour-supply response, and climate
damages. The exercise varies parameters individually; it does not
establish robustness to simultaneous changes or alternative model
structures.

\clearpage

\end{document}